\documentclass[12pt]{article}
\usepackage{graphicx}
\usepackage{xcolor}
\usepackage[ruled,vlined]{algorithm2e}
\usepackage{amsmath,epsfig,amssymb,amsfonts,amsthm,epsfig,verbatim,color,lscape,longtable,natbib,epstopdf,subfigure,graphicx,ltxtable,dcolumn,array,multirow,booktabs,adjustbox,url,mathrsfs,appendix,adjustbox,rotating,tablefootnote,algpseudocode}
\DeclareMathOperator*{\argmin}{arg\,min}

\usepackage{geometry}
\usepackage{indentfirst}
\usepackage{fancyhdr}
\usepackage{titlesec}
\usepackage{setspace}
\usepackage{fullpage}
\usepackage{arydshln}
\usepackage{subcaption}
\usepackage{colortbl}
\usepackage{caption}
\usepackage{siunitx}
\usepackage{mathtools}
\usepackage{placeins}
\usepackage{stmaryrd}
\usepackage{bm}
\usepackage{authblk}
\usepackage{enumitem}
\usepackage{hyperref}
\usepackage[protrusion=true,expansion=false]{microtype}
\usepackage{ragged2e}
\usepackage{pdfpages}
\hypersetup{colorlinks = true,
            linkcolor = blue,
            anchorcolor = blue,
            urlcolor = blue,
            citecolor = blue}

\newtheorem{Con}{Condition}

\newtheorem{Mth}{Theorem}

\newtheorem{Rem}{Remark}
\newtheorem{Cor}{Corollary}

\newcolumntype{R}[1]{>{\raggedleft\arraybackslash}p{#1}}
\newcolumntype{C}[1]{>{\centering\arraybackslash}p{#1}}
\newcommand{\myarrow}[1]{\overset{\smash{\raisebox{-0.3ex}{\scalebox{0.8}{$\rightarrow$}}}}{#1}}
\newcommand{\vz}{\myarrow{\boldsymbol{z}}}
\newcommand{\hA}{\widehat{\mathcal{A}}}
\newcommand{\nA}{n_{\widehat{\mathcal{A}}}}

\title{\vspace{-4em}\textbf{Semi-supervised M-estimation with multi-source heterogeneous data}}
\author{
    {\small\textbf{Fengchuan Zhang\textsuperscript{1,2},}}
    {\small\textbf{Jiangyu Guo\textsuperscript{3},}}
    {\small\textbf{Ruiyue Yang\textsuperscript{3},}}
    {\small\textbf{Guanzhou Chen\textsuperscript{3},\\}}
    {\small\textbf{Shuangge Ma\textsuperscript{4}},}
    {\small\textbf{Zechen Zhou\textsuperscript{3},}}
    {\small\textbf{Liang Sun\textsuperscript{3,*}, }}%
    {\small\textbf{Sanguo Zhang\textsuperscript{1,2,*}}}
}
    \date{}

\begin{document}
\maketitle
\vspace{-3em}
\begin{center}
\small
\textsuperscript{1}School of Mathematical Sciences, University of Chinese Academy of Sciences\\
\textsuperscript{2}Key Laboratory of Big Data Mining and Knowledge Management, Chinese Academy of Sciences\\
\textsuperscript{3}The NHC Key Laboratory of Geriatrics, Institute of Geriatric Medicine, Chinese Academy of Medical Sciences, Beijing Hospital/National Center of Gerontology of National Health Commission\\
\textsuperscript{4}Department of Biostatistics, Yale School of Public Health\\
\textsuperscript{*} Corresponding author\\
\textsuperscript{*} Liang Sun: \href{mailto:sunbmu@foxmail.com}{sunbmu@foxmail.com}\\
\textsuperscript{*} Sanguo Zhang: \href{mailto:sgzhang@ucas.ac.cn}{sgzhang@ucas.ac.cn}
\end{center}

\vspace{1.5em}

\begin{abstract}
In many biomedical applications, a small labeled target sample is accompanied by unlabeled data collected from different centers, times, or populations, so that the covariate distributions are heterogeneous across sources. This paper is motivated by the early screening of cognitive impairment from gait videos, where a limited number of labeled subjects from one center are supplemented by large numbers of unlabeled subjects from the same and external centers, whose gait-feature distributions differ appreciably. Existing semi-supervised methods rely mainly on the assumption that the labeled and unlabeled covariates are homogeneous, which makes them unsuitable for multi-source heterogeneous unlabeled data. When all unlabeled data are pooled indiscriminately, they can even perform worse than using only the labeled data. To address this limitation, we propose a semi-supervised M-estimation method tailored to multi-source heterogeneous unlabeled data. The method employs a moment similarity criterion to select and leverage informative unlabeled data. By integrating a concave multi-directional separation penalty with minimum spanning tree-based clustering, it adaptively filters out non-informative unlabeled domains and makes efficient use of the informative ones. Additionally, we develop a computationally efficient algorithm. Simulations and the gait-video analysis show that the proposed approach improves on the supervised and existing semi-supervised methods and yields interpretable findings. We also establish the selection consistency, consistency and asymptotic normality of the estimator and characterize the trade-off between bias and variance relative to the supervised estimator.
\end{abstract}
{\it Keywords:} Semi-supervised learning, covariate shift, multi-source data, concave multi-directional separation penalty, projection method

\newpage
\doublespacing

\section{Introduction}\label{(section 1)}
\noindent In many practical applications, obtaining responses (outcomes) from study subjects is costly, whereas collecting covariate data is much more affordable \citep{chapelle2009semi}. For instance, automatically extracting covariate information is straightforward in analyzing electronic medical records (EMRs), but manually labeling each observation is extremely time-consuming \citep{gronsbell2018semi}. Similar situations are also common in document classification, speech recognition \citep{van2020survey}, and genome-wide association studies (GWAS) \citep{tony2020semisupervised}. Semi-supervised learning (SSL), which aims to leverage large amounts of unlabeled data along with a small set of labeled data to improve over supervised learning, has received widespread attention \citep{gronsbell2018semi}.

In biomedical applications, unlabeled data often come from several sources, such as different centers, time periods, or populations, and their covariate distributions can differ. Our motivating application is the early screening of cognitive impairment, a major public health problem in aging populations. Early identification of high-risk individuals allows timely intervention \citep{sims2023donanemab,little2018reversible}, and gait-based video monitoring is a promising noninvasive screening tool because it can capture kinematic changes that precede overt clinical symptoms \citep{sui2022review,vcepukaityte2024early}. In our study, a small number of subjects from one center have an assessed frailty status, a phenotype closely associated with cognitive decline. Many more subjects from the same center and from an external center have gait videos but no frailty assessment. The covariates are functional principal component features of joint-angle trajectories extracted from the videos, and the outcome is frailty status. Gait features differ across centers because of differences in recording environments and population characteristics \citep{mc2021impact}, so the unlabeled subjects cannot be assumed to share the covariate distribution of the labeled subjects. The practical question is which unlabeled subjects should be used.

Whether unlabeled data help depends on how the parameter of interest relates to the covariate distribution \citep{gronsbell2018semi}. When the working model is correctly specified and the parameter depends only on $\mathrm{Pr}(y|\boldsymbol{x})$, unlabeled data bring no benefit \citep{seeger2000learning,zhang2000value,chen2023enhancing}. The gains arise mainly under misspecification, where semi-supervised estimators can be substantially more efficient than their supervised counterparts, as shown for linear regression \citep{azriel2022semi,deng2023optimal} and M-estimation \citep{zhang2019semi,song2024general}. This is the regime of our motivating study, where a simple working model is used for interpretability while the true gait--frailty relationship is unknown.

Most of these methods, however, assume identical covariate distributions in the labeled and unlabeled data \citep{azriel2022semi,tony2020semisupervised,chakrabortty2018efficient,deng2023optimal,zhang2019semi,song2024general,zhang2022high}, the ``missing completely at random'' (MCAR) condition \citep{chen2023enhancing}. This often fails with multi-source data, as in the multi-center gait study above, where spatial, temporal, and population heterogeneity makes the covariate distributions of the unlabeled sources differ from that of the labeled sample. Pooling all unlabeled data may then fail to help or even give a worse estimate than the labeled data alone, an effect known as negative transfer. In what follows, we call the labeled sample the labeled domain and the unlabeled data from each source an unlabeled domain.

In supervised settings, integrating multi-source data by density-ratio weighting is relatively mature \citep{chen2019tailoring,zhao2023residual}. In the semi-supervised setting, high covariate dimensionality and limited samples make density-ratio estimation difficult \citep{choi2022density}. Projection-based semi-supervised models, however, do not require identical covariate distributions in the labeled and unlabeled data. They exploit the observation of \citet{song2024general} that it suffices for the first- and second-order moments of a deterministically transformed covariate to converge at suitable rates to a common limit in the labeled and unlabeled data. This weaker requirement makes it feasible to select only those unlabeled domains whose moment structure is compatible with the labeled domain.

This paper develops a semi-supervised M-estimation method that uses only the informative unlabeled domains, that is, the domains whose transformed covariates have mean vectors and covariance matrices close to those of the labeled domain. We call this criterion moment similarity. Informative domains tend to be close to one another, so the method first clusters the unlabeled domains with a minimum spanning tree (MST) and then selects clusters with a concave multi-directional separation penalty (CMDSP). The selected domains enter a projection-based semi-supervised estimator, and the whole procedure is fast to compute. In simulations and in the gait study, the method improves on the supervised estimator and on semi-supervised estimators that pool all unlabeled data. We show that the selection step recovers the informative domains with probability tending to one, establish the consistency and asymptotic normality of the estimator, and characterize how the moment discrepancy of the selected domains trades bias against variance.

The remainder of this paper is organized as follows. Section~\ref{(section 2)} describes the data setting and the proposed procedure step by step. Section~\ref{(section 3)} studies its theoretical properties. Section~\ref{(section 4)} presents simulation results. Section~\ref{(section 5)} analyzes the gait-video data of the motivating study. Section~\ref{(section 6)} concludes with a discussion. Proofs, algorithms, and additional results are provided in the Supplementary Material.

\section{Methodology}\label{(section 2)}
{\noindent
\noindent This section describes how the proposed estimator is computed from the observed data. Section~\ref{sec:data-model} introduces the data and the target parameter. Section~\ref{sec:overview} explains the idea of the method and lists its five steps, Sections~\ref{sec:selection} and~\ref{sec:estimation} describe the steps in detail, and Section~\ref{sec:computation} gives the choice of the tuning parameters and the computational details. The main computations are sample means and covariance matrices, minimum spanning trees, a penalized moment-matching problem, and a weighted fit of the working model. The theoretical properties are studied in Section~\ref{(section 3)}.

}
\subsection{Data and target parameter}\label{sec:data-model}
{\noindent
\noindent Let $y\in\mathbb{R}$ be the outcome and $\boldsymbol{x}\in\mathbb{R}^{p}$ the covariate vector. The labeled domain $\mathcal{L}=\{(y_i,\boldsymbol{x}_{i}^{(0)})\}_{i=1}^{n_0}$ consists of $n_0$ independent and identically distributed observations from the target population, with joint distribution $\mathbb{P}$. In addition, there are $K$ unlabeled domains $\mathcal{U}^{(k)}=\{\boldsymbol{x}_{j}^{(k)}\}_{j=1}^{n_k}$, $k=1,\ldots,K$, in which only the covariates are observed. The observations in $\mathcal{U}^{(k)}$ are independent and identically distributed draws from a covariate distribution $\mathbb{P}_{\boldsymbol{x}^{(k)}}$, which may differ from the covariate distribution of the labeled domain. We write $\mathcal{U}=\bigcup_{k=1}^{K}\mathcal{U}^{(k)}$ and $N=\sum_{k=1}^{K}n_k$, and assume that $\mathcal{L}$ and $\mathcal{U}$ are independent. In the gait study, $\mathcal{L}$ contains the labeled subjects from the target center, $y$ is their frailty status, and $\boldsymbol{x}^{(0)}$ contains the functional principal component scores of their joint-angle trajectories. The unlabeled subjects are grouped by center into $\mathcal{U}^{(1)},\ldots,\mathcal{U}^{(K)}$. Section~\ref{(section 5)} describes these data in detail.

The analysis is based on a working model, such as a linear or a logistic regression. Let $L(y,\boldsymbol{x}^{(0)},\boldsymbol{\theta})$ be the loss function of the working model with parameter $\boldsymbol{\theta}\in\Theta\subset\mathbb{R}^{d}$, for example the squared loss for linear regression or the negative log-likelihood for logistic regression. The target parameter is
\begin{equation}\label{(1)}
\boldsymbol{\theta}^{\star}\left(\mathbb{P}\right) = \underset{\boldsymbol{\theta}\in\Theta}{\argmin}\; \mathbb{E}\left\{L\left(y,\boldsymbol{x}^{(0)},\boldsymbol{\theta}\right)\right\},
\end{equation}
where the expectation is taken under $\mathbb{P}$. If the working model is correct, $\boldsymbol{\theta}^{\star}$ is the true regression coefficient. Otherwise, $\boldsymbol{\theta}^{\star}$ is the coefficient of the best approximation to the data within the working model, often called the pseudo-true parameter. For example, suppose that $y=a_0+a_1x_1^{(0)}+a_2x_2^{(0)}+\varepsilon$, but the working model regresses $y$ on $x_1^{(0)}$ only. Then $\theta_1^{\star}$ is the slope of the population least squares line of $y$ on $x_1^{(0)}$, and it differs from $a_1$ when $a_2\neq0$ and $x_1^{(0)}$ is correlated with $x_2^{(0)}$. For an estimator $\widehat{\theta}_1$, the error $\widehat{\theta}_1-a_1=(\widehat{\theta}_1-\theta_1^{\star})+(\theta_1^{\star}-a_1)$ splits into a sampling error and a fixed approximation error of the working model. Unlabeled covariates can reduce the sampling error but not the approximation error. Our goal is to estimate $\boldsymbol{\theta}^{\star}$ more precisely.

}
\subsection{Moment similarity and overview of the procedure}\label{sec:overview}
\begin{figure}[!tb]
\begin{center}
\setlength{\abovecaptionskip}{-1cm}
\includegraphics[width=0.97\textwidth]{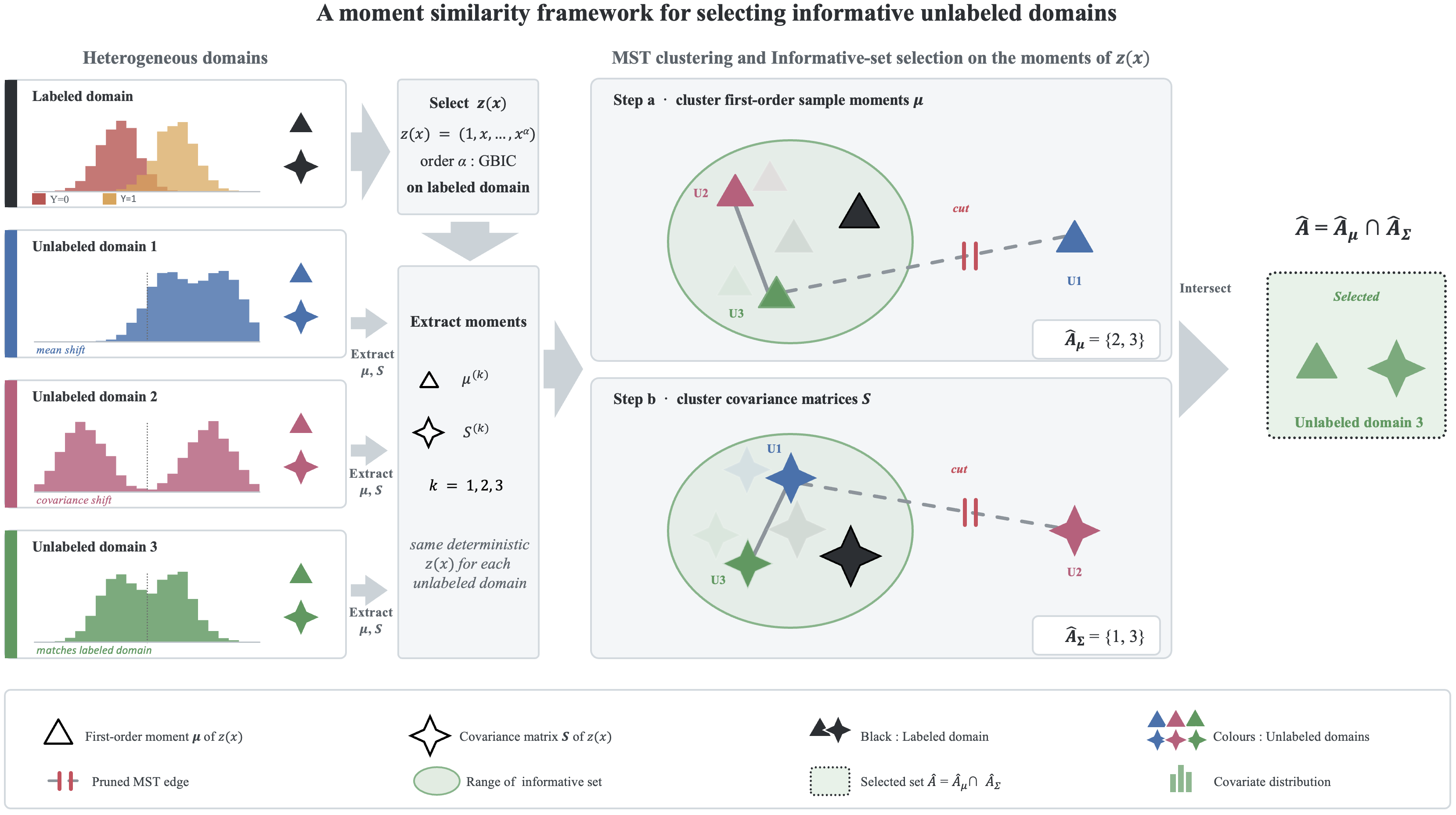}
\end{center}
\caption{Overview of the proposed procedure. The labeled domain and three unlabeled domains have different covariate distributions. The transformation $\boldsymbol{z}(\boldsymbol{x})$, whose polynomial order is chosen by GBIC on the labeled domain, is applied to every domain, and the sample mean (triangle) and covariance matrix (star) of $\boldsymbol{z}$ are computed. Minimum spanning trees on the means (step a) and on the covariance matrices (step b) cluster the unlabeled domains, and long edges are cut. Unlabeled domain~1 has a shifted mean, unlabeled domain~2 has a shifted covariance matrix, and only unlabeled domain~3 is retained by both steps.}\label{fig:data-structure}
\end{figure}

{\noindent
\noindent Under misspecification, $\boldsymbol{\theta}^{\star}$ depends on the distribution of the covariates, so unlabeled covariates carry information about it. Projection-based semi-supervised estimators \citep{song2024general} use this information in two stages. They first regress the losses of the labeled observations on a vector of transformed covariates $\boldsymbol{z}=\boldsymbol{z}(\boldsymbol{x})$, such as polynomial terms of $\boldsymbol{x}$, and then average the fitted values over the unlabeled observations. The unlabeled data therefore enter the estimator through the sample mean of $\boldsymbol{z}$, and the covariance matrix of $\boldsymbol{z}$ affects its variance. For this reason, an unlabeled domain is useful when the mean vector and the covariance matrix of its transformed covariates are close to those of the labeled domain. We refer to this closeness as moment similarity. Domains with high moment similarity are called informative, and their collection is the informative set. Domains with shifted means bias the estimator, domains with shifted covariance matrices change its variance, and both should be excluded. Informative domains need not follow the covariate distribution of the labeled domain. They may differ in higher-order features of the covariates, as in Example~4 of Section~\ref{(section 4)}. The formal definition of the informative set is given in Section~\ref{sec:conditions}.

The proposed method estimates the informative set from the data and uses only the selected domains. It consists of the following five steps, which Figure~\ref{fig:data-structure} illustrates.
\begin{enumerate}[leftmargin=2.2em,itemsep=0.15em,topsep=0.3em]
\item \textit{Transform the covariates.} Choose the polynomial order of $\boldsymbol{z}$ on the labeled data and compute $\boldsymbol{z}$ for all observations in all domains.
\item \textit{Summarize each domain.} Compute the sample mean and the sample covariance matrix of $\boldsymbol{z}$ in the labeled domain and in each unlabeled domain.
\item \textit{Cluster the unlabeled domains.} Build minimum spanning trees on the domain means and on the domain covariance matrices, cut the long edges, and average the summaries within each cluster.
\item \textit{Select the informative domains.} Pull the labeled-domain mean and covariance matrix toward the nearest cluster summaries with a concave penalty, and keep the domains that belong to the clusters onto which both are pulled.
\item \textit{Estimate $\boldsymbol{\theta}^{\star}$.} Fit the working model to the labeled data with weights computed from the transformed covariates of the labeled and the selected unlabeled observations, and compute standard errors.
\end{enumerate}
The outcome is used only in Steps~1 and~5. Steps~2 to~4 use only the covariates.

}

\subsection{Selection of informative domains}\label{sec:selection}
\begin{figure}[!htb]
\centering
\includegraphics[width=0.95\textwidth]{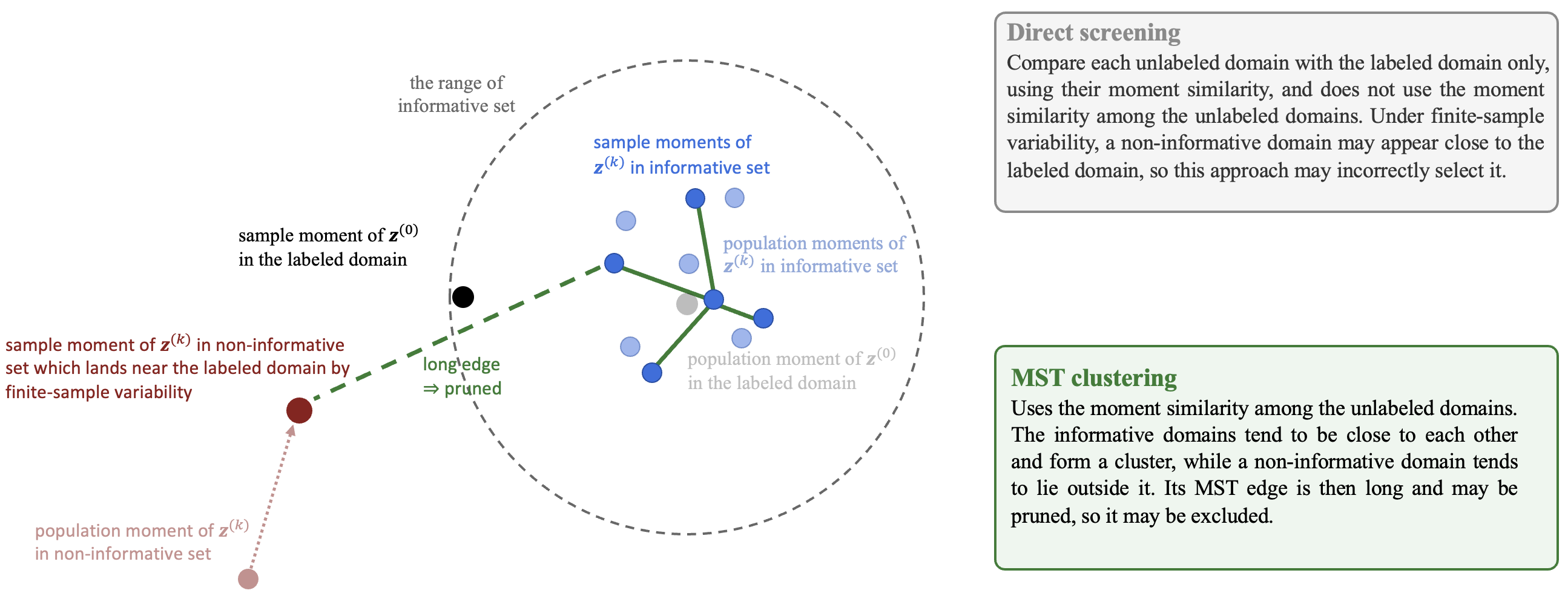}
\caption{Why the unlabeled domains are clustered before the selection. The dashed circle marks the range of the informative set. Faded and solid points are population and sample moments of $\boldsymbol{z}$, and the black point is the sample moment of the labeled domain. The minimum spanning tree (green) joins the informative domains (blue). The sample moment of a non-informative domain (red) falls near the labeled domain by chance, but its edge to the informative cluster is long and is cut.}
\label{fig:mst_vs_screening}
\end{figure}

{\noindent
\noindent\textbf{Step 1: transformed covariates.} Following \citet{song2024general}, we use polynomial terms of the covariates up to order $\alpha$,
\[
\boldsymbol{z}_{\alpha}(\boldsymbol{x})=\bigl(\boldsymbol{x}^{\top},(\boldsymbol{x}^{2})^{\top},\ldots,(\boldsymbol{x}^{\alpha})^{\top}\bigr)^{\top},\qquad
\vz_{\alpha}(\boldsymbol{x})=\bigl(1,\boldsymbol{z}_{\alpha}(\boldsymbol{x})^{\top}\bigr)^{\top},
\]
where powers are taken componentwise. The vector $\boldsymbol{z}_{\alpha}$ has dimension $q=p\alpha$, and $\vz_{\alpha}$ adds an intercept. A larger $\alpha$ gives a richer approximation but more terms and less stable estimates. We choose $\alpha$ on the labeled data by the generalized Bayesian information criterion (GBIC) of Section~\ref{sec:computation}, and from now on we write $\boldsymbol{z}=\boldsymbol{z}_{\widehat\alpha}$ and $\vz=\vz_{\widehat\alpha}$. For the $i$th observation of domain $k$, $k=0,1,\ldots,K$, let $\boldsymbol{z}^{(k)}_i=\boldsymbol{z}(\boldsymbol{x}^{(k)}_i)$ and $\vz^{(k)}_i=\vz(\boldsymbol{x}^{(k)}_i)$. The same transformation is applied to every domain. Section~\ref{sec:conditions} defines the optimal transformation used in the theory, and the polynomial basis is a practical approximation to it.

\noindent\textbf{Step 2: domain summaries.} For each domain $k=0,1,\ldots,K$, we compute the sample mean and the sample covariance matrix of the transformed covariates,
\[
\overline{\boldsymbol{z}}^{(k)}=\frac{1}{n_k}\sum_{i=1}^{n_k}\boldsymbol{z}^{(k)}_i,\qquad
\boldsymbol{S}^{(k)}=\frac{1}{n_k}\sum_{i=1}^{n_k}\bigl(\boldsymbol{z}^{(k)}_i-\overline{\boldsymbol{z}}^{(k)}\bigr)\bigl(\boldsymbol{z}^{(k)}_i-\overline{\boldsymbol{z}}^{(k)}\bigr)^{\top}.
\]
Steps~3 and~4 use only these summaries.

\noindent\textbf{Step 3: clustering the unlabeled domains.} A simple approach would compare each unlabeled domain with the labeled domain separately. Under sampling variability, however, a non-informative domain can appear close to the labeled domain by chance and be selected. Informative domains are close to the labeled domain and therefore close to one another, so they tend to form a cluster. We recover this cluster structure before the selection. Figure~\ref{fig:mst_vs_screening} illustrates the idea. A non-informative domain whose sample moment falls near the labeled domain still lies away from the cluster of informative domains, so its edge in the minimum spanning tree is long and is cut.

}
{\leavevmode
We build two minimum spanning trees (MSTs) \citep{grygorash2006minimum,li2019spatial}, one for the means and one for the covariance matrices. For the means, consider the complete graph whose vertices are the $K$ unlabeled domains and whose edge between domains $i$ and $j$ has length $D^{\boldsymbol{\mu}}_{ij}=\|\overline{\boldsymbol{z}}^{(i)}-\overline{\boldsymbol{z}}^{(j)}\|_2$. The MST is the set of $K-1$ edges that connects all domains with the smallest total length. It is computed by Prim's algorithm \citep{kershenbaum1972computing}, which starts from one domain and repeatedly adds the closest domain that is not yet connected. We then cut the edges longer than $C_{\lambda_1}\phi^{\boldsymbol{\mu}}_{n_0}$, where $\phi^{\boldsymbol{\mu}}_{n_0}=(q/n_0)^{1/2}$ is the order of the sampling error of $\overline{\boldsymbol{z}}^{(0)}$ and $C_{\lambda_1}>0$ is a tuning parameter. After pruning, the tree splits into $\widetilde{K}_1$ disconnected subtrees, and the domains in each subtree form a cluster. We denote the index sets of these clusters by $\widehat{\boldsymbol{\Omega}}^{\boldsymbol{\mu}}_1,\ldots,\widehat{\boldsymbol{\Omega}}^{\boldsymbol{\mu}}_{\widetilde{K}_1}$. A larger $C_{\lambda_1}$ gives fewer and larger clusters. The covariance matrices are treated in the same way, with edge lengths $D^{\boldsymbol{\Sigma}}_{ij}=\|\boldsymbol{S}^{(i)}-\boldsymbol{S}^{(j)}\|_{\mathrm{F}}$ and cutoff $C_{\lambda_2}\phi^{\boldsymbol{\Sigma}}_{n_0}$ with $\phi^{\boldsymbol{\Sigma}}_{n_0}=(q^2\log q/n_0)^{1/2}$, which gives $\widetilde{K}_2$ clusters with index sets $\widehat{\boldsymbol{\Omega}}^{\boldsymbol{\Sigma}}_1,\ldots,\widehat{\boldsymbol{\Omega}}^{\boldsymbol{\Sigma}}_{\widetilde{K}_2}$. Within each cluster, we average the domain summaries with weights proportional to the domain sizes,
\begin{equation}\label{(2)}
\widetilde{\boldsymbol{\xi}}^{\boldsymbol{\mu}}_{\widetilde{k}}=\frac{\sum_{k\in\widehat{\boldsymbol{\Omega}}^{\boldsymbol{\mu}}_{\widetilde{k}}}n_k\overline{\boldsymbol{z}}^{(k)}}{\sum_{k\in\widehat{\boldsymbol{\Omega}}^{\boldsymbol{\mu}}_{\widetilde{k}}}n_k},\ \ \widetilde{k}=1,\ldots,\widetilde{K}_1,\qquad
\widetilde{\boldsymbol{\xi}}^{\boldsymbol{\Sigma}}_{\widetilde{k}}=\frac{\sum_{k\in\widehat{\boldsymbol{\Omega}}^{\boldsymbol{\Sigma}}_{\widetilde{k}}}n_k\boldsymbol{S}^{(k)}}{\sum_{k\in\widehat{\boldsymbol{\Omega}}^{\boldsymbol{\Sigma}}_{\widetilde{k}}}n_k},\ \ \widetilde{k}=1,\ldots,\widetilde{K}_2.
\end{equation}
Here $k$ indexes the unlabeled domains and $\widetilde{k}$ indexes the clusters. The MST needs neither the number of clusters nor their centers, and it can recover clusters of irregular shape because it does not assume that they are spherical. With $K$ unlabeled domains, Prim's algorithm needs $O(K^2)$ operations, which is negligible compared with the rest of the procedure.

\noindent\textbf{Step 4: selecting the informative domains.} We compare the summaries of the labeled domain with the cluster summaries through the penalized problems
\begin{equation}\label{(3)}
\widehat{\boldsymbol{\mu}} = \underset{\boldsymbol{\mu}}{\argmin}\;\frac{1}{2}\bigl\|\boldsymbol{\mu}-\overline{\boldsymbol{z}}^{(0)}\bigr\|_2^2+\min_{1\leq \widetilde{k}\leq \widetilde{K}_1}p\bigl(\bigl\|\boldsymbol{\mu}-\widetilde{\boldsymbol{\xi}}^{\boldsymbol{\mu}}_{\widetilde{k}}\bigr\|_2,\lambda_1\bigr),
\end{equation}
\begin{equation}\label{(4)}
\widehat{\boldsymbol{\Sigma}}=\underset{\boldsymbol{\Sigma}}{\argmin}\;\frac{1}{2}\bigl\|\boldsymbol{\Sigma}-\boldsymbol{S}^{(0)}\bigr\|_{\mathrm{F}}^{2}+\min_{1\leq \widetilde{k}\leq \widetilde{K}_2}p\bigl(\bigl\|\boldsymbol{\Sigma}-\widetilde{\boldsymbol{\xi}}^{\boldsymbol{\Sigma}}_{\widetilde{k}}\bigr\|_{\mathrm{F}},\lambda_2\bigr),
\end{equation}
where $p(t,\lambda)=\lambda t-t^2/(2a)$ for $0\le t\le a\lambda$ and $p(t,\lambda)=a\lambda^2/2$ for $t>a\lambda$ is the minimax concave penalty (MCP) \citep{zhang2010nearly} with $a>1$. The first term in (\ref{(3)}) measures the lack of fit to the labeled mean $\overline{\boldsymbol{z}}^{(0)}$, and the second, the concave multi-directional separation penalty (CMDSP), drives the selection by pulling $\widehat{\boldsymbol{\mu}}$ toward the nearest cluster mean. If the nearest cluster mean lies within distance $\lambda_1$ of $\overline{\boldsymbol{z}}^{(0)}$, the solution equals that cluster mean. If all cluster means are farther than $a\lambda_1$ from $\overline{\boldsymbol{z}}^{(0)}$, the solution stays at $\overline{\boldsymbol{z}}^{(0)}$. The second property is due to the concavity of the penalty. With a convex penalty such as the lasso, the solution would still move toward a distant cluster when no cluster is close. Other concave penalties, such as SCAD \citep{fan2001variable}, could also be used. Problem (\ref{(4)}) works in the same way for the covariance matrices. A domain is selected if it belongs both to the mean cluster whose summary equals $\widehat{\boldsymbol{\mu}}$ and to the covariance cluster whose summary equals $\widehat{\boldsymbol{\Sigma}}$, that is,
\begin{equation}\label{(5)}
\widehat{\mathcal{A}}=\Bigl\{k\in\{1,\ldots,K\}:\ k\in \widehat{\boldsymbol{\Omega}}_{\widetilde{k}}^{\boldsymbol{\mu}}\cap\widehat{\boldsymbol{\Omega}}_{\widetilde{k}^{\prime}}^{\boldsymbol{\Sigma}}\ \text{for some}\ \widetilde{k},\widetilde{k}^{\prime}\ \text{with}\ \widehat{\boldsymbol{\mu}}=\widetilde{\boldsymbol{\xi}}^{\boldsymbol{\mu}}_{\widetilde{k}}\ \text{and}\ \widehat{\boldsymbol{\Sigma}}=\widetilde{\boldsymbol{\xi}}^{\boldsymbol{\Sigma}}_{\widetilde{k}^{\prime}}\Bigr\}.
\end{equation}
The set $\widehat{\mathcal{A}}$ is the estimated informative set, and $\nA=\sum_{k\in\hA}n_k$ is the number of selected unlabeled observations. If $\hA$ is empty, no unlabeled data are used.

}
\subsection{Weighted estimation and inference}\label{sec:estimation}
{\noindent
\noindent\textbf{Step 5: weighted estimation.} Let $\widehat{\boldsymbol{z}}_j$ and $\widehat{\vz}_j=(1,\widehat{\boldsymbol{z}}_j^{\top})^{\top}$, $j=1,\ldots,\nA$, denote the transformed covariates of the selected unlabeled observations, and let $\overline{\vz}_{\hA}=\nA^{-1}\sum_{j=1}^{\nA}\widehat{\vz}_j$ be their mean. For each $\boldsymbol{\theta}$, let
\[
\widehat{\boldsymbol{\beta}}(\boldsymbol{\theta})=\Bigl(\sum_{i=1}^{n_0}\vz_{i}^{(0)}\vz_{i}^{(0)\top}\Bigr)^{-1}\sum_{i=1}^{n_0}\vz_{i}^{(0)}L(y_i,\boldsymbol{x}_{i}^{(0)},\boldsymbol{\theta})
\]
be the least squares coefficient from regressing the labeled losses on $\vz$, so that $\vz^{\top}\widehat{\boldsymbol{\beta}}(\boldsymbol{\theta})$ predicts the loss from the transformed covariates. The proposed estimator $\widehat{\boldsymbol{\theta}}$ minimizes
\begin{equation}\label{(6)}
\begin{aligned}
\mathcal{L}(\boldsymbol{\theta})&=\frac{c^{\star}}{n_0}\sum_{i=1}^{n_0}L(y_i,\boldsymbol{x}^{(0)}_{i},\boldsymbol{\theta})+(1-c^{\star})\,\overline{\vz}_{\hA}^{\top}\widehat{\boldsymbol{\beta}}(\boldsymbol{\theta})
=\frac{1}{n_0}\sum_{i=1}^{n_0}w_i\,L(y_i,\boldsymbol{x}^{(0)}_{i},\boldsymbol{\theta}),\\
w_i&=c^{\star}+(1-c^{\star})\,\overline{\vz}_{\hA}^{\top}\Bigl(\frac{1}{n_0}\sum_{l=1}^{n_0}\vz_{l}^{(0)}\vz_{l}^{(0)\top}\Bigr)^{-1}\vz_{i}^{(0)},
\end{aligned}
\end{equation}
where $c^{\star}=n_0/(n_0+\nA)$ is the proportion of labeled observations among the labeled and the selected unlabeled observations. The first term of $\mathcal{L}(\boldsymbol{\theta})$ is the average loss over the labeled data, and the second term is the predicted loss averaged over the selected unlabeled data. The second expression shows that $\widehat{\boldsymbol{\theta}}$ is obtained by fitting the working model to the labeled data with observation weights $w_i$. The weights depend only on the covariates and can be computed before the model is fitted. They average to one, and they make the weighted mean of $\vz$ over the labeled data equal to its mean over the combined labeled and selected unlabeled data, $n_0^{-1}\sum_{i=1}^{n_0}w_i\vz^{(0)}_i=c^{\star}\overline{\vz}^{(0)}+(1-c^{\star})\overline{\vz}_{\hA}$, where $\overline{\vz}^{(0)}=n_0^{-1}\sum_{i=1}^{n_0}\vz^{(0)}_i$. If no domain is selected, we set $c^{\star}=1$, so that all weights equal one and $\widehat{\boldsymbol{\theta}}$ reduces to the supervised estimator $\widehat{\boldsymbol{\theta}}_{\mathrm{sup}}=\argmin_{\boldsymbol{\theta}}n_0^{-1}\sum_{i=1}^{n_0}L(y_i,\boldsymbol{x}^{(0)}_{i},\boldsymbol{\theta})$.

The role of the unlabeled data becomes clearer from the estimating equation of (\ref{(6)}). Let $\overline{\boldsymbol{s}}(\boldsymbol{\theta})=n_0^{-1}\sum_{i=1}^{n_0}\partial L(y_i,\boldsymbol{x}^{(0)}_i,\boldsymbol{\theta})/\partial\boldsymbol{\theta}$ be the average score over the labeled data, let $\widehat{\boldsymbol{A}}(\boldsymbol{\theta})=(\sum_{i=1}^{n_0}\vz_i^{(0)}\vz_i^{(0)\top})^{-1}\sum_{i=1}^{n_0}\vz_i^{(0)}\{\partial L(y_i,\boldsymbol{x}^{(0)}_i,\boldsymbol{\theta})/\partial\boldsymbol{\theta}\}^{\top}$ be the coefficient matrix from regressing the scores on $\vz$, and let $\widehat{\boldsymbol{M}}=n_{0}^{-1}\sum_{i=1}^{n_{0}}\partial^{2}L(y_{i},\boldsymbol{x}_{i}^{(0)},\widehat{\boldsymbol{\theta}})/\partial\boldsymbol{\theta}\,\partial\boldsymbol{\theta}^{\top}$ be the Hessian matrix at $\widehat{\boldsymbol{\theta}}$. Because $\vz$ contains an intercept, the gradient of $\mathcal{L}(\boldsymbol{\theta})$ equals $\overline{\boldsymbol{s}}(\boldsymbol{\theta})+(1-c^{\star})\widehat{\boldsymbol{A}}(\boldsymbol{\theta})^{\top}(\overline{\vz}_{\hA}-\overline{\vz}^{(0)})$, whereas $\widehat{\boldsymbol{\theta}}_{\mathrm{sup}}$ solves $\overline{\boldsymbol{s}}(\boldsymbol{\theta})=\boldsymbol{0}$. A first-order expansion therefore gives
\[
\widehat{\boldsymbol{\theta}}\approx\widehat{\boldsymbol{\theta}}_{\mathrm{sup}}-(1-c^{\star})\widehat{\boldsymbol{M}}^{-1}\widehat{\boldsymbol{A}}(\widehat{\boldsymbol{\theta}})^{\top}\bigl(\overline{\vz}_{\hA}-\overline{\vz}^{(0)}\bigr),
\]
with equality for the linear working model. The proposed estimator thus shifts the supervised estimate by a linear function of the difference between the mean of the transformed covariates in the selected unlabeled sample and that in the labeled sample. If the selected domains have the same population mean of $\boldsymbol{z}$ as the labeled domain, this difference reflects only sampling error, which comes mostly from the smaller labeled sample, and the shift removes part of the sampling error of $\widehat{\boldsymbol{\theta}}_{\mathrm{sup}}$. If their population means differ, the shift also contains a bias. This is why only domains close to the labeled domain should be used.

\noindent\textbf{Standard errors and confidence intervals.} Let $\boldsymbol{s}_i=\partial L(y_i,\boldsymbol{x}_{i}^{(0)},\widehat{\boldsymbol{\theta}})/\partial\boldsymbol{\theta}$ be the estimated score of observation $i$, let $\widehat{\boldsymbol{A}}=\widehat{\boldsymbol{A}}(\widehat{\boldsymbol{\theta}})$, and let $\widehat{\boldsymbol{\delta}}_{i}=\boldsymbol{s}_i-\widehat{\boldsymbol{A}}^{\top}\vz_{i}^{(0)}$ be the residuals from regressing the scores on $\vz$. Section~\ref{(section 3)} shows that $\widehat{\boldsymbol{\theta}}$ is approximately normal with a sandwich covariance matrix, which we estimate by $\widehat{\mathrm{Cov}}(\widehat{\boldsymbol{\theta}})=\widehat{\boldsymbol{M}}^{-1}(\widehat{\boldsymbol{V}}_{1}+\widehat{\boldsymbol{V}}_{2}+\widehat{\boldsymbol{V}}_{3})\widehat{\boldsymbol{M}}^{-1}/n_{0}$ with
\[
\begin{aligned}
\widehat{\boldsymbol{V}}_{1}&=\frac{1}{n_0}\sum_{i=1}^{n_0}\widehat{\boldsymbol{\delta}}_{i}\widehat{\boldsymbol{\delta}}_{i}^{\top},\qquad
\widehat{\boldsymbol{V}}_{2}=\frac{c^{\star2}}{n_0}\sum_{i=1}^{n_0}\widehat{\boldsymbol{A}}^{\top}\bigl(\vz_i^{(0)}-\overline{\vz}^{(0)}\bigr)\bigl(\vz_i^{(0)}-\overline{\vz}^{(0)}\bigr)^{\top}\widehat{\boldsymbol{A}},\\
\widehat{\boldsymbol{V}}_{3}&=(1-c^{\star})^{2}\rho_{\hA}\sum_{k\in\hA}\frac{n_{k}}{\nA}\,\frac{1}{n_k}\sum_{i=1}^{n_k}\widehat{\boldsymbol{A}}^{\top}\bigl(\vz_i^{(k)}-\overline{\vz}^{(k)}\bigr)\bigl(\vz_i^{(k)}-\overline{\vz}^{(k)}\bigr)^{\top}\widehat{\boldsymbol{A}},
\end{aligned}
\]
where $\rho_{\hA}=n_0/\nA$ and $\overline{\vz}^{(k)}$ is the mean of $\vz$ in domain $k$. The matrix $\widehat{\boldsymbol{V}}_{1}$ measures the part of the score that $\vz$ does not explain, and $\widehat{\boldsymbol{V}}_{2}$ and $\widehat{\boldsymbol{V}}_{3}$ measure the variation of the explained part in the labeled data and in the selected unlabeled domains. In the simulations of Section~\ref{(section 4)}, the residuals $\widehat{\boldsymbol{\delta}}_{i}$ in $\widehat{\boldsymbol{V}}_{1}$ are computed by five-fold cross-fitting, which reduces the downward bias of $\widehat{\boldsymbol{V}}_{1}$ in small samples. The standard error of $\widehat{\theta}_t$ is $\widehat{\mathrm{se}}(\widehat{\theta}_{t})=\{\widehat{\mathrm{Cov}}(\widehat{\boldsymbol{\theta}})\}_{tt}^{1/2}$, and the 95\% confidence interval for $\theta^{\star}_t$ is $\widehat{\theta}_{t}\pm1.96\,\widehat{\mathrm{se}}(\widehat{\theta}_{t})$. Remark~\ref{rem:inference} shows that this interval is valid when the selected domains are close enough to the labeled domain for the bias described above to be small relative to the standard error.

}
\subsection{Tuning parameter selection and computation}\label{sec:computation}
{\noindent
\noindent\textbf{Polynomial order.} Let $\psi_{it}=\partial L(y_i,\boldsymbol{x}^{(0)}_i,\widehat{\boldsymbol{\theta}}_{\mathrm{sup}})/\partial\theta_t$ be the $t$th component of the estimated score of observation $i$ at the supervised estimator, $t=1,\ldots,d$. For a candidate order $\alpha$, let $\boldsymbol{Z}_\alpha=(\vz_\alpha(\boldsymbol{x}^{(0)}_1),\ldots,\vz_\alpha(\boldsymbol{x}^{(0)}_{n_{0}}))^\top\in\mathbb{R}^{n_0\times(p\alpha+1)}$. For each $t$, we regress $\boldsymbol{\psi}_{\cdot t}=(\psi_{1t},\ldots,\psi_{n_{0}t})^\top$ on $\boldsymbol{Z}_\alpha$ by least squares, with coefficient $\widehat{\boldsymbol{a}}_{\alpha,t}=(\boldsymbol{Z}_\alpha^\top \boldsymbol{Z}_\alpha)^{+}\boldsymbol{Z}_\alpha^\top\boldsymbol{\psi}_{\cdot t}$ and residuals $\delta_{\alpha,it}=\psi_{it}-\vz_\alpha(\boldsymbol{x}^{(0)}_i)^\top\widehat{\boldsymbol{a}}_{\alpha,t}$, where $(\cdot)^{+}$ is the Moore--Penrose pseudo-inverse. Let $\widehat\sigma^2_{\alpha,t}=(n_{0}-p\alpha-1)^{-1}\sum_{i=1}^{n_{0}}\delta_{\alpha,it}^2$, $\boldsymbol{\delta}_{\alpha,\cdot t}=(\delta_{\alpha,1t},\ldots,\delta_{\alpha,n_0t})^\top$, and $\boldsymbol{G}_{\alpha,t}=(\widehat\sigma^2_{\alpha,t}\boldsymbol{Z}_\alpha^\top \boldsymbol{Z}_\alpha)^{+}\{\operatorname{diag}(\boldsymbol{\delta}_{\alpha,\cdot t})\boldsymbol{Z}_\alpha\}^\top\{\operatorname{diag}(\boldsymbol{\delta}_{\alpha,\cdot t})\boldsymbol{Z}_\alpha\}$. The criterion is
\[
\mathrm{GBIC}(\alpha)=\sum_{t=1}^{d}\frac{1}{n_{0}}\biggl\{\frac{\sum_{i=1}^{n_{0}}\delta_{\alpha,it}^2}{\widehat\sigma^2_{\alpha,t}}+n_{0}\log\widehat\sigma^2_{\alpha,t}+p\alpha\log n_{0}+\operatorname{tr}(\boldsymbol{G}_{\alpha,t})-\log|\boldsymbol{G}_{\alpha,t}|\biggr\}.
\]
The first three terms are the usual BIC terms for goodness of fit and complexity. The last two terms correct for misspecification of the candidate model. They are close to their minimum when the candidate model is correctly specified, because $\boldsymbol{G}_{\alpha,t}$ is then close to the identity matrix, and they add a penalty otherwise. We search $\alpha$ over $\{1,\ldots,5\}$ subject to $p\alpha+1<n_0$, so that $\widehat\sigma^2_{\alpha,t}$ is well defined, and use the minimizer $\widehat{\alpha}$.

\noindent\textbf{Pruning and penalty parameters.} The pruning parameters $C_{\lambda_1}$ and $C_{\lambda_2}$ in Step~3 and the penalty parameters $\lambda_1$ and $\lambda_2$ in Step~4 are chosen on the labeled data with a validation split. The labeled data are divided into a training half and a validation half, and Algorithm~S1 of the Supplementary Material describes how the split is chosen. We describe the choice of $(C_{\lambda_1},\lambda_1)$, and $(C_{\lambda_2},\lambda_2)$ is chosen in the same way.
\begin{enumerate}[leftmargin=2.2em,itemsep=0.15em,topsep=0.3em]
\item \textit{Range of $C_{\lambda_1}$.} Starting from a pilot value, we halve $C_{\lambda_1}$ until every unlabeled domain forms its own cluster, which gives the lower end $C_{\lambda_1,\mathrm{start}}$. We then double it until all unlabeled domains form a single cluster, which gives the upper end $C_{\lambda_1,\mathrm{end}}$.
\item \textit{Range of $\lambda_1$.} For a given clustering, a large $\lambda_1$ pulls $\widehat{\boldsymbol{\mu}}$ onto a cluster mean and a small $\lambda_1$ leaves it at $\overline{\boldsymbol{z}}^{(0)}$. By halving and doubling a pilot value, we find the interval $[\lambda_{1,\mathrm{start}},\lambda_{1,\mathrm{end}}]$ over which $\widehat{\boldsymbol{\mu}}$ moves between these two extremes.
\item \textit{Validation.} For each pair $(C_{\lambda_1},\lambda_1)$ on a $50\times50$ grid of equally spaced values in these ranges, we solve (\ref{(3)}) with the training half and compute the validation error $\|\widehat{\boldsymbol{\mu}}-\overline{\boldsymbol{z}}^{(0)}_{\mathrm{val}}\|_2$, where $\overline{\boldsymbol{z}}^{(0)}_{\mathrm{val}}$ is the mean of $\boldsymbol{z}$ in the validation half. We use the pair with the smallest error. For (\ref{(4)}), the validation error is $\|\widehat{\boldsymbol{\Sigma}}-\boldsymbol{S}^{(0)}_{\mathrm{val}}\|_{\mathrm{F}}$, where $\boldsymbol{S}^{(0)}_{\mathrm{val}}$ is the sample covariance matrix of $\boldsymbol{z}$ in the validation half.
\end{enumerate}
The validation error measures how well the selected moments predict the moments of new labeled data, which is the property the final estimator relies on.

\noindent\textbf{Optimization.} Problems (\ref{(3)}) and (\ref{(4)}) are solved by the alternating direction method of multipliers (ADMM). Each update has a closed form, consisting of an averaging step, a search for the nearest cluster summary, and an MCP thresholding step. We use the ADMM penalty parameter $\kappa=1$, the MCP parameter $a=3$, at most 50 iterations, and tolerance $10^{-5}$. For the linear working model, (\ref{(6)}) is a weighted least squares problem with a closed-form solution. For other losses, we minimize (\ref{(6)}) by gradient descent from $\boldsymbol{\theta}=\boldsymbol{0}$ with step size $1$, until the gradient norm falls below $10^{-5}$. Algorithms~S1--S12 of the Supplementary Material give the pseudocode. In the simulations, the whole procedure takes less than two seconds per data set (TIME columns of Tables~\ref{(tab:exm1_nk5000)} and~\ref{(tab:exm3_homo_nk5000)} and Tables~S3--S6 of the Supplementary Material).

}
\section{Theoretical properties}\label{(section 3)}
\noindent We now develop the theoretical properties of the proposed method. In this section we establish the clustering consistency, the domain selection consistency, and the consistency and asymptotic normality of the resulting estimator, and make precise how the moment similarity between the labeled and unlabeled domains governs its bias and variance. The results characterize when and why the selective use of unlabeled domains improves estimation, and they justify the standard errors of Section~\ref{sec:estimation}. Readers mainly interested in applying the method can go directly to Section~\ref{(section 4)}.

\subsection{Informative set and conditions}\label{sec:conditions}
{\noindent
\noindent For $k=0,1,\ldots,K$, let $\boldsymbol{z}^{(k)}=\boldsymbol{z}(\boldsymbol{x}^{(k)})$, and let $\boldsymbol{\mu}^{(k)\star}=\mathbb{E}\{\boldsymbol{z}^{(k)}\}\in\mathbb{R}^{q}$ and $\boldsymbol{\Sigma}^{(k)\star}=\mathrm{Cov}\{\boldsymbol{z}^{(k)}\}$ be the population mean and covariance matrix of the transformed covariates in domain $k$. We also write $\myarrow{\boldsymbol{\mu}}^{(k)\star}=\mathbb{E}\{\vz^{(k)}\}=(1,\boldsymbol{\mu}^{(k)\star\top})^{\top}$. For thresholds $h_{\boldsymbol{\mu}}>0$ and $h_{\boldsymbol{\Sigma}}>0$, the informative set is
\[
\mathcal{A}=\mathcal{A}_{\boldsymbol{\mu}}\cap\mathcal{A}_{\boldsymbol{\Sigma}},\qquad
\begin{aligned}
\mathcal{A}_{\boldsymbol{\mu}}&=\bigl\{1\le k\le K:\|\boldsymbol{\mu}^{(k)\star}-\boldsymbol{\mu}^{(0)\star}\|_2\le h_{\boldsymbol{\mu}}\bigr\},\\
\mathcal{A}_{\boldsymbol{\Sigma}}&=\bigl\{1\le k\le K:\|\boldsymbol{\Sigma}^{(k)\star}-\boldsymbol{\Sigma}^{(0)\star}\|_{\mathrm F}\le h_{\boldsymbol{\Sigma}}\bigr\}.
\end{aligned}
\]
The thresholds describe how close an informative domain must be to the labeled domain. They appear only in the theory. The procedure of Section~\ref{(section 2)} does not require them, because the clustering and the selection are driven by the data. The definition involves only the first two moments of $\boldsymbol{z}$, so informative domains may differ from the labeled domain in other features of the covariate distribution.

The theory is stated for a fixed transformation $\boldsymbol{z}$ of dimension $q$. Let $\boldsymbol{A}(\boldsymbol{\theta}^{\star})=\{\mathbb{E}(\vz^{(0)}\vz^{(0)\top})\}^{-1}\mathbb{E}[\vz^{(0)}\{\partial L(y,\boldsymbol{x}^{(0)},\boldsymbol{\theta}^{\star})/\partial\boldsymbol{\theta}\}^{\top}]$ be the population coefficient matrix from regressing the score on $\vz^{(0)}$, and let $\boldsymbol{\delta}_{\vz^{(0)}}=\partial L(y,\boldsymbol{x}^{(0)},\boldsymbol{\theta}^{\star})/\partial\boldsymbol{\theta}-\boldsymbol{A}(\boldsymbol{\theta}^{\star})^{\top}\vz^{(0)}$ be the projection residual. We call $\boldsymbol{z}$ optimal if $\mathbb{E}\{f(\boldsymbol{x}^{(0)})\boldsymbol{\delta}_{\vz^{(0)}}\}=\boldsymbol{0}_{d}$ for every function $f:\mathbb{R}^{p}\to\mathbb{R}$, that is, if $\vz$ captures all of the score that can be predicted from the covariates. This makes the residual variance $\mathbb{E}(\boldsymbol{\delta}_{\vz^{(0)}}\boldsymbol{\delta}_{\vz^{(0)}}^{\top})$, and hence the asymptotic variance of $\widehat{\boldsymbol{\theta}}$, as small as possible. The polynomial basis of Step~1 is a practical approximation to an optimal $\boldsymbol{z}$.

Let $n_{\mathcal{B}}=\min_{1\le k\le K}n_{k}$ be the smallest unlabeled sample size and $n_{\mathcal{A}}=\sum_{k\in\mathcal{A}}n_k$ the number of unlabeled observations in the informative set. We assume that $n_0/n_{\mathcal{A}}\to\rho_{\mathcal{A}}\in[0,\infty)$. For a matrix $\boldsymbol{B}$, $\Psi_{\min}(\boldsymbol{B})$ and $\Psi_{\max}(\boldsymbol{B})$ denote its smallest and largest eigenvalues, and $|\cdot|$ denotes the cardinality of a set. For a sample size $m$, let $\phi^{\boldsymbol{\mu}}_{m}=(q/m)^{1/2}$ and $\phi^{\boldsymbol{\Sigma}}_{m}=(q^2\log q/m)^{1/2}$ be the rates at which a sample mean and a sample covariance matrix of $\boldsymbol{z}$ based on $m$ observations converge. Table~\ref{tab:notation-main} summarizes the main notation.

}
\begin{table}[ht!]
\centering
{
\setstretch{1.0}\small
\renewcommand{\arraystretch}{1.1}
\caption{Summary of the main notation. The complete list is given in Table~S1 of the Supplementary Material.}\label{tab:notation-main}
\begin{tabular}{@{}lp{0.68\textwidth}@{}}
\toprule
Symbol & Description \\
\midrule
$\boldsymbol{x}^{(0)},\ \boldsymbol{x}^{(k)}$ & covariate vector in the labeled domain and in the $k$th unlabeled domain, $k=1,\ldots,K$ \\
$p,\ d$ & dimensions of $\boldsymbol{x}$ and of $\boldsymbol{\theta}$ \\
$n_0,\ n_k,\ N$ & sample sizes of the labeled domain and of the $k$th unlabeled domain, and $N=\sum_{k=1}^{K}n_k$ \\
$\boldsymbol{\theta}^{\star},\ \widehat{\boldsymbol{\theta}}_{\mathrm{sup}},\ \widehat{\boldsymbol{\theta}}$ & target parameter in (\ref{(1)}), supervised estimator, and proposed estimator \\
$\boldsymbol{z},\ \vz,\ q$ & transformed covariates without and with intercept, and $q$ the dimension of $\boldsymbol{z}$ \\
$\overline{\boldsymbol{z}}^{(k)},\ \boldsymbol{S}^{(k)}$ & sample mean and covariance matrix of $\boldsymbol{z}$ in domain $k$, $k=0,1,\ldots,K$ \\
$\boldsymbol{\mu}^{(k)\star},\ \boldsymbol{\Sigma}^{(k)\star}$ & population mean and covariance matrix of $\boldsymbol{z}$ in domain $k$ \\
$\widehat{\boldsymbol{\Omega}}^{\boldsymbol{\mu}}_{\widetilde{k}},\ \widehat{\boldsymbol{\Omega}}^{\boldsymbol{\Sigma}}_{\widetilde{k}}$ & index sets of the clusters obtained from the pruned minimum spanning trees \\
$\widetilde{\boldsymbol{\xi}}^{\boldsymbol{\mu}}_{\widetilde{k}},\ \widetilde{\boldsymbol{\xi}}^{\boldsymbol{\Sigma}}_{\widetilde{k}}$ & size-weighted cluster summaries in (\ref{(2)}) \\
$\mathcal{A},\ \hA,\ \nA$ & informative set, estimated informative set, and number of selected unlabeled observations \\
$h_{\boldsymbol{\mu}},\ h_{\boldsymbol{\Sigma}}$ & thresholds that define the informative set \\
$c^{\star},\ \rho_{\hA}$ & $n_0/(n_0+\nA)$ and $n_0/\nA$ \\
$\boldsymbol{A}(\boldsymbol{\theta}^{\star})$ & population coefficient matrix from regressing the score on $\vz$ \\
$\myarrow{\boldsymbol{\Delta}}_{\boldsymbol{\mu}}$ & weighted mean shift of the selected domains, $\sum_{k\in\hA}(n_k/\nA)(\myarrow{\boldsymbol{\mu}}^{(k)\star}-\myarrow{\boldsymbol{\mu}}^{(0)\star})$ \\
\bottomrule
\end{tabular}
}
\end{table}

\begin{Con}\label{(condition 1)}
    Suppose that $\underset{k\notin\mathcal{A}_{\boldsymbol{\mu}}}{\min}\lVert\boldsymbol{\mu}^{(k)\star}-\boldsymbol{\mu}^{(0)\star}\rVert_2\gg\phi^{\boldsymbol{\mu}}_{n_0}$ and $\underset{k\notin\mathcal{A}_{\boldsymbol{\Sigma}}}{\min}\lVert\boldsymbol{\Sigma}^{(k)\star}-\boldsymbol{\Sigma}^{(0)\star}\rVert_{\mathrm{F}}\gg\phi^{\boldsymbol{\Sigma}}_{n_0}$.
\end{Con}
\begin{Con}\label{(condition 2)}
    For $0\leq k\leq K$, $\lVert\boldsymbol{z}^{(k)}\rVert_{\infty}\leq c$ almost surely for a constant $c$, $\lVert(\boldsymbol{\Sigma}^{(0)\star})^{-1/2}\rVert_{\infty}$ is bounded, and there exists a constant $c^{\prime}>0$ such that $1/c^{\prime}<\Psi_{\min}(\boldsymbol{\Sigma}^{(k)\star})\leq\Psi_{\max}(\boldsymbol{\Sigma}^{(k)\star})<c^{\prime}$.
\end{Con}
\begin{Con}\label{(condition 3)}
    $\boldsymbol\theta^{\star}$ is an interior point of $\Theta$, a compact subset of $\mathbb{R}^{d}$, and $\boldsymbol\theta^{\star}$ is the unique minimizer of the population risk $\mathbb{E}\{L(y,\boldsymbol{x}^{(0)},\boldsymbol{\theta})\}$ over $\Theta$.
\end{Con}
\begin{Con}\label{(condition 4)}
    $\mathbb{E}\{\sup_{\boldsymbol{\theta}\in\Theta}[L(y,\boldsymbol{x}^{(0)},\boldsymbol{\theta})^2]\}<\infty$.
\end{Con}
\begin{Con}\label{(condition 5)}
    For any $\boldsymbol{\theta}\in\Theta$, $L(y,\boldsymbol{x}^{(0)},\boldsymbol{\theta})$ is continuously differentiable almost everywhere with respect to $\boldsymbol{\theta}$, and its first-order partial derivative satisfies $\mathbb{E}\{\lVert\partial L(y,\boldsymbol{x}^{(0)},\boldsymbol{\theta}^{\star})/\partial\boldsymbol{\theta}\rVert_2^{2}\}<\infty$. There exists a small neighborhood of $\boldsymbol{\theta}^{\star}$, denoted by $\mathcal{N}$, in which $L(y,\boldsymbol{x}^{(0)},\boldsymbol{\theta})$ is twice continuously differentiable almost everywhere with respect to $\boldsymbol{\theta}$, and $\partial^{2}L(y,\boldsymbol{x}^{(0)},\boldsymbol{\theta})/\partial\boldsymbol{\theta}
    \partial\boldsymbol{\theta}^{\top}$ satisfies $\mathbb{E}\{\sup_{\boldsymbol{\theta}\in\mathcal{N}}\lVert\partial^{2}L(y,\boldsymbol{x}^{(0)},\boldsymbol{\theta})/\partial\boldsymbol{\theta}\partial\boldsymbol{\theta}^{\top}\rVert_2\}<\infty$. The matrix $\mathbb{E}\{\partial^2L(y,\boldsymbol{x}^{(0)},\boldsymbol{\theta}^{\star})/\partial\boldsymbol{\theta}\partial\boldsymbol{\theta}^{\top}\}$ is nonsingular.
\end{Con}
\begin{Con}\label{(condition 6)}
    There exists a constant $M^{\prime}>0$ such that
    \[
    \mathbb{E}\lVert\vz^{(0)}\boldsymbol{\delta}_{\vz^{(0)}}^{(t)}\rVert_2^{2}\big/\{\mathbb{E}\lVert\vz^{(0)}\rVert_2^{2}\mathbb{E}|\boldsymbol{\delta}^{(t)}_{\vz^{(0)}}|^2\}\leq M^{\prime},\qquad t=1,\dots,d,
    \]
    where $\boldsymbol{\delta}_{\vz^{(0)}}^{(t)}$ is the $t$th component of the projection residual $\boldsymbol{\delta}_{\vz^{(0)}}$ defined above.
\end{Con}
\noindent Condition~\ref{(condition 1)} requires a sufficient gap between the moments of the transformed covariates in the informative and non-informative unlabeled domains. Similar separation conditions appear in the transfer learning literature. For example, \citet{tian2023transfer} assumed a sufficient gap between auxiliary-domain coefficients outside the informative set and the target-domain coefficients. Conditions~\ref{(condition 2)} and~\ref{(condition 3)} are regularity conditions. The uniqueness requirement in Condition~\ref{(condition 3)} ensures that the target parameter $\boldsymbol{\theta}^{\star}$ is well-defined and that the limiting laws in Theorem~\ref{(theorem 3)} are centered at a unique value. Strict convexity is one sufficient condition for uniqueness. The target parameter in (\ref{(1)}) is well defined under standard conditions. In particular, if $\Theta$ is compact, $L(y,\boldsymbol{x}^{(0)},\boldsymbol{\theta})$ is almost surely continuous in $\boldsymbol{\theta}$, and $\mathbb{E}\sup_{\boldsymbol{\theta}\in\Theta}|L(y,\boldsymbol{x}^{(0)},\boldsymbol{\theta})|<\infty$, the population risk is continuous and attains a minimum. Condition~\ref{(condition 3)} strengthens this statement by requiring the minimizer to be unique and interior. Conditions~\ref{(condition 3)} and~\ref{(condition 4)} are used for consistency, while Condition~\ref{(condition 5)} supplies the differentiability and Hessian regularity required for asymptotic normality. Condition~\ref{(condition 6)} controls the projected-score moments in the limiting argument. Similar conditions can be found in \citet{song2024general} and \citet{zhang2019semi}.

Condition~\ref{(condition 6)} is a moment regularity condition for the projected-score residual. It controls the normalized joint second moment of $\vz^{(0)}$ and $\boldsymbol{\delta}_{\vz^{(0)}}$  and is analogous to Condition~(2.11) in \citet{zhang2019semi} for growing-dimensional semi-supervised inference. Rather than requiring independence between $\vz^{(0)}$ and $\boldsymbol{\delta}_{\vz^{(0)}}$, it bounds the ratio $\mathbb{E}\{\|\vz^{(0)}\|_2^2|\boldsymbol{\delta}_{\vz^{(0)}}^{(t)}|^2\}/[\mathbb{E}\|\vz^{(0)}\|_2^2\mathbb{E}|\boldsymbol{\delta}_{\vz^{(0)}}^{(t)}|^2]$, which rules out cases where large transformed covariates and large residuals occur together too often. The condition holds under the regularity conditions above. If $\|\boldsymbol{z}^{(0)}\|_\infty \le c$ almost surely and $\Psi_{\min}\{\mathbb{E}(\boldsymbol{z}^{(0)}\boldsymbol{z}^{(0)\top})\}\ge 1/c^{\prime}>0$, then $\|\vz^{(0)}\|_2^2=1+\|\boldsymbol{z}^{(0)}\|_2^2\le \max\{1,c\}^2(q+1)$ and $\mathbb{E}\|\vz^{(0)}\|_2^2=\mathrm{tr}\{\mathbb{E}(\vz^{(0)}\vz^{(0)\top})\}\ge q/c^{\prime}+1$. For each $t=1,\ldots,d$, if $0<\mathbb{E}|\boldsymbol{\delta}_{\vz^{(0)}}^{(t)}|^2<\infty$, the ratio is bounded above by $\max\{1,c\}^2\max\{1,c^{\prime}\}$. Therefore, Condition~\ref{(condition 6)} holds when the transformed covariates are uniformly bounded, their covariance matrix is non-degenerate, and the projected-score residual has a finite and nonzero second moment.

\subsection{Main results}\label{sec:results}
\noindent Theorems~\ref{(theorem 1)}--\ref{(theorem 3)} correspond to the three main steps of the proposed method and are connected in a chain. Three objects should be distinguished. The true informative set $\mathcal{A}$ is defined at the population level. The subtrees obtained from the pruned minimum spanning trees give a clustering of the unlabeled domains, with index sets $\widehat{\boldsymbol{\Omega}}^{\boldsymbol{\mu}}_{\widetilde{k}}$ and $\widehat{\boldsymbol{\Omega}}^{\boldsymbol{\Sigma}}_{\widetilde{k}}$. The estimated informative set $\widehat{\mathcal{A}}$ is produced by the penalized selection step. Theorem~\ref{(theorem 1)} concerns the clustering step (Step~3) and shows that, with probability tending to one, the pruned subtrees separate the informative unlabeled domains from the non-informative ones, so that $\mathcal{A}$ equals the intersection of a mean subtree index set and a covariance subtree index set. Theorem~\ref{(theorem 2)} concerns the selection step (Step~4). It shows that the CMDSP selects the true informative set with $\Pr(\widehat{\mathcal{A}}=\mathcal{A})\to 1$ and gives the convergence rate at which the moments of the transformed covariates in the selected unlabeled samples converge to those of the labeled domain. Theorem~\ref{(theorem 3)} concerns the estimation step (Step~5) and establishes the consistency and asymptotic normality of the semi-supervised estimator.

\begin{Mth}\label{(theorem 1)}
    Suppose that Conditions~\ref{(condition 1)} and~\ref{(condition 2)} hold, $n_0\lesssim n_{\mathcal{B}}$, $h_{\boldsymbol{\mu}}\lesssim\phi_{n_0}^{\boldsymbol{\mu}}$, $h_{\boldsymbol{\Sigma}}\lesssim\phi_{n_0}^{\boldsymbol{\Sigma}}$, $q^2\log q = o(n_{\mathcal{B}})$, and $K$ is fixed. Suppose also that the pruning cutoffs in Step~3 are of larger order than $\phi^{\boldsymbol{\mu}}_{n_0}$ and $\phi^{\boldsymbol{\Sigma}}_{n_0}$, respectively, and of smaller order than the corresponding minimum distances in Condition~\ref{(condition 1)}. Then the index sets $\widehat{\boldsymbol{\Omega}}^{\boldsymbol{\mu}}_{1},\ldots,\widehat{\boldsymbol{\Omega}}^{\boldsymbol{\mu}}_{\widetilde{K}_{1}}$ and $\widehat{\boldsymbol{\Omega}}^{\boldsymbol{\Sigma}}_{1},\ldots,\widehat{\boldsymbol{\Omega}}^{\boldsymbol{\Sigma}}_{\widetilde{K}_{2}}$ of the clusters satisfy the following.\\
    (1) If $\mathcal{A}$ is non-empty, $\mathrm{Pr}\bigl(\mathcal{A}=\widehat{\boldsymbol{\Omega}}_{\widetilde{k}}^{\boldsymbol{\mu}}\cap\widehat{\boldsymbol{\Omega}}_{\widetilde{k}^{\prime}}^{\boldsymbol{\Sigma}}\ \text{for some}\ 1\leq \widetilde{k}\leq \widetilde{K}_{1}\ \text{and}\ 1\leq \widetilde{k}^{\prime}\leq \widetilde{K}_{2}\bigr)\rightarrow 1$.\\
    (2) For all $1\leq\widetilde{k}\leq\widetilde{K}_{1}$ and $1\leq\widetilde{k}^{\prime}\leq\widetilde{K}_{2}$, $\mathrm{Pr}\bigl(\widehat{\boldsymbol{\Omega}}_{\widetilde{k}}^{\boldsymbol{\mu}}\cap\widehat{\boldsymbol{\Omega}}_{\widetilde{k}^{\prime}}^{\boldsymbol{\Sigma}}\subseteq\mathcal{A}^{c}\ \text{or}\ \widehat{\boldsymbol{\Omega}}_{\widetilde{k}}^{\boldsymbol{\mu}}\cap\widehat{\boldsymbol{\Omega}}_{\widetilde{k}^{\prime}}^{\boldsymbol{\Sigma}} = \mathcal{A}\bigr)\rightarrow 1$.
\end{Mth}
\noindent Theorem~\ref{(theorem 1)} implies that, when $\mathcal{A}$ is non-empty, the informative set $\mathcal{A}$ and its complement $\mathcal{A}^{c}$ are separated with high probability. We focus on scenarios where each unlabeled domain is not much smaller than the labeled domain, $n_0\lesssim n_{\mathcal{B}}$. In this case, the sample moments of the informative domains differ from one another by at most the order of the sampling error, whereas, by Condition~\ref{(condition 1)}, their distances to the non-informative domains are of larger order. A cutoff between these two orders therefore keeps the informative domains connected and cuts their edges to the non-informative domains. The result also highlights the role of the MST, which recovers the informative set without generating many redundant clusters and thus reduces the computational burden.

\begin{Mth}\label{(theorem 2)}
    Suppose that the conditions of Theorem~\ref{(theorem 1)} hold and that $\lambda_{1} = C_{\lambda_1}\phi^{\boldsymbol{\mu}}_{n_0}$ and $\lambda_{2} = C_{\lambda_2}\phi^{\boldsymbol{\Sigma}}_{n_0}$. Then, as $n_0\rightarrow\infty$, the unique global minimizers $\widehat{\boldsymbol{\mu}}$ of (\ref{(3)}) and $\widehat{\boldsymbol{\Sigma}}$ of (\ref{(4)}) satisfy the following.\\
    (1) (Consistency of the mean estimate)
    \footnotesize
    \begin{equation*}
    \widehat{\boldsymbol{\mu}} =
    \begin{cases}
    \overline{\boldsymbol{z}}^{(0)}, & \mathcal{A}_{\boldsymbol{\mu}}\; \text{is empty}, \\[4pt]
    \widetilde{\boldsymbol{\xi}}^{\boldsymbol{\mu}}_{\widetilde{k}}, & \mathcal{A}_{\boldsymbol{\mu}}\;\text{is non-empty},
    \end{cases}
    \;\;\text{where\;\;}
    \widehat{\boldsymbol{\Omega}}^{\boldsymbol{\mu}}_{\widetilde{k}}
    = \mathcal{A}_{\boldsymbol{\mu}},\;\;
    1 \leq \widetilde{k} \leq \widetilde{K}_1,
    \end{equation*}
    \vspace{-0.4cm}
    \begin{equation*}
    \lVert\widehat{\boldsymbol{\mu}}-\boldsymbol{\mu}^{(0)\star}\rVert_2 = O_{p}\left[\left(h_{\boldsymbol{\mu}}+\sqrt{\frac{q\,|\widehat{\boldsymbol{\Omega}}_{\widetilde{k}}^{\boldsymbol{\mu}}|}{\sum_{k\in\widehat{\boldsymbol{\Omega}}_{\widetilde{k}}^{\boldsymbol{\mu}}}n_{k}}}\right)\mathbb{I}(\mathcal{A}_{\boldsymbol{\mu}}\;\text{is non-empty})+\phi_{n_0}^{\boldsymbol{\mu}}\mathbb{I}(\mathcal{A}_{\boldsymbol{\mu}}\;\text{is empty})\right].
    \end{equation*}\normalsize
    (2) (Consistency of the covariance estimate) \footnotesize
    \begin{equation*}
    \widehat{\boldsymbol{\Sigma}} =
    \begin{cases}
    \boldsymbol{S}^{(0)}, & \mathcal{A}_{\boldsymbol{\Sigma}}\; \text{is empty}, \\[4pt]
    \widetilde{\boldsymbol{\xi}}^{\boldsymbol{\Sigma}}_{\widetilde{k}}, & \mathcal{A}_{\boldsymbol{\Sigma}}\; \text{is non-empty},
    \end{cases}
    \;\;\text{where}\;\;\widehat{\boldsymbol{\Omega}}^{\boldsymbol{\Sigma}}_{\widetilde{k}}
    = \mathcal{A}_{\boldsymbol{\Sigma}},\;\;
    1 \leq \widetilde{k} \leq \widetilde{K}_2,
    \end{equation*}
    \vspace{-0.4cm}
    \begin{equation*}
    \lVert\widehat{\boldsymbol{\Sigma}}-\boldsymbol{\Sigma}^{(0)\star}\rVert_{\mathrm{F}} = O_{p}\left[\left(h_{\boldsymbol{\Sigma}}+\sqrt{\frac{q^2\log q\,|\widehat{\boldsymbol{\Omega}}_{\widetilde{k}}^{\boldsymbol{\Sigma}}|}{\sum_{k\in\widehat{\boldsymbol{\Omega}}_{\widetilde{k}}^{\boldsymbol{\Sigma}}}n_{k}}}\right)\mathbb{I}(\mathcal{A}_{\boldsymbol{\Sigma}}\;\text{is non-empty})+\phi_{n_0}^{\boldsymbol{\Sigma}}\mathbb{I}(\mathcal{A}_{\boldsymbol{\Sigma}}\;\text{is empty})\right].
    \end{equation*}\normalsize
    (3) (Selection consistency) $\mathrm{Pr}\left(\widehat{\mathcal{A}} = \mathcal{A}\right)\rightarrow 1.$\\
    (4) (Moments of the selected sample) With $\overline{\boldsymbol{z}}_{\hA}=\nA^{-1}\sum_{j=1}^{\nA}\widehat{\boldsymbol{z}}_{j}$,
    \small
    \begin{equation*}
    \begin{aligned}
        &\bigl\lVert\overline{\boldsymbol{z}}_{\hA}-\boldsymbol{\mu}^{(0)\star}\bigr\rVert_2 = O_p\bigl(h_{\boldsymbol{\mu}}+\phi^{\boldsymbol{\mu}}_{\nA}\bigr),\\
        &\Bigl\lVert\frac{1}{\nA}\sum_{j=1}^{\nA}\bigl(\widehat{\boldsymbol{z}}_{j}-\overline{\boldsymbol{z}}_{\hA}\bigr)\bigl(\widehat{\boldsymbol{z}}_{j}-\overline{\boldsymbol{z}}_{\hA}\bigr)^{\top}-\boldsymbol{\Sigma}^{(0)\star}\Bigr\rVert_{\mathrm{F}} = O_{p}\bigl(h_{\boldsymbol{\Sigma}}+\phi^{\boldsymbol{\Sigma}}_{\nA}\bigr).
    \end{aligned}
    \end{equation*}
\end{Mth}
\normalsize
\noindent Theorem~\ref{(theorem 2)} establishes selection consistency for the informative set and allows the dimension $q$ of $\boldsymbol{z}$ to diverge. When $\mathcal{A}_{\boldsymbol{\mu}}$ and $\mathcal{A}_{\boldsymbol{\Sigma}}$ are non-empty and the unlabeled domains are sufficiently large, the solutions of (\ref{(3)}) and (\ref{(4)}) equal the summaries $\widetilde{\boldsymbol{\xi}}^{\boldsymbol{\mu}}_{\widetilde{k}}$ and $\widetilde{\boldsymbol{\xi}}^{\boldsymbol{\Sigma}}_{\widetilde{k}}$ of the clusters whose index sets coincide with $\mathcal{A}_{\boldsymbol{\mu}}$ and $\mathcal{A}_{\boldsymbol{\Sigma}}$. When they are empty, the solutions are anchored to the labeled-only estimates and do not shrink toward any unlabeled summary. Together with the corresponding convergence rates, this yields the selection consistency $\mathrm{Pr}(\widehat{\mathcal{A}}=\mathcal{A})\to1$, so the method recovers the informative set with high probability. The convergence rate of the selected samples toward the labeled domain population then provides the foundation for the consistency and asymptotic normality of the final estimator.

\begin{Mth}\label{(theorem 3)}
Suppose that the conditions of Theorem~\ref{(theorem 2)} and Conditions~\ref{(condition 3)} and~\ref{(condition 4)} hold, $n_0\lesssim n_{\mathcal{B}}$, and $q^{2}\log q=o(n_0)$. Then $\widehat{\boldsymbol{\theta}}\overset{p}{\rightarrow}\boldsymbol{\theta}^{\star}$ as $n_0\rightarrow\infty$. If, in addition, Conditions~\ref{(condition 5)} and~\ref{(condition 6)} hold, the following central limit theorems hold as $n_0\rightarrow\infty$. In each case, $\boldsymbol{M}=\mathbb{E}\{\partial^{2}L(y,\boldsymbol{x}^{(0)},\boldsymbol{\theta}^{\star})/\partial\boldsymbol{\theta}\,\partial\boldsymbol{\theta}^{\top}\}$, and the asymptotic covariance matrix has the sandwich form $\boldsymbol{\Sigma}_{\bullet}=\boldsymbol{M}^{-1}\boldsymbol{V}_{\bullet}\boldsymbol{M}^{-1}$.

\smallskip
\noindent\textit{(i) Supervised estimator.}
\begin{equation}
\begin{aligned}
&\sqrt{n_0}\,\boldsymbol{\Sigma}^{-\frac{1}{2}}\!\left(\widehat{\boldsymbol{\theta}}_{\mathrm{sup}}-\boldsymbol{\theta}^{\star}\right)
\overset{d}{\rightarrow}\mathcal{N}\!\left(\boldsymbol{0}_{d},\boldsymbol{I}_{d}\right),\\[2pt]
&\boldsymbol{V}=\mathbb{E}\!\left[\boldsymbol{\delta}_{\vz^{(0)}}\boldsymbol{\delta}^{\top}_{\vz^{(0)}}\right]
+\mathbb{E}\!\left[\boldsymbol{A}(\boldsymbol{\theta}^{\star})^{\top}\vz^{(0)}\vz^{(0)\top}\boldsymbol{A}(\boldsymbol{\theta}^{\star})\right].
\end{aligned}
\end{equation}
\smallskip
\noindent\textit{(ii) Proposed estimator when all unlabeled domains have the covariate distribution of the labeled domain}
\ $(\rho=n_0/N,\ c=n_0/(n_0+N))$.
\begin{equation}
\begin{aligned}
&\sqrt{n_0}\,\boldsymbol{\Sigma}_{\rho}^{-\frac{1}{2}}\!\left(\widehat{\boldsymbol{\theta}}-\boldsymbol{\theta}^{\star}\right)
\overset{d}{\rightarrow}\mathcal{N}\!\left(\boldsymbol{0}_{d},\boldsymbol{I}_{d}\right),\\[2pt]
&\boldsymbol{V}_{\rho}=\mathbb{E}\!\left[\boldsymbol{\delta}_{\vz^{(0)}}\boldsymbol{\delta}^{\top}_{\vz^{(0)}}\right]
+\bigl(c^{2}+(1-c)^{2}\rho\bigr)\,
\mathbb{E}\!\left[\boldsymbol{A}(\boldsymbol{\theta}^{\star})^{\top}\vz^{(0)}\vz^{(0)\top}\boldsymbol{A}(\boldsymbol{\theta}^{\star})\right].
\end{aligned}
\end{equation}
\smallskip
\noindent\textit{(iii) Proposed estimator under covariate shift}
\ $(\rho_{\hA}=n_0/\nA,\ c^{\star}=n_0/(n_0+\nA))$. Assume further that $q$ is fixed, so that $h_{\boldsymbol{\mu}}\lesssim\phi^{\boldsymbol{\mu}}_{n_0}$ gives $h_{\boldsymbol{\mu}}=O(n_0^{-1/2})$. Then
\begin{equation}
\begin{aligned}
&\sqrt{n_0}\,\boldsymbol{\Sigma}_{\rho_{\hA}}^{-\frac{1}{2}}
\!\left(\widehat{\boldsymbol{\theta}}-\boldsymbol{\theta}^{\star}
-\boldsymbol{B}_{\boldsymbol{\mu}}\right)
\overset{d}{\rightarrow}\mathcal{N}\!\left(\boldsymbol{0}_{d},\boldsymbol{I}_{d}\right),\\[2pt]
&\boldsymbol{V}_{\rho_{\hA}}
=\mathbb{E}\!\left[\boldsymbol{\delta}_{\vz^{(0)}}\boldsymbol{\delta}^{\top}_{\vz^{(0)}}\right]
+\bigl\{c^{\star2}+(1-c^{\star})^{2}\rho_{\hA}\bigr\}
\mathbb{E}\!\left[\boldsymbol{A}(\boldsymbol{\theta}^{\star})^{\top}\vz^{(0)}\vz^{(0)\top}\boldsymbol{A}(\boldsymbol{\theta}^{\star})\right]
+\boldsymbol{R}_{\boldsymbol{\Sigma}},
\end{aligned}
\end{equation}
where
\begin{equation}
\begin{aligned}
&\boldsymbol{B}_{\boldsymbol{\mu}}
=-(1-c^{\star})\boldsymbol{M}^{-1}\boldsymbol{A}(\boldsymbol{\theta}^{\star})^{\top}
\myarrow{\boldsymbol{\Delta}}_{\boldsymbol{\mu}},\qquad
\myarrow{\boldsymbol{\Delta}}_{\boldsymbol{\mu}}
=\sum_{k\in\hA}\frac{n_{k}}{\nA}
\bigl(\myarrow{\boldsymbol{\mu}}^{(k)\star}-\myarrow{\boldsymbol{\mu}}^{(0)\star}\bigr),\\
&\boldsymbol{R}_{\boldsymbol{\Sigma}}
=(1-c^{\star})^{2}\rho_{\hA}\,
\boldsymbol{A}(\boldsymbol{\theta}^{\star})^{\top}
\!\left[\sum_{k\in\hA}\frac{n_{k}}{\nA}
\bigl\{\operatorname{Cov}(\vz^{(k)})-\operatorname{Cov}(\vz^{(0)})\bigr\}\right]\!
\boldsymbol{A}(\boldsymbol{\theta}^{\star}).
\end{aligned}
\end{equation}
Furthermore,
$\|\myarrow{\boldsymbol{\Delta}}_{\boldsymbol{\mu}}\|_2=O_p(h_{\boldsymbol{\mu}})$,
$\|\boldsymbol{B}_{\boldsymbol{\mu}}\|_2=O_p\{(1-c^{\star})h_{\boldsymbol{\mu}}\}$, and
$\|\boldsymbol{R}_{\boldsymbol{\Sigma}}\|_2=O_p\!\bigl\{(1-c^{\star})^{2}\rho_{\hA}\,h_{\boldsymbol{\Sigma}}\bigr\}$.
\end{Mth}

\noindent Theorem~\ref{(theorem 3)} establishes the consistency and asymptotic normality of the proposed semi-supervised estimator. In the two cases without covariate shift, (i) and (ii), the limiting distribution is centered at $\boldsymbol{\theta}^{\star}$. Since $c^{2}+(1-c)^{2}\rho=c$, homogeneous unlabeled data shrink the part of the score variance explained by $\vz$ by the factor $c=n_0/(n_0+N)$ and leave the unexplained part $\mathbb{E}(\boldsymbol{\delta}_{\vz^{(0)}}\boldsymbol{\delta}^{\top}_{\vz^{(0)}})$ unchanged. Under covariate shift (iii), a first-order bias $\boldsymbol{B}_{\boldsymbol{\mu}}=-(1-c^{\star})\boldsymbol{M}^{-1}\boldsymbol{A}(\boldsymbol{\theta}^{\star})^{\top}\myarrow{\boldsymbol{\Delta}}_{\boldsymbol{\mu}}$ arises, where $\myarrow{\boldsymbol{\Delta}}_{\boldsymbol{\mu}}$ is the weighted mean shift of the transformed covariates across the selected domains and satisfies $\|\myarrow{\boldsymbol{\Delta}}_{\boldsymbol{\mu}}\|_2=O_p(h_{\boldsymbol{\mu}})$, giving $\|\boldsymbol{B}_{\boldsymbol{\mu}}\|_2=O_p\{(1-c^{\star})h_{\boldsymbol{\mu}}\}$. This bias is the population counterpart of the shift $\widehat{\boldsymbol{\theta}}-\widehat{\boldsymbol{\theta}}_{\mathrm{sup}}$ derived in Section~\ref{sec:estimation}. The selection mechanism controls this bias through the moment similarity criterion while the unlabeled data reduce the variance.

The bias vanishes under local moment homogeneity, where the informative domains have the same mean vector and covariance matrix of $\boldsymbol{z}$ as the labeled domain and the moments of the other domains differ from those of the labeled domain by fixed amounts. Since $\phi^{\boldsymbol{\mu}}_{n_0}$ and $\phi^{\boldsymbol{\Sigma}}_{n_0}$ tend to zero, these fixed differences satisfy Condition~\ref{(condition 1)}, and by Theorem~\ref{(theorem 2)} the selected domains are exactly the informative ones with probability tending to one. On this event, $\myarrow{\boldsymbol{\Delta}}_{\boldsymbol{\mu}}=\boldsymbol{0}$ and $\boldsymbol{R}_{\boldsymbol{\Sigma}}=\boldsymbol{0}$, so part (iii) of Theorem~\ref{(theorem 3)} reduces to part (ii) with $\rho$ and $c$ replaced by $\rho_{\hA}$ and $c^{\star}$. The selected domains thus reduce the variance as in the homogeneous case without introducing asymptotic bias, even though their covariate distributions may differ from that of the labeled domain in higher-order features, as in Example~4 of Section~\ref{(section 4)}. More generally, Corollary~\ref{(corollary 1)} below quantifies the net effect on the mean squared error, and Remark~\ref{rem:inference} discusses the consequences for confidence intervals. The following result decomposes the coordinate-wise mean squared error into the squared bias and the variance reduction contributed by the unlabeled data.

\begin{Cor}\label{(corollary 1)}
Suppose that the conditions of Theorem~\ref{(theorem 3)} (iii) hold, and that $\vz$ is normalized so that $\mathbb{E}(\vz^{(0)}\vz^{(0)\top})=\boldsymbol{I}_{q+1}$, as in Section~G of the Supplementary Material. For each coordinate $t\in\{1,\dots,d\}$, let $\boldsymbol{r}_t
=
\boldsymbol{A}(\boldsymbol{\theta}^{\star})\boldsymbol{M}^{-1}\boldsymbol{e}_t$, where $\boldsymbol{e}_t$ is the $t$th standard basis vector of $\mathbb{R}^d$. Then
\begin{equation}\label{eq:mse-decomp}
\begin{aligned}
\operatorname{MSE}(\widehat{\theta}_t)
-
\operatorname{MSE}(\widehat{\theta}_{\mathrm{sup},t})
\,&=\,
(1-c^{\star})^{2}
\bigl(\boldsymbol{r}_t^{\top}\myarrow{\boldsymbol{\Delta}}_{\boldsymbol{\mu}}\bigr)^{2}
-
\frac{1-c^{\star}}{n_0}\|\boldsymbol{r}_t\|_2^{2}\\
&\quad
+\,O_p\!\Bigl\{\frac{(1-c^{\star})^{2}\rho_{\hA}h_{\boldsymbol{\Sigma}}}{n_0}\Bigr\}
+\,o_p\!\bigl\{(1-c^{\star})^{2}h_{\boldsymbol{\mu}}^{2}+n_0^{-1}\bigr\}.
\end{aligned}
\end{equation}
In particular, if
\[
\bigl|\boldsymbol{r}_t^{\top}\myarrow{\boldsymbol{\Delta}}_{\boldsymbol{\mu}}\bigr|
\,=\,
o_p\!\bigl(\|\boldsymbol{r}_t\|_2/\sqrt{(1-c^{\star})n_0}\bigr)
\quad\text{and}\quad
\rho_{\hA}\,h_{\boldsymbol{\Sigma}}
\,=\,
o(1),
\]
then the proposed estimator is strictly more efficient than the supervised estimator for coordinate $t$, that is, $\operatorname{MSE}(\widehat{\theta}_t)<\operatorname{MSE}(\widehat{\theta}_{\mathrm{sup},t})$ asymptotically. If the working model is correctly specified, $\boldsymbol{A}(\boldsymbol{\theta}^{\star})=\boldsymbol{0}$, so $\boldsymbol{r}_t=\boldsymbol{0}$ for every $t$, and the proposed estimator has the same asymptotic efficiency as the supervised estimator.
\end{Cor}
\noindent Corollary~\ref{(corollary 1)} establishes that the change in mean squared error relative to the supervised estimator is determined by the balance between the variance reduction from unlabeled data and the squared bias introduced by the selected informative domains. In practical settings, the parameter dimension $d$ and covariate dimension $p$ are fixed, and the polynomial order $\alpha$ is selected from a small candidate set, so the dimension $q$ of the transformed covariate $\boldsymbol{z}$ remains fixed as the sample size grows. The thresholds $h_{\boldsymbol{\mu}}$ and $h_{\boldsymbol{\Sigma}}$ in the definition of the informative set quantify how similar each informative domain is to the labeled domain. Theorem~\ref{(theorem 2)} establishes that the proposed method filters out unlabeled domains whose moment discrepancy exceeds the scale $\phi_{n_0}^{\boldsymbol{\mu}}=\sqrt{q/n_0}$ by more than any fixed factor, while retaining all domains in $\mathcal{A}$ whenever $h_{\boldsymbol{\mu}}\lesssim\phi_{n_0}^{\boldsymbol{\mu}}$. With $q$ fixed, the scale $\phi_{n_0}^{\boldsymbol{\mu}}$ is proportional to $n_0^{-1/2}$, so the method guarantees that the selected domains have a moment discrepancy no larger than a constant multiple of $n_0^{-1/2}$. In multi-center studies where centers follow similar protocols or have similar patient populations, the informative domains are often substantially more similar to the labeled domain than the theoretical upper bound of order $n_0^{-1/2}$, so that $h_{\boldsymbol{\mu}}=o(n_0^{-1/2})$. In such cases, since $|\boldsymbol{r}_t^{\top}\myarrow{\boldsymbol{\Delta}}_{\boldsymbol{\mu}}|\le\|\boldsymbol{r}_t\|_2\|\myarrow{\boldsymbol{\Delta}}_{\boldsymbol{\mu}}\|_2$ by the Cauchy--Schwarz inequality, the squared bias term in~\eqref{eq:mse-decomp} is of order $o(n_0^{-1})$ while the variance reduction term remains of order $n_0^{-1}$. The term involving $h_{\boldsymbol{\Sigma}}$ is also of order $o(n_0^{-1})$, because $\rho_{\hA}$ is bounded under $n_0\lesssim n_{\mathcal{B}}$ and $h_{\boldsymbol{\Sigma}}\lesssim\phi^{\boldsymbol{\Sigma}}_{n_0}$ tends to zero. Hence the proposed estimator has a strictly smaller asymptotic mean squared error than the supervised estimator for every coordinate with $\boldsymbol{r}_t\neq\boldsymbol{0}$. Even when $h_{\boldsymbol{\mu}}$ is of order $n_0^{-1/2}$, both the squared bias and variance reduction terms remain of order $n_0^{-1}$, so the proposed estimator maintains the same convergence rate as the supervised estimator. When the working model is correctly specified, the score $\partial L(y,\boldsymbol{x}^{(0)},\boldsymbol{\theta}^{\star})/\partial\boldsymbol{\theta}$ is orthogonal to all deterministic functions of $\boldsymbol{x}^{(0)}$, so $\boldsymbol{A}(\boldsymbol{\theta}^{\star})=\boldsymbol{0}$, both the bias $\boldsymbol{B}_{\boldsymbol{\mu}}$ and the additional covariance term $\boldsymbol{R}_{\boldsymbol{\Sigma}}$ vanish, and the proposed estimator achieves the same asymptotic efficiency as the supervised estimator even under covariate shift. These results establish that the proposed method improves efficiency when informative unlabeled data with high moment similarity are available, while, under the conditions of Theorem~\ref{(theorem 2)}, the selection mechanism ensures that the estimator maintains at least the supervised convergence rate, because the domains that would cause a bias of larger order are excluded.

\begin{Rem}
[Confidence intervals]\label{rem:inference}
The asymptotic distribution in Theorem~\ref{(theorem 3)} (iii) is centered at $\boldsymbol{\theta}^{\star}+\boldsymbol{B}_{\boldsymbol{\mu}}$ rather than at $\boldsymbol{\theta}^{\star}$. The confidence interval of Section~\ref{sec:estimation} is therefore asymptotically valid when $n_0^{1/2}\boldsymbol{B}_{\boldsymbol{\mu}}\to\boldsymbol{0}$ in probability. This holds, for example, when the selected domains are closer to the labeled domain than the sampling error of the labeled moments, $h_{\boldsymbol{\mu}}=o(n_0^{-1/2})$, as under local moment homogeneity, or when the working model is correct, so that $\boldsymbol{A}(\boldsymbol{\theta}^{\star})=\boldsymbol{0}$. In the simulations of Section~\ref{(section 4)}, the intervals have coverage close to the nominal level. The assumption that $q$ is fixed in Theorem~\ref{(theorem 3)} (iii) is used to control the remainder of the first-order expansion of the estimating equation of (\ref{(6)}) around $\boldsymbol{\theta}^{\star}$. This remainder is the product of the difference between the sample Hessian matrix and $\boldsymbol{M}$, which is $o_p(1)$ under the conditions of Theorem~\ref{(theorem 3)}, and $\widehat{\boldsymbol{\theta}}-\boldsymbol{\theta}^{\star}$, which contains the bias $\boldsymbol{B}_{\boldsymbol{\mu}}$. When $q$ is fixed, $\|\boldsymbol{B}_{\boldsymbol{\mu}}\|_2=O_p(n_0^{-1/2})$, so that $\|\widehat{\boldsymbol{\theta}}-\boldsymbol{\theta}^{\star}\|_2=O_p(n_0^{-1/2})$ and the remainder is $o_p(n_0^{-1/2})$, which does not affect the limiting distribution.
\end{Rem}

\begin{Rem}[Data-driven choices]\label{rem:tuning}
The theoretical analysis assumes knowledge of the theoretically optimal basis $\boldsymbol{z}$ and oracle tuning of the pruning parameters $C_{\lambda_1}$ and $C_{\lambda_2}$ and the penalty parameters $\lambda_1$ and $\lambda_2$, whereas the practical implementation selects the polynomial order $\alpha$ via GBIC, reuses the labeled data across clustering and selection steps, and tunes these parameters on a labeled validation set. The additional variability from data-driven basis selection and practical tuning is not captured in Theorems~\ref{(theorem 1)}--\ref{(theorem 3)}. Our numerical studies indicate that the procedure remains stable and effective under this practical tuning, with performance close to that of the oracle estimator that uses the true informative set, and a complete joint asymptotic theory incorporating the selected basis is left for future research.
\end{Rem}

\section{Simulation studies}\label{(section 4)}
\noindent We evaluate the proposed method with a linear working model. The data are generated from
\begin{equation}\label{generate data}
y = \beta_{0}+\boldsymbol{\beta}_{1}^{\top}\boldsymbol{x}^{(0)}+\boldsymbol{\beta}_{2}^{\top}\boldsymbol{x}^{(0)2}+\varepsilon,
\qquad \varepsilon\sim\mathcal{N}(0,1),
\end{equation}
where $\boldsymbol{x}^{(0)} = (x^{(0)}_{1},x^{(0)}_{2},\ldots,x^{(0)}_{p})^{\top}$, $\boldsymbol{x}^{(0)2} = (x^{(0)2}_{1},x^{(0)2}_{2},\ldots,x^{(0)2}_{p})^{\top}$, $\boldsymbol{x}^{(0)}\sim\mathcal{N}(\boldsymbol{\mu},\boldsymbol{\Sigma})$ with $\boldsymbol{\mu}=\boldsymbol{0}_{p}$, and $\boldsymbol{\Sigma} = (0.8^{|j-m|})_{1\leq j,m\leq p}$ is a first-order autoregressive correlation matrix. We set $(\beta_{0},\boldsymbol{\beta}_{1}^{\top},\boldsymbol{\beta}_{2}^{\top})^{\top} = (1, \boldsymbol{1}_{p}^{\top}, \boldsymbol{1}_{p}^{\top})^{\top}$. The working model is linear in $\myarrow{\boldsymbol{x}}^{(0)}=(1,\boldsymbol{x}^{(0)\top})^\top$, whereas the true model contains quadratic terms, so the working model is misspecified. The target parameter is $\boldsymbol{\theta}^{\star} = \argmin_{\boldsymbol{\theta}\in\Theta}\mathbb{E}[\{y-\myarrow{\boldsymbol{x}}^{(0)\top}\boldsymbol{\theta}\}^{2}]$. We generate 500 replicates for each setting and consider four examples that differ in the unlabeled domains and in the sample sizes.

$\mathbf{Example\;1.}$ This example varies the labeled sample size and the similarity of the unlabeled domains to the labeled domain. We set the covariate dimension $p=5$, the labeled sample size $n_0\in\{250, 500, 1000, 2000\}$, the number of unlabeled domains $K = 6$, and the size of each unlabeled domain $n_k\in\{1000, 5000, 10000\}$. The unlabeled domains are obtained by perturbing the mean and the covariance matrix of the labeled covariate distribution, $\boldsymbol{x}^{(k)}\sim\mathcal{N}(\boldsymbol{\mu} + \epsilon^{\boldsymbol{\mu}}_{k}\boldsymbol{1}_{p}, \boldsymbol{\Sigma} + \epsilon^{\boldsymbol{\Sigma}}_{k}\boldsymbol{I}_{p})$, where $\epsilon^{\boldsymbol{\mu}}_{k}$ and $\epsilon^{\boldsymbol{\Sigma}}_{k}$ are the $k$th elements of $\boldsymbol{\epsilon}^{\boldsymbol{\mu}} = (-0.01, 0.01, -0.5, 0.5, -1, 1)$ and $\boldsymbol{\epsilon}^{\boldsymbol{\Sigma}} = (0.01, 0.01, 0.5, 0.5, 1, 1)$. 

$\mathbf{Example\;2.}$ This example uses a large number of unlabeled domains. We set $p = 5$, $n_0\in\{250, 500, 1000, 2000\}$, $K = 36$, and $n_k = 5000$. The unlabeled domains cross the six mean perturbations with the six covariance perturbations of Example~1, $\boldsymbol{x}^{(i,j)}\sim\mathcal{N}(\boldsymbol{\mu}+\epsilon^{\boldsymbol{\mu}}_{i}\boldsymbol{1}_{p}, \boldsymbol{\Sigma}+\epsilon^{\boldsymbol{\Sigma}}_j\boldsymbol{I}_{p})$, $i,j=1,\ldots,6$.

$\mathbf{Example\;3.}$ This example examines the homogeneous setting without covariate shift. We set $p=5$, $n_0\in\{250,500,1000,2000\}$, $K=1$, and $n_k=5000$, and the unlabeled domain has the same distribution as the labeled domain.

$\mathbf{Example\;4.}$ This example examines whether the method can use unlabeled domains that match the first two moments of $\boldsymbol{z}$ but differ in higher-order features, while excluding domains with low-order shifts. We set $p=5$, $n_0\in\{250,500,1000,2000\}$, $K=6$, and $n_k=5000$. The first four unlabeled domains match the mean and the covariance matrix of $\boldsymbol{z}=(\boldsymbol{x}^{\top},(\boldsymbol{x}^{2})^{\top},(\boldsymbol{x}^{3})^{\top})^{\top}$ in the labeled domain but differ in higher-order features. Specifically, $\boldsymbol{x}^{(k)}=\boldsymbol{\mu}+\boldsymbol{L}\boldsymbol{u}^{(k)}$, $k=1,\ldots,4$, where $\boldsymbol{L}\boldsymbol{L}^{\top}=\boldsymbol{\Sigma}$ and each component of $\boldsymbol{u}^{(k)}$ has a symmetric distribution with the same first six moments as the standard normal distribution. The strength of higher-order heterogeneity is controlled by $(R_k,\tau_k)$, set to $(5,2)$, $(6,2)$, $(6,3)$, and $(8,3)$ for $k=1,\ldots,4$. Section~I and Table~S2 of the Supplementary Material give the construction. The two remaining domains have low-order shifts, $\boldsymbol{x}^{(5)}\sim\mathcal{N}(\boldsymbol{\mu}-\boldsymbol{1}_{p},\boldsymbol{\Sigma}+\boldsymbol{I}_{p})$ and $\boldsymbol{x}^{(6)}\sim\mathcal{N}(\boldsymbol{\mu}+\boldsymbol{1}_{p},\boldsymbol{\Sigma}+\boldsymbol{I}_{p})$.

We report the following measures, each averaged over the $p+1$ coordinates of $\boldsymbol{\theta}^{\star}$: (a) the empirical standard deviation of the estimates (SE), (b) the average estimated standard error (SSE), (c) the asymptotic relative efficiency with respect to the supervised estimator (ARE), (d) the absolute bias (BIAS), (e) the mean squared error (MSE), (f) the proportional reduction in MSE relative to the supervised estimator (MRR), (g) the empirical coverage probability of nominal 95\% confidence intervals (CP), which for the proposed method are the intervals of Section~\ref{sec:estimation}, and (h) the average running time per replicate in seconds (TIME). We also record how often each unlabeled domain is selected.

We are not aware of semi-supervised methods designed for heterogeneous multi-source unlabeled data, so we compare the proposed method (PROPOSED) with the following estimators: (a) supervised linear regression (SUPERVISED), which uses only the labeled data, (b) the density-ratio-estimation-based semi-supervised estimator (DRESS) of \citet{kawakita2013semi}, and (c) the projection-based semi-supervised estimator (PSS) of \citet{song2024general}. DRESS and PSS assume homogeneous labeled and unlabeled data and pool all unlabeled domains. We also include (d) an oracle estimator (ORACLE), which applies the same estimation step as PROPOSED but uses the true informative set of the data-generating design instead of the selected one. ORACLE therefore shows how much efficiency is lost through data-driven selection, and it serves as a benchmark for the proposed method.

Table~\ref{(tab:exm1_nk5000)} reports the results of Example~1 for $n_k=5000$. Tables~S3 and~S4 of the Supplementary Material give the results for $n_k=1000$ and $10000$, Figure~S1 shows how the MSE changes with $n_0$ and $n_k$, and Figures~S2 and~S3 show the selection frequencies. DRESS and PSS have much larger MSE than SUPERVISED, with MRR between $-2.2$ and $-1.4$, and their coverage is far below 0.95. Pooling all unlabeled domains without selection thus reduces the accuracy substantially. PROPOSED reduces the MSE of SUPERVISED by about 48\%--58\%, and its BIAS and SE decrease as $n_0$ increases. The MSE of PROPOSED is close to that of ORACLE at all sample sizes, so the data-driven selection loses little efficiency. The CP values of SUPERVISED and PROPOSED are close to 0.95.

\begin{table}[!ht]
\centering
\caption{Results for Example 1 with $K = 6$ and $n_k = 5000$ under the linear working model. Entries are averages over 500 replicates and over the coordinates of $\boldsymbol{\theta}^{\star}$. TIME is the average running time per replicate in seconds.}
\label{(tab:exm1_nk5000)}
\setlength{\tabcolsep}{5pt}\scalebox{1}{
\begin{tabular}{llccccccccc}
\toprule
\textsc{Method} & \(p\) & \(n_0\) & \textsc{SE} & \textsc{SSE} & \textsc{ARE} & \textsc{BIAS} & \textsc{MSE} & \textsc{MRR} & \textsc{CP} & \textsc{TIME} \\
\midrule
\multirow{4}{*}{SUPERVISED} & \multirow{4}{*}{5} & 250 & 0.642 & 0.608 & 1.000 & 0.028 & 0.440 & 0.000 & 0.936 & 0.0001 \\
 & & 500 & 0.454 & 0.437 & 1.000 & 0.038 & 0.221 & 0.000 & 0.945 & 0.0001 \\
 & & 1000 & 0.321 & 0.311 & 1.000 & 0.038 & 0.111 & 0.000 & 0.943 & 0.0001 \\
 & & 2000 & 0.222 & 0.221 & 1.000 & 0.033 & 0.054 & 0.000 & 0.947 & 0.0002 \\
\addlinespace[0.5em]
\multirow{4}{*}{DRESS} & \multirow{4}{*}{5} & 250 & 1.037 & 0.369 & 0.466 & 0.039 & 1.197 & -1.723 & 0.552 & 0.0020 \\
 & & 500 & 0.701 & 0.268 & 0.492 & 0.058 & 0.547 & -1.470 & 0.584 & 0.0021 \\
 & & 1000 & 0.521 & 0.196 & 0.461 & 0.046 & 0.302 & -1.710 & 0.564 & 0.0022 \\
 & & 2000 & 0.387 & 0.143 & 0.422 & 0.045 & 0.172 & -2.153 & 0.562 & 0.0026 \\
\addlinespace[0.5em]
\multirow{4}{*}{PSS} & \multirow{4}{*}{5} & 250 & 1.031 & 0.368 & 0.470 & 0.038 & 1.181 & -1.687 & 0.554 & 0.0020 \\
 & & 500 & 0.693 & 0.268 & 0.500 & 0.057 & 0.534 & -1.410 & 0.590 & 0.0020 \\
 & & 1000 & 0.509 & 0.195 & 0.475 & 0.046 & 0.288 & -1.587 & 0.572 & 0.0022 \\
 & & 2000 & 0.371 & 0.143 & 0.446 & 0.044 & 0.157 & -1.879 & 0.582 & 0.0025 \\
\addlinespace[0.5em]
\multirow{4}{*}{PROPOSED} & \multirow{4}{*}{5} & 250 & 0.436 & 0.454 & 2.143 & 0.042 & 0.196 & 0.554 & 0.948 & 0.7702 \\
 & & 500 & 0.298 & 0.310 & 2.298 & 0.040 & 0.092 & 0.583 & 0.953 & 0.7745 \\
 & & 1000 & 0.219 & 0.222 & 2.137 & 0.031 & 0.051 & 0.545 & 0.947 & 0.7772 \\
 & & 2000 & 0.162 & 0.164 & 1.867 & 0.030 & 0.028 & 0.477 & 0.952 & 0.7735 \\
\addlinespace[0.5em]
\multirow{4}{*}{ORACLE} & \multirow{4}{*}{5} & 250 & 0.425 & 0.456 & 2.275 & 0.042 & 0.186 & 0.578 & 0.952 & 0.0017 \\
 & & 500 & 0.294 & 0.311 & 2.356 & 0.040 & 0.090 & 0.591 & 0.958 & 0.0020 \\
 & & 1000 & 0.215 & 0.223 & 2.238 & 0.033 & 0.049 & 0.564 & 0.951 & 0.0024 \\
 & & 2000 & 0.157 & 0.165 & 1.993 & 0.029 & 0.027 & 0.508 & 0.958 & 0.0035 \\
\bottomrule
\end{tabular}
}
\end{table}

\begin{figure}[!tb]
\begin{center}
\setlength{\abovecaptionskip}{-0.2cm}
\includegraphics[width=\textwidth]{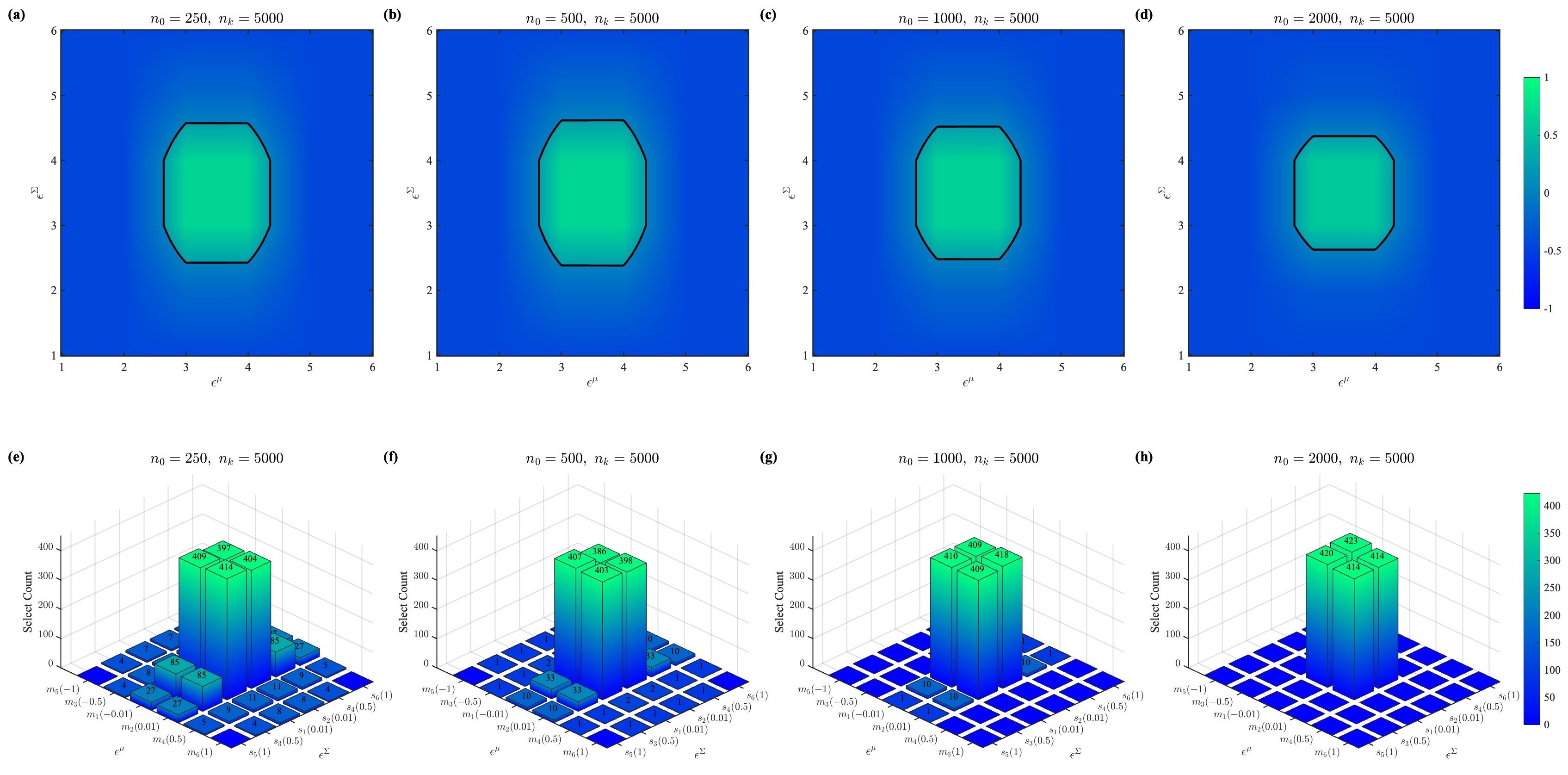}
\end{center}
\caption{Example 2. (a)--(d) MRR obtained by adding each unlabeled domain to the labeled data, plotted against the mean and covariance perturbations of the domain, for four labeled sample sizes. The region inside the black curve is the informative set. (e)--(h) Number of replicates, out of 500, in which each unlabeled domain is selected.}\label{fig:example2}
\end{figure}

Table~S5 of the Supplementary Material reports the results of Example~2. PROPOSED reduces the MSE of SUPERVISED by about 47\%--57\%, and it approaches ORACLE as $n_0$ increases, whereas DRESS and PSS more than double the MSE of SUPERVISED. Figure~\ref{fig:example2}(a)--(d) shows, for each labeled sample size, the MRR obtained when each of the 36 unlabeled domains is added to the labeled data in turn, as a function of the mean and covariance perturbations of the domain. The surfaces are interpolated over the $6\times6$ grid of perturbations, and the region inside the black curve is the informative set. This region shrinks as $n_0$ increases, because a larger labeled sample is already more precise and gains only from unlabeled domains with smaller shifts. Figure~\ref{fig:example2}(e)--(h) shows that the method selects the four domains in the center of this region in about 80\% of the replicates, and that domains with larger shifts are selected less often as $n_0$ increases, in line with the shrinking region.

Table~\ref{(tab:exm3_homo_nk5000)} reports the results of Example~3, and Figure~S4 of the Supplementary Material shows the selection frequency. Because the unlabeled domain has the same distribution as the labeled domain, all semi-supervised methods borrow information effectively. DRESS, PSS, and PROPOSED all reduce SE and MSE relative to SUPERVISED, and PROPOSED reduces the MSE by about 46\%--59\%. Its MSE is comparable to that of DRESS and PSS and slightly smaller for small samples, and its CP stays close to 0.95. PROPOSED performs almost the same as ORACLE, so the selection step causes no loss of efficiency in this setting.

\begin{table}[!ht]
\centering
\caption{Results for Example 3 with $K = 1$ and $n_k = 5000$ under the linear working model. Entries are averages over 500 replicates and over the coordinates of $\boldsymbol{\theta}^{\star}$. TIME is the average running time per replicate in seconds.}
\label{(tab:exm3_homo_nk5000)}
\setlength{\tabcolsep}{5pt}\scalebox{1}{
\begin{tabular}{llccccccccc}
\toprule
\textsc{Method} & \(p\) & \(n_0\) & \textsc{SE} & \textsc{SSE} & \textsc{ARE} & \textsc{BIAS} & \textsc{MSE} & \textsc{MRR} & \textsc{CP} & \textsc{TIME} \\
\midrule
\multirow{4}{*}{SUPERVISED} & \multirow{4}{*}{5} & 250 & 0.642 & 0.608 & 1.000 & 0.028 & 0.440 & 0.000 & 0.936 & 0.0001 \\
 & & 500 & 0.454 & 0.437 & 1.000 & 0.038 & 0.221 & 0.000 & 0.945 & 0.0001 \\
 & & 1000 & 0.321 & 0.311 & 1.000 & 0.038 & 0.111 & 0.000 & 0.943 & 0.0001 \\
 & & 2000 & 0.222 & 0.221 & 1.000 & 0.033 & 0.054 & 0.000 & 0.947 & 0.0002 \\
\addlinespace[0.5em]
\multirow{4}{*}{DRESS} & \multirow{4}{*}{5} & 250 & 0.430 & 0.368 & 2.211 & 0.042 & 0.191 & 0.566 & 0.894 & 0.0010 \\
 & & 500 & 0.303 & 0.282 & 2.220 & 0.039 & 0.096 & 0.568 & 0.928 & 0.0010 \\
 & & 1000 & 0.230 & 0.215 & 1.932 & 0.033 & 0.056 & 0.501 & 0.929 & 0.0010 \\
 & & 2000 & 0.176 & 0.165 & 1.568 & 0.029 & 0.033 & 0.385 & 0.933 & 0.0010 \\
\addlinespace[0.5em]
\multirow{4}{*}{PSS} & \multirow{4}{*}{5} & 250 & 0.427 & 0.368 & 2.250 & 0.041 & 0.187 & 0.574 & 0.898 & 0.0010 \\
 & & 500 & 0.299 & 0.281 & 2.289 & 0.038 & 0.093 & 0.580 & 0.930 & 0.0010 \\
 & & 1000 & 0.224 & 0.215 & 2.041 & 0.033 & 0.053 & 0.526 & 0.934 & 0.0010 \\
 & & 2000 & 0.166 & 0.165 & 1.768 & 0.030 & 0.030 & 0.451 & 0.944 & 0.0010 \\
\addlinespace[0.5em]
\multirow{4}{*}{PROPOSED} & \multirow{4}{*}{5} & 250 & 0.421 & 0.457 & 2.311 & 0.047 & 0.183 & 0.583 & 0.957 & 0.5140 \\
 & & 500 & 0.296 & 0.316 & 2.336 & 0.039 & 0.091 & 0.588 & 0.958 & 0.5110 \\
 & & 1000 & 0.225 & 0.228 & 2.025 & 0.033 & 0.053 & 0.523 & 0.946 & 0.5140 \\
 & & 2000 & 0.165 & 0.170 & 1.778 & 0.029 & 0.030 & 0.456 & 0.956 & 0.5190 \\
\addlinespace[0.5em]
\multirow{4}{*}{ORACLE} & \multirow{4}{*}{5} & 250 & 0.427 & 0.458 & 2.250 & 0.041 & 0.187 & 0.574 & 0.955 & 0.0011 \\
 & & 500 & 0.299 & 0.316 & 2.289 & 0.038 & 0.093 & 0.580 & 0.957 & 0.0014 \\
 & & 1000 & 0.224 & 0.228 & 2.041 & 0.033 & 0.053 & 0.526 & 0.947 & 0.0021 \\
 & & 2000 & 0.166 & 0.170 & 1.768 & 0.030 & 0.030 & 0.451 & 0.954 & 0.0030 \\
\bottomrule
\end{tabular}
}
\end{table}

Table~S6 and Figure~S5 of the Supplementary Material report the results of Example~4. The first four unlabeled domains match the low-order moments of $\boldsymbol{z}$ but differ in higher-order features, while the last two have clear low-order shifts. DRESS and PSS pool all domains and suffer from the two shifted ones, so their MSE is larger than that of SUPERVISED and their MRR is negative. PROPOSED never selects the two shifted domains, selects each of the first four in about 75\%--85\% of the replicates, and reduces the MSE of SUPERVISED by about 53\%--61\% with CP close to 0.95. Its MSE is close to that of ORACLE at all sample sizes. These results support the moment similarity criterion. An unlabeled domain can be informative when the low-order moments of $\boldsymbol{z}$ match, even if its higher-order features differ.

\section{Application to gait-video data}\label{(section 5)}
\begin{figure}[!htb]
\begin{center}
\setlength{\abovecaptionskip}{-0.2cm}
\includegraphics[width=0.72\textwidth]{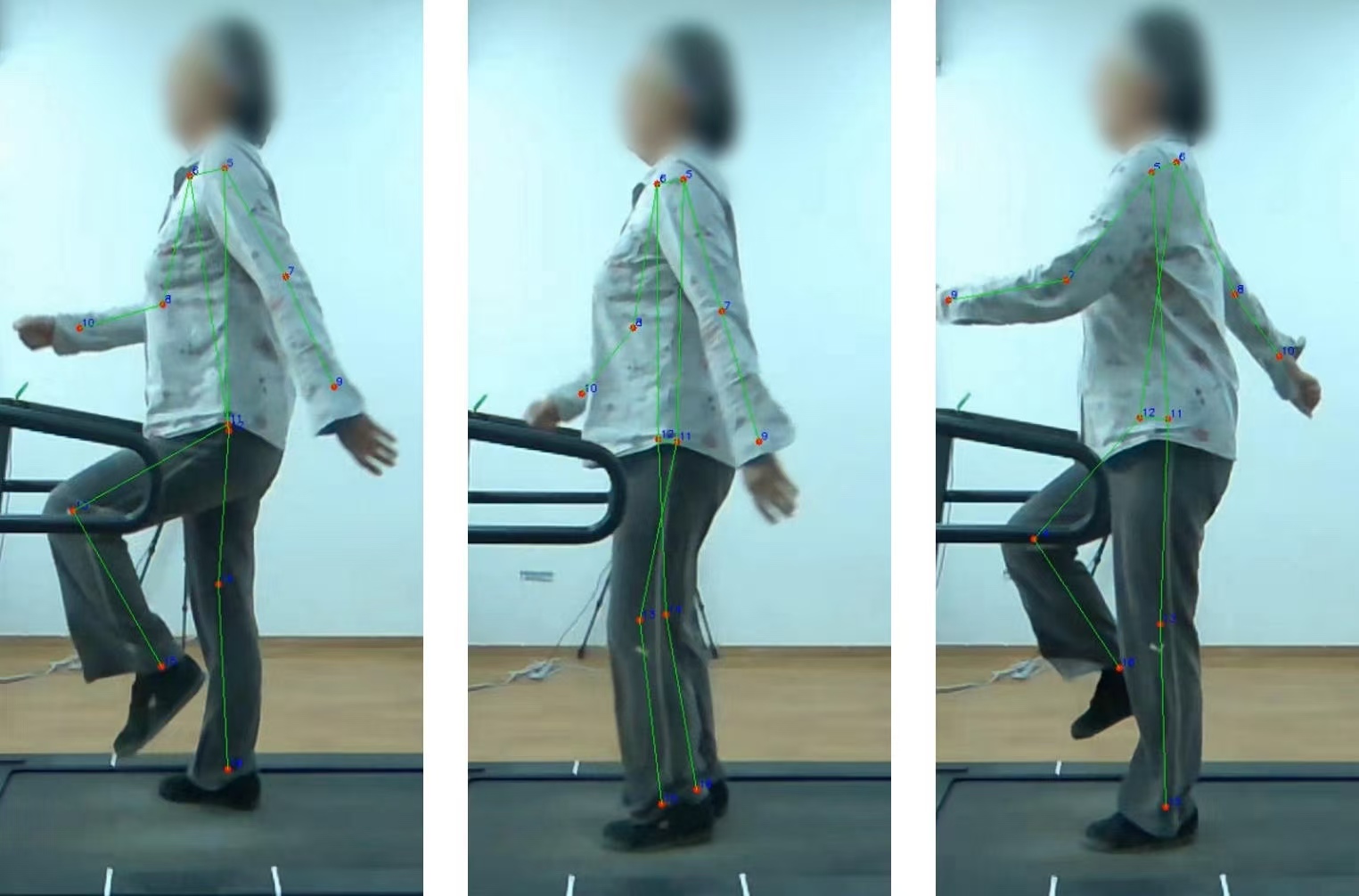}
\end{center}
\caption{Representative gait-video frames with pose keypoints predicted by a pretrained model (Keypoint R-CNN). The face of the participant has been blurred to protect personal privacy.}\label{fig:keypoint}
\end{figure}

\noindent We now return to the gait-video study that motivates this paper.
The study includes gait videos from two centers. Cohort 1 contains 164 labeled subjects and 248 unlabeled subjects, and cohort 2 contains 1008 unlabeled subjects. The labeled subjects of cohort 1 form the labeled domain. The unlabeled subjects of cohort 1 form a within-center unlabeled domain, and those of cohort 2 form an external-center unlabeled domain, so $K=2$. To capture signals of early functional decline, we used dual-task walking videos. All videos were recorded under a standardized protocol, and each sequence has 600 frames. A pretrained Keypoint R-CNN model, based on the Mask R-CNN architecture \citep{he2017mask}, was applied to each frame to extract 17 skeletal keypoints (Figure~\ref{fig:keypoint}). From these keypoints we computed the swing-angle trajectories of the left and right shoulders, elbows, wrists, hips, knees, and ankles, and the same quality control was applied to all sequences. We applied functional principal component analysis (FPCA) to each joint-angle trajectory and kept the first principal component score of each joint, based on the cumulative explained variance and the validation performance. This gives $p=12$ covariates. The outcome is the functional frailty index F\_FRAIL\_G2, coded as 0 for non-frail and 1 for pre-frail or frail, a composite phenotype closely associated with cognitive decline. We used a logistic regression working model. The labeled data were randomly split into a training set (70\%) and a test set (30\%), and the methods were compared by their prediction accuracy on the test set.

Table~\ref{tab:real_data_source_heterogeneity} describes how the two unlabeled domains differ from the labeled domain. All features were standardized by the mean and standard deviation of the labeled subjects, and we computed the Euclidean distance between the mean vectors and the Frobenius distance between the covariance matrices of each unlabeled domain and the labeled domain. The within-center domain is closer to the labeled domain than the external-center domain, with mean distance 0.329 versus 0.728, covariance distance 1.589 versus 2.382, and average absolute standardized mean difference 0.077 versus 0.185.

\begin{table}[htbp]
\centering
\caption{Differences between each unlabeled domain and the labeled domain in the gait-video study. Features are standardized by the labeled subjects of cohort 1. SMD, standardized mean difference.}
\label{tab:real_data_source_heterogeneity}
\scriptsize
\begin{tabular}{lrrrrr}
\toprule
Unlabeled domain & Sample size & Mean distance & Covariance distance & Avg. abs. SMD & Max abs. SMD \\
\midrule
Cohort 1 (within-center) & 248  & 0.329 & 1.589 & 0.077 & 0.184 \\
Cohort 2 (external-center) & 1008 & 0.728 & 2.382 & 0.185 & 0.447 \\
\bottomrule
\end{tabular}
\end{table}

The proposed method retained the within-center domain and excluded the external-center domain, in agreement with Table~\ref{tab:real_data_source_heterogeneity}. The choice is also plausible in practice. The selected subjects were recorded at the same center as the labeled subjects, whereas the external center may differ in population background, recording environment, and workflow. On the test set, SUPERVISED had an accuracy of 77.1\%. Pooling all unlabeled subjects reduced the accuracy to 58.3\% for DRESS and 60.4\% for PSS, whereas the proposed method increased it to 79.2\%. Table~\ref{tab:real_data_coefficients} reports the estimated coefficients. With the proposed method, the left and right hips ($p=0.016$ and $0.045$) and the left and right shoulders ($p=0.038$ and $0.016$) are significant at the 5\% level, and their estimates are close to the supervised estimates. DRESS and PSS give markedly different coefficients, for example positive coefficients for the hips, which suggests that pooling heterogeneous unlabeled data distorts the estimated associations.

\begin{table}[htbp]
\centering
\caption{Estimated coefficients of the logistic working model and test accuracies in the gait-video study.}
\label{tab:real_data_coefficients}
\scriptsize
\resizebox{\textwidth}{!}{
\begin{tabular}{lrrrrrrrr}
\toprule
 & \multicolumn{2}{c}{SUPERVISED} & \multicolumn{2}{c}{DRESS} & \multicolumn{2}{c}{PSS} & \multicolumn{2}{c}{PROPOSED} \\
\cmidrule(lr){2-3}\cmidrule(lr){4-5}\cmidrule(lr){6-7}\cmidrule(lr){8-9}
Joint variable
& \multicolumn{2}{c}{Test accuracy: 77.1\%}
& \multicolumn{2}{c}{Test accuracy: 58.3\%}
& \multicolumn{2}{c}{Test accuracy: 60.4\%}
& \multicolumn{2}{c}{Test accuracy: 79.2\%} \\
\cmidrule(lr){2-3}\cmidrule(lr){4-5}\cmidrule(lr){6-7}\cmidrule(lr){8-9}
 & Estimate & $p$-value & Estimate & $p$-value & Estimate & $p$-value & Estimate & $p$-value \\
\midrule
Intercept      & -0.7234 & 0.0031 & -0.8338 & 0.0030 & -0.8016 & 0.0022 & -0.7368 & 0.0030 \\
Left Shoulder  & -0.3950 & 0.1098 & -0.9353 & 0.0183 & -0.8390 & 0.0222 & -0.5142 & 0.0375 \\
Right Shoulder &  0.3662 & 0.1069 &  1.1722 & 0.0054 &  1.0298 & 0.0063 &  0.4647 & 0.0160 \\
Left Elbow     & -0.0426 & 0.8966 & -0.1843 & 0.4999 & -0.1758 & 0.5137 & -0.1576 & 0.5860 \\
Right Elbow    & -0.1259 & 0.7366 & -0.3390 & 0.1740 & -0.2843 & 0.2281 & -0.1820 & 0.6006 \\
Left Wrist     &  1.3228 & 0.0268 &  0.5797 & 0.0778 &  0.5588 & 0.0822 &  0.9746 & 0.1094 \\
Right Wrist    &  0.8901 & 0.0471 & -0.4998 & 0.1457 & -0.4064 & 0.2185 &  0.7378 & 0.0812 \\
Left Hip       & -1.0208 & 0.0244 &  0.0736 & 0.8140 &  0.0113 & 0.9699 & -0.9922 & 0.0159 \\
Right Hip      & -0.8195 & 0.0634 &  1.1370 & 0.0244 &  0.9499 & 0.0528 & -0.8786 & 0.0453 \\
Left Knee      & -1.8097 & 0.0291 &  0.0765 & 0.6595 &  0.0536 & 0.7554 & -1.7457 & 0.1840 \\
Right Knee     & -2.3728 & 0.0152 & -0.1278 & 0.4843 & -0.1436 & 0.4347 & -1.9784 & 0.0698 \\
Left Ankle     & -1.1482 & 0.1703 & -0.7100 & 0.0010 & -0.6879 & 0.0016 & -3.6256 & 0.5158 \\
Right Ankle    & -0.5463 & 0.5254 & -0.5331 & 0.0151 & -0.5079 & 0.0218 & -3.2782 & 0.5812 \\
\bottomrule
\end{tabular}
}
\end{table}

The hip finding is consistent with \citet{oh2018abnormal}, who detected abnormal cerebrospinal fluid biomarkers of Alzheimer's disease and other neurodegenerative pathologies, including decreased A$\beta$42/40 ratios and elevated tau levels, in most elderly patients with hip fracture, often before a clinical diagnosis of dementia. Our results add kinematic evidence, as they suggest that hip swing patterns differ already at an early stage of functional decline. As a key site for balance and gait stability, the hip joint may therefore be related not only to the risk of falls and fractures but also to early cognitive impairment.

\section{Discussion}\label{(section 6)}
This paper was motivated by the early screening of cognitive impairment from gait videos, in which a small labeled sample from one center is accompanied by many unlabeled subjects from the same center and from an external center, and the gait features differ across centers. Such data are common in biomedical studies, and pooling all unlabeled data can make the estimate worse rather than better. We proposed a semi-supervised method that selects the unlabeled domains whose transformed covariates have means and covariance matrices close to those of the labeled domain and uses only these domains in a projection-based estimator. In the gait-video study, the method increased the test accuracy from 77.1\% for the supervised analysis to 79.2\% and pointed to the hip joints as candidate kinematic markers of early decline, whereas DRESS and PSS, which pool all unlabeled data, reduced the accuracy to 58.3\% and 60.4\%. In the simulations, it reduced the MSE of the supervised estimator by about half with coverage close to 0.95, while the pooling methods often increased the MSE. The theory establishes the selection consistency, consistency, and asymptotic normality of the estimator and shows how the moment discrepancy of the selected domains trades bias against variance.

The method can be viewed as selective pooling under local moment homogeneity. It pools only the informative domains, whose transformed covariates have means and covariance matrices within $h_{\boldsymbol{\mu}}$ and $h_{\boldsymbol{\Sigma}}$ of those of the labeled domain, while the other domains differ from the labeled domain in the mean or the covariance matrix by more than the order of the sampling error (Condition~\ref{(condition 1)}). Because $h_{\boldsymbol{\mu}}$ and $h_{\boldsymbol{\Sigma}}$ shrink as $n_0$ grows, closer agreement is required when the supervised estimator is more precise, and the bias introduced by the selected domains is kept under control, as quantified in Theorem~\ref{(theorem 3)} and Corollary~\ref{(corollary 1)}. Density-ratio weighting, propensity weighting, calibration, and doubly robust methods correct covariate shift by reweighting the observations, so that the reweighted data represent the target population. The proposed method does not reweight the unlabeled data and only requires the selected domains to agree with the labeled domain in the mean and covariance matrix of $\boldsymbol{z}$. This is sufficient because the unlabeled data enter the projection-based estimator through the mean of $\boldsymbol{z}$, and the covariance matrix of $\boldsymbol{z}$ affects its variance (Section~\ref{sec:overview}).
The selection principle can also be applied to inverse probability weighted, augmented inverse probability weighted, and doubly robust estimating equations in place of the score of the loss, in which case the target may be a causal parameter.

The proposed method is a practical tool for modeling when labeled data are limited but related unlabeled data are abundant. Several directions remain for future research, including a joint asymptotic analysis of the data-driven basis and the tuning parameters, a formal theory for the extension to causal parameters, and extensions to more complex data structures, such as longitudinal and matrix data, and to high-dimensional parameters.

\section*{Acknowledgments}
This work was partially supported by the National High Level Hospital Clinical Research Funding (BJ-2024-161/ 219, BJ-2025-126), the National Natural Science Foundation of China (No. 12571298), the Fundamental and Interdisciplinary Disciplines Breakthrough Plan of the Ministry of Education of China (JYB2025XDXM612), and the Fundamental Research Funds for the Central Universities.

\section*{Data and codes}
The code used for the numerical studies is available at the following public repository:
\href{https://github.com/Zhang-Fengchuan/Semi-supervised-M-estimation-with-multi-source-heterogeneous-data}{GitHub repository}.

\section*{Data Availability Statement}
The original data are restricted by confidentiality agreements to protect patient privacy and cannot be shared. Access to derived metrics is subject to approval from the hospital, and requests should be directed to the corresponding author.

\bibliographystyle{agsm}
\bibliography{ref}
\clearpage


\section*{Supplementary material}

# Supporting Information for “Semi-supervised M-estimation with multi-source heterogeneous data”


**Fengchuan Zhang[1,2], Jiangyu Guo[3], Ruiyue Yang[3], Guanzhou Chen[3], Shuangge Ma[4], Zechen Zhou[3], Liang Sun[3,*],Sanguo Zhang[1,2,*]**

[1]School of Mathematical Sciences, University of Chinese Academy of Sciences
[2]Key Laboratory of Big Data Mining and Knowledge Management, Chinese Academy of Sciences
[3]The NHC Key Laboratory of Geriatrics, Institute of Geriatric Medicine, Chinese Academy of Medical Sciences, Beijing Hospital/National Center of Gerontology of National Health Commission
[4]Department of Biostatistics, Yale School of Public Health
[*] Corresponding author
[*] Liang Sun: sunbmu@foxmail.com
[*] Sanguo Zhang: sgzhang@ucas.ac.cn


## A Notations

Table S1: Summary of the main notations.

| Symbol | Description |
| --- | --- |
| *Data and dimensions* | |
| $y$ | outcome variable |
| $\boldsymbol{x},\ \boldsymbol{x}^{(0)}$ | covariate vector, where superscript 0 denotes the labeled domain |
| $\boldsymbol{x}^{(k)}$ | covariates of the $k$th unlabeled domain, $k = 1, \ldots, K$ |
| $p,\ d$ | dimensions of $\boldsymbol{x}$ and of $\boldsymbol{\theta}$ |
| $K$ | number of unlabeled domains |
| $n_0,\ n_k$ | sample sizes of the labeled domain and the $k$th unlabeled domain |
| $N$ | total unlabeled sample size, $N = \sum_{k=1}^{K} n_k$ |
| $n_{\mathcal{B}}$ | minimum unlabeled sample size, $n_{\mathcal{B}} = \min_{k=1,\ldots,K} n_k$ |
| $n_{\widehat{\mathcal{A}}}$ | total sample size of the selected informative unlabeled domains, $n_{\widehat{\mathcal{A}}} = \sum_{j=1}^{\lvert\widehat{\mathcal{A}}\rvert} n_{k(j)}$ |
| $\rho, \rho_{\mathcal{A}}, \rho_{\widehat{\mathcal{A}}}$ | ratios $n_0/N$, $n_0/n_{\mathcal{A}}$ and $n_0/n_{\widehat{\mathcal{A}}}$ |
| $\mathbb{P},\ \mathbb{P}_{\boldsymbol{x}^{(k)}}$ | joint distribution of $(y, \boldsymbol{x}^{(0)})$, and marginal distribution of $\boldsymbol{x}^{(k)}$ |
| $\mathcal{L}$ | labeled dataset, $\mathcal{L} = \{(y_i, \boldsymbol{x}_i^{(0)})\}_{i=1}^{n_0} \sim \mathbb{P}$ |
| $\mathcal{U}^{(k)},\ \mathcal{U}$ | $k$th unlabeled dataset $\mathcal{U}^{(k)} = \{\boldsymbol{x}_j^{(k)}\}_{j=1}^{n_k}$, and all unlabeled data $\mathcal{U} = \bigcup_{k=1}^{K} \mathcal{U}^{(k)}$ |

*continued on next page*

*Table S1 (continued)*

| Symbol | Description |
| --- | --- |
| $\mathcal{D} = \mathcal{L} \cup \mathcal{U}$ | full semi-supervised dataset |
| *Target parameter and loss* | |
| $L(y, \boldsymbol{x}^{(0)}, \boldsymbol{\theta})$ | loss function induced by working model |
| $\boldsymbol{\Theta}$ | parameter space, a compact subset of $\mathbb{R}^d$ |
| $\boldsymbol{\theta}^\star = \boldsymbol{\theta}^\star(\mathbb{P})$ | target parameter, $\arg\min_{\boldsymbol{\theta} \in \boldsymbol{\Theta}} \mathbb{E}\{L(y, \boldsymbol{x}^{(0)}, \boldsymbol{\theta})\}$ |
| *Transformation* | |
| $\boldsymbol{z} = \boldsymbol{z}(\boldsymbol{x})$ | deterministic function of $\boldsymbol{x}$, without intercept |
| $\boldsymbol{z}^{(0)},\ \boldsymbol{z}^{(k)}$ | same transform applied to $\boldsymbol{x}^{(0)}$ and $\boldsymbol{x}^{(k)}$, that is $\boldsymbol{z}^{(0)} = \boldsymbol{z}(\boldsymbol{x}^{(0)})$ and $\boldsymbol{z}^{(k)} = \boldsymbol{z}(\boldsymbol{x}^{(k)})$ |
| $\overrightarrow{\boldsymbol{z}} = (1, \boldsymbol{z}^\top)^\top$ | deterministic function of $\boldsymbol{x}$, with intercept 1 |
| $\overrightarrow{\boldsymbol{z}}^{(0)},\ \overrightarrow{\boldsymbol{z}}^{(k)}$ | augmented transforms $(1, \boldsymbol{z}^{(0)\top})^\top$ and $(1, \boldsymbol{z}^{(k)\top})^\top$ |
| $\alpha$ | polynomial order used to construct $\boldsymbol{z}$, selected by GBIC |
| $q$ | dimension of $\boldsymbol{z}$ |
| *Moments and informative set* | |
| $\boldsymbol{\mu}^{(k)\star},\ \boldsymbol{\Sigma}^{(k)\star}$ | population mean and covariance of $\boldsymbol{z}^{(k)}$, $k = 0, 1, \ldots, K$ (the labeled domain corresponds to $k = 0$) |
| $\overrightarrow{\boldsymbol{\mu}}^{(k)\star}$ | population mean of the augmented transform, $\overrightarrow{\boldsymbol{\mu}}^{(k)\star} = \mathbb{E}\{\overrightarrow{\boldsymbol{z}}^{(k)}\} = (1, \boldsymbol{\mu}^{(k)\star\top})^\top \in \mathbb{R}^{q+1}$ |
| $\overline{\boldsymbol{z}}^{(k)},\ \boldsymbol{S}^{(k)}$ | sample mean and covariance of $\boldsymbol{z}^{(k)}$ |
| $h_{\boldsymbol{\mu}},\ h_{\boldsymbol{\Sigma}}$ | thresholds defining the informative set |
| $\mathcal{A} = \mathcal{A}_{\boldsymbol{\mu}} \cap \mathcal{A}_{\boldsymbol{\Sigma}}$ | informative set (mean part $\mathcal{A}_{\boldsymbol{\mu}}$, covariance part $\mathcal{A}_{\boldsymbol{\Sigma}}$) |
| $\widehat{\mathcal{A}}$ | estimated informative set |
| $k(j)$ | index of the $j$th domain in $\widehat{\mathcal{A}}$, $1 \le j \le \lvert\widehat{\mathcal{A}}\rvert$ |
| *Clustering and selection* | |
| $\boldsymbol{D}^{\boldsymbol{\mu}},\ \boldsymbol{D}^{\boldsymbol{\Sigma}}$ | $K \times K$ pairwise distance matrices among the $K$ unlabeled domains: $\boldsymbol{D}^{\boldsymbol{\mu}}$ uses the $\ell_2$ distance between the means of $\boldsymbol{z}^{(k)}$, $\boldsymbol{D}^{\boldsymbol{\Sigma}}$ uses the Frobenius distance between the covariances of $\boldsymbol{z}^{(k)}$ |
| $\mathbb{T}^{\boldsymbol{\mu}},\ \mathbb{T}^{\boldsymbol{\Sigma}}$ | minimum spanning trees built from $\boldsymbol{D}^{\boldsymbol{\mu}}$ and $\boldsymbol{D}^{\boldsymbol{\Sigma}}$ over the $K$ unlabeled domains |
| $\widehat{\boldsymbol{\Omega}}^{\boldsymbol{\mu}}_{\tilde{k}},\ \widehat{\boldsymbol{\Omega}}^{\boldsymbol{\Sigma}}_{\tilde{k}}$ | index sets of the unlabeled domains in the $\tilde{k}$th subtree after pruning |
| $\widetilde{\boldsymbol{\xi}}^{\boldsymbol{\mu}}_{\tilde{k}}$ | weighted average of the means of $\boldsymbol{z}^{(k)}$ over the unlabeled domains in the $\tilde{k}$th subtree, with weights proportional to their sample sizes |
| $\widetilde{\boldsymbol{\xi}}^{\boldsymbol{\Sigma}}_{\tilde{k}}$ | weighted average of the covariances of $\boldsymbol{z}^{(k)}$ over the unlabeled domains in the $\tilde{k}$th subtree, with weights proportional to their sample sizes |
| $p(\cdot, \lambda_1)$, $p(\cdot, \lambda_2)$ | minimax concave penalty, with tuning parameters $\lambda_1, \lambda_2$ |
| $C_{\lambda_1},\ C_{\lambda_2}$ | tuning parameters in the MST pruning cutoffs $C_{\lambda_1} \phi^{\boldsymbol{\mu}}_{n_0}$ and $C_{\lambda_2} \phi^{\boldsymbol{\Sigma}}_{n_0}$ |

*continued on next page*

*Table S1 (continued)*

| Symbol | Description |
| --- | --- |
| $\phi_{n_0}^{\boldsymbol{\mu}},\ \phi_{n_0}^{\boldsymbol{\Sigma}}$ | convergence rates, $\phi_{n_0}^{\boldsymbol{\mu}} = \sqrt{q/n_0}$ and $\phi_{n_0}^{\boldsymbol{\Sigma}} = \sqrt{q^2 \log q/n_0}$ |
| *Projection, estimator, and asymptotics* | |
| $\widehat{\boldsymbol{\beta}}(\boldsymbol{\theta})$ | empirical projection coefficient of the loss onto $\overrightarrow{\boldsymbol{z}}$, $\widehat{\boldsymbol{\beta}}(\boldsymbol{\theta}) = (\sum_{i=1}^{n_0} \overrightarrow{\boldsymbol{z}}_i^{(0)} \overrightarrow{\boldsymbol{z}}_i^{(0)\top})^{-1}\{\sum_{i=1}^{n_0} \overrightarrow{\boldsymbol{z}}_i^{(0)} L(y_i, \boldsymbol{x}_i^{(0)}, \boldsymbol{\theta})\}$ |
| $\boldsymbol{A}(\boldsymbol{\theta})$ | population projection coefficient matrix of the score onto $\overrightarrow{\boldsymbol{z}}$, $\boldsymbol{A}(\boldsymbol{\theta}^\star) = \{\mathbb{E}(\overrightarrow{\boldsymbol{z}}\overrightarrow{\boldsymbol{z}}^\top)\}^{-1}\mathbb{E}[\overrightarrow{\boldsymbol{z}}\{\partial L(y, \boldsymbol{x}^{(0)}, \boldsymbol{\theta}^\star)/\partial\boldsymbol{\theta}\}^\top]$ |
| $\boldsymbol{\delta}_{\overrightarrow{\boldsymbol{z}}}$ | score projection residual, $\boldsymbol{\delta}_{\overrightarrow{\boldsymbol{z}}} = \partial L(y, \boldsymbol{x}^{(0)}, \boldsymbol{\theta}^\star)/\partial\boldsymbol{\theta} - \boldsymbol{A}(\boldsymbol{\theta}^\star)^\top \overrightarrow{\boldsymbol{z}}$ |
| $c,\ c^\star$ | weights $n_0/(n_0 + N)$ and $n_0/(n_0 + n_{\widehat{\mathcal{A}}})$ balancing labeled and unlabeled data |
| $\widehat{\boldsymbol{\theta}}_{\text{sup}}$ | supervised estimator of $\boldsymbol{\theta}^\star$, using the labeled data only |
| $\widehat{\boldsymbol{\theta}}$ | semi-supervised estimator of $\boldsymbol{\theta}^\star$ |
| $\boldsymbol{M}$ | population Hessian of the loss at $\boldsymbol{\theta}^\star$, $\boldsymbol{M} = \mathbb{E}\{\partial^2 L(y, \boldsymbol{x}^{(0)}, \boldsymbol{\theta}^\star)/\partial\boldsymbol{\theta}\partial\boldsymbol{\theta}^\top\}$ |
| $\boldsymbol{V},\ \boldsymbol{\Sigma} = \boldsymbol{M}^{-1}\boldsymbol{V}\boldsymbol{M}^{-1}$ | variance, asymptotic covariance of the supervised estimator |
| $\boldsymbol{V}_\rho,\ \boldsymbol{\Sigma}_\rho = \boldsymbol{M}^{-1}\boldsymbol{V}_\rho\boldsymbol{M}^{-1}$ | variance, asymptotic covariance under homogeneous unlabeled data |
| $\boldsymbol{V}_{\rho_{\widehat{\mathcal{A}}}},\ \boldsymbol{\Sigma}_{\rho_{\widehat{\mathcal{A}}}} = \boldsymbol{M}^{-1}\boldsymbol{V}_{\rho_{\widehat{\mathcal{A}}}}\boldsymbol{M}^{-1}$ | variance, asymptotic covariance under heterogeneous unlabeled data |
| $\overrightarrow{\boldsymbol{\Delta}}_{\boldsymbol{\mu}}$ | weighted mean shift of the selected domains, $\overrightarrow{\boldsymbol{\Delta}}_{\boldsymbol{\mu}} = \sum_{j=1}^{\lvert\widehat{\mathcal{A}}\rvert}\{n_{k(j)}/n_{\widehat{\mathcal{A}}}\}(\overrightarrow{\boldsymbol{\mu}}^{(k(j))\star} - \overrightarrow{\boldsymbol{\mu}}^{(0)\star})$ |
| $\boldsymbol{B}_{\boldsymbol{\mu}}$ | first-order asymptotic bias under covariate shift, $\boldsymbol{B}_{\boldsymbol{\mu}} = -(1 - c^\star)\boldsymbol{M}^{-1}\boldsymbol{A}(\boldsymbol{\theta}^\star)^\top\overrightarrow{\boldsymbol{\Delta}}_{\boldsymbol{\mu}}$ |
| $\boldsymbol{R}_{\boldsymbol{\Sigma}}$ | additional covariance term under covariate shift, $\boldsymbol{R}_{\boldsymbol{\Sigma}} = (1 - c^\star)^2\rho_{\widehat{\mathcal{A}}}\boldsymbol{A}(\boldsymbol{\theta}^\star)^\top[\sum_{j=1}^{\lvert\widehat{\mathcal{A}}\rvert}\{n_{k(j)}/n_{\widehat{\mathcal{A}}}\}\{\text{Cov}(\overrightarrow{\boldsymbol{z}}^{(k(j))}) - \text{Cov}(\overrightarrow{\boldsymbol{z}}^{(0)})\}]\boldsymbol{A}(\boldsymbol{\theta}^\star)$ |

# B Lemmas

**Lemma S1.** *(One-side Bernstein's inequality) Given $n$ independent random variables such that $z_i \leq c$ almost surely, $c$ is a constant, we have*

$$\Pr\left(\sum_{i=1}^{n}(z_i - \mathbb{E}(z_i)) \geq n\delta\right) \leq \exp\left(-\frac{n\delta^2}{2(\frac{1}{n}\sum_{i=1}^{n}\mathbb{E}(z_i^2) + \frac{c\delta}{3})}\right) \tag{A.1}$$

**Lemma S2.** *(Vector Bernstein's inequality) Given $n$ independent $q$-dimensional random vectors $\boldsymbol{z}_i$, $1 \leq i \leq n$. If it holds almost surely that $\|\boldsymbol{z}_i\|_\infty \leq c_1$ and $\Psi_{\max}\big(\text{Cov}(\boldsymbol{z}_i)\big) \leq c_2$,*

*where $c_1, c_2$ are constants independent of $n$ and $q$, then for any $\delta > 0$ we have*

$$\Pr\left(\left\|\sum_{i=1}^{n}\big(\boldsymbol{z}_i - \mathbb{E}(\boldsymbol{z}_i)\big)\right\|_2 \geq n\delta\right) \leq 2\exp\left\{-\frac{n\delta^2}{2\left(qc_2 + \frac{2c_1\sqrt{q}\,\delta}{3}\right)}\right\}.$$

**Lemma S3.** *(Covariance matrix concentration inequality) Let $\boldsymbol{z}_1, \ldots, \boldsymbol{z}_n$ be i.i.d. zero-mean $q$-dimensional random vectors with covariance $\boldsymbol{\Sigma}$ such that $\|\boldsymbol{x}_j\|_2 \leq \sqrt{b}$ almost surely. Then for all $\delta > 0$, the sample covariance matrix $\widehat{\boldsymbol{\Sigma}} = \frac{1}{n}\sum_{i=1}^{n} \boldsymbol{z}_i\boldsymbol{z}_i^\top$ satisfies*

$$\Pr(\|\widehat{\boldsymbol{\Sigma}} - \boldsymbol{\Sigma}\|_2 \geq \delta) \leq 2q\exp\left(-\frac{n\delta^2}{2b(\|\boldsymbol{\Sigma}\|_2 + \delta)}\right) \tag{A.2}$$

**Lemma S4.** *(Sample mean convergence rate) Given $n$ independent $q$-dimensional random vectors such that $\|\boldsymbol{z}_i\|_\infty \leq c$ almost surely, $\Psi_{\max}(\mathrm{Cov}(\boldsymbol{z}_i))$ is bounded, and $q = o(n)$, we have $\|(\frac{1}{n}\sum_{i=1}^{n} \boldsymbol{z}_i) - \mathbb{E}(\boldsymbol{z}_i)\|_2 = O_p(\sqrt{\frac{q}{n}})$.*

**Lemma S5.** *(Sample covariance convergence rate) Given $n$ independent $q$-dimensional random vectors such that $\|\boldsymbol{z}_i\|_\infty \leq c$ almost surely, $\Psi_{\max}(\mathrm{Cov}(\boldsymbol{z}_i))$ is bounded, and $q\log q = o(n)$, we have $\|\frac{1}{n}\sum_{i=1}^{n}(\boldsymbol{z}_i - \overline{\boldsymbol{z}})(\boldsymbol{z}_i - \overline{\boldsymbol{z}})^\top - \mathrm{Cov}(\boldsymbol{z}_i)\|_2 = O_p(\sqrt{\frac{q\log q}{n}})$.*

**Lemma S6.** *(Mst consistency for mean) Under Conditions 1-2, assume that $n_0 \lesssim n_{\mathcal{B}}$, $h_{\boldsymbol{\mu}} \lesssim \phi_{n_0}^{\boldsymbol{\mu}}$, $q = o(n_{\mathcal{B}})$, and $\phi_{n_0}^{\boldsymbol{\mu}} \ll C_{\lambda_1}\phi_{n_0}^{\boldsymbol{\mu}} \ll \min_{k \notin \mathcal{A}_{\boldsymbol{\mu}}}\|\boldsymbol{\mu}^{(k)\star} - \boldsymbol{\mu}^{(0)\star}\|_2$, if $\mathcal{A}_{\boldsymbol{\mu}}$ is non-empty, $\Pr(\mathcal{A}_{\boldsymbol{\mu}} = \widehat{\boldsymbol{\Omega}}_{\widetilde{k}}^{\boldsymbol{\mu}}$ for some $1 \leq \widetilde{k} \leq \widetilde{K}_1) \to 1$.*

**Lemma S7.** *(Mst consistency for covariance) Under Conditions 1-2, assume that $n_0 \lesssim n_{\mathcal{B}}$, $h_{\boldsymbol{\Sigma}} \lesssim \phi_{n_0}^{\boldsymbol{\Sigma}}$, $q^2\log q = o(n_{\mathcal{B}})$, and $\phi_{n_0}^{\boldsymbol{\Sigma}} \ll C_{\lambda_2}\phi_{n_0}^{\boldsymbol{\Sigma}} \ll \min_{k \notin \mathcal{A}_{\boldsymbol{\Sigma}}}\|\boldsymbol{\Sigma}^{(k)\star} - \boldsymbol{\Sigma}^{(0)\star}\|_{\mathrm{F}}$, if $\mathcal{A}_{\boldsymbol{\Sigma}}$ is non-empty, $\Pr(\mathcal{A}_{\boldsymbol{\Sigma}} = \widehat{\boldsymbol{\Omega}}_{\widetilde{k}'}^{\boldsymbol{\Sigma}}$ for some $1 \leq \widetilde{k}' \leq \widetilde{K}_2) \to 1$.*

**Lemma S8.** *(Single fusion mean estimate) Under Conditions 1-2, assume that $n_0 \lesssim n_{\mathcal{B}}$, $h_{\boldsymbol{\mu}} \lesssim \phi_{n_0}^{\boldsymbol{\mu}}$, $q = o(n_{\mathcal{B}})$, denote $\mathcal{Q}_{\boldsymbol{\mu}}^{(\widetilde{k})}(\boldsymbol{\mu}) = l_{\boldsymbol{\mu}}^{(\widetilde{k})}(\boldsymbol{\mu}) + p_{\boldsymbol{\mu}}^{(\widetilde{k})}(\boldsymbol{\mu}) = \frac{1}{2}\|\boldsymbol{\mu} - \overline{\boldsymbol{z}}^{(0)}\|_2^2 + p(\|\boldsymbol{\mu} - \widetilde{\boldsymbol{\xi}}_{\widetilde{k}}^{\boldsymbol{\mu}}\|_2, \lambda_1)$, $\widehat{\boldsymbol{\mu}}^{(\widetilde{k})} = \arg\min_{\boldsymbol{\mu} \in \mathbb{R}^q} \mathcal{Q}_{\boldsymbol{\mu}}^{(\widetilde{k})}(\boldsymbol{\mu})$, where $\lambda_1 = C_{\lambda_1}\phi_{n_0}^{\boldsymbol{\mu}}$ with $\phi_{n_0}^{\boldsymbol{\mu}} \ll C_{\lambda_1}\phi_{n_0}^{\boldsymbol{\mu}} \ll \min_{k \notin \mathcal{A}_{\boldsymbol{\mu}}}\|\boldsymbol{\mu}^{(k)\star} -$*

$\boldsymbol{\mu}^{(0)\star}\|_2$, *when* $n_0 \to \infty$, *the global unique minimizer* $\widehat{\boldsymbol{\mu}}^{(\widetilde{k})}$ *is*

$$
\begin{aligned}
\widehat{\boldsymbol{\mu}}^{(\widetilde{k})} = & \overline{\boldsymbol{z}}^{(0)} \left[ \mathbb{I}(\mathcal{A}_{\boldsymbol{\mu}} \text{ is empty}) + \mathbb{I}(\widehat{\boldsymbol{\Omega}}_{\widetilde{k}}^{\boldsymbol{\mu}} \subseteq \mathcal{A}_{\boldsymbol{\mu}}^{c}) \mathbb{I}(\mathcal{A}_{\boldsymbol{\mu}} \text{ is non-empty}) \right] \\
& + \widetilde{\boldsymbol{\xi}}_{\widetilde{k}}^{\boldsymbol{\mu}} \left[ \mathbb{I}(\widehat{\boldsymbol{\Omega}}_{\widetilde{k}}^{\boldsymbol{\mu}} = \mathcal{A}_{\boldsymbol{\mu}}) \mathbb{I}(\mathcal{A}_{\boldsymbol{\mu}} \text{ is non-empty}) \right]
\end{aligned}
$$

**Lemma S9.** *(Weyl inequality corollary) Denote* $\boldsymbol{S}$ *and* $\boldsymbol{\Sigma}$ *as symmetric matrices, then we have* $\Psi_{\max}(\boldsymbol{S} + \boldsymbol{\Sigma}) \leq \Psi_{\max}(\boldsymbol{S}) + \Psi_{\max}(\boldsymbol{\Sigma})$ *and* $\Psi_{\min}(\boldsymbol{S} + \boldsymbol{\Sigma}) \geq \Psi_{\min}(\boldsymbol{S}) + \Psi_{\min}(\boldsymbol{\Sigma})$.

**Lemma S10.** *(Matrix Bernstein's inequality) Let* $\boldsymbol{X}_1, \ldots, \boldsymbol{X}_n$ *be independent, mean zero,* $q \times q$ *symmetric random matrices, such that* $\|\boldsymbol{X}_i\|_2 \leq K$ *almost surely for all* $i$. *Then, for every* $\delta \geq 0$, *we have*

$$
\Pr\left( \left\| \sum_{i=1}^{n} \boldsymbol{X}_i \right\|_2 \geq \delta \right) \leq 2q \exp\left( -\frac{\delta^2/2}{\sigma^2 + K\delta/3} \right),
$$

*where* $\sigma^2 = \|\sum_{i=1}^{n} \mathbb{E}(\boldsymbol{X}_i^2)\|_2$ *is the norm of the matrix variance of the sum.*

**Lemma S11.** *(Bound on eigenvalue of the sample covariance matrix) Given* $n$ *independent* $q$*-dimensional random vectors such that* $\|\boldsymbol{z}_i\|_\infty < c$ *almost surely, there exists a constant* $c'$ *such that* $1/c' < \Psi(\mathrm{Cov}(\boldsymbol{z}_i)) < c'$, $q \log q = o(n)$, *then there exist two constants* $t_1 > t_2 > 0$ *such that*

$$
\Pr\left( t_1 > \Psi\left( \frac{1}{n} \sum_{i=1}^{n} (\boldsymbol{z}_i - \overline{\boldsymbol{z}})(\boldsymbol{z}_i - \overline{\boldsymbol{z}})^\top \right) > t_2 \right) \to 1.
$$

**Lemma S12.** *Denote* $\boldsymbol{S}^{(0)} = \frac{1}{n_0} \sum_{i=1}^{n_0} (\boldsymbol{z}_i^{(0)} - \overline{\boldsymbol{z}}^{(0)})(\boldsymbol{z}_i^{(0)} - \overline{\boldsymbol{z}}^{(0)})^\top$, *where* $\{\boldsymbol{z}_i^{(0)}\}_{i=1}^{n_0}$ *are* $n_0$ *independent* $q$*-dimensional random vectors such that* $\|\boldsymbol{z}_i^{(0)}\|_\infty < c$ *almost surely, there exists a constant* $c'$ *such that* $1/c' < \Psi(\mathrm{Cov}(\boldsymbol{z}_i^{(0)})) < c'$, $q \log q = o(n_0)$. *Denote that* $l_{\boldsymbol{\Sigma}}^{(\widetilde{k})}(\boldsymbol{\Sigma}) = \frac{1}{2}\|\boldsymbol{\Sigma} - \boldsymbol{S}^{(0)}\|_{\mathrm{F}}^2$, *then* $\boldsymbol{S}^{(0)}$ *is the global unique minimizer of* $l_{\boldsymbol{\Sigma}}^{(\widetilde{k})}(\boldsymbol{\Sigma})$.

**Lemma S13.** *(Single fusion covariance matrix estimate) Under Conditions 1-2, assume that* $n_0 \lesssim n_{\mathcal{B}}$, $h_{\boldsymbol{\Sigma}} \lesssim \phi_{n_0}^{\boldsymbol{\Sigma}}$, $q^2 \log q = o(n_{\mathcal{B}})$, *the objective function* $\mathcal{Q}_{\boldsymbol{\Sigma}}^{(\widetilde{k})}(\boldsymbol{\Sigma}) = l_{\boldsymbol{\Sigma}}^{(\widetilde{k})}(\boldsymbol{\Sigma}) + p_{\boldsymbol{\Sigma}}^{(\widetilde{k})}(\boldsymbol{\Sigma}) =$

$(\frac{1}{2}\|\boldsymbol{\Sigma} - \boldsymbol{S}^{(0)}\|_{\mathrm{F}}^2) + p(\|\boldsymbol{\Sigma} - \widetilde{\boldsymbol{\xi}}_{\widetilde{k}}^{\boldsymbol{\mu}}\|_{\mathrm{F}}, \lambda_2)$, $\widehat{\boldsymbol{\Sigma}}^{(\widetilde{k})} = \arg\min_{\boldsymbol{\Sigma} \in \mathbb{R}^{q \times q}} \mathcal{Q}_{\boldsymbol{\Sigma}}^{(\widetilde{k})}(\boldsymbol{\Sigma})$, *where* $\lambda_2 = C_{\lambda_2}\phi_{n_0}^{\boldsymbol{\Sigma}}$ *with* $\phi_{n_0}^{\boldsymbol{\Sigma}} \ll C_{\lambda_2}\phi_{n_0}^{\boldsymbol{\Sigma}} \ll \min_{k \notin \mathcal{A}_{\boldsymbol{\Sigma}}} \|\boldsymbol{\Sigma}^{(k)\star} - \boldsymbol{\Sigma}^{(0)\star}\|_{\mathrm{F}}$, *when* $n_0 \to \infty$, *the global unique minimizer* $\widehat{\boldsymbol{\Sigma}}^{(\widetilde{k})}$ *is*

$$
\begin{aligned}
\widehat{\boldsymbol{\Sigma}}^{(\widetilde{k})} =& \boldsymbol{S}^{(0)} \left[ \mathbb{I}(\mathcal{A}_{\boldsymbol{\Sigma}} \textit{ is empty}) + \mathbb{I}(\widehat{\boldsymbol{\Omega}}_{\widetilde{k}}^{\boldsymbol{\Sigma}} \subseteq \mathcal{A}_{\boldsymbol{\Sigma}}^c) \mathbb{I}(\mathcal{A}_{\boldsymbol{\Sigma}} \textit{ is non-empty}) \right] \\
&+ \widetilde{\boldsymbol{\xi}}_{\widetilde{k}}^{\boldsymbol{\Sigma}} \left[ \mathbb{I}(\widehat{\boldsymbol{\Omega}}_{\widetilde{k}}^{\boldsymbol{\Sigma}} = \mathcal{A}_{\boldsymbol{\Sigma}}) \mathbb{I}(\mathcal{A}_{\boldsymbol{\Sigma}} \textit{ is non-empty}) \right]
\end{aligned}
$$

**Lemma S14.** *(Multiple direction mean estimate) Under Conditions 1-2, assume that* $n_0 \lesssim n_{\mathcal{B}}$, $h_{\boldsymbol{\mu}} \lesssim \phi_{n_0}^{\boldsymbol{\mu}}$, $q = o(\sum_{i=1}^{|\widehat{\boldsymbol{\Omega}}_{\widetilde{k}}^{\boldsymbol{\mu}}|} n_{\widehat{\boldsymbol{\Omega}}_{\widetilde{k}}^{\boldsymbol{\mu}}[i]} / |\widehat{\boldsymbol{\Omega}}_{\widetilde{k}}^{\boldsymbol{\mu}}|)$, *denote* $\mathcal{Q}_{\boldsymbol{\mu}}(\boldsymbol{\mu}) = l_{\boldsymbol{\mu}}(\boldsymbol{\mu}) + p_{\boldsymbol{\mu}}(\boldsymbol{\mu}) = \frac{1}{2}\|\boldsymbol{\mu} - \overline{\boldsymbol{z}}^{(0)}\|_2^2 + \min\{p(\|\boldsymbol{\mu} - \widetilde{\boldsymbol{\xi}}_{\widetilde{k}}^{\boldsymbol{\mu}}\|_2, \lambda_1)\}_{\widetilde{k}=1}^{\widetilde{K}_1}$, $\widehat{\boldsymbol{\mu}} = \arg\min_{\boldsymbol{\mu} \in \mathbb{R}^q} \mathcal{Q}_{\boldsymbol{\mu}}(\boldsymbol{\mu})$, *where* $\lambda_1 = C_{\lambda_1}\phi_{n_0}^{\boldsymbol{\mu}}$ *with* $\phi_{n_0}^{\boldsymbol{\mu}} \ll C_{\lambda_1}\phi_{n_0}^{\boldsymbol{\mu}} \ll \min_{k \notin \mathcal{A}_{\boldsymbol{\mu}}} \|\boldsymbol{\mu}^{(k)\star} - \boldsymbol{\mu}^{(0)\star}\|_2$, *when* $n_0 \to \infty$, *the global unique minimizer* $\widehat{\boldsymbol{\mu}}$ *satisfies the following equation,*

$$
\begin{aligned}
&\widehat{\boldsymbol{\mu}} = \overline{\boldsymbol{z}}^{(0)} \mathbb{I}(\mathcal{A}_{\boldsymbol{\mu}} \textit{ is empty}) + \{\widetilde{\boldsymbol{\xi}}_{\widetilde{k}}^{\boldsymbol{\mu}} | \widehat{\boldsymbol{\Omega}}_{\widetilde{k}}^{\boldsymbol{\mu}} = \mathcal{A}_{\boldsymbol{\mu}}, 1 \leq \widetilde{k} \leq \widetilde{K}_1\} \mathbb{I}(\mathcal{A}_{\boldsymbol{\mu}} \textit{ is non-empty}), \\
&\|\widehat{\boldsymbol{\mu}} - \boldsymbol{\mu}^{(0)\star}\|_2 = O_p \left[ \left( h_{\boldsymbol{\mu}} + \sqrt{\frac{|\widehat{\boldsymbol{\Omega}}_{\widetilde{k}}^{\boldsymbol{\mu}}| q}{\sum_{i=1}^{|\widehat{\boldsymbol{\Omega}}_{\widetilde{k}}^{\boldsymbol{\mu}}|} n_{\widehat{\boldsymbol{\Omega}}_{\widetilde{k}}^{\boldsymbol{\mu}}[i]}}} \right) \mathbb{I}(\mathcal{A}_{\boldsymbol{\mu}} \textit{ is non-empty}) + \phi_{n_0}^{\boldsymbol{\mu}} \mathbb{I}(\mathcal{A}_{\boldsymbol{\mu}} \textit{ is empty}) \right].
\end{aligned}
$$

**Lemma S15.** *(Multiple direction covariance matrix estimate) Under Conditions 1-2, assume that* $n_0 \lesssim n_{\mathcal{B}}$, $h_{\boldsymbol{\Sigma}} \lesssim \phi_{n_0}^{\boldsymbol{\Sigma}}$, $q^2 \log q = o(\sum_{i=1}^{|\widehat{\boldsymbol{\Omega}}_{\widetilde{k}}^{\boldsymbol{\Sigma}}|} n_{\widehat{\boldsymbol{\Omega}}_{\widetilde{k}}^{\boldsymbol{\Sigma}}[i]} / |\widehat{\boldsymbol{\Omega}}_{\widetilde{k}}^{\boldsymbol{\Sigma}}|)$, *denote* $\mathcal{Q}_{\boldsymbol{\Sigma}}(\boldsymbol{\Sigma}) = l_{\boldsymbol{\Sigma}}(\boldsymbol{\Sigma}) + p_{\boldsymbol{\Sigma}}(\boldsymbol{\Sigma}) = \frac{1}{2}\|\boldsymbol{\Sigma} - \boldsymbol{S}^{(0)}\|_{\mathrm{F}}^2 + \min\{p(\|\boldsymbol{\Sigma} - \widetilde{\boldsymbol{\xi}}_{\widetilde{k}}^{\boldsymbol{\Sigma}}\|_{\mathrm{F}}, \lambda_2)\}_{\widetilde{k}=1}^{\widetilde{K}_2}$, $\widehat{\boldsymbol{\Sigma}} = \arg\min_{\boldsymbol{\Sigma} \in \mathbb{R}^{q \times q}} \mathcal{Q}_{\boldsymbol{\Sigma}}(\boldsymbol{\Sigma})$, *where* $\lambda_2 = C_{\lambda_2}\phi_{n_0}^{\boldsymbol{\Sigma}}$ *with* $\phi_{n_0}^{\boldsymbol{\Sigma}} \ll C_{\lambda_2}\phi_{n_0}^{\boldsymbol{\Sigma}} \ll \min_{k \notin \mathcal{A}_{\boldsymbol{\Sigma}}} \|\boldsymbol{\Sigma}^{(k)\star} - \boldsymbol{\Sigma}^{(0)\star}\|_{\mathrm{F}}$, *when* $n_0 \to \infty$, *the global unique minimizer* $\widehat{\boldsymbol{\Sigma}}$ *satisfies the following equation,*

$$
\begin{aligned}
&\widehat{\boldsymbol{\Sigma}} = \boldsymbol{S}^{(0)} \mathbb{I}(\mathcal{A}_{\boldsymbol{\Sigma}} \textit{ is empty}) + \{\widetilde{\boldsymbol{\xi}}_{\widetilde{k}}^{\boldsymbol{\Sigma}} | \widehat{\boldsymbol{\Omega}}_{\widetilde{k}}^{\boldsymbol{\Sigma}} = \mathcal{A}_{\boldsymbol{\Sigma}}, 1 \leq \widetilde{k} \leq \widetilde{K}_2\} \mathbb{I}(\mathcal{A}_{\boldsymbol{\Sigma}} \textit{ is non-empty}), \\
&\|\widehat{\boldsymbol{\Sigma}} - \boldsymbol{\Sigma}^{(0)\star}\|_{\mathrm{F}} = O_p \left[ \left( h_{\boldsymbol{\Sigma}} + \sqrt{\frac{|\widehat{\boldsymbol{\Omega}}_{\widetilde{k}}^{\boldsymbol{\Sigma}}| q^2 \log q}{\sum_{i=1}^{|\widehat{\boldsymbol{\Omega}}_{\widetilde{k}}^{\boldsymbol{\Sigma}}|} n_{\widehat{\boldsymbol{\Omega}}_{\widetilde{k}}^{\boldsymbol{\Sigma}}[i]}}} \right) \mathbb{I}(\mathcal{A}_{\boldsymbol{\Sigma}} \textit{ is non-empty}) + \phi_{n_0}^{\boldsymbol{\Sigma}} \mathbb{I}(\mathcal{A}_{\boldsymbol{\Sigma}} \textit{ is empty}) \right].
\end{aligned}
$$

**Lemma S16.** *(Objective function convergence) Suppose that* $\boldsymbol{z}_1, \ldots, \boldsymbol{z}_n$ *are i.i.d, and the*

*parameter space $\Theta$ is compact and $\boldsymbol{\mathcal{L}}$ is continuous in $\boldsymbol{\theta} \in \Theta$ almost everywhere. Moreover, there exists a function $f(\boldsymbol{z})$ satisfying $\|\boldsymbol{\mathcal{L}}(\boldsymbol{z}, \boldsymbol{\theta})\|_2 \leq f(\boldsymbol{z})$ for arbitrary $\boldsymbol{\theta} \in \Theta$ and $\mathbb{E}(f(\boldsymbol{z})) < \infty$, then $\mathbb{E}(\boldsymbol{\mathcal{L}}(\boldsymbol{z}, \boldsymbol{\theta}))$ is continuous in $\boldsymbol{\theta}$ and*

$$\sup_{\boldsymbol{\theta} \in \Theta} \left\| \frac{1}{n} \sum_{i=1}^{n} \boldsymbol{\mathcal{L}}(\boldsymbol{z}_i, \boldsymbol{\theta}) - \mathbb{E}(\boldsymbol{\mathcal{L}}(\boldsymbol{z}, \boldsymbol{\theta})) \right\|_2 \stackrel{p}{\longrightarrow} 0.$$

**Lemma S17.** *(Nemirovski moment inequality) Let $\boldsymbol{z}_1, ..., \boldsymbol{z}_n$ be independent random vectors, and let $\gamma_1, ..., \gamma_j$ be real-valued measurable functions such that $\mathbb{E}|\gamma_j(\boldsymbol{z}_i)| < \infty$ for all $i = 1, ...n$ and $j = 1, ...q$. If $m \geq 1$ and $q \geq e^{(m-1)}$, we have*

$$\mathbb{E}\left[ \max_{1 \leq j \leq q} \left| \sum_{i=1}^{n} \left( \gamma_j(\boldsymbol{z}_i) - \mathbb{E}\left[\gamma_j(\boldsymbol{z}_i)\right] \right) \right|^m \right] \leq [8 \log(2q)]^{m/2} \mathbb{E}\left[ \left( \max_{1 \leq j \leq q} \sum_{i=1}^{n} \gamma_j^2(\boldsymbol{z}_i) \right)^{m/2} \right].$$

**Lemma S18.** *(Intermediate step for consistency proof) Under Conditions 2,3,4 if $\log q = O(n_0)$, then we have*

$$\left\| \frac{1}{n_0} \sum_{i=1}^{n_0} \overrightarrow{\boldsymbol{z}}_{ij}^{(0)} L(y_i, \boldsymbol{x}_i^{(0)}, \boldsymbol{\theta}) \right\|_2 = O_p(\sqrt{q}).$$

**Lemma S19.** *(Intermediate step for consistency proof) Under Condition of Theorem 2, if $\mathbb{E}(\overrightarrow{\boldsymbol{z}}^{(0)} \overrightarrow{\boldsymbol{z}}^{(0)\top}) = \boldsymbol{I}_{q+1}$ and $\mathbb{E}(\overrightarrow{\boldsymbol{z}}^{(0)}) = (1, \boldsymbol{0}_q^\top)^\top$, then we have*

$$\left\| \frac{1}{n_{\widehat{\mathcal{A}}}} \sum_{i=1}^{n_{\widehat{\mathcal{A}}}} \overrightarrow{\boldsymbol{z}}_i \left( \frac{1}{n_0} \sum_{i=1}^{n_0} \overrightarrow{\boldsymbol{z}}_i^{(0)} \overrightarrow{\boldsymbol{z}}_i^{(0)\top} \right)^{-1} - \mathbb{E}\left( \overrightarrow{\boldsymbol{z}}^{(0)\top} \right) \left\{ \mathbb{E}\left( \overrightarrow{\boldsymbol{z}}^{(0)} \overrightarrow{\boldsymbol{z}}^{(0)\top} \right) \right\}^{-1} \right\|_2 = O_p\left( \sqrt{\frac{q}{n_0}} + \sqrt{\frac{q \log q}{n_0}} \right).$$

**Lemma S20.** *(Invariant under affine transformation) Denote the sample space $\mathcal{S}$ as*

$$
\begin{aligned}
\mathcal{S} = \Bigg\{ & \{\overrightarrow{\boldsymbol{z}}_i^{(0)}\}_{i=1}^{n_0}, \{\overrightarrow{\boldsymbol{z}}_i\}_{i=1}^{n_{\widehat{\mathcal{A}}}}, \overrightarrow{\boldsymbol{z}}_i^{(0)} = (1, \boldsymbol{z}_i^{(0)\top})^\top, \overrightarrow{\boldsymbol{z}}_i = (1, \widehat{\boldsymbol{z}}_i^\top)^\top \in \mathbb{R}^{q+1} \Bigg| \|\boldsymbol{z}_i^{(0)}\|_\infty, \|\widehat{\boldsymbol{z}}_i\|_\infty \\
& \textit{is bounded a.e. There exists a constant } c' \textit{ such that } 1/c' < \Psi(\mathrm{Cov}(\boldsymbol{z}_i^{(0)})) < c' \textit{ and } 1/c' < \Psi(\mathrm{Cov}(\widehat{\boldsymbol{z}}_i)) < c'. \\
& \textit{There exists a constant } M' \textit{ such that } \mathbb{E}\|\overrightarrow{\boldsymbol{z}}^{(0)} \boldsymbol{\delta}_{\overrightarrow{\boldsymbol{z}}^{(0)}}^{(t)}\|_2^2 / \{\mathbb{E}\|\overrightarrow{\boldsymbol{z}}^{(0)}\|_2^2 \mathbb{E}|\boldsymbol{\delta}_{\overrightarrow{\boldsymbol{z}}^{(0)}}^{(t)}|^2\} \le M', \ t = 1, \ldots, d. \\
& \|\frac{1}{n_{\widehat{\mathcal{A}}}} \sum_{i=1}^{n_{\widehat{\mathcal{A}}}} \overrightarrow{\boldsymbol{z}}_i - \overrightarrow{\boldsymbol{\mu}}^{(0)\star}\|_2 = O_p\left\{(h_{\boldsymbol{\mu}} + \phi_{n_{\widehat{\mathcal{A}}}}^{\boldsymbol{\mu}})\right\}, \\
& \|\frac{1}{n_{\widehat{\mathcal{A}}}} \sum_{i=1}^{n_{\widehat{\mathcal{A}}}} \left(\overrightarrow{\boldsymbol{z}}_i - \overrightarrow{\overline{\boldsymbol{z}}}\right)\left(\overrightarrow{\boldsymbol{z}}_i - \overrightarrow{\overline{\boldsymbol{z}}}\right)^\top - \overrightarrow{\boldsymbol{\Sigma}}^{(0)\star}\|_{\mathrm{F}} = O_p\left\{(h_{\boldsymbol{\Sigma}} + \phi_{n_{\widehat{\mathcal{A}}}}^{\boldsymbol{\Sigma}})\right\}. \|(\boldsymbol{\Sigma}^{(0)\star})^{-1/2}\|_\infty \textit{ is bounded} \Bigg\},
\end{aligned}
$$

*where $\boldsymbol{\Sigma}^{(0)\star} = \mathrm{Cov}(\boldsymbol{z}_i^{(0)})$, $\boldsymbol{\Sigma}^{(k)\star} = \mathrm{Cov}(\widehat{\boldsymbol{z}}_i)$, $\widehat{\boldsymbol{z}}_i$ belongs to the k-th unlabeled dataset. $\overrightarrow{\overline{\boldsymbol{z}}} = \frac{1}{n_{\widehat{\mathcal{A}}}} \sum_{i=1}^{n_{\widehat{\mathcal{A}}}} \overrightarrow{\boldsymbol{z}}_i$, $\overrightarrow{\boldsymbol{\Sigma}}^{(0)\star} = [0, \boldsymbol{0}_q^\top; \boldsymbol{0}_q, \mathrm{Cov}(\boldsymbol{z}_i^{(0)})]$, $\overrightarrow{\boldsymbol{\mu}}^{(0)\star} = (1, \mathbb{E}(\boldsymbol{z}_i^{(0)})^\top)^\top$, the definition of $\boldsymbol{\delta}_{\overrightarrow{\boldsymbol{z}}^{(0)}}^{(t)}$ is in Condition 6. If denote $\overrightarrow{\boldsymbol{s}_i}^{(0)} = (1, \boldsymbol{s}_i^{(0)\top})^\top$, $\overrightarrow{\boldsymbol{s}_i} = (1, \boldsymbol{s}_i^\top)^\top$, where $\boldsymbol{s}_i = (\boldsymbol{\Sigma}^{(0)\star})^{-1/2}(\widehat{\boldsymbol{z}}_i - \boldsymbol{\mu}^{(0)\star})$, $\boldsymbol{s}_i^{(0)} = (\boldsymbol{\Sigma}^{(0)\star})^{-1/2}(\boldsymbol{z}_i^{(0)} - \boldsymbol{\mu}^{(0)\star})$, then $\{\overrightarrow{\boldsymbol{s}}_i^{(0)}\}_{i=1}^{n_0}$, $\{\overrightarrow{\boldsymbol{s}}_i\}_{i=1}^{n_{\widehat{\mathcal{A}}}} \in \mathcal{S}$.*

**Lemma S21.** *(Semi-supervised consistency) Under Conditions of Theorem 2 and Conditions 3,4, if $q^2 \log q = o(n_0)$, $q = o(\sqrt{n_0/\log n_0})$, then we have $\widehat{\boldsymbol{\theta}} \xrightarrow{p} \boldsymbol{\theta}^\star$ as $n_0 \to \infty$.*

**Lemma S22.** *(Intermediate step for asymptotic normality proof) Under Conditions of Theorem 2 and Conditions 3-6, if $\mathbb{E}(\overrightarrow{\boldsymbol{z}}^{(0)} \overrightarrow{\boldsymbol{z}}^{(0)\top}) = \boldsymbol{I}_{q+1}$ and $\mathbb{E}(\overrightarrow{\boldsymbol{z}}^{(0)}) = (1, \boldsymbol{0}_q^\top)^\top$, $q^2 \log q = o(n_0)$, $q = o(\sqrt{n_0/\log n_0})$, then we have*

$$
\frac{\partial^2}{\partial \boldsymbol{\theta} \partial \boldsymbol{\theta}^\top} L(\breve{\boldsymbol{\theta}}) = \mathbb{E}\left\{\frac{\partial^2}{\partial \boldsymbol{\theta} \partial \boldsymbol{\theta}^\top} L(y_i, \boldsymbol{x}_i^{(0)}, \boldsymbol{\theta}^\star)\right\} + o_p(1),
$$

*where $\breve{\boldsymbol{\theta}}$ is between $\widehat{\boldsymbol{\theta}}$ and $\boldsymbol{\theta}^\star$.*

# C Proof of Lemmas

Lemma S1 and Lemma S3 are from Proposition 2.14 and Corollary 6.20 in [7], respectively. We first prove Lemma S2 from Lemma S1, then prove Lemma S4 by Lemma S2, then prove

Lemma S5 by Lemma S2 and Lemma S3. Lemma S10 is from Theorem 5.4.1 in [6]. Lemma S17 is from Lemma 14.24 in [1].

## C.1 Proof of Lemma S2

Let $\boldsymbol{X}_i = \boldsymbol{z}_i - \mathbb{E}(\boldsymbol{z}_i)$, $i = 1, \ldots, n$, so that $\mathbb{E}(\boldsymbol{X}_i) = \mathbf{0}$. We directly apply the Bernstein-type inequality in Hilbert spaces. Specifically, Theorem 3.4 of [4] gives a Bennett-type inequality in Banach spaces, while the finite-dimensional Euclidean space $\mathbb{R}^q$ is a Hilbert space and therefore falls within the scope of this result. Moreover, from the derivation of Theorem 3.4 of [4] in Appendix D.1-D.2 of [3], if $\|\boldsymbol{X}_i\|_2 \leq B$ almost surely, and $V \geq \sum_{i=1}^n \mathbb{E}\|\boldsymbol{X}_i\|_2^2$, then for any $t > 0$,

$$\Pr\left(\left\|\sum_{i=1}^n \boldsymbol{X}_i\right\|_2 \geq t\right) \leq 2\exp\left\{-\frac{t^2}{2\left(V + \frac{Bt}{3}\right)}\right\}.$$

Therefore, it remains only to verify $B$ and $V$. By $\|\boldsymbol{z}_i\|_\infty \leq c_1$ and $\|\mathbb{E}(\boldsymbol{z}_i)\|_\infty \leq \mathbb{E}\|\boldsymbol{z}_i\|_\infty \leq c_1$, we have $\|\boldsymbol{X}_i\|_2 \leq \|\boldsymbol{z}_i\|_2 + \|\mathbb{E}(\boldsymbol{z}_i)\|_2 \leq \sqrt{q}\,\|\boldsymbol{z}_i\|_\infty + \sqrt{q}\,\|\mathbb{E}(\boldsymbol{z}_i)\|_\infty \leq 2c_1\sqrt{q}$ almost surely, and hence we may take $B = 2c_1\sqrt{q}$. On the other hand, $\mathbb{E}\|\boldsymbol{X}_i\|_2^2 = \mathrm{tr}\big(\mathrm{Cov}(\boldsymbol{z}_i)\big) \leq q\,\Psi_{\max}\big(\mathrm{Cov}(\boldsymbol{z}_i)\big) \leq qc_2$, which implies that $\sum_{i=1}^n \mathbb{E}\|\boldsymbol{X}_i\|_2^2 \leq nqc_2$,, so we may take $V = nqc_2$. Substituting the above $B$ and $V$ into the Bernstein-type inequality, we obtain that for any $t > 0$,

$$\Pr\left(\left\|\sum_{i=1}^n \big(\boldsymbol{z}_i - \mathbb{E}(\boldsymbol{z}_i)\big)\right\|_2 \geq t\right) \leq 2\exp\left\{-\frac{t^2}{2\left(nqc_2 + \frac{2c_1\sqrt{q}\,t}{3}\right)}\right\}.$$

Finally, taking $t = n\delta$ yields

$$\Pr\left(\left\|\sum_{i=1}^n \big(\boldsymbol{z}_i - \mathbb{E}(\boldsymbol{z}_i)\big)\right\|_2 \geq n\delta\right) \leq 2\exp\left\{-\frac{n\delta^2}{2\left(qc_2 + \frac{2c_1\sqrt{q}\,\delta}{3}\right)}\right\}.$$

## C.2 Proof of Lemma S4

Let $\overline{\boldsymbol{X}} = \frac{1}{n} \sum_{i=1}^{n} \big(\boldsymbol{z}_i - \mathbb{E}(\boldsymbol{z}_i)\big)$. Since $\boldsymbol{z}_1, \ldots, \boldsymbol{z}_n$ are independent, we have

$$\mathbb{E}\|\overline{\boldsymbol{X}}\|_2^2 = \frac{1}{n^2} \sum_{i=1}^{n} \mathbb{E}\left\|\boldsymbol{z}_i - \mathbb{E}(\boldsymbol{z}_i)\right\|_2^2.$$

Moreover, since

$$\mathbb{E}\left\|\boldsymbol{z}_i - \mathbb{E}(\boldsymbol{z}_i)\right\|_2^2 = \mathrm{tr}\big(\mathrm{Cov}(\boldsymbol{z}_i)\big) \leq q\, \Psi_{\max}\big(\mathrm{Cov}(\boldsymbol{z}_i)\big),$$

by the boundedness of $\Psi_{\max}\big(\mathrm{Cov}(\boldsymbol{z}_i)\big)$, there exists a constant $C > 0$ such that

$$\mathbb{E}\|\overline{\boldsymbol{X}}\|_2^2 \leq \frac{Cq}{n}.$$

Thus, for any $M > 0$, by Markov's inequality, we have

$$\Pr\left(\|\overline{\boldsymbol{X}}\|_2 \geq M\sqrt{\frac{q}{n}}\right) \leq \frac{\mathbb{E}\|\overline{\boldsymbol{X}}\|_2^2}{M^2 q/n} \leq \frac{C}{M^2}.$$

Therefore, for any $\varepsilon > 0$, it suffices to take $M$ sufficiently large such that $C/M^2 < \varepsilon$, which gives

$$\left\|\frac{1}{n} \sum_{i=1}^{n} \big(\boldsymbol{z}_i - \mathbb{E}(\boldsymbol{z}_i)\big)\right\|_2 = O_p\left(\sqrt{\frac{q}{n}}\right).$$

## C.3 Proof of Lemma S5

Let

$$\overline{\boldsymbol{z}} = \frac{1}{n} \sum_{i=1}^{n} \boldsymbol{z}_i, \qquad \boldsymbol{S} = \frac{1}{n} \sum_{i=1}^{n} (\boldsymbol{z}_i - \overline{\boldsymbol{z}})(\boldsymbol{z}_i - \overline{\boldsymbol{z}})^\top.$$

Then we have

$$\boldsymbol{S} - \boldsymbol{\Sigma} = \left\{\frac{1}{n} \sum_{i=1}^{n} (\boldsymbol{z}_i - \boldsymbol{\mu})(\boldsymbol{z}_i - \boldsymbol{\mu})^\top - \boldsymbol{\Sigma}\right\} - (\overline{\boldsymbol{z}} - \boldsymbol{\mu})(\overline{\boldsymbol{z}} - \boldsymbol{\mu})^\top.$$

Therefore,

$$\|\boldsymbol{S} - \boldsymbol{\Sigma}\|_2 \leq \left\| \frac{1}{n} \sum_{i=1}^{n} (\boldsymbol{z}_i - \boldsymbol{\mu})(\boldsymbol{z}_i - \boldsymbol{\mu})^\top - \boldsymbol{\Sigma} \right\|_2 + \left\| (\overline{\boldsymbol{z}} - \boldsymbol{\mu})(\overline{\boldsymbol{z}} - \boldsymbol{\mu})^\top \right\|_2.$$

By Lemma S3, we have

$$\left\| \frac{1}{n} \sum_{i=1}^{n} (\boldsymbol{z}_i - \boldsymbol{\mu})(\boldsymbol{z}_i - \boldsymbol{\mu})^\top - \boldsymbol{\Sigma} \right\|_2 = O_p\left( \sqrt{\frac{q \log q}{n}} \right).$$

On the other hand, by Lemma S4,

$$\|\overline{\boldsymbol{z}} - \boldsymbol{\mu}\|_2 = O_p\left( \sqrt{\frac{q}{n}} \right),$$

and hence

$$\left\| (\overline{\boldsymbol{z}} - \boldsymbol{\mu})(\overline{\boldsymbol{z}} - \boldsymbol{\mu})^\top \right\|_2 = \|\overline{\boldsymbol{z}} - \boldsymbol{\mu}\|_2^2 = O_p\left( \frac{q}{n} \right).$$

Moreover, since $q \log q = o(n)$, we have

$$\frac{q}{n} = o\left( \sqrt{\frac{q \log q}{n}} \right).$$

Thus,

$$\left\| (\overline{\boldsymbol{z}} - \boldsymbol{\mu})(\overline{\boldsymbol{z}} - \boldsymbol{\mu})^\top \right\|_2 = o_p\left( \sqrt{\frac{q \log q}{n}} \right).$$

Combining the above results yields

$$\left\| \frac{1}{n} \sum_{i=1}^{n} (\boldsymbol{z}_i - \overline{\boldsymbol{z}})(\boldsymbol{z}_i - \overline{\boldsymbol{z}})^\top - \boldsymbol{\Sigma} \right\|_2 = O_p\left( \sqrt{\frac{q \log q}{n}} \right).$$

## C.4 Proof of Lemma S6 and Lemma S7

*Choice of $C_{\lambda_1}$ and $C_{\lambda_2}$.* As in Theorem 1 of the main text, the pruning cutoffs satisfy $\phi_{n_0}^{\boldsymbol{\mu}} \ll C_{\lambda_1}\phi_{n_0}^{\boldsymbol{\mu}} \ll \min_{k\notin\mathcal{A}_{\boldsymbol{\mu}}}\|\boldsymbol{\mu}^{(k)\star} - \boldsymbol{\mu}^{(0)\star}\|_2$ and $\phi_{n_0}^{\boldsymbol{\Sigma}} \ll C_{\lambda_2}\phi_{n_0}^{\boldsymbol{\Sigma}} \ll \min_{k\notin\mathcal{A}_{\boldsymbol{\Sigma}}}\|\boldsymbol{\Sigma}^{(k)\star} - \boldsymbol{\Sigma}^{(0)\star}\|_{\mathrm{F}}$. The proofs below bound each random term of order $O_p(\phi_{n_0}^{\boldsymbol{\mu}})$ by a constant multiple of $\phi_{n_0}^{\boldsymbol{\mu}}$, for example $\|\overline{\boldsymbol{z}}^{(0)} - \boldsymbol{\mu}^{(0)\star}\|_2 \leq c_{\phi_{n_0}^{\boldsymbol{\mu}}}\phi_{n_0}^{\boldsymbol{\mu}}$, and then require $C_{\lambda_1}$ to exceed fixed multiples of these constants, as in (A.7)–(A.9). For any $\varepsilon > 0$, the constants can be chosen so that all these bounds hold with probability at least $1 - \varepsilon$ for all large $n_0$. Since the cutoff $C_{\lambda_1}\phi_{n_0}^{\boldsymbol{\mu}}$ is of larger order than $\phi_{n_0}^{\boldsymbol{\mu}}$, these requirements hold for every $\varepsilon > 0$ once $n_0$ is large, so the conclusions hold with probability tending to one. The same argument applies to $C_{\lambda_2}$ with (A.20)–(A.22).

By Lemma S4 and Lemma S5, we have $\|\overline{\boldsymbol{z}}^{(k)} - \boldsymbol{\mu}^{(k)\star}\|_2 = O_p(\sqrt{\frac{q}{n_k}})$, $k = 1, \ldots, K$. By $n_0 \lesssim n_{\mathcal{B}}$, we know that $\phi_n^{\boldsymbol{\mu}} \lesssim \phi_{n_0}^{\boldsymbol{\mu}}$. If $\mathcal{A}_{\boldsymbol{\mu}}$ is non-empty, for any $k \in \mathcal{A}_{\boldsymbol{\mu}}$, we know that $\|\overline{\boldsymbol{z}}^{(k)} - \boldsymbol{\mu}^{(0)\star}\|_2 \leq \|\overline{\boldsymbol{z}}^{(k)} - \boldsymbol{\mu}^{(k)\star}\|_2 + \|\boldsymbol{\mu}^{(k)\star} - \boldsymbol{\mu}^{(0)\star}\|_2 = O_p(\phi_n^{\boldsymbol{\mu}} + h_{\boldsymbol{\mu}}) \lesssim \phi_{n_0}^{\boldsymbol{\mu}}$. Thus, for any $k, k' \in \mathcal{A}_{\boldsymbol{\mu}}$, we have $\|\overline{\boldsymbol{z}}^{(k)} - \overline{\boldsymbol{z}}^{(k')}\|_2 = O_p(\phi_{n_0}^{\boldsymbol{\mu}})$. Then we need to prove that for any $k$, $k' \in \mathcal{A}_{\boldsymbol{\mu}}$, there exists a path on the minimum spanning tree $\mathbb{T}^{\boldsymbol{\mu}}$ such that the path connects $\overline{\boldsymbol{z}}^{(k)}$ and $\overline{\boldsymbol{z}}^{(k')}$ and there is no point on the path which is from $\mathcal{A}_{\boldsymbol{\mu}}^c$. Due to the connectivity of the tree, there must exist a path connecting $\overline{\boldsymbol{z}}^{(k)}$ and $\overline{\boldsymbol{z}}^{(k')}$, we use the proof by contradiction.

Assuming that the path which connects $\overline{\boldsymbol{z}}^{(k)}$ and $\overline{\boldsymbol{z}}^{(k')}$ includes a point from $\mathcal{A}_{\boldsymbol{\mu}}^c$, we denote this point as $\overline{\boldsymbol{z}}^{(\widetilde{k})}$. By condition 1, $\min\limits_{k\notin\mathcal{A}_{\boldsymbol{\mu}}}\|\boldsymbol{\mu}^{(k)\star} - \boldsymbol{\mu}^{(0)\star}\|_2 \gg \phi_{n_0}^{\boldsymbol{\mu}}$, we know there exists at least one edge $e^\star$ on the path between $\overline{\boldsymbol{z}}^{(k)}$ and $\overline{\boldsymbol{z}}^{(\widetilde{k})}$, and $D_{e^\star}^{\boldsymbol{\mu}} \gg \phi_{n_0}^{\boldsymbol{\mu}}$ and $D_{e^\star}^{\boldsymbol{\mu}} \gg \|\overline{\boldsymbol{z}}^{(k)} - \overline{\boldsymbol{z}}^{(\widetilde{k})}\|_2$, we can add the edge $(\overline{\boldsymbol{z}}^{k}, \overline{\boldsymbol{z}}^{k'})$ to the path and get a circle, then we can remove the edge $e^\star$ whose weight $D_{e^\star}^{\boldsymbol{\mu}} \gg \phi_{n_0}^{\boldsymbol{\mu}}$ on the path between $(\overline{\boldsymbol{z}}^{(k)}, \overline{\boldsymbol{z}}^{(\widetilde{k})})$, then we get a new spanning tree, the sum of the edge weights of this spanning tree is less than the sum of the edge weights of the previous spanning tree, which contradict with the previous spanning tree is a minimum spanning tree. So for any $k$, $k' \in \mathcal{A}_{\boldsymbol{\mu}}$, there exists a path on the minimum spanning tree $\mathbb{T}^{\boldsymbol{\mu}}$, such that the path connects $\overline{\boldsymbol{z}}^{(k)}$ and $\overline{\boldsymbol{z}}^{(k')}$ and there is no point on the path which is from

$\mathcal{A}_{\boldsymbol{\mu}}^c$.

It is also clear that the edges in the minimum spanning tree which connect $\overline{\boldsymbol{z}}^{(k)}$, $k \in \mathcal{A}_{\boldsymbol{\mu}}$ and $\overline{\boldsymbol{z}}^{(\widetilde{k})} \in \mathcal{A}_{\boldsymbol{\mu}}^c$, their weights $D_{e^\star}^{\boldsymbol{\mu}} \gg C_{\lambda_1} \phi_{n_0}^{\boldsymbol{\mu}}$ so they can not be included in the subtrees $\{\widehat{\mathbb{T}}_1^{\boldsymbol{\mu}}, \ldots, \widehat{\mathbb{T}}_{\widetilde{K}_1}^{\boldsymbol{\mu}}\}$, thus if $\mathcal{A}_{\boldsymbol{\mu}}$ is non-empty, $\Pr(\mathcal{A}_{\boldsymbol{\mu}} = \widehat{\boldsymbol{\Omega}}_{\widetilde{k}}^{\boldsymbol{\mu}} \textit{ for some } 1 \leq \widetilde{k} \leq \widetilde{K}_1) \to 1$, and by the subtrees are disconnected, we know that for any $1 \leq \widetilde{k} \leq \widetilde{K}_1$, $\Pr(\widehat{\boldsymbol{\Omega}}_{\widetilde{k}}^{\boldsymbol{\mu}} \subseteq \mathcal{A}_{\boldsymbol{\mu}}^c \text{ or } \widehat{\boldsymbol{\Omega}}_{\widetilde{k}}^{\boldsymbol{\mu}} = \mathcal{A}_{\boldsymbol{\mu}}) \to 1$. The proof is similar to that of Lemma S6 and is omitted here.

## C.5 Proof of Lemma S8

When $n_0 \lesssim n_{\mathcal{B}}$ and $n_0 \to \infty$, we have $\min\{n_k\}_{k=0}^K \to \infty$, by Lemma S6, if $\mathcal{A}_{\boldsymbol{\mu}}$ is non-empty, $\Pr(\mathcal{A}_{\boldsymbol{\mu}} = \widehat{\boldsymbol{\Omega}}_{\widetilde{k}}^{\boldsymbol{\mu}} \textit{ for some } 1 \leq \widetilde{k} \leq \widetilde{K}_1) \to 1$, and for any $1 \leq \widetilde{k} \leq \widetilde{K}_1$, $\Pr(\widehat{\boldsymbol{\Omega}}_{\widetilde{k}}^{\boldsymbol{\mu}} \subseteq \mathcal{A}_{\boldsymbol{\mu}}^c \text{ or } \widehat{\boldsymbol{\Omega}}_{\widetilde{k}}^{\boldsymbol{\mu}} = \mathcal{A}_{\boldsymbol{\mu}}) \to 1$. To prove that $\widehat{\boldsymbol{\mu}}^{(\widetilde{k})}$ is the global unique minimizer of $\mathcal{Q}_{\boldsymbol{\mu}}^{(\widetilde{k})}(\boldsymbol{\mu})$ as $n_0$ is large enough, we consider the following three steps: (i) As $\mathcal{A}_{\boldsymbol{\mu}}$ is empty, $\forall\ \boldsymbol{u} \in \mathbb{R}^q$ and $\|\boldsymbol{u}\|_2 = 1$, $r > 0$, we have $\mathcal{Q}_{\boldsymbol{\mu}}^{(\widetilde{k})}(\overline{\boldsymbol{z}}^{(0)} + \boldsymbol{u}r) > \mathcal{Q}_{\boldsymbol{\mu}}^{(\widetilde{k})}(\overline{\boldsymbol{z}}^{(0)})$. (ii) As $\mathcal{A}_{\boldsymbol{\mu}}$ is non-empty and $\widehat{\boldsymbol{\Omega}}_{\widetilde{k}}^{\boldsymbol{\mu}} = \mathcal{A}_{\boldsymbol{\mu}}$, $\forall\ \boldsymbol{u} \in \mathbb{R}^q$ and $\|\boldsymbol{u}\|_2 = 1$, $r > 0$, we have $\mathcal{Q}_{\boldsymbol{\mu}}^{(\widetilde{k})}(\overline{\boldsymbol{z}}^{(\widetilde{k})} + \boldsymbol{u}r) > \mathcal{Q}_{\boldsymbol{\mu}}^{(\widetilde{k})}(\overline{\boldsymbol{z}}^{(\widetilde{k})})$. (iii) As $\mathcal{A}_{\boldsymbol{\mu}}$ is non-empty and $\widehat{\boldsymbol{\Omega}}_{\widetilde{k}}^{\boldsymbol{\mu}} \subseteq \mathcal{A}_{\boldsymbol{\mu}}^c$, $\forall\ \boldsymbol{u} \in \mathbb{R}^q$ and $\|\boldsymbol{u}\|_2 = 1$, $r > 0$, we have $\mathcal{Q}_{\boldsymbol{\mu}}^{(\widetilde{k})}(\overline{\boldsymbol{z}}^{(0)} + \boldsymbol{u}r) > \mathcal{Q}_{\boldsymbol{\mu}}^{(\widetilde{k})}(\overline{\boldsymbol{z}}^{(0)})$.

For (i), we consider $r \leq \|\overline{\boldsymbol{z}}^{(0)} - \overline{\boldsymbol{z}}^{(\widetilde{k})}\|_2 - a\lambda_1$ firstly, where $a$ is the constant in MCP (Minimax Concave Penalty, [8]). Expanding the goal, we get

$$
\begin{aligned}
\mathcal{Q}_{\boldsymbol{\mu}}^{(\widetilde{k})}(\overline{\boldsymbol{z}}^{(0)} + \boldsymbol{u}r) - \mathcal{Q}_{\boldsymbol{\mu}}^{(\widetilde{k})}(\overline{\boldsymbol{z}}^{(0)}) &= l_{\boldsymbol{\mu}}^{(\widetilde{k})}(\overline{\boldsymbol{z}}^{(0)} + \boldsymbol{u}r) - l_{\boldsymbol{\mu}}^{(\widetilde{k})}(\overline{\boldsymbol{z}}^{(0)}) + p_{\boldsymbol{\mu}}^{(\widetilde{k})}(\overline{\boldsymbol{z}}^{(0)} + \boldsymbol{u}r) - p_{\boldsymbol{\mu}}^{(\widetilde{k})}(\overline{\boldsymbol{z}}^{(0)}) \\
&\triangleq \Gamma_1^{(\widetilde{k})} + \Gamma_2^{(\widetilde{k})}.
\end{aligned}
$$

Denote $\widetilde{\boldsymbol{\xi}}_{\widetilde{k}}^{\boldsymbol{\mu}\star} = \sum_{i=1}^{|\widehat{\boldsymbol{\Omega}}_{\widetilde{k}}^{\boldsymbol{\mu}}|} \boldsymbol{\mu}^{(s_i^{\boldsymbol{\mu},\widetilde{k}})\star} n_{s_i^{\boldsymbol{\mu},\widetilde{k}}} / \sum_{i=1}^{|\widehat{\boldsymbol{\Omega}}_{\widetilde{k}}^{\boldsymbol{\mu}}|} n_{s_i^{\boldsymbol{\mu},\widetilde{k}}}$, $h^{(\widetilde{k})} \triangleq \|\widetilde{\boldsymbol{\xi}}_{\widetilde{k}}^{\boldsymbol{\mu}\star} - \boldsymbol{\mu}^{(0)\star}\|_2$, $\widetilde{k} = \widetilde{1}, \ldots, \widetilde{K}_1$, due to $\mathcal{A}_{\boldsymbol{\mu}}$ is empty, by Condition 1, we know that $h^{(\widetilde{k})} \gg \phi_{n_0}^{\boldsymbol{\mu}}$. By Lemma S4, we know that

$\|\overline{\boldsymbol{z}}^{(0)} - \boldsymbol{\mu}^{(0)\star}\|_2 = O_p(\sqrt{\frac{q}{n_0}})$, that is $\|\overline{\boldsymbol{z}}^{(0)} - \boldsymbol{\mu}^{(0)\star}\|_2 \leq c_{\phi_{n_0}^{\boldsymbol{\mu}}} \phi_{n_0}^{\boldsymbol{\mu}}$, as $n_0 \to \infty$. And we also have

$$
\begin{aligned}
\|\widetilde{\boldsymbol{\xi}}_{\widetilde{k}}^{\boldsymbol{\mu}} - \widetilde{\boldsymbol{\xi}}_{\widetilde{k}}^{\boldsymbol{\mu}\star}\|_2 &= \left\| \frac{\sum_{i=1}^{|\widehat{\boldsymbol{\Omega}}_{\widetilde{k}}^{\boldsymbol{\mu}}|} \left[ \overline{\boldsymbol{z}}^{(\widehat{\boldsymbol{\Omega}}_{\widetilde{k}}^{\boldsymbol{\mu}}[i])} - \boldsymbol{\mu}^{(\widehat{\boldsymbol{\Omega}}_{\widetilde{k}}^{\boldsymbol{\mu}}[i])\star} \right] n_{\widehat{\boldsymbol{\Omega}}_{\widetilde{k}}^{\boldsymbol{\mu}}[i]}}{\sum_{i=1}^{|\widehat{\boldsymbol{\Omega}}_{\widetilde{k}}^{\boldsymbol{\mu}}|} n_{\widehat{\boldsymbol{\Omega}}_{\widetilde{k}}^{\boldsymbol{\mu}}[i]}} \right\|_2 \\
&\leq \sum_{i=1}^{|\widehat{\boldsymbol{\Omega}}_{\widetilde{k}}^{\boldsymbol{\mu}}|} \frac{n_{\widehat{\boldsymbol{\Omega}}_{\widetilde{k}}^{\boldsymbol{\mu}}[i]}}{\sum_{i=1}^{|\widehat{\boldsymbol{\Omega}}_{\widetilde{k}}^{\boldsymbol{\mu}}|} n_{\widehat{\boldsymbol{\Omega}}_{\widetilde{k}}^{\boldsymbol{\mu}}[i]}} \|\overline{\boldsymbol{z}}^{(\widehat{\boldsymbol{\Omega}}_{\widetilde{k}}^{\boldsymbol{\mu}}[i])} - \boldsymbol{\mu}^{(\widehat{\boldsymbol{\Omega}}_{\widetilde{k}}^{\boldsymbol{\mu}}[i])\star}\|_2 \\
&= O_p \left( \sum_{i=1}^{|\widehat{\boldsymbol{\Omega}}_{\widetilde{k}}^{\boldsymbol{\mu}}|} \frac{n_{\widehat{\boldsymbol{\Omega}}_{\widetilde{k}}^{\boldsymbol{\mu}}[i]}}{\sum_{i=1}^{|\widehat{\boldsymbol{\Omega}}_{\widetilde{k}}^{\boldsymbol{\mu}}|} n_{\widehat{\boldsymbol{\Omega}}_{\widetilde{k}}^{\boldsymbol{\mu}}[i]}} \sqrt{\frac{q}{n_{\widehat{\boldsymbol{\Omega}}_{\widetilde{k}}^{\boldsymbol{\mu}}[i]}}} \right) \\
&\leq O_p \left( \sqrt{\frac{|\widehat{\boldsymbol{\Omega}}_{\widetilde{k}}^{\boldsymbol{\mu}}| q}{\sum_{i=1}^{|\widehat{\boldsymbol{\Omega}}_{\widetilde{k}}^{\boldsymbol{\mu}}|} n_{\widehat{\boldsymbol{\Omega}}_{\widetilde{k}}^{\boldsymbol{\mu}}[i]}}} \right) = O_p \left( \sqrt{\frac{q}{n_{\mathcal{B}}}} \right) = O_p(\phi_n^{\boldsymbol{\mu}}),
\end{aligned}
\tag{A.3}
$$

Then by $n_0 \lesssim n_{\mathcal{B}}$, we have $\phi_n^{\boldsymbol{\mu}} = \sqrt{\frac{q}{n_{\mathcal{B}}}} \lesssim \phi_{n_0}^{\boldsymbol{\mu}} = \sqrt{\frac{q}{n_0}}$, that is $\phi_n^{\boldsymbol{\mu}} \leq c_{\phi} \phi_{n_0}^{\boldsymbol{\mu}}$. Thus $\|\widetilde{\boldsymbol{\xi}}_{\widetilde{k}}^{\boldsymbol{\mu}} - \widetilde{\boldsymbol{\xi}}_{\widetilde{k}}^{\boldsymbol{\mu}\star}\|_2 \leq c_{\phi_n^{\boldsymbol{\mu}}} \phi_n^{\boldsymbol{\mu}} \leq c_{\phi_n^{\boldsymbol{\mu}}} c_{\phi} \phi_{n_0}^{\boldsymbol{\mu}}$ as $n_0 \to \infty$. Then combine with $h^{(\widetilde{k})} \gg \phi_{n_0}^{\boldsymbol{\mu}}$, $\|\widetilde{\boldsymbol{\xi}}_{\widetilde{k}}^{\boldsymbol{\mu}} - \widetilde{\boldsymbol{\xi}}_{\widetilde{k}}^{\boldsymbol{\mu}\star}\|_2 \leq c_{\phi_n^{\boldsymbol{\mu}}} c_{\phi} \phi_{n_0}^{\boldsymbol{\mu}}$, and $\|\overline{\boldsymbol{z}}^{(0)} - \boldsymbol{\mu}^{(0)\star}\|_2 \leq c_{\phi_{n_0}^{\boldsymbol{\mu}}} \phi_{n_0}^{\boldsymbol{\mu}}$, we have

$$
\|\overline{\boldsymbol{z}}^{(0)} - \widetilde{\boldsymbol{\xi}}_{\widetilde{k}}^{\boldsymbol{\mu}}\|_2 \geq h^{(\widetilde{k})} - c_{\phi_n^{\boldsymbol{\mu}}} c_{\phi} \phi_{n_0}^{\boldsymbol{\mu}} - c_{\phi_{n_0}^{\boldsymbol{\mu}}} \phi_{n_0}^{\boldsymbol{\mu}} \gg \phi_{n_0}^{\boldsymbol{\mu}},
$$

so $\|\overline{\boldsymbol{z}}^{(0)} - \widetilde{\boldsymbol{\xi}}_{\widetilde{k}}^{\boldsymbol{\mu}}\|_2 > a C_{\lambda_1} \phi_{n_0}^{\boldsymbol{\mu}} = a\lambda_1$. Note that as $r \leq \|\overline{\boldsymbol{z}}^{(0)} - \widetilde{\boldsymbol{\xi}}_{\widetilde{k}}^{\boldsymbol{\mu}}\|_2 - a\lambda_1$, we have

$$
\|\overline{\boldsymbol{z}}^{(0)} + \boldsymbol{u}r - \widetilde{\boldsymbol{\xi}}_{\widetilde{k}}^{\boldsymbol{\mu}}\|_2 \geq \|\overline{\boldsymbol{z}}^{(0)} - \widetilde{\boldsymbol{\xi}}_{\widetilde{k}}^{\boldsymbol{\mu}}\|_2 - r \geq a\lambda_1,
$$

then by the MCP, $p_{\boldsymbol{\mu}}^{(\widetilde{k})}(\overline{\boldsymbol{z}}^{(0)} + \boldsymbol{u}r) = p_{\boldsymbol{\mu}}^{(\widetilde{k})}(\overline{\boldsymbol{z}}^{(0)})$, thus

$$
\Gamma_2^{(\widetilde{k})} = p_{\boldsymbol{\mu}}^{(\widetilde{k})}(\overline{\boldsymbol{z}}^{(0)} + \boldsymbol{u}r) - p_{\boldsymbol{\mu}}^{(\widetilde{k})}(\overline{\boldsymbol{z}}^{(0)}) = 0.
$$

Thanks to $\overline{\boldsymbol{z}}^{(0)}$ is the global minimum of $l_{\boldsymbol{\mu}}^{(\widetilde{k})}(\boldsymbol{\mu})$, we know that $l_{\boldsymbol{\mu}}^{(\widetilde{k})}(\overline{\boldsymbol{z}}^{(0)} + \boldsymbol{u}r) > l_{\boldsymbol{\mu}}^{(\widetilde{k})}(\overline{\boldsymbol{z}}^{(0)})$,

so $\Gamma_1^{(\widetilde{k})} > 0$, and $\mathcal{Q}_{\boldsymbol{\mu}}^{(\widetilde{k})}(\overline{\boldsymbol{z}}^{(0)} + \boldsymbol{u}r) - \mathcal{Q}_{\boldsymbol{\mu}}^{(\widetilde{k})}(\overline{\boldsymbol{z}}^{(0)}) = \Gamma_1^{(\widetilde{k})} + \Gamma_2^{(\widetilde{k})} > 0$. Next, we consider $r > \|\overline{\boldsymbol{z}}^{(0)} - \widetilde{\boldsymbol{\xi}}_{\widetilde{k}}^{\boldsymbol{\mu}}\|_2 - a\lambda_1$. Similarly, we consider $\Gamma_1^{(\widetilde{k})}$ and $\Gamma_2^{(\widetilde{k})}$,

$$\Gamma_1^{(\widetilde{k})} = l_{\boldsymbol{\mu}}^{(\widetilde{k})}(\overline{\boldsymbol{z}}^{(0)} + \boldsymbol{u}r) - l_{\boldsymbol{\mu}}^{(\widetilde{k})}(\overline{\boldsymbol{z}}^{(0)}) = \left.\frac{\partial l_{\boldsymbol{\mu}}^{(\widetilde{k})}(\boldsymbol{\mu})}{\partial \boldsymbol{\mu}^{\top}}\right|_{\boldsymbol{\mu} = \breve{\boldsymbol{\mu}}} \boldsymbol{u}r,$$

where $\breve{\boldsymbol{\mu}}$ is a vector between $\overline{\boldsymbol{z}}^{(0)} + \boldsymbol{u}r$ and $\overline{\boldsymbol{z}}^{(0)}$, that is, $\breve{\boldsymbol{\mu}} = \overline{\boldsymbol{z}}^{(0)} + \boldsymbol{u}rt$, where $t \in (0, 1)$ is a constant, and we denote that

$$\mathrm{U}^{(\widetilde{k})}(\boldsymbol{\mu}) = \frac{\partial l_{\boldsymbol{\mu}}^{(\widetilde{k})}(\boldsymbol{\mu})}{\partial \boldsymbol{\mu}} = \boldsymbol{\mu} - \overline{\boldsymbol{z}}^{(0)},$$

using Taylor expansion, we have

$$\mathrm{U}^{(\widetilde{k})}(\breve{\boldsymbol{\mu}}) - \mathrm{U}^{(\widetilde{k})}(\overline{\boldsymbol{z}}^{(0)}) = \mathrm{U}^{(\widetilde{k})}(\overline{\boldsymbol{z}}^{(0)} + (rt)\boldsymbol{u}) - \mathrm{U}^{(\widetilde{k})}(\overline{\boldsymbol{z}}^{(0)}) = (rt)\boldsymbol{u},$$

by $\mathrm{U}^{(\widetilde{k})}(\overline{\boldsymbol{z}}^{(0)}) = 0$, we know that $\mathrm{U}^{(\widetilde{k})}(\breve{\boldsymbol{\mu}}) = (rt)\boldsymbol{u}$, and $\Gamma_1^{(\widetilde{k})} = r^2 t$. Due to $r > \|\overline{\boldsymbol{z}}^{(0)} - \widetilde{\boldsymbol{\xi}}_{\widetilde{k}}^{\boldsymbol{\mu}}\|_2 - a\lambda_1 \geq \|\boldsymbol{\mu}^{(0)\star} - \widetilde{\boldsymbol{\xi}}_{\widetilde{k}}^{\boldsymbol{\mu}\star}\|_2 - \|\widetilde{\boldsymbol{\xi}}_{\widetilde{k}}^{\boldsymbol{\mu}} - \widetilde{\boldsymbol{\xi}}_{\widetilde{k}}^{\boldsymbol{\mu}\star}\|_2 - \|\overline{\boldsymbol{z}}^{(0)} - \boldsymbol{\mu}^{(0)\star}\|_2 - a\lambda_1 \geq h^{(\widetilde{k})} - c_{\phi_n^{\boldsymbol{\mu}}} c_{\phi} \phi_{n_0}^{\boldsymbol{\mu}} - c_{\phi_{n_0}^{\boldsymbol{\mu}}} \phi_{n_0}^{\boldsymbol{\mu}} - aC_{\lambda_1} \phi_{n_0}^{\boldsymbol{\mu}} \gg \phi_{n_0}^{\boldsymbol{\mu}}$, so we have $\Gamma_1^{(\widetilde{k})} \gg t\phi_{n_0}^{\boldsymbol{\mu}2}$. Next, we consider $\Gamma_2^{(\widetilde{k})}$, by $\|\overline{\boldsymbol{z}}^{(0)} - \widetilde{\boldsymbol{\xi}}_{\widetilde{k}}^{\boldsymbol{\mu}}\|_2 \gg a\lambda_1$ and the MCP, we have $\Gamma_2^{\widetilde{k}} = p_{\boldsymbol{\mu}}^{(\widetilde{k})}(\overline{\boldsymbol{z}}^{(0)} + \boldsymbol{u}r) - p_{\boldsymbol{\mu}}^{(\widetilde{k})}(\overline{\boldsymbol{z}}^{(0)}) \geq -p_{\boldsymbol{\mu}}^{(\widetilde{k})}(\overline{\boldsymbol{z}}^{(0)}) = -\frac{a\lambda_1^2}{2}$. Then we know that $\Gamma_2^{(\widetilde{k})} = O_p(\phi_{n_0}^{\boldsymbol{\mu}2})$, combining with $\Gamma_1^{(\widetilde{k})} \gg \phi_{n_0}^{\boldsymbol{\mu}}$, we have $\mathcal{Q}_{\boldsymbol{\mu}}^{(\widetilde{k})}(\overline{\boldsymbol{z}}^{(0)} + \boldsymbol{u}r) - \mathcal{Q}_{\boldsymbol{\mu}}^{(\widetilde{k})}(\overline{\boldsymbol{z}}^{(0)}) = \Gamma_1^{(\widetilde{k})} + \Gamma_2^{(\widetilde{k})} > 0$. Therefore, as $\mathcal{A}_{\boldsymbol{\mu}}$ is non-empty, for $\boldsymbol{u} \in \mathbb{R}^q$, $\|\boldsymbol{u}\|_2 = 1$, and any $r > 0$, we have $\mathcal{Q}_{\boldsymbol{\mu}}^{(\widetilde{k})}(\overline{\boldsymbol{z}}^{(0)} + \boldsymbol{u}r) - \mathcal{Q}_{\boldsymbol{\mu}}^{(\widetilde{k})}(\overline{\boldsymbol{z}}^{(0)}) = \Gamma_1^{(\widetilde{k})} + \Gamma_2^{(\widetilde{k})} > 0$, thus (i) is proved.

For (ii), we first consider the case $a \leq 1$, for $\widehat{\boldsymbol{\Omega}}_{\widetilde{k}}^{\boldsymbol{\mu}} = \mathcal{A}_{\boldsymbol{\mu}}$, we expand the goal,

$$\mathcal{Q}_{\boldsymbol{\mu}}^{(\widetilde{k})}(\widetilde{\boldsymbol{\xi}}_{\widetilde{k}}^{\boldsymbol{\mu}} + \boldsymbol{u}r) - \mathcal{Q}_{\boldsymbol{\mu}}^{(\widetilde{k})}(\widetilde{\boldsymbol{\xi}}_{\widetilde{k}}^{\boldsymbol{\mu}}) = l_{\boldsymbol{\mu}}^{(\widetilde{k})}(\widetilde{\boldsymbol{\xi}}_{\widetilde{k}}^{\boldsymbol{\mu}} + \boldsymbol{u}r) - l_{\boldsymbol{\mu}}^{(\widetilde{k})}(\widetilde{\boldsymbol{\xi}}_{\widetilde{k}}^{\boldsymbol{\mu}}) + p_{\boldsymbol{\mu}}^{(\widetilde{k})}(\widetilde{\boldsymbol{\xi}}_{\widetilde{k}}^{\boldsymbol{\mu}}) - p_{\boldsymbol{\mu}}^{(\widetilde{k})}(\widetilde{\boldsymbol{\xi}}_{\widetilde{k}}^{\boldsymbol{\mu}}) \triangleq \Gamma_1^{(\widetilde{k})} + \Gamma_2^{(\widetilde{k})},$$

by the MCP, we know that

$$\Gamma_2^{(\widetilde{k})} = p_{\boldsymbol{\mu}}^{(\widetilde{k})}(\widetilde{\boldsymbol{\xi}}_{\widetilde{k}}^{\boldsymbol{\mu}} + \boldsymbol{u}r) - p_{\boldsymbol{\mu}}^{(\widetilde{k})}(\widetilde{\boldsymbol{\xi}}_{\widetilde{k}}^{\boldsymbol{\mu}}) = \begin{cases} \lambda_1 r - \frac{r^2}{2a}, & r \leq a\lambda_1, \\ \frac{a\lambda_1^2}{2}, & r > a\lambda_1. \end{cases} \tag{A.4}$$

Then we consider $\Gamma_1^{(\widetilde{k})}$,

$$\Gamma_1^{(\widetilde{k})} = l_{\boldsymbol{\mu}}^{(\widetilde{k})}(\widetilde{\boldsymbol{\xi}}_{\widetilde{k}}^{\boldsymbol{\mu}} + \boldsymbol{u}r) - l_{\boldsymbol{\mu}}^{(\widetilde{k})}(\widetilde{\boldsymbol{\xi}}_{\widetilde{k}}^{\boldsymbol{\mu}}) = \left. \frac{\partial l_{\boldsymbol{\mu}}^{(\widetilde{k})}(\boldsymbol{\mu})}{\partial \boldsymbol{\mu}^{\top}} \right|_{\boldsymbol{\mu} = \breve{\boldsymbol{\mu}}} \boldsymbol{u}r,$$

where $\breve{\boldsymbol{\mu}}$ is a vector between $\widetilde{\boldsymbol{\xi}}_{\widetilde{k}}^{\boldsymbol{\mu}} + \boldsymbol{u}r$ and $\widetilde{\boldsymbol{\xi}}_{\widetilde{k}}^{\boldsymbol{\mu}}$, that is, $\breve{\boldsymbol{\mu}} = \widetilde{\boldsymbol{\xi}}_{\widetilde{k}}^{\boldsymbol{\mu}} + \boldsymbol{u}rt$, where $t \in (0, 1)$ is a constant, and we denote that

$$\mathrm{U}^{(\widetilde{k})}(\boldsymbol{\mu}) = \frac{\partial l_{\boldsymbol{\mu}}^{(\widetilde{k})}(\boldsymbol{\mu})}{\partial \boldsymbol{\mu}},$$

then we need to control $\|\mathrm{U}^{(\widetilde{k})}(\breve{\boldsymbol{\mu}})\|_2$, using Taylor expansion,

$$\begin{aligned} \|\mathrm{U}^{(\widetilde{k})}(\breve{\boldsymbol{\mu}})\|_2 &= \|\mathrm{U}^{(\widetilde{k})}(\breve{\boldsymbol{\mu}}) - \mathrm{U}^{(\widetilde{k})}(\overline{\boldsymbol{z}}^{(0)})\|_2 \\ &= \|\mathrm{U}^{(\widetilde{k})}(\widetilde{\boldsymbol{\xi}}_{\widetilde{k}}^{\boldsymbol{\mu}} + (rt)\boldsymbol{u}) - \mathrm{U}^{(\widetilde{k})}(\overline{\boldsymbol{z}}^{(0)})\|_2 \\ &= \|\widetilde{\boldsymbol{\xi}}_{\widetilde{k}}^{\boldsymbol{\mu}} + (rt)\boldsymbol{u} - \overline{\boldsymbol{z}}^{(0)}\|_2 \\ &\leq rt + \|\widetilde{\boldsymbol{\xi}}_{\widetilde{k}}^{\boldsymbol{\mu}} - \widetilde{\boldsymbol{\xi}}_{\widetilde{k}}^{\boldsymbol{\mu}\star}\|_2 + \|\widetilde{\boldsymbol{\xi}}_{\widetilde{k}}^{\boldsymbol{\mu}\star} - \boldsymbol{\mu}^{(0)\star}\|_2 + \|\overline{\boldsymbol{z}}^{(0)} - \boldsymbol{\mu}^{(0)\star}\|_2 \\ &\leq rt + c_{\phi_n^{\boldsymbol{\mu}}} c_{\phi} \phi_{n_0}^{\boldsymbol{\mu}} + h^{(\widetilde{k})} + c_{\phi_{n_0}^{\boldsymbol{\mu}}} \phi_{n_0}^{\boldsymbol{\mu}} \\ &\leq rt + (c_{\phi_n^{\boldsymbol{\mu}}} c_{\phi} + c_h + c_{\phi_{n_0}^{\boldsymbol{\mu}}}) \phi_{n_0}^{\boldsymbol{\mu}}, \end{aligned} \tag{A.5}$$

then we have

$$\Gamma_1^{(\widetilde{k})} \geq -\{r^2 t + (c_{\phi_n^{\boldsymbol{\mu}}} c_{\phi} + c_h + c_{\phi_{n_0}^{\boldsymbol{\mu}}}) \phi_{n_0}^{\boldsymbol{\mu}} r\}, \tag{A.6}$$

by (A.5) and (A.6), we get

$$\Gamma_1^{(\widetilde{k})} + \Gamma_2^{(\widetilde{k})} \geq r\{\lambda_1 - \frac{r}{2a} - rt - (c_{\phi_n^{\boldsymbol{\mu}}} c_\phi + c_h + c_{\phi_{n_0}^{\boldsymbol{\mu}}})\phi_{n_0}^{\boldsymbol{\mu}}\},$$

we denote

$$\widetilde{\Gamma}^{(\widetilde{k})} = \{\lambda_1 - \frac{r}{2a} - rt - (c_{\phi_n^{\boldsymbol{\mu}}} c_\phi + c_h + c_{\phi_{n_0}^{\boldsymbol{\mu}}})\phi_{n_0}^{\boldsymbol{\mu}}\}.$$

Note that $\widetilde{\Gamma}^{(\widetilde{k})}$ is decreasing function about $r$, so when $r \leq \frac{a\lambda_1}{2}$,

$$\begin{aligned} \widetilde{\Gamma}^{(\widetilde{k})} &\geq C_{\lambda_1}\phi_{n_0}^{\boldsymbol{\mu}} - \frac{C_{\lambda_1}}{4}\phi_{n_0}^{\boldsymbol{\mu}} - \frac{aC_{\lambda_1}t}{2}\phi_{n_0}^{\boldsymbol{\mu}} - (c_{\phi_n^{\boldsymbol{\mu}}} c_\phi + c_h + c_{\phi_{n_0}^{\boldsymbol{\mu}}})\phi_{n_0}^{\boldsymbol{\mu}} \\ &\geq \frac{C_{\lambda_1}(1 - at) - (2c_{\phi_n^{\boldsymbol{\mu}}} c_\phi + 2c_h + 2c_{\phi_{n_0}^{\boldsymbol{\mu}}})}{2}\phi_{n_0}^{\boldsymbol{\mu}}, \end{aligned}$$

due to $t \in (0, 1)$, as $a \leq 1$ and $C_{\lambda_1}$ is large enough to satisfy,

$$C_{\lambda_1} > \frac{(2c_{\phi_n^{\boldsymbol{\mu}}} c_\phi + 2c_h + 2c_{\phi_{n_0}^{\boldsymbol{\mu}}})}{(1 - at)}, \tag{A.7}$$

we have $\widetilde{\Gamma}^{(\widetilde{k})} > 0$ which means

$$\mathcal{Q}_{\boldsymbol{\mu}}^{(\widetilde{k})}(\widetilde{\boldsymbol{\xi}}_{\widetilde{k}}^{\boldsymbol{\mu}} + \boldsymbol{u}r) - \mathcal{Q}_{\boldsymbol{\mu}}^{(\widetilde{k})}(\widetilde{\boldsymbol{\xi}}_{\widetilde{k}}^{\boldsymbol{\mu}}) > 0.$$

As $a \leq 1$ and $r > \frac{a\lambda_1}{2}$, by the conclusion that $\|\overline{\boldsymbol{z}}^{(0)} - \widetilde{\boldsymbol{\xi}}_{\widetilde{k}}^{\boldsymbol{\mu}}\|_2 \leq (c_{\phi_n^{\boldsymbol{\mu}}} c_\phi + c_h + c_{\phi_{n_0}^{\boldsymbol{\mu}}})\phi_{n_0}^{\boldsymbol{\mu}}$. If $C_{\lambda_1}$ is large enough to satisfy:

$$C_{\lambda_1} > \frac{(2c_{\phi_n^{\boldsymbol{\mu}}} c_\phi + 2c_h + 2c_{\phi_{n_0}^{\boldsymbol{\mu}}})}{a}, \tag{A.8}$$

then we have $\|\widetilde{\boldsymbol{\xi}}_{\widetilde{k}}^{\boldsymbol{\mu}} + \boldsymbol{u}r - \widetilde{\boldsymbol{\xi}}_{\widetilde{k}}^{\boldsymbol{\mu}}\|_2 = r > \frac{a\lambda_1}{2} = \frac{aC_{\lambda_1}\phi_{n_0}^{\boldsymbol{\mu}}}{2} \geq \|\overline{\boldsymbol{z}}^{(0)} - \widetilde{\boldsymbol{\xi}}_{\widetilde{k}}^{\boldsymbol{\mu}}\|_2$, so $p_{\boldsymbol{\mu}}^{(\widetilde{k})}(\widetilde{\boldsymbol{\xi}}_{\widetilde{k}}^{\boldsymbol{\mu}} + \boldsymbol{u}r) \geq p_{\boldsymbol{\mu}}^{(\widetilde{k})}(\overline{\boldsymbol{z}}^{(0)})$, and $l_{\boldsymbol{\mu}}^{(\widetilde{k})}(\widetilde{\boldsymbol{\xi}}_{\widetilde{k}}^{\boldsymbol{\mu}} + \boldsymbol{u}r) > l_{\boldsymbol{\mu}}^{(\widetilde{k})}(\overline{\boldsymbol{z}}^{(0)})$. So $\mathcal{Q}_{\boldsymbol{\mu}}^{(\widetilde{k})}(\widetilde{\boldsymbol{\xi}}_{\widetilde{k}}^{\boldsymbol{\mu}} + \boldsymbol{u}r) - \mathcal{Q}_{\boldsymbol{\mu}}^{(\widetilde{k})}(\overline{\boldsymbol{z}}^{(0)})$. Due to $\frac{a\lambda_1}{2} = \frac{aC_{\lambda_1}\phi_{n_0}^{\boldsymbol{\mu}}}{2} \geq \|\overline{\boldsymbol{z}}^{(0)} - \widetilde{\boldsymbol{\xi}}_{\widetilde{k}}^{\boldsymbol{\mu}}\|_2$, by the previous steps we know for any $r \leq \frac{a\lambda_1}{2}$, $\mathcal{Q}_{\boldsymbol{\mu}}^{(\widetilde{\boldsymbol{k}})}(\widetilde{\boldsymbol{\xi}}_{\widetilde{k}}^{\boldsymbol{\mu}} + \boldsymbol{u}r) > \mathcal{Q}_{\boldsymbol{\mu}}^{(\widetilde{k})}(\widetilde{\boldsymbol{\xi}}_{\widetilde{k}}^{\boldsymbol{\mu}})$, so $\mathcal{Q}_{\boldsymbol{\mu}}^{(\widetilde{k})}(\overline{\boldsymbol{z}}^{(0)}) > \mathcal{Q}_{\boldsymbol{\mu}}^{(\widetilde{k})}(\widetilde{\boldsymbol{\xi}}_{\widetilde{k}}^{\boldsymbol{\mu}})$, and $\mathcal{Q}_{\boldsymbol{\mu}}^{(\widetilde{k})}(\widetilde{\boldsymbol{\xi}}_{\widetilde{k}}^{\boldsymbol{\mu}} + \boldsymbol{u}r) > \mathcal{Q}_{\boldsymbol{\mu}}^{(\widetilde{k})}(\overline{\boldsymbol{z}}^{(0)}) > \mathcal{Q}_{\boldsymbol{\mu}}^{(\widetilde{k})}(\widetilde{\boldsymbol{\xi}}_{\widetilde{k}}^{\boldsymbol{\mu}})$. From the previous

discussion, as $\mathcal{A}_{\boldsymbol{\mu}}$ is non-empty, for $\widehat{\boldsymbol{\Omega}}_{\widetilde{k}}^{\boldsymbol{\mu}} = \mathcal{A}_{\boldsymbol{\mu}}$, when $a \leq 1$ and $C_{\lambda_1}$ is large enough to satisfy $(A.7)(A.8)$, $\forall\ r > 0$, we have

$$\mathcal{Q}_{\boldsymbol{\mu}}^{(\widetilde{k})}(\widetilde{\boldsymbol{\xi}}_{\widetilde{k}}^{\boldsymbol{\mu}} + \boldsymbol{u}r) - \mathcal{Q}_{\boldsymbol{\mu}}^{(\widetilde{k})}(\widetilde{\boldsymbol{\xi}}_{\widetilde{k}}^{\boldsymbol{\mu}}) = \Gamma_1^{(\widetilde{k})} + \Gamma_2^{(\widetilde{k})} > 0.$$

Next, we consider the case $a > 1$ in (ii). Define $\mathcal{O}_{\boldsymbol{\mu}}^{(\widetilde{k})} = \{\boldsymbol{\mu} | \|\boldsymbol{\mu} - \widetilde{\boldsymbol{\xi}}_{\widetilde{k}}^{\boldsymbol{\mu}}\|_2 > a\lambda_1\}$ and $\mathcal{O}_{\boldsymbol{\mu}}^{(\widetilde{k})c} = \{\boldsymbol{\mu} | \|\boldsymbol{\mu} - \widetilde{\boldsymbol{\xi}}_{\widetilde{k}}^{\boldsymbol{\mu}}\|_2 \leq a\lambda_1\}$. We will show the following two facts to prove that $\widetilde{\boldsymbol{\xi}}_{\widetilde{k}}^{\boldsymbol{\mu}}$ is the global minimum of $\mathcal{Q}_{\boldsymbol{\mu}}^{(\widetilde{k})}$.

**Fact 1.** $\|\overline{\boldsymbol{z}}^{(0)} - \widetilde{\boldsymbol{\xi}}_{\widetilde{k}}^{\boldsymbol{\mu}}\|_2 < a\lambda_1$*, so that* $\overline{\boldsymbol{z}}^{(0)} \in \mathcal{O}_{\boldsymbol{\mu}}^{(\widetilde{k})c}$*, and* $\mathcal{Q}_{\boldsymbol{\mu}}^{(\widetilde{k})}(\boldsymbol{\mu}) > \mathcal{Q}_{\boldsymbol{\mu}}^{(\widetilde{k})}(\overline{\boldsymbol{z}}^{(0)})$ *for any* $\boldsymbol{\mu} \in \mathcal{O}_{\boldsymbol{\mu}}^{(\widetilde{k})} \cup \partial\mathcal{O}_{\boldsymbol{\mu}}^{(\widetilde{k})c}$*, where* $\partial\mathcal{O}_{\boldsymbol{\mu}}^{(\widetilde{k})c} = \{\boldsymbol{\mu} | \|\boldsymbol{\mu} - \widetilde{\boldsymbol{\xi}}_{\widetilde{k}}^{\boldsymbol{\mu}}\|_2 = a\lambda_1\}$ *is the boundary of* $\mathcal{O}_{\boldsymbol{\mu}}^{(\widetilde{k})c}$.

**Fact 2.** *For any* $\widehat{\boldsymbol{\mu}} \in \mathcal{O}_{\boldsymbol{\mu}}^{(\widetilde{k})c}$ *(including* $\overline{\boldsymbol{z}}^{(0)}$*), if* $\mathcal{Q}_{\boldsymbol{\mu}}^{(\widetilde{k})}$ *is differentiable at* $\widehat{\boldsymbol{\mu}}$*, then we have* $\frac{\partial \mathcal{Q}_{\boldsymbol{\mu}}^{(\widetilde{k})}(\boldsymbol{\mu})}{\partial \boldsymbol{\mu}}\Big|_{\boldsymbol{\mu}=\widehat{\boldsymbol{\mu}}} \neq 0$.

Based on Fact 1, the global minimum of $\mathcal{Q}_{\boldsymbol{\mu}}^{(\widetilde{k})}$ must be in the region $\mathcal{O}_{\boldsymbol{\mu}}^{(\widetilde{k})c} \setminus \partial\mathcal{O}_{\boldsymbol{\mu}}^{(\widetilde{k})c}$. Note that $\mathcal{Q}_{\boldsymbol{\mu}}^{(\widetilde{k})}$ is defined and continuous on the closed set $\mathcal{O}_{\boldsymbol{\mu}}^{(\widetilde{k})}$, so there must be the minimum of $\mathcal{Q}_{\boldsymbol{\mu}}^{(\widetilde{k})}$ in the closed set $\mathcal{O}_{\boldsymbol{\mu}}^{(\widetilde{k})c}$. Furthermore, based on Facts 1 and 2, the minimum of $\mathcal{Q}_{\boldsymbol{\mu}}^{(\widetilde{k})}$ is not on the boundary of $\mathcal{O}_{\boldsymbol{\mu}}^{(\widetilde{k})c}$, and there is no $\widehat{\mu} \in \mathcal{O}_{\boldsymbol{\mu}}^{(\widetilde{k})c}$ such that $\frac{\partial \mathcal{Q}_{\boldsymbol{\mu}}^{(\widetilde{k})}(\boldsymbol{\mu})}{\partial \boldsymbol{\mu}}\Big|_{\boldsymbol{\mu}=\widehat{\boldsymbol{\mu}}} = 0$ if $\mathcal{Q}_{\boldsymbol{\mu}}^{(\widetilde{k})}$ is differentiable at $\widehat{\boldsymbol{\mu}}$. Therefore, the minimum of $\mathcal{Q}_{\boldsymbol{\mu}}^{(\widetilde{k})}$ must be at the point where $\mathcal{Q}_{\boldsymbol{\mu}}^{(\widetilde{k})}$ is not differentiable, that is, $\widetilde{\boldsymbol{\xi}}_{\widetilde{k}}^{\boldsymbol{\mu}}$. It is equivalent to (ii).

Now we begin to prove Fact 1, from $(A.5)$, $\|\overline{\boldsymbol{z}}^{(0)} - \widetilde{\boldsymbol{\xi}}_{\widetilde{k}}^{\boldsymbol{\mu}}\|_2 \leq (c_{\phi_n^{\boldsymbol{\mu}}} c_\phi + c_h + c_{\phi_{n_0}^{\boldsymbol{\mu}}})\phi_{n_0}^{\boldsymbol{\mu}}$. If $C_{\lambda_1}$ is sufficiently large such that

$$C_{\lambda_1} > (c_{\phi_n^{\boldsymbol{\mu}}} c_\phi + c_h + c_{\phi_{n_0}^{\boldsymbol{\mu}}}), \tag{A.9}$$

then we have

$$\|\overline{\boldsymbol{z}}^{(0)} - \widetilde{\boldsymbol{\xi}}_{\widetilde{k}}^{\boldsymbol{\mu}}\|_2 < \lambda_1. \tag{A.10}$$

Therefore, $\overline{\boldsymbol{z}}^{(0)} \in \mathcal{O}_{\boldsymbol{\mu}}^{(\widetilde{k})c}$. Furthermore, for any $\boldsymbol{\mu} \in \mathcal{O}_{\boldsymbol{\mu}}^{(\widetilde{k})} \cup \partial\mathcal{O}_{\boldsymbol{\mu}}^{(\widetilde{k})c}$, that is, $\|\boldsymbol{\mu} - \widetilde{\boldsymbol{\xi}}_{\boldsymbol{\mu}}^{(\widetilde{k})}\|_2 \geq a\lambda_1$, we have $l_{\boldsymbol{\mu}}^{(\widetilde{k})}(\overline{\boldsymbol{z}}^{(0)}) < l_{\boldsymbol{\mu}}^{(\widetilde{k})}(\boldsymbol{\mu})$ and $p_{\boldsymbol{\mu}}^{(\widetilde{k})}(\overline{\boldsymbol{z}}^{(0)}) < p_{\boldsymbol{\mu}}^{(\widetilde{k})}(\boldsymbol{\mu})$, where the first inequality is from the definition of $\overline{\boldsymbol{z}}^{(0)}$, and the second inequality is from the definition of MCP. Therefore, for any $\boldsymbol{\mu} \in \mathcal{O}_{\boldsymbol{\mu}}^{(\widetilde{k})} \cup \partial\mathcal{O}_{\boldsymbol{\mu}}^{(\widetilde{k})c}$, we have

$$\mathcal{Q}_{\boldsymbol{\mu}}^{(\widetilde{k})}(\overline{\boldsymbol{z}}^{(0)}) < \mathcal{Q}_{\boldsymbol{\mu}}^{(\widetilde{k})}(\boldsymbol{\mu}).$$

As for Fact 2, it is necessary to check the derivative of $\mathcal{Q}_{\boldsymbol{\mu}}^{(\widetilde{k})}$. For $\boldsymbol{\mu} \in \mathcal{O}_{\boldsymbol{\mu}}^{(\widetilde{k})c}$, $\boldsymbol{\mu} \neq \widetilde{\boldsymbol{\xi}}_{\widetilde{k}}^{\boldsymbol{\mu}}$,

$$\frac{\partial \mathcal{Q}_{\boldsymbol{\mu}}^{(\widetilde{k})}}{\partial \boldsymbol{\mu}} = \boldsymbol{\mu} - \widetilde{\boldsymbol{z}}^{(0)} + \begin{cases} \frac{(\boldsymbol{\mu} - \widetilde{\boldsymbol{\xi}}_{\widetilde{k}}^{\boldsymbol{\mu}})\lambda_1}{\|\boldsymbol{\mu} - \widetilde{\boldsymbol{\xi}}_{\boldsymbol{\mu}}^{(\widetilde{k})}\|_2} - \frac{(\boldsymbol{\mu} - \widetilde{\boldsymbol{\xi}}_{\widetilde{k}}^{\boldsymbol{\mu}})}{a}, & \|\boldsymbol{\mu} - \widetilde{\boldsymbol{\xi}}_{\widetilde{k}}^{\boldsymbol{\mu}}\|_2 \leq a\lambda_1, \\ 0, & \|\boldsymbol{\mu} - \widetilde{\boldsymbol{\xi}}_{\widetilde{k}}^{\boldsymbol{\mu}}\|_2 > a\lambda_1. \end{cases} \tag{A.11}$$

Let (A.11) equal to 0, we get the estimation equation:

$$0 = \boldsymbol{\mu} - \overline{\boldsymbol{z}}^{(0)} + \begin{cases} \frac{(\boldsymbol{\mu} - \widetilde{\boldsymbol{\xi}}_{\widetilde{k}}^{\boldsymbol{\mu}})\lambda_1}{\|\boldsymbol{\mu} - \widetilde{\boldsymbol{\xi}}_{\boldsymbol{\mu}}^{(\widetilde{k})}\|_2} - \frac{(\boldsymbol{\mu} - \widetilde{\boldsymbol{\xi}}_{\widetilde{k}}^{\boldsymbol{\mu}})}{a}, & \|\boldsymbol{\mu} - \widetilde{\boldsymbol{\xi}}_{\widetilde{k}}^{\boldsymbol{\mu}}\|_2 \leq a\lambda_1, \\ 0, & \|\boldsymbol{\mu} - \widetilde{\boldsymbol{\xi}}_{\widetilde{k}}^{\boldsymbol{\mu}}\|_2 > a\lambda_1, \end{cases}$$

when $\|\boldsymbol{\mu} - \widetilde{\boldsymbol{\xi}}_{\widetilde{k}}^{\boldsymbol{\mu}}\|_2 \leq a\lambda_1$,

$$(1 - \frac{1}{a} + \frac{\lambda_1}{\|\boldsymbol{\mu} - \widetilde{\boldsymbol{\xi}}_{\widetilde{k}}^{\boldsymbol{\mu}}\|_2})\boldsymbol{\mu} = \overline{\boldsymbol{z}}^{(0)} + (\frac{\lambda_1}{\|\boldsymbol{\mu} - \widetilde{\boldsymbol{\xi}}_{\widetilde{k}}^{\boldsymbol{\mu}}\|_2} - \frac{1}{a})\widetilde{\boldsymbol{\xi}}_{\widetilde{k}}^{\boldsymbol{\mu}},$$

after appropriate adjustments, we get

$$(1 - \frac{1}{a} + \frac{\lambda_1}{\|\boldsymbol{\mu} - \widetilde{\boldsymbol{\xi}}_{\widetilde{k}}^{\boldsymbol{\mu}}\|_2})\boldsymbol{\mu} = \overline{\boldsymbol{z}}^{(0)} + (1 - \frac{1}{a} + \frac{\lambda_1}{\|\boldsymbol{\mu} - \widetilde{\boldsymbol{\xi}}_{\widetilde{k}}^{\boldsymbol{\mu}}\|_2})\widetilde{\boldsymbol{\xi}}_{\widetilde{k}}^{\boldsymbol{\mu}} - \widetilde{\boldsymbol{\xi}}_{\widetilde{k}}^{\boldsymbol{\mu}},$$

and

$$(1 - \frac{1}{a} + \frac{\lambda_1}{\|\boldsymbol{\mu} - \widetilde{\boldsymbol{\xi}}_{\widetilde{k}}^{\boldsymbol{\mu}}\|_2})(\boldsymbol{\mu} - \widetilde{\boldsymbol{\xi}}_{\widetilde{k}}^{\boldsymbol{\mu}}) = \overline{\boldsymbol{z}}^{(0)} - \widetilde{\boldsymbol{\xi}}_{\widetilde{k}}^{\boldsymbol{\mu}},$$

we denote that

$$T \triangleq \left[ 1 - \frac{1}{a} + \frac{\lambda_1}{\|\boldsymbol{\mu} - \widetilde{\boldsymbol{\xi}}_{\widetilde{k}}^{\boldsymbol{\mu}}\|_2} \right],$$

by $\|\boldsymbol{\mu} - \widetilde{\boldsymbol{\xi}}_{\widetilde{k}}^{\boldsymbol{\mu}}\|_2 \leq a\lambda_1$, we know that $T > 1$, and we have

$$\|\boldsymbol{\mu} - \widetilde{\boldsymbol{\xi}}_{\widetilde{k}}^{\boldsymbol{\mu}}\|_2 = \frac{\|\overline{\boldsymbol{z}}^{(0)} - \widetilde{\boldsymbol{\xi}}_{\widetilde{k}}^{\boldsymbol{\mu}}\|_2 - \lambda_1}{1 - \frac{1}{a}}, \tag{A.12}$$

If there exists $\widehat{\boldsymbol{\mu}} \in \mathcal{O}_{\boldsymbol{\mu}}^{(\widetilde{k})c}$, $\widehat{\boldsymbol{\mu}} \neq \widetilde{\boldsymbol{\xi}}_{\widetilde{k}}^{\boldsymbol{\mu}}$, such that $\mathcal{Q}_{\boldsymbol{\mu}}^{(\widetilde{k})}$ is differentiable at $\widehat{\boldsymbol{\mu}}$, then combining $\|\widehat{\boldsymbol{\mu}} - \widetilde{\boldsymbol{\xi}}_{\widetilde{k}}^{\boldsymbol{\mu}}\|_2 > 0$, $a > 1$, and (A.12), it must hold that

$$\|\overline{\boldsymbol{z}}^{(0)} - \widetilde{\boldsymbol{\xi}}_{\widetilde{k}}^{\boldsymbol{\mu}}\|_2 \geq \lambda_1, \tag{A.13}$$

which is contradictory to (A.10). Therefore, we know that there is no $\widehat{\boldsymbol{\mu}} \in \mathcal{O}_{\boldsymbol{\mu}}^{(\widetilde{k})c}$ such that $\frac{\partial \mathcal{Q}_{\boldsymbol{\mu}}^{(\widetilde{k})}(\boldsymbol{\mu})}{\partial \boldsymbol{\mu}} \Big|_{\boldsymbol{\mu} = \widehat{\boldsymbol{\mu}}} = 0$. Fact 2 is proved. These conclude (ii) of Lemma S8. For (iii) of Lemma S8, the proof is similar to that of (i) of Lemma S8 and is omitted here.

Based on (i)(ii)(iii) we can get the conclusion that the $\widehat{\boldsymbol{\mu}}^{(\widetilde{k})}$ is the global unique minimizer of $\mathcal{Q}_{\boldsymbol{\mu}}^{(\widetilde{k})}(\boldsymbol{\mu})$ when $n_0 \to \infty$, where

$$\begin{aligned}
\widehat{\boldsymbol{\mu}}^{(\widetilde{k})} =& \overline{\boldsymbol{z}}^{(0)} \left[ \mathbb{I}(\mathcal{A}_{\boldsymbol{\mu}} \textit{ is empty}) + \mathbb{I}(\widehat{\boldsymbol{\Omega}}_{\widetilde{k}}^{\boldsymbol{\mu}} \subseteq \mathcal{A}_{\boldsymbol{\mu}}^c) \mathbb{I}(\mathcal{A}_{\boldsymbol{\mu}} \textit{ is } \text{non-empty}) \right] \\
&+ \widetilde{\boldsymbol{\xi}}_{\widetilde{k}}^{\boldsymbol{\mu}} \left[ \mathbb{I}(\widehat{\boldsymbol{\Omega}}_{\widetilde{k}}^{\boldsymbol{\mu}} = \mathcal{A}_{\boldsymbol{\mu}}) \mathbb{I}(\mathcal{A}_{\boldsymbol{\mu}} \text{ is non-empty}) \right]
\end{aligned}$$

## C.6 Proof of Lemma S9

By the equivalent definition of eigenvalues, we know that

$$\begin{aligned}
\Psi_{\max}(\boldsymbol{S} + \boldsymbol{\Sigma}) &= \max_{\|\boldsymbol{u}\|_2 = 1} \boldsymbol{u}^\top (\boldsymbol{S} + \boldsymbol{\Sigma}) \boldsymbol{u} \leq \max_{\|\boldsymbol{u}\|_2 = 1} \boldsymbol{u}^\top \boldsymbol{S} \boldsymbol{u} + \max_{\|\boldsymbol{u}'\|_2 = 1} \boldsymbol{u}'^\top \boldsymbol{\Sigma} \boldsymbol{u}' \\
&\leq \Psi_{\max}(\boldsymbol{S}) + \Psi_{\max}(\boldsymbol{\Sigma}),
\end{aligned}$$

and

$$
\begin{aligned}
\Psi_{\min}(\boldsymbol{S}+\boldsymbol{\Sigma}) &= \min_{\|\boldsymbol{u}\|_2=1} \boldsymbol{u}^\top (\boldsymbol{S}+\boldsymbol{\Sigma})\, \boldsymbol{u} \geq \min_{\|\boldsymbol{u}\|_2=1} \boldsymbol{u}^\top \boldsymbol{S}\boldsymbol{u} + \min_{\|\boldsymbol{u}'\|_2=1} \boldsymbol{u}'^\top \boldsymbol{\Sigma}\boldsymbol{u}' \\
&\geq \Psi_{\min}(\boldsymbol{S}) + \Psi_{\min}(\boldsymbol{\Sigma}).
\end{aligned}
$$

## C.7 Proof of Lemma S11

Let $\boldsymbol{\mu} = \mathbb{E}(\boldsymbol{z}_i)$, $\boldsymbol{\Sigma} = \mathrm{Cov}(\boldsymbol{z}_i)$, $\bar{\boldsymbol{z}} = \frac{1}{n}\sum_{i=1}^n \boldsymbol{z}_i$, and $\boldsymbol{S}_n = \frac{1}{n}\sum_{i=1}^n (\boldsymbol{z}_i - \bar{\boldsymbol{z}})(\boldsymbol{z}_i - \bar{\boldsymbol{z}})^\top$. Then $\boldsymbol{S}_n - \boldsymbol{\Sigma} = \{\frac{1}{n}\sum_{i=1}^n (\boldsymbol{z}_i - \boldsymbol{\mu})(\boldsymbol{z}_i - \boldsymbol{\mu})^\top - \boldsymbol{\Sigma}\} - (\bar{\boldsymbol{z}} - \boldsymbol{\mu})(\bar{\boldsymbol{z}} - \boldsymbol{\mu})^\top$. Hence, $\|\boldsymbol{S}_n - \boldsymbol{\Sigma}\|_2 \leq \|\frac{1}{n}\sum_{i=1}^n (\boldsymbol{z}_i - \boldsymbol{\mu})(\boldsymbol{z}_i - \boldsymbol{\mu})^\top - \boldsymbol{\Sigma}\|_2 + \|(\bar{\boldsymbol{z}} - \boldsymbol{\mu})(\bar{\boldsymbol{z}} - \boldsymbol{\mu})^\top\|_2$. For any $\eta > 0$, by the union bound, we have

$$
\begin{aligned}
\Pr\big(\|\boldsymbol{S}_n - \boldsymbol{\Sigma}\|_2 \geq \eta\big) &\leq \Pr\left( \left\| \frac{1}{n}\sum_{i=1}^n (\boldsymbol{z}_i - \boldsymbol{\mu})(\boldsymbol{z}_i - \boldsymbol{\mu})^\top - \boldsymbol{\Sigma} \right\|_2 \geq \frac{\eta}{2} \right) \\
&\quad + \Pr\left( \|(\bar{\boldsymbol{z}} - \boldsymbol{\mu})(\bar{\boldsymbol{z}} - \boldsymbol{\mu})^\top\|_2 \geq \frac{\eta}{2} \right).
\end{aligned}
$$

We next control the two terms on the right-hand side separately. First, let $\boldsymbol{x}_i = \boldsymbol{z}_i - \boldsymbol{\mu}$, then $\mathbb{E}(\boldsymbol{x}_i) = \boldsymbol{0}$. Moreover, since $\|\boldsymbol{z}_i\|_\infty < c$ and $\|\boldsymbol{\mu}\|_\infty \leq \mathbb{E}\|\boldsymbol{z}_i\|_\infty < c$, we have $\|\boldsymbol{x}_i\|_2 \leq \|\boldsymbol{z}_i\|_2 + \|\boldsymbol{\mu}\|_2 \leq \sqrt{q}\|\boldsymbol{z}_i\|_\infty + \sqrt{q}\|\boldsymbol{\mu}\|_\infty < 2c\sqrt{q}$ almost surely. Therefore, taking $b = 4c^2q$ in Lemma S3, we obtain

$$
\Pr\left( \left\| \frac{1}{n}\sum_{i=1}^n (\boldsymbol{z}_i - \boldsymbol{\mu})(\boldsymbol{z}_i - \boldsymbol{\mu})^\top - \boldsymbol{\Sigma} \right\|_2 \geq \frac{\eta}{2} \right) \leq 2q \exp\left( -\frac{n\eta^2}{32c^2q\,(\|\boldsymbol{\Sigma}\|_2 + \eta/2)} \right).
$$

Second, note that $\|(\bar{\boldsymbol{z}} - \boldsymbol{\mu})(\bar{\boldsymbol{z}} - \boldsymbol{\mu})^\top\|_2 = \|\bar{\boldsymbol{z}} - \boldsymbol{\mu}\|_2^2$. Hence, by Lemma S2 and taking the threshold $\sqrt{\eta/2}$, we have

$$
\begin{aligned}
\Pr\left( \|(\bar{\boldsymbol{z}} - \boldsymbol{\mu})(\bar{\boldsymbol{z}} - \boldsymbol{\mu})^\top\|_2 \geq \frac{\eta}{2} \right) &= \Pr\left( \|\bar{\boldsymbol{z}} - \boldsymbol{\mu}\|_2 \geq \sqrt{\frac{\eta}{2}} \right) \\
&\leq 2\exp\left\{ -\frac{n\eta}{4\left( qc' + \frac{2c\sqrt{q\eta/2}}{3} \right)} \right\} \\
&\leq 2\exp\left( -C_1\frac{n}{q} \right),
\end{aligned}
$$

where $C_1 > 0$ is a constant depending only on $c, c'$ and $\eta$. Therefore,

$$\Pr\bigl(\|\boldsymbol{S}_n - \boldsymbol{\Sigma}\|_2 \geq \eta\bigr) \leq 2q \exp\left(-\frac{n\eta^2}{32c^2 q\left(\|\boldsymbol{\Sigma}\|_2 + \eta/2\right)}\right) + 2\exp\left(-C_1\frac{n}{q}\right).$$

Since $q \log q = o(n)$, we have $q = o(n)$, and thus the right-hand side converges to 0. Therefore, for any fixed $\eta > 0$, $\|\boldsymbol{S}_n - \boldsymbol{\Sigma}\|_2 = o_p(1)$. We next give the lower and upper bounds for the eigenvalues of the sample covariance matrix. By the condition $1/c' < \Psi(\boldsymbol{\Sigma}) < c'$, $\Psi_{\min}(\boldsymbol{\Sigma})$ and $\Psi_{\max}(\boldsymbol{\Sigma})$ have a positive lower bound and a finite upper bound, respectively. Let $\eta_1 = \frac{\Psi_{\min}(\boldsymbol{\Sigma})}{2}$ and $\eta_2 = \frac{\Psi_{\max}(\boldsymbol{\Sigma})}{2}$. From the conclusion above, we have $\Pr\bigl(\|\boldsymbol{S}_n - \boldsymbol{\Sigma}\|_2 \leq \eta_1\bigr) \to 1$ and $\Pr\bigl(\|\boldsymbol{S}_n - \boldsymbol{\Sigma}\|_2 \leq \eta_2\bigr) \to 1$. Then, by Lemma S9, as $n \to \infty$, with probability tending to 1,

$$\Psi_{\min}(\boldsymbol{S}_n) \geq \Psi_{\min}(\boldsymbol{\Sigma}) - \|\boldsymbol{S}_n - \boldsymbol{\Sigma}\|_2 \geq \frac{\Psi_{\min}(\boldsymbol{\Sigma})}{2},$$

and

$$\Psi_{\max}(\boldsymbol{S}_n) \leq \Psi_{\max}(\boldsymbol{\Sigma}) + \|\boldsymbol{S}_n - \boldsymbol{\Sigma}\|_2 \leq \frac{3\Psi_{\max}(\boldsymbol{\Sigma})}{2}.$$

Therefore, there exist two constants $t_1 > t_2 > 0$ such that

$$\Pr\left(t_1 > \Psi(\boldsymbol{S}_n) > t_2\right) \to 1.$$

This completes the proof of Lemma S11.

## C.8 Proof of Lemma S12

We first derive the first-order derivative of $l_{\boldsymbol{\Sigma}}^{(\widetilde{k})}(\boldsymbol{\Sigma})$,

$$
\begin{aligned}
\mathrm{d} l_{\boldsymbol{\Sigma}}^{(\widetilde{k})} &= \mathrm{d}\left(\frac{1}{2}\|\boldsymbol{\Sigma} - \boldsymbol{S}^{(0)}\|_{\mathrm{F}}^2\right) = \mathrm{d}\left(\frac{1}{2}\mathrm{tr}\left((\boldsymbol{\Sigma} - \boldsymbol{S}^{(0)})(\boldsymbol{\Sigma} - \boldsymbol{S}^{(0)})\right)\right) \\
&= \frac{1}{2}\mathrm{tr}\left(\left(2(\boldsymbol{\Sigma} - \boldsymbol{S}^{(0)})\mathrm{d}\boldsymbol{\Sigma}\right)\right) \\
&= \mathrm{tr}\left((\boldsymbol{\Sigma} - \boldsymbol{S}^{(0)})\mathrm{d}\boldsymbol{\Sigma}\right),
\end{aligned}
$$

thus $\partial l_{\boldsymbol{\Sigma}}^{(\widetilde{k})}(\boldsymbol{\Sigma}) = \boldsymbol{\Sigma} - \boldsymbol{S}^{(0)}$, and $\partial l_{\boldsymbol{\Sigma}}^{(\widetilde{k})}/\partial\boldsymbol{\Sigma}\partial\boldsymbol{\Sigma} = \boldsymbol{I}_{q^2 \times q^2}$, thus $\boldsymbol{S}^{(0)}$ is the global unique minimizer of $l_{\boldsymbol{\Sigma}}^{(\widetilde{k})}(\boldsymbol{\Sigma})$.

## C.9 Proof of Lemma S13

When $n_0 \lesssim n_{\mathcal{B}}$ and $n_0 \to \infty$, we have $\min\{n_k\}_{k=0}^{K} \to \infty$, by Lemma S7, if $\mathcal{A}_{\boldsymbol{\Sigma}}$ is non-empty, $\Pr(\mathcal{A}_{\boldsymbol{\Sigma}} = \widehat{\boldsymbol{\Omega}}_{\widetilde{k}}^{\boldsymbol{\Sigma}} \textit{ for some } 1 \le \widetilde{k} \le \widetilde{K}_2) \to 1$, and for any $1 \le \widetilde{k} \le \widetilde{K}_2$, $\Pr(\widehat{\boldsymbol{\Omega}}_{\widetilde{k}}^{\boldsymbol{\Sigma}} \subseteq \mathcal{A}_{\boldsymbol{\Sigma}}^{c} \text{ or } \widehat{\boldsymbol{\Omega}}_{\widetilde{k}}^{\boldsymbol{\Sigma}} = \mathcal{A}_{\boldsymbol{\Sigma}}) \to 1$. To prove $\widehat{\boldsymbol{\Sigma}}^{(\widetilde{k})}$ defined in Lemma S13 is the global unique minimizer of $\mathcal{Q}_{\boldsymbol{\Sigma}}^{(\widetilde{k})}(\boldsymbol{\Sigma})$, We also consider three steps (i) As $\mathcal{A}_{\boldsymbol{\Sigma}}$ is empty, $\forall\ r > 0$, $\boldsymbol{U} \in \mathbb{R}^{q \times q}$, $\|\boldsymbol{U}\|_{\mathrm{F}} = 1$, we have $\mathcal{Q}_{\boldsymbol{\Sigma}}^{(\widetilde{k})}(\boldsymbol{S}^{(0)} + \boldsymbol{U}r) > \mathcal{Q}_{\boldsymbol{\Sigma}}^{(\widetilde{k})}(\boldsymbol{S}^{(0)})$. (ii) As $\mathcal{A}_{\boldsymbol{\Sigma}}$ is non-empty and $\widehat{\boldsymbol{\Omega}}_{\widetilde{k}}^{\boldsymbol{\Sigma}} = \mathcal{A}_{\boldsymbol{\Sigma}}$, $\forall\ r > 0$ and $\boldsymbol{U} \in \mathbb{R}^{q \times q}$, $\|\boldsymbol{U}\|_{\mathrm{F}} = 1$, we have $\mathcal{Q}_{\boldsymbol{\Sigma}}^{(\widetilde{k})}(\widetilde{\boldsymbol{\xi}}_{\widetilde{k}}^{\boldsymbol{\Sigma}} + \boldsymbol{U}r) > \mathcal{Q}_{\boldsymbol{\Sigma}}^{(\widetilde{k})}(\widetilde{\boldsymbol{\xi}}_{\widetilde{k}}^{\boldsymbol{\Sigma}})$. (iii) As $\mathcal{A}_{\boldsymbol{\Sigma}}$ is non-empty and $\widehat{\boldsymbol{\Omega}}_{\widetilde{k}}^{\boldsymbol{\Sigma}} \subseteq \mathcal{A}_{\boldsymbol{\Sigma}}^{c}$, $\forall\ r > 0$ and $\boldsymbol{U} \in \mathbb{R}^{q \times q}$, $\|\boldsymbol{U}\|_{\mathrm{F}} = 1$, we have $\mathcal{Q}_{\boldsymbol{\Sigma}}^{(\widetilde{k})}(\boldsymbol{S}^{(0)} + \boldsymbol{u}r) > \mathcal{Q}_{\boldsymbol{\Sigma}}^{(\widetilde{k})}(\boldsymbol{S}^{(0)})$.

For (i), we consider $r \le \|\boldsymbol{S}^{(0)} - \widetilde{\boldsymbol{\xi}}_{\widetilde{k}}^{\boldsymbol{\Sigma}}\|_{\mathrm{F}} - a\lambda_2$ firstly, where $a$ is the constant in MCP (Minimax Concave Penalty, [8]). Expanding the goal, we get

$$
\begin{aligned}
\mathcal{Q}_{\boldsymbol{\Sigma}}^{(\widetilde{k})}(\boldsymbol{S}^{(0)} + \boldsymbol{U}r) - \mathcal{Q}_{\boldsymbol{\Sigma}}^{(\widetilde{k})}(\boldsymbol{S}^{(0)}) &= l_{\boldsymbol{\Sigma}}^{(\widetilde{k})}(\boldsymbol{S}^{(0)} + \boldsymbol{U}r) - l_{\boldsymbol{\Sigma}}^{(\widetilde{k})}(\boldsymbol{S}^{(0)}) + p_{\boldsymbol{\Sigma}}^{(\widetilde{k})}(\boldsymbol{S}^{(0)} + \boldsymbol{U}r) - p_{\boldsymbol{\mu}}^{(\widetilde{k})}(\boldsymbol{S}^{(0)}) \\
&\triangleq \Gamma_1^{(\widetilde{k})} + \Gamma_2^{(\widetilde{k})}.
\end{aligned}
$$

Denote $\widetilde{\boldsymbol{\xi}}_{\widetilde{k}}^{\boldsymbol{\Sigma}\star} = \sum_{i=1}^{|\widehat{\boldsymbol{\Omega}}_{\widetilde{k}}^{\boldsymbol{\Sigma}}|} \boldsymbol{\Sigma}^{(\widehat{\boldsymbol{\Omega}}_{\widetilde{k}}^{\boldsymbol{\Sigma}}[i])\star} n_{\widehat{\boldsymbol{\Omega}}_{\widetilde{k}}^{\boldsymbol{\Sigma}}[i]} \big/ \sum_{i=1}^{|\widehat{\boldsymbol{\Omega}}_{\widetilde{k}}^{\boldsymbol{\Sigma}}|} n_{\widehat{\boldsymbol{\Omega}}_{\widetilde{k}}^{\boldsymbol{\Sigma}}[i]}$, $h^{(\widetilde{k})} \triangleq \|\widetilde{\boldsymbol{\xi}}_{\widetilde{k}}^{\boldsymbol{\Sigma}\star} - \boldsymbol{\Sigma}^{(0)\star}\|_{\mathrm{F}}$, $\widetilde{k} = \widetilde{1}, \ldots, \widetilde{K}_2$, due to $\mathcal{A}_{\boldsymbol{\Sigma}}$ is empty, by Condition 1, we know that $h^{(\widetilde{k})} \gg \phi_{n_0}^{\boldsymbol{\Sigma}}$. By Lemma S4, we know

that $\|\boldsymbol{S}^{(0)} - \boldsymbol{\Sigma}^{(0)\star}\|_2 = O_p(\sqrt{\frac{q \log q}{n_0}})$, then we know $\|\boldsymbol{S}^{(0)} - \boldsymbol{\Sigma}^{(0)\star}\|_{\mathrm{F}} = O_p(\sqrt{\frac{q^2 \log q}{n_0}})$, that is $\|\boldsymbol{S}^{(0)} - \boldsymbol{\Sigma}^{(0)\star}\|_{\mathrm{F}} \leq c_{\phi_{n_0}^{\boldsymbol{\Sigma}}} \phi_{n_0}^{\boldsymbol{\Sigma}}$, as $n_0 \to \infty$. And we also have

$$
\begin{aligned}
\|\widetilde{\boldsymbol{\xi}}_{\widetilde{k}}^{\boldsymbol{\Sigma}} - \widetilde{\boldsymbol{\xi}}_{\widetilde{k}}^{\boldsymbol{\Sigma}\star}\|_{\mathrm{F}} &= \left\| \frac{\sum_{i=1}^{|\widehat{\boldsymbol{\Omega}}_{\widetilde{k}}^{\boldsymbol{\Sigma}}|} \left[ \boldsymbol{S}^{(\widehat{\boldsymbol{\Omega}}_{\widetilde{k}}^{\boldsymbol{\Sigma}}[i])} - \boldsymbol{\Sigma}^{(\widehat{\boldsymbol{\Omega}}_{\widetilde{k}}^{\boldsymbol{\Sigma}}[i])\star} \right] n_{\widehat{\boldsymbol{\Omega}}_{\widetilde{k}}^{\boldsymbol{\Sigma}}[i]}}{\sum_{i=1}^{|\widehat{\boldsymbol{\Omega}}_{\widetilde{k}}^{\boldsymbol{\Sigma}}|} n_{\widehat{\boldsymbol{\Omega}}_{\widetilde{k}}^{\boldsymbol{\Sigma}}[i]}} \right\|_{\mathrm{F}} \\
&\leq \sum_{i=1}^{|\widehat{\boldsymbol{\Omega}}_{\widetilde{k}}^{\boldsymbol{\Sigma}}|} \frac{n_{\widehat{\boldsymbol{\Omega}}_{\widetilde{k}}^{\boldsymbol{\Sigma}}[i]}}{\sum_{i=1}^{|\widehat{\boldsymbol{\Omega}}_{\widetilde{k}}^{\boldsymbol{\Sigma}}|} n_{\widehat{\boldsymbol{\Omega}}_{\widetilde{k}}^{\boldsymbol{\Sigma}}[i]}} \|\boldsymbol{S}^{(\widehat{\boldsymbol{\Omega}}_{\widetilde{k}}^{\boldsymbol{\Sigma}}[i])} - \boldsymbol{\Sigma}^{(\widehat{\boldsymbol{\Omega}}_{\widetilde{k}}^{\boldsymbol{\Sigma}}[i])\star}\|_{\mathrm{F}} \\
&= O_p \left( \sum_{i=1}^{|\widehat{\boldsymbol{\Omega}}_{\widetilde{k}}^{\boldsymbol{\Sigma}}|} \frac{n_{\widehat{\boldsymbol{\Omega}}_{\widetilde{k}}^{\boldsymbol{\Sigma}}[i]}}{\sum_{i=1}^{|\widehat{\boldsymbol{\Omega}}_{\widetilde{k}}^{\boldsymbol{\Sigma}}|} n_{\widehat{\boldsymbol{\Omega}}_{\widetilde{k}}^{\boldsymbol{\Sigma}}[i]}} \sqrt{\frac{q^2 \log q}{n_{\widehat{\boldsymbol{\Omega}}_{\widetilde{k}}^{\boldsymbol{\Sigma}}[i]}}} \right) \\
&\leq O_p \left( \sqrt{\frac{|\widehat{\boldsymbol{\Omega}}_{\widetilde{k}}^{\boldsymbol{\Sigma}}| q^2 \log q}{\sum_{i=1}^{|\widehat{\boldsymbol{\Omega}}_{\widetilde{k}}^{\boldsymbol{\Sigma}}|} n_{\widehat{\boldsymbol{\Omega}}_{\widetilde{k}}^{\boldsymbol{\Sigma}}[i]}}} \right) = O_p \left( \sqrt{\frac{q^2 \log q}{n_{\mathcal{B}}}} \right) = O_p(\phi_n^{\boldsymbol{\Sigma}}),
\end{aligned}
\tag{A.14}
$$

Then by $n_0 \lesssim n_{\mathcal{B}}$, we have $\phi_n^{\boldsymbol{\Sigma}} = \sqrt{\frac{q^2 \log q}{n_{\mathcal{B}}}} \lesssim \phi_{n_0}^{\boldsymbol{\Sigma}} = \sqrt{\frac{q^2 \log q}{n_0}}$, that is $\phi_n^{\boldsymbol{\Sigma}} \leq c_\phi \phi_{n_0}^{\boldsymbol{\Sigma}}$. Thus $\|\widetilde{\boldsymbol{\xi}}_{\widetilde{k}}^{\boldsymbol{\Sigma}} - \widetilde{\boldsymbol{\Sigma}}_{\widetilde{k}}^{\boldsymbol{\Sigma}\star}\|_{\mathrm{F}} \leq c_{\phi_n^{\boldsymbol{\Sigma}}} \phi_n^{\boldsymbol{\Sigma}} \leq c_{\phi_n^{\boldsymbol{\Sigma}}} c_\phi \phi_{n_0}^{\boldsymbol{\Sigma}}$ as $n_0 \to \infty$. Then combine with $h^{(\widetilde{k})} \gg \phi_{n_0}^{\boldsymbol{\Sigma}}$, $\|\widetilde{\boldsymbol{\xi}}_{\widetilde{k}}^{\boldsymbol{\Sigma}} - \widetilde{\boldsymbol{\xi}}_{\widetilde{k}}^{\boldsymbol{\Sigma}\star}\|_{\mathrm{F}} \leq c_{\phi_n^{\boldsymbol{\Sigma}}} c_\phi \phi_{n_0}^{\boldsymbol{\Sigma}}$, and $\|\boldsymbol{S}^{(0)} - \boldsymbol{\Sigma}^{(0)\star}\|_{\mathrm{F}} \leq c_{\phi_{n_0}^{\boldsymbol{\Sigma}}} \phi_{n_0}^{\boldsymbol{\Sigma}}$, we have

$$
\|\boldsymbol{S}^{(0)} - \widetilde{\boldsymbol{\xi}}_{\widetilde{k}}^{\boldsymbol{\Sigma}}\|_{\mathrm{F}} \geq h^{(\widetilde{k})} - c_{\phi_n^{\boldsymbol{\Sigma}}} c_\phi \phi_{n_0}^{\boldsymbol{\Sigma}} - c_{\phi_{n_0}^{\boldsymbol{\Sigma}}} \phi_{n_0}^{\boldsymbol{\Sigma}} \gg \phi_{n_0}^{\boldsymbol{\Sigma}},
$$

so $\|\boldsymbol{S}^{(0)} - \widetilde{\boldsymbol{\xi}}_{\widetilde{k}}^{\boldsymbol{\Sigma}}\|_{\mathrm{F}} > a C_{\lambda_2} \phi_{n_0}^{\boldsymbol{\Sigma}} = a\lambda_2$. Note that as $r \leq \|\boldsymbol{S}^{(0)} - \widetilde{\boldsymbol{\xi}}_{\widetilde{k}}^{\boldsymbol{\Sigma}}\|_{\mathrm{F}} - a\lambda_2$, we have

$$
\|\boldsymbol{S}^{(0)} + \boldsymbol{U}r - \widetilde{\boldsymbol{\xi}}_{\widetilde{k}}^{\boldsymbol{\Sigma}}\|_{\mathrm{F}} \geq \|\boldsymbol{S}^{(0)} - \widetilde{\boldsymbol{\xi}}_{\widetilde{k}}^{\boldsymbol{\Sigma}}\|_{\mathrm{F}} - r \geq a\lambda_2,
$$

then by the MCP, $p_{\boldsymbol{\Sigma}}^{(\widetilde{k})}(\boldsymbol{S}^{(0)} + \boldsymbol{U}r) = p_{\boldsymbol{\Sigma}}^{(\widetilde{k})}(\boldsymbol{S}^{(0)})$, thus

$$
\Gamma_2^{(\widetilde{k})} = p_{\boldsymbol{\Sigma}}^{(\widetilde{k})}(\boldsymbol{S}^{(0)} + \boldsymbol{U}r) - p_{\boldsymbol{\Sigma}}^{(\widetilde{k})}(\boldsymbol{S}^{(0)}) = 0.
$$

By Lemma S12, thanks to $\boldsymbol{S}^{(0)}$ is the global minimum of $l_{\boldsymbol{\Sigma}}^{(\widetilde{k})}(\boldsymbol{\Sigma})$, we know that $l_{\boldsymbol{\Sigma}}^{(\widetilde{k})}(\boldsymbol{S}^{(0)} + \boldsymbol{U}r) > l_{\boldsymbol{\Sigma}}^{(\widetilde{k})}(\boldsymbol{S}^{(0)})$, so $\Gamma_1^{(\widetilde{k})} > 0$, and $\mathcal{Q}_{\boldsymbol{\Sigma}}^{(\widetilde{k})}(\boldsymbol{S}^{(0)} + \boldsymbol{U}r) - \mathcal{Q}_{\boldsymbol{\Sigma}}^{(\widetilde{k})}(\boldsymbol{S}^{(0)}) = \Gamma_1^{(\widetilde{k})} + \Gamma_2^{(\widetilde{k})} > 0$. Next, we consider $r > \|\boldsymbol{S}^{(0)} - \widetilde{\boldsymbol{\xi}}_{\widetilde{k}}^{\boldsymbol{\Sigma}}\|_{\mathrm{F}} - a\lambda_1$. Similarly, we consider $\Gamma_1^{(\widetilde{k})}$ and $\Gamma_2^{(\widetilde{k})}$, we denote that

$$\mathrm{U}^{(\widetilde{k})}(\boldsymbol{\Sigma}) = \frac{\partial l_{\boldsymbol{\Sigma}}^{(\widetilde{k})}(\boldsymbol{\Sigma})}{\partial \boldsymbol{\Sigma}} = \boldsymbol{\Sigma} - \boldsymbol{S}^{(0)}, \tag{A.15}$$

using Taylor expansion, we have

$$\begin{aligned}
\Gamma_1^{(\widetilde{k})} &= l_{\boldsymbol{\Sigma}}^{(\widetilde{k})}(\boldsymbol{S}^{(0)} + \boldsymbol{U}r) - l_{\boldsymbol{\Sigma}}^{(\widetilde{k})}(\boldsymbol{S}^{(0)}) \\
&= \mathrm{tr}\left( \left. \frac{\partial l_{\boldsymbol{\Sigma}}^{(\widetilde{k})}(\boldsymbol{\Sigma})}{\partial \boldsymbol{\Sigma}^{\top}} \right|_{\boldsymbol{\Sigma} = \boldsymbol{S}^{(0)}} (\boldsymbol{U}r)^{\top} \right) + \mathrm{vec}\left(\boldsymbol{U}r\right)^{\top} \nabla^2 l_{\boldsymbol{\Sigma}}^{(\widetilde{k})}(\breve{\boldsymbol{\Sigma}}) \mathrm{vec}\left(\boldsymbol{U}r\right) \\
&= \mathrm{tr}\left( (\boldsymbol{S}^{(0)} - \boldsymbol{S}^{(0)})^{\top} (\boldsymbol{U}r)^{\top} \right) + r^2 \mathrm{vec}(\boldsymbol{U})^{\top} \boldsymbol{I}_{q^2 \times q^2} \mathrm{vec}(\boldsymbol{U}) = r^2,
\end{aligned} \tag{A.16}$$

where $\breve{\boldsymbol{\Sigma}}$ is a vector between $\boldsymbol{S}^{(0)} + \boldsymbol{U}r$ and $\boldsymbol{S}^{(0)}$, that is, $\breve{\boldsymbol{\Sigma}} = \boldsymbol{S}^{(0)} + \boldsymbol{U}rt$, where $t \in (0, 1)$ is a constant. Due to $r > \|\boldsymbol{S}^{(0)} - \widetilde{\boldsymbol{\xi}}_{\widetilde{k}}^{\boldsymbol{\Sigma}}\|_2 - a\lambda_2 \geq \|\boldsymbol{S}^{(0)\star} - \widetilde{\boldsymbol{\xi}}_{\widetilde{k}}^{\boldsymbol{\Sigma}\star}\|_2 - \|\widetilde{\boldsymbol{\Sigma}}_{\widetilde{k}}^{\boldsymbol{\Sigma}} - \widetilde{\boldsymbol{\xi}}_{\widetilde{k}}^{\boldsymbol{\Sigma}\star}\|_2 - \|\boldsymbol{S}^{(0)} - \boldsymbol{\Sigma}^{(0)\star}\|_2 - a\lambda_2 \geq h^{(\widetilde{k})} - c_{\phi_n^{\boldsymbol{\Sigma}}} c_{\phi} \phi_{n_0}^{\boldsymbol{\Sigma}} - c_{\phi_{n_0}^{\boldsymbol{\Sigma}}} \phi_{n_0}^{\boldsymbol{\Sigma}} - aC_{\lambda_2} \phi_{n_0}^{\boldsymbol{\Sigma}} \gg \phi_{n_0}^{\boldsymbol{\Sigma}}$, so we have $\Gamma_1^{(\widetilde{k})} \gg t\phi_{n_0}^{\boldsymbol{\Sigma}2}$. Next, we consider $\Gamma_2^{(\widetilde{k})}$, by $\|\boldsymbol{S}^{(0)} - \widetilde{\boldsymbol{\xi}}_{\widetilde{k}}^{\boldsymbol{\Sigma}}\|_2 \gg a\lambda_2$ and the MCP, we have $\Gamma_2^{\widetilde{k}} = p_{\boldsymbol{\Sigma}}^{(\widetilde{k})}(\boldsymbol{S}^{(0)} + \boldsymbol{U}r) - p_{\boldsymbol{\Sigma}}^{(\widetilde{k})}(\boldsymbol{S}^{(0)}) \geq -p_{\boldsymbol{\mu}}^{(\widetilde{k})}(\boldsymbol{S}^{(0)}) = -\frac{a\lambda_2^2}{2}$. Then we know that $\Gamma_2^{(\widetilde{k})} = O_p(\phi_{n_0}^{\boldsymbol{\Sigma}2})$, combining with $\Gamma_1^{(\widetilde{k})} \gg \phi_{n_0}^{\boldsymbol{\Sigma}}$, we have $\mathcal{Q}_{\boldsymbol{\Sigma}}^{(\widetilde{k})}(\boldsymbol{S}^{(0)} + \boldsymbol{U}r) - \mathcal{Q}_{\boldsymbol{\Sigma}}^{(\widetilde{k})}(\boldsymbol{S}^{(0)}) = \Gamma_1^{(\widetilde{k})} + \Gamma_2^{(\widetilde{k})} > 0$. Therefore, as $\mathcal{A}_{\boldsymbol{\Sigma}}$ is non-empty, for $\boldsymbol{U} \in \mathbb{R}^{q \times q}$, $\|\boldsymbol{U}\|_{\mathrm{F}} = 1$, and any $r > 0$, we have $\mathcal{Q}_{\boldsymbol{\Sigma}}^{(\widetilde{k})}(\boldsymbol{S}^{(0)} + \boldsymbol{U}r) - \mathcal{Q}_{\boldsymbol{\Sigma}}^{(\widetilde{k})}(\boldsymbol{S}^{(0)}) = \Gamma_1^{(\widetilde{k})} + \Gamma_2^{(\widetilde{k})} > 0$, thus (i) is proved.

For (ii), we first consider the case $a \leq 1$, for $\widehat{\boldsymbol{\Omega}}_{\widetilde{k}}^{\boldsymbol{\Sigma}} = \mathcal{A}_{\boldsymbol{\mu}}$, we expand the goal,

$$\mathcal{Q}_{\boldsymbol{\Sigma}}^{(\widetilde{k})}(\widetilde{\boldsymbol{\xi}}_{\widetilde{k}}^{\boldsymbol{\Sigma}} + \boldsymbol{U}r) - \mathcal{Q}_{\boldsymbol{\Sigma}}^{(\widetilde{k})}(\widetilde{\boldsymbol{\xi}}_{\widetilde{k}}^{\boldsymbol{\Sigma}}) = l_{\boldsymbol{\Sigma}}^{(\widetilde{k})}(\widetilde{\boldsymbol{\xi}}_{\widetilde{k}}^{\boldsymbol{\Sigma}} + \boldsymbol{U}r) - l_{\boldsymbol{\Sigma}}^{(\widetilde{k})}(\widetilde{\boldsymbol{\xi}}_{\widetilde{k}}^{\boldsymbol{\Sigma}}) + p_{\boldsymbol{\Sigma}}^{(\widetilde{k})}(\widetilde{\boldsymbol{\xi}}_{\widetilde{k}}^{\boldsymbol{\Sigma}}) - p_{\boldsymbol{\Sigma}}^{(\widetilde{k})}(\widetilde{\boldsymbol{\xi}}_{\widetilde{k}}^{\boldsymbol{\Sigma}}) \triangleq \Gamma_1^{(\widetilde{k})} + \Gamma_2^{(\widetilde{k})},$$

by the MCP, we know that

$$\Gamma_2^{(\widetilde{k})} = p_{\boldsymbol{\Sigma}}^{(\widetilde{k})}(\widetilde{\boldsymbol{\xi}}_{\widetilde{k}}^{\boldsymbol{\Sigma}} + \boldsymbol{U}r) - p_{\boldsymbol{\Sigma}}^{(\widetilde{k})}(\widetilde{\boldsymbol{\xi}}_{\widetilde{k}}^{\boldsymbol{\Sigma}}) = \begin{cases} \lambda_2 r - \frac{r^2}{2a}, & r \leq a\lambda_2, \\ \frac{a\lambda_2^2}{2}, & r > a\lambda_2. \end{cases} \tag{A.17}$$

Then we consider $\Gamma_1^{(\widetilde{k})}$,

$$\Gamma_1^{(\widetilde{k})} = l_{\boldsymbol{\Sigma}}^{(\widetilde{k})}(\widetilde{\boldsymbol{\xi}}_{\widetilde{k}}^{\boldsymbol{\Sigma}} + \boldsymbol{U}r) - l_{\boldsymbol{\Sigma}}^{(\widetilde{k})}(\widetilde{\boldsymbol{\xi}}_{\widetilde{k}}^{\boldsymbol{\Sigma}}) = \left. \frac{\partial l_{\boldsymbol{\Sigma}}^{(\widetilde{k})}(\boldsymbol{\Sigma})}{\partial \boldsymbol{\Sigma}^\top} \right|_{\boldsymbol{\Sigma} = \breve{\boldsymbol{\Sigma}}} \boldsymbol{U}r,$$

where $\breve{\boldsymbol{\Sigma}}$ is a vector between $\widetilde{\boldsymbol{\xi}}_{\widetilde{k}}^{\boldsymbol{\Sigma}} + \boldsymbol{U}r$ and $\widetilde{\boldsymbol{\xi}}_{\widetilde{k}}^{\boldsymbol{\Sigma}}$, that is, $\breve{\boldsymbol{\mu}} = \widetilde{\boldsymbol{\xi}}_{\widetilde{k}}^{\boldsymbol{\mu}} + \boldsymbol{U}rt$, where $t \in (0, 1)$ is a constant, and we denote that

$$\mathrm{U}^{(\widetilde{k})}(\boldsymbol{\Sigma}) = \frac{\partial l_{\boldsymbol{\Sigma}}^{(\widetilde{k})}(\boldsymbol{\Sigma})}{\partial \boldsymbol{\Sigma}},$$

then we need to control $\|\mathrm{U}^{(\widetilde{k})}(\breve{\boldsymbol{\Sigma}})\|_{\mathrm{F}}$, using Taylor expansion,

$$\begin{aligned}
\|\mathrm{U}^{(\widetilde{k})}(\breve{\boldsymbol{\Sigma}})\|_{\mathrm{F}} &= \|\mathrm{U}^{(\widetilde{k})}(\breve{\boldsymbol{\Sigma}}) - \mathrm{U}^{(\widetilde{k})}(\boldsymbol{S}^{(0)})\|_{\mathrm{F}} \\
&= \|\mathrm{U}^{(\widetilde{k})}(\widetilde{\boldsymbol{\xi}}_{\widetilde{k}}^{\boldsymbol{\Sigma}} + (rt)\boldsymbol{U}) - \mathrm{U}^{(\widetilde{k})}(\boldsymbol{S}^{(0)})\|_{\mathrm{F}} \\
&= \|\widetilde{\boldsymbol{\xi}}_{\widetilde{k}}^{\boldsymbol{\Sigma}} + (rt)\boldsymbol{U} - \boldsymbol{S}^{(0)}\|_{\mathrm{F}} \\
&\leq rt + \|\widetilde{\boldsymbol{\xi}}_{\widetilde{k}}^{\boldsymbol{\Sigma}} - \widetilde{\boldsymbol{\xi}}_{\widetilde{k}}^{\boldsymbol{\Sigma}\star}\|_{\mathrm{F}} + \|\widetilde{\boldsymbol{\xi}}_{\widetilde{k}}^{\boldsymbol{\Sigma}\star} - \boldsymbol{\Sigma}^{(0)\star}\|_{\mathrm{F}} + \|\boldsymbol{S}^{(0)} - \boldsymbol{\Sigma}^{(0)\star}\|_{\mathrm{F}} \\
&\leq rt + c_{\phi_n^{\boldsymbol{\Sigma}}} c_\phi \phi_{n_0}^{\boldsymbol{\Sigma}} + h^{(\widetilde{k})} + c_{\phi_{n_0}^{\boldsymbol{\Sigma}}} \phi_{n_0}^{\boldsymbol{\Sigma}} \\
&\leq rt + (c_{\phi_n^{\boldsymbol{\Sigma}}} c_\phi + c_h + c_{\phi_{n_0}^{\boldsymbol{\Sigma}}}) \phi_{n_0}^{\boldsymbol{\Sigma}},
\end{aligned} \tag{A.18}$$

then we have

$$\Gamma_1^{(\widetilde{k})} \geq -\{r^2 t + (c_{\phi_n^{\boldsymbol{\Sigma}}} c_\phi + c_h + c_{\phi_{n_0}^{\boldsymbol{\Sigma}}}) \phi_{n_0}^{\boldsymbol{\Sigma}} r\}, \tag{A.19}$$

by (A.18) and (A.19), we get

$$\Gamma_1^{(\widetilde{k})} + \Gamma_2^{(\widetilde{k})} \geq r\{\lambda_2 - \frac{r}{2a} - rt - (c_{\phi_n^{\boldsymbol{\Sigma}}} c_\phi + c_h + c_{\phi_{n_0}^{\boldsymbol{\Sigma}}})\phi_{n_0}^{\boldsymbol{\Sigma}}\},$$

we denote

$$\widetilde{\Gamma}^{(\widetilde{k})} = \{\lambda_2 - \frac{r}{2a} - rt - (c_{\phi_n^{\boldsymbol{\Sigma}}} c_\phi + c_h + c_{\phi_{n_0}^{\boldsymbol{\Sigma}}})\phi_{n_0}^{\boldsymbol{\Sigma}}\}.$$

Note that $\widetilde{\Gamma}^{(\widetilde{k})}$ is decreasing function about $r$, so when $r \leq \frac{a\lambda_2}{2}$,

$$\begin{aligned}
\widetilde{\Gamma}^{(\widetilde{k})} &\geq C_{\lambda_2}\phi_{n_0}^{\boldsymbol{\Sigma}} - \frac{C_{\lambda_2}}{4}\phi_{n_0}^{\boldsymbol{\Sigma}} - \frac{aC_{\lambda_2}t}{2}\phi_{n_0}^{\boldsymbol{\Sigma}} - (c_{\phi_n^{\boldsymbol{\Sigma}}} c_\phi + c_h + c_{\phi_{n_0}^{\boldsymbol{\Sigma}}})\phi_{n_0}^{\boldsymbol{\Sigma}} \\
&\geq \frac{C_{\lambda_2}(1 - at) - (2c_{\phi_n^{\boldsymbol{\Sigma}}} c_\phi + 2c_h + 2c_{\phi_{n_0}^{\boldsymbol{\Sigma}}})}{2}\phi_{n_0}^{\boldsymbol{\Sigma}},
\end{aligned}$$

due to $t \in (0, 1)$, as $a \leq 1$ and $C_{\lambda_2}$ is large enough to satisfy,

$$C_{\lambda_2} > \frac{(2c_{\phi_n^{\boldsymbol{\Sigma}}} c_\phi + 2c_h + 2c_{\phi_{n_0}^{\boldsymbol{\Sigma}}})}{(1 - at)}, \tag{A.20}$$

we have $\widetilde{\Gamma}^{(\widetilde{k})} > 0$ which means

$$\mathcal{Q}_{\boldsymbol{\Sigma}}^{(\widetilde{k})}(\widetilde{\boldsymbol{\xi}}_{\widetilde{k}}^{\boldsymbol{\Sigma}} + \boldsymbol{U}r) - \mathcal{Q}_{\boldsymbol{\Sigma}}^{(\widetilde{k})}(\widetilde{\boldsymbol{\xi}}_{\widetilde{k}}^{\boldsymbol{\Sigma}}) > 0.$$

As $a \leq 1$ and $r > \frac{a\lambda_2}{2}$, by the conclusion that $\|\boldsymbol{S}^{(0)} - \widetilde{\boldsymbol{\xi}}_{\widetilde{k}}^{\boldsymbol{\Sigma}}\|_{\mathrm{F}} \leq (c_{\phi_n^{\boldsymbol{\Sigma}}} c_\phi + c_h + c_{\phi_{n_0}^{\boldsymbol{\Sigma}}})\phi_{n_0}^{\boldsymbol{\Sigma}}$. If $C_{\lambda_2}$ is large enough to satisfy:

$$C_{\lambda_2} > \frac{(2c_{\phi_n^{\boldsymbol{\Sigma}}} c_\phi + 2c_h + 2c_{\phi_{n_0}^{\boldsymbol{\Sigma}}})}{a}, \tag{A.21}$$

then we have $\|\widetilde{\boldsymbol{\xi}}_{\widetilde{k}}^{\boldsymbol{\Sigma}} + \boldsymbol{U}r - \widetilde{\boldsymbol{\xi}}_{\widetilde{k}}^{\boldsymbol{\Sigma}}\|_2 = r > \frac{a\lambda_2}{2} = \frac{aC_{\lambda_2}\phi_{n_0}^{\boldsymbol{\Sigma}}}{2} \geq \|\boldsymbol{S}^{(0)} - \widetilde{\boldsymbol{\xi}}_{\widetilde{k}}^{\boldsymbol{\Sigma}}\|_{\mathrm{F}}$, so $p_{\boldsymbol{\Sigma}}^{(\widetilde{k})}(\widetilde{\boldsymbol{\xi}}_{\widetilde{k}}^{\boldsymbol{\Sigma}} + \boldsymbol{U}r) \geq p_{\boldsymbol{\Sigma}}^{(\widetilde{k})}(\boldsymbol{S}^{(0)})$, and $l_{\boldsymbol{\Sigma}}^{(\widetilde{k})}(\widetilde{\boldsymbol{\xi}}_{\widetilde{k}}^{\boldsymbol{\Sigma}} + \boldsymbol{U}r) > l_{\boldsymbol{\Sigma}}^{(\widetilde{k})}(\boldsymbol{S}^{(0)})$. So $\mathcal{Q}_{\boldsymbol{\Sigma}}^{(\widetilde{k})}(\widetilde{\boldsymbol{\xi}}_{\widetilde{k}}^{\boldsymbol{\Sigma}} + \boldsymbol{U}r) - \mathcal{Q}_{\boldsymbol{\Sigma}}^{(\widetilde{k})}(\boldsymbol{S}^{(0)})$. Due to $\frac{a\lambda_2}{2} = \frac{aC_{\lambda_2}\phi_{n_0}^{\boldsymbol{\Sigma}}}{2} \geq \|\boldsymbol{S}^{(0)} - \widetilde{\boldsymbol{\xi}}_{\widetilde{k}}^{\boldsymbol{\Sigma}}\|_{\mathrm{F}}$, by the previous steps we know for any $r \leq \frac{a\lambda_2}{2}$, $\mathcal{Q}_{\boldsymbol{\Sigma}}^{(\widetilde{\boldsymbol{k}})}(\widetilde{\boldsymbol{\xi}}_{\widetilde{k}}^{\boldsymbol{\Sigma}} + \boldsymbol{U}r) > \mathcal{Q}_{\boldsymbol{\Sigma}}^{(\widetilde{k})}(\widetilde{\boldsymbol{\xi}}_{\widetilde{k}}^{\boldsymbol{\Sigma}})$, so $\mathcal{Q}_{\boldsymbol{\Sigma}}^{(\widetilde{k})}(\boldsymbol{S}^{(0)}) > \mathcal{Q}_{\boldsymbol{\Sigma}}^{(\widetilde{k})}(\widetilde{\boldsymbol{\xi}}_{\widetilde{k}}^{\boldsymbol{\Sigma}})$, and $\mathcal{Q}_{\boldsymbol{\Sigma}}^{(\widetilde{k})}(\widetilde{\boldsymbol{\xi}}_{\widetilde{k}}^{\boldsymbol{\Sigma}} + \boldsymbol{U}r) > \mathcal{Q}_{\boldsymbol{\Sigma}}^{(\widetilde{k})}(\boldsymbol{S}^{(0)}) > \mathcal{Q}_{\boldsymbol{\Sigma}}^{(\widetilde{k})}(\widetilde{\boldsymbol{\xi}}_{\widetilde{k}}^{\boldsymbol{\Sigma}})$. From the

previous discussion, as $\mathcal{A}_{\boldsymbol{\mu}}$ is non-empty, for $\widehat{\boldsymbol{\Omega}}_{\widetilde{k}}^{\boldsymbol{\Sigma}} = \mathcal{A}_{\boldsymbol{\Sigma}}$, when $a \leq 1$ and $C_{\lambda_2}$ is large enough to satisfy $(A.20)(A.21)$, $\forall\ r > 0$, we have

$$\mathcal{Q}_{\boldsymbol{\Sigma}}^{(\widetilde{k})}(\widetilde{\boldsymbol{\xi}}_{\widetilde{k}}^{\boldsymbol{\Sigma}} + \boldsymbol{U}r) - \mathcal{Q}_{\boldsymbol{\Sigma}}^{(\widetilde{k})}(\widetilde{\boldsymbol{\xi}}_{\widetilde{k}}^{\boldsymbol{\Sigma}}) = \Gamma_1^{(\widetilde{k})} + \Gamma_2^{(\widetilde{k})} > 0.$$

Next, we consider the case $a > 1$ in (ii). Define $\mathcal{O}_{\boldsymbol{\Sigma}}^{(\widetilde{k})} = \{\boldsymbol{\Sigma} | \|\boldsymbol{\Sigma} - \widetilde{\boldsymbol{\xi}}_{\widetilde{k}}^{\boldsymbol{\Sigma}}\|_{\mathrm{F}} > a\lambda_2\}$ and $\mathcal{O}_{\boldsymbol{\Sigma}}^{(\widetilde{k})c} = \{\boldsymbol{\Sigma} | \|\boldsymbol{\Sigma} - \widetilde{\boldsymbol{\xi}}_{\widetilde{k}}^{\boldsymbol{\Sigma}}\|_{\mathrm{F}} \leq a\lambda_2\}$. We will show the following two facts to prove that $\widetilde{\boldsymbol{\xi}}_{\widetilde{k}}^{\boldsymbol{\Sigma}}$ is the global minimum of $\mathcal{Q}_{\boldsymbol{\Sigma}}^{(\widetilde{k})}$.

**Fact 3.** $\|\boldsymbol{S}^{(0)} - \widetilde{\boldsymbol{\xi}}_{\widetilde{k}}^{\boldsymbol{\Sigma}}\|_{\mathrm{F}} < a\lambda_2$*, so that* $\boldsymbol{S}^{(0)} \in \mathcal{O}_{\boldsymbol{\Sigma}}^{(\widetilde{k})c}$*, and* $\mathcal{Q}_{\boldsymbol{\Sigma}}^{(\widetilde{k})}(\boldsymbol{\Sigma}) > \mathcal{Q}_{\boldsymbol{\Sigma}}^{(\widetilde{k})}(\boldsymbol{S}^{(0)})$ *for any* $\boldsymbol{\Sigma} \in \mathcal{O}_{\boldsymbol{\Sigma}}^{(\widetilde{k})} \cup \partial\mathcal{O}_{\boldsymbol{\Sigma}}^{(\widetilde{k})c}$*, where* $\partial\mathcal{O}_{\boldsymbol{\Sigma}}^{(\widetilde{k})c} = \{\boldsymbol{\Sigma} | \|\boldsymbol{\Sigma} - \widetilde{\boldsymbol{\xi}}_{\widetilde{k}}^{\boldsymbol{\Sigma}}\|_{\mathrm{F}} = a\lambda_2\}$ *is the boundary of* $\mathcal{O}_{\boldsymbol{\Sigma}}^{(\widetilde{k})c}$.

**Fact 4.** *For any* $\widehat{\boldsymbol{\Sigma}} \in \mathcal{O}_{\boldsymbol{\Sigma}}^{(\widetilde{k})c}$ *(including* $\boldsymbol{S}^{(0)}$*), if* $\mathcal{Q}_{\boldsymbol{\Sigma}}^{(\widetilde{k})}$ *is differentiable at* $\widehat{\boldsymbol{\Sigma}}$*, then we have* $\frac{\partial \mathcal{Q}_{\boldsymbol{\Sigma}}^{(\widetilde{k})}(\boldsymbol{\Sigma})}{\partial \boldsymbol{\Sigma}}\Big|_{\boldsymbol{\Sigma}=\widehat{\boldsymbol{\Sigma}}} \neq 0$.

Based on Fact 3, the global minimum of $\mathcal{Q}_{\boldsymbol{\Sigma}}^{(\widetilde{k})}$ must be in the region $\mathcal{O}_{\boldsymbol{\Sigma}}^{(\widetilde{k})c} \setminus \partial\mathcal{O}_{\boldsymbol{\Sigma}}^{(\widetilde{k})c}$. Note that $\mathcal{Q}_{\boldsymbol{\Sigma}}^{(\widetilde{k})}$ is defined and continuous on the closed set $\mathcal{O}_{\boldsymbol{\Sigma}}^{(\widetilde{k})}$, so there must be the minimum of $\mathcal{Q}_{\boldsymbol{\Sigma}}^{(\widetilde{k})}$ in the closed set $\mathcal{O}_{\boldsymbol{\Sigma}}^{(\widetilde{k})c}$. Furthermore, based on Facts 3 and 4, the minimum of $\mathcal{Q}_{\boldsymbol{\Sigma}}^{(\widetilde{k})}$ is not on the boundary of $\mathcal{O}_{\boldsymbol{\Sigma}}^{(\widetilde{k})c}$, and there is no $\widehat{\boldsymbol{\Sigma}} \in \mathcal{O}_{\boldsymbol{\Sigma}}^{(\widetilde{k})c}$ such that $\frac{\partial \mathcal{Q}_{\boldsymbol{\Sigma}}^{(\widetilde{k})}(\boldsymbol{\Sigma})}{\partial \boldsymbol{\Sigma}}\Big|_{\boldsymbol{\Sigma}=\widehat{\boldsymbol{\Sigma}}} = 0$ if $\mathcal{Q}_{\boldsymbol{\Sigma}}^{(\widetilde{k})}$ is differentiable at $\widehat{\boldsymbol{\Sigma}}$. Therefore, the minimum of $\mathcal{Q}_{\boldsymbol{\Sigma}}^{(\widetilde{k})}$ must be at the point where $\mathcal{Q}_{\boldsymbol{\Sigma}}^{(\widetilde{k})}$ is not differentiable, that is, $\widetilde{\boldsymbol{\xi}}_{\widetilde{k}}^{\boldsymbol{\Sigma}}$. It is equivalent to (ii).

Now we begin to prove Fact 3, from $(A.18)$, $\|\boldsymbol{S}^{(0)} - \widetilde{\boldsymbol{\xi}}_{\widetilde{k}}^{\boldsymbol{\Sigma}}\|_{\mathrm{F}} \leq (c_{\phi_n^{\boldsymbol{\Sigma}}} c_\phi + c_h + c_{\phi_{n_0}^{\boldsymbol{\Sigma}}})\phi_{n_0}^{\boldsymbol{\Sigma}}$. If $C_{\lambda_2}$ is sufficiently large such that

$$C_{\lambda_2} > (c_{\phi_n^{\boldsymbol{\Sigma}}} c_\phi + c_h + c_{\phi_{n_0}^{\boldsymbol{\Sigma}}}), \tag{A.22}$$

then we have

$$\|\boldsymbol{S}^{(0)} - \widetilde{\boldsymbol{\xi}}_{\widetilde{k}}^{\boldsymbol{\Sigma}}\|_2 < \lambda_2. \tag{A.23}$$

Therefore, $\boldsymbol{S}^{(0)} \in \mathcal{O}_{\boldsymbol{\Sigma}}^{(\widetilde{k})c}$. Furthermore, for any $\boldsymbol{\Sigma} \in \mathcal{O}_{\boldsymbol{\Sigma}}^{(\widetilde{k})} \cup \partial\mathcal{O}_{\boldsymbol{\Sigma}}^{(\widetilde{k})c}$, that is, $\|\boldsymbol{\Sigma} - \widetilde{\boldsymbol{\xi}}_{\boldsymbol{\Sigma}}^{(\widetilde{k})}\|_{\mathrm{F}} \geq a\lambda_2$, we have $l_{\boldsymbol{\Sigma}}^{(\widetilde{k})}(\boldsymbol{S}^{(0)}) < l_{\boldsymbol{\Sigma}}^{(\widetilde{k})}(\boldsymbol{\Sigma})$ and $p_{\boldsymbol{\Sigma}}^{(\widetilde{k})}(\boldsymbol{S}^{(0)}) < p_{\boldsymbol{\Sigma}}^{(\widetilde{k})}(\boldsymbol{\Sigma})$, where the first inequality is from the definition of $\boldsymbol{S}^{(0)}$, and the second inequality is from the definition of MCP. Therefore, for any $\boldsymbol{\Sigma} \in \mathcal{O}_{\boldsymbol{\Sigma}}^{(\widetilde{k})} \cup \partial\mathcal{O}_{\boldsymbol{\Sigma}}^{(\widetilde{k})c}$, we have

$$\mathcal{Q}_{\boldsymbol{\Sigma}}^{(\widetilde{k})}(\boldsymbol{S}^{(0)}) < \mathcal{Q}_{\boldsymbol{\Sigma}}^{(\widetilde{k})}(\boldsymbol{\Sigma}).$$

As for Fact 4, it is necessary to check the derivative of $\mathcal{Q}_{\boldsymbol{\Sigma}}^{(\widetilde{k})}$. For $\boldsymbol{\Sigma} \in \mathcal{O}_{\boldsymbol{\Sigma}}^{(\widetilde{k})c}$, $\boldsymbol{\Sigma} \neq \widetilde{\boldsymbol{\xi}}_{\widetilde{k}}^{\boldsymbol{\Sigma}}$,

$$\frac{\partial \mathcal{Q}_{\boldsymbol{\Sigma}}^{(\widetilde{k})}}{\partial \boldsymbol{\Sigma}} = \boldsymbol{\Sigma} - \boldsymbol{S}^{(0)} + \begin{cases} \frac{(\boldsymbol{\Sigma} - \widetilde{\boldsymbol{\xi}}_{\widetilde{k}}^{\boldsymbol{\Sigma}})\lambda_2}{\|\boldsymbol{\Sigma} - \widetilde{\boldsymbol{\xi}}_{\widetilde{k}}^{\boldsymbol{\Sigma}}\|_2} - \frac{(\boldsymbol{\Sigma} - \widetilde{\boldsymbol{\xi}}_{\widetilde{k}}^{\boldsymbol{\Sigma}})}{a}, & \|\boldsymbol{\Sigma} - \widetilde{\boldsymbol{\xi}}_{\widetilde{k}}^{\boldsymbol{\Sigma}}\|_{\mathrm{F}} \leq a\lambda_2, \\ 0, & \|\boldsymbol{\Sigma} - \widetilde{\boldsymbol{\xi}}_{\widetilde{k}}^{\boldsymbol{\Sigma}}\|_{\mathrm{F}} > a\lambda_2. \end{cases} \tag{A.24}$$

Let (A.24) equal to 0, we get the estimation equation:

$$0 = \boldsymbol{\Sigma} - \boldsymbol{S}^{(0)} + \begin{cases} \frac{(\boldsymbol{\Sigma} - \widetilde{\boldsymbol{\xi}}_{\widetilde{k}}^{\boldsymbol{\Sigma}})\lambda_2}{\|\boldsymbol{\Sigma} - \widetilde{\boldsymbol{\xi}}_{\widetilde{k}}^{\boldsymbol{\Sigma}}\|_{\mathrm{F}}} - \frac{(\boldsymbol{\Sigma} - \widetilde{\boldsymbol{\xi}}_{\widetilde{k}}^{\boldsymbol{\Sigma}})}{a}, & \|\boldsymbol{\Sigma} - \widetilde{\boldsymbol{\xi}}_{\widetilde{k}}^{\boldsymbol{\Sigma}}\|_{\mathrm{F}} \leq a\lambda_2, \\ 0, & \|\boldsymbol{\Sigma} - \widetilde{\boldsymbol{\xi}}_{\widetilde{k}}^{\boldsymbol{\Sigma}}\|_{\mathrm{F}} > a\lambda_2, \end{cases}$$

when $\|\boldsymbol{\Sigma} - \widetilde{\boldsymbol{\xi}}_{\widetilde{k}}^{\boldsymbol{\Sigma}}\|_{\mathrm{F}} \leq a\lambda_2$,

$$(1 - \frac{1}{a} + \frac{\lambda_2}{\|\boldsymbol{\Sigma} - \widetilde{\boldsymbol{\xi}}_{\widetilde{k}}^{\boldsymbol{\Sigma}}\|_{\mathrm{F}}})\boldsymbol{\Sigma} = \boldsymbol{S}^{(0)} + (\frac{\lambda_2}{\|\boldsymbol{\Sigma} - \widetilde{\boldsymbol{\xi}}_{\widetilde{k}}^{\boldsymbol{\Sigma}}\|_{\mathrm{F}}} - \frac{1}{a})\widetilde{\boldsymbol{\xi}}_{\widetilde{k}}^{\boldsymbol{\Sigma}},$$

after appropriate adjustments, we get

$$(1 - \frac{1}{a} + \frac{\lambda_2}{\|\boldsymbol{\Sigma} - \widetilde{\boldsymbol{\xi}}_{\widetilde{k}}^{\boldsymbol{\Sigma}}\|_{\mathrm{F}}})\boldsymbol{\Sigma} = \boldsymbol{S}^{(0)} + (1 - \frac{1}{a} + \frac{\lambda_2}{\|\boldsymbol{\Sigma} - \widetilde{\boldsymbol{\xi}}_{\widetilde{k}}^{\boldsymbol{\Sigma}}\|_{\mathrm{F}}})\widetilde{\boldsymbol{\xi}}_{\widetilde{k}}^{\boldsymbol{\Sigma}} - \widetilde{\boldsymbol{\xi}}_{\widetilde{k}}^{\boldsymbol{\Sigma}},$$

and

$$(1 - \frac{1}{a} + \frac{\lambda_2}{\|\boldsymbol{\Sigma} - \widetilde{\boldsymbol{\xi}}_{\widetilde{k}}^{\boldsymbol{\Sigma}}\|_{\mathrm{F}}})(\boldsymbol{\Sigma} - \widetilde{\boldsymbol{\xi}}_{\widetilde{k}}^{\boldsymbol{\Sigma}}) = \boldsymbol{S}^{(0)} - \widetilde{\boldsymbol{\xi}}_{\widetilde{k}}^{\boldsymbol{\Sigma}},$$

we denote that

$$T \triangleq \left[ 1 - \frac{1}{a} + \frac{\lambda_2}{\|\boldsymbol{\Sigma} - \widetilde{\boldsymbol{\xi}}_{\widetilde{k}}^{\boldsymbol{\Sigma}}\|_{\mathrm{F}}} \right],$$

by $\|\boldsymbol{\Sigma} - \widetilde{\boldsymbol{\xi}}_{\widetilde{k}}^{\boldsymbol{\Sigma}}\|_{\mathrm{F}} \leq a\lambda_2$, we know that $T > 1$, and we have

$$\|\boldsymbol{\Sigma} - \widetilde{\boldsymbol{\xi}}_{\widetilde{k}}^{\boldsymbol{\Sigma}}\|_{\mathrm{F}} = \frac{\|\boldsymbol{S}^{(0)} - \widetilde{\boldsymbol{\xi}}_{\widetilde{k}}^{\boldsymbol{\Sigma}}\|_{\mathrm{F}} - \lambda_2}{1 - \frac{1}{a}}, \tag{A.25}$$

If there exists $\widehat{\boldsymbol{\Sigma}} \in \mathcal{O}_{\boldsymbol{\Sigma}}^{(\widetilde{k})c}$, $\widehat{\boldsymbol{\Sigma}} \neq \widetilde{\boldsymbol{\xi}}_{\widetilde{k}}^{\boldsymbol{\Sigma}}$, such that $\mathcal{Q}_{\boldsymbol{\Sigma}}^{(\widetilde{k})}$ is differentiable at $\widehat{\boldsymbol{\Sigma}}$, then combining $\|\widehat{\boldsymbol{\Sigma}} - \widetilde{\boldsymbol{\xi}}_{\widetilde{k}}^{\boldsymbol{\Sigma}}\|_2 > 0$, $a > 1$, and (A.25), it must hold that

$$\|\boldsymbol{S}^{(0)} - \widetilde{\boldsymbol{\xi}}_{\widetilde{k}}^{\boldsymbol{\Sigma}}\|_{\mathrm{F}} \geq \lambda_2, \tag{A.26}$$

which is contradictory to (A.23). Therefore, we know that there is no $\widehat{\boldsymbol{\Sigma}} \in \mathcal{O}_{\boldsymbol{\Sigma}}^{(\widetilde{k})c}$ such that $\frac{\partial \mathcal{Q}_{\boldsymbol{\Sigma}}^{(\widetilde{k})}(\boldsymbol{\Sigma})}{\partial \boldsymbol{\Sigma}} \Big|_{\boldsymbol{\Sigma} = \widehat{\boldsymbol{\Sigma}}} = 0$. Fact 4 is proved. These conclude (ii) of Lemma S13. For (iii) of Lemma S13, the proof is similar to that of (i) of Lemma S13 and is omitted here.

Based on (i)(ii)(iii) we can get the conclusion that the $\widehat{\boldsymbol{\Sigma}}^{(\widetilde{k})}$ is the global unique minimizer of $\mathcal{Q}_{\boldsymbol{\Sigma}}^{(\widetilde{k})}(\boldsymbol{\Sigma})$ when $n_0 \to \infty$, where

$$\begin{aligned}
\widehat{\boldsymbol{\Sigma}}^{(\widetilde{k})} =& \boldsymbol{S}^{(0)} \left[ \mathbb{I}(\mathcal{A}_{\boldsymbol{\Sigma}} \textit{ is empty}) + \mathbb{I}(\widehat{\boldsymbol{\Omega}}_{\widetilde{k}}^{\boldsymbol{\Sigma}} \subseteq \mathcal{A}_{\boldsymbol{\Sigma}}^c) \mathbb{I}(\mathcal{A}_{\boldsymbol{\Sigma}} \textit{ is } \text{non-empty}) \right] \\
&+ \widetilde{\boldsymbol{\xi}}_{\widetilde{k}}^{\boldsymbol{\Sigma}} \left[ \mathbb{I}(\widehat{\boldsymbol{\Omega}}_{\widetilde{k}}^{\boldsymbol{\Sigma}} = \mathcal{A}_{\boldsymbol{\Sigma}}) \mathbb{I}(\mathcal{A}_{\boldsymbol{\Sigma}} \text{ is non-empty}) \right]
\end{aligned}$$

## C.10 Proof of Lemma S14

We will use Lemma S8 to prove this Lemma. We first consider the objective function,

$$\mathcal{Q}_{\boldsymbol{\mu}}(\boldsymbol{\mu}) = \frac{1}{2} \|\boldsymbol{\mu} - \overline{\boldsymbol{z}}^{(0)}\|_2^2 + \min\{p(\|\boldsymbol{\mu} - \widetilde{\boldsymbol{\xi}}_{\widetilde{k}}^{\boldsymbol{\mu}}\|_2, \lambda_1)\}_{\widetilde{k}=1}^{\widetilde{K}_1}, \tag{A.27}$$

and we can get the equivalent form of (A.27),

$$
\begin{aligned}
\mathcal{Q}_{\boldsymbol{\mu}}(\boldsymbol{\mu}) = \frac{1}{2} & \|\boldsymbol{\mu} - \overline{\boldsymbol{z}}^{(0)}\|_2^2 + p(\|\boldsymbol{\mu} - \widetilde{\boldsymbol{\xi}}_{\widetilde{k}}^{\boldsymbol{\mu}}\|_2, \lambda_1) \\
\text{s.t } & p(\|\boldsymbol{\mu} - \widetilde{\boldsymbol{\xi}}_{\widetilde{k}}^{\boldsymbol{\mu}}\|_2, \lambda_1) \leq p(\|\boldsymbol{\mu} - \widetilde{\boldsymbol{\xi}}_{\widetilde{k}'}^{\boldsymbol{\mu}}\|_2, \lambda_1), \text{ for } \forall\ \widetilde{k}' \neq \widetilde{k} \text{ and } 1 \leq \widetilde{k}' \leq \widetilde{K}_1,
\end{aligned}
\tag{A.28}
$$

and we denote that

$$
\begin{aligned}
\mathcal{O}_{\boldsymbol{\mu}}^{(\widetilde{k})} &= \left\{ \boldsymbol{\mu} \middle| \|\boldsymbol{\mu} - \widetilde{\boldsymbol{\xi}}_{\widetilde{k}}^{\boldsymbol{\mu}}\|_2 > a\lambda_2 \right\}, \\
\mathcal{V}_{\boldsymbol{\mu}}^{(\widetilde{k})} &= \left\{ \boldsymbol{\mu} \middle| \|\boldsymbol{\mu} - \widetilde{\boldsymbol{\xi}}_{\widetilde{k}}^{\boldsymbol{\mu}}\|_2 \leq \min_{\widetilde{k}' \in \{1,\ldots,\widetilde{K}_1\} \backslash \widetilde{k}} \|\boldsymbol{\mu} - \widetilde{\boldsymbol{\xi}}_{\widetilde{k}'}^{\boldsymbol{\mu}}\|_2 \right\}.
\end{aligned}
$$

According to (A.27) and (A.28), $\widehat{\boldsymbol{\mu}} = \arg\min_{\boldsymbol{\mu} \in \mathbb{R}^q} \mathcal{Q}_{\boldsymbol{\mu}}(\boldsymbol{\mu})$, and $\widehat{\boldsymbol{\mu}} \in (\underset{\widetilde{k} \in \{1,\ldots,\widetilde{K}_1\}}{\cup} (\mathcal{V}_{\boldsymbol{\mu}}^{(\widetilde{k})} \cap \mathcal{O}_{\boldsymbol{\mu}}^{(\widetilde{k})c})) \cup (\underset{\widetilde{k} \in \{1,\ldots,\widetilde{K}_1\}}{\cap} \mathcal{O}_{\boldsymbol{\mu}}^{(\widetilde{k})})$, which motivates us to define,

$$
\begin{aligned}
\widehat{\boldsymbol{\mu}}^{(\widetilde{k})\circ} = & \underset{\boldsymbol{\mu} \in \mathbb{R}^q}{\arg\min} \frac{1}{2} \|\boldsymbol{\mu} - \overline{\boldsymbol{z}}^{(0)}\|_2^2 + p(\|\boldsymbol{\mu} - \widetilde{\boldsymbol{\xi}}_{\widetilde{k}}^{\boldsymbol{\mu}}\|_2, \lambda_1) \\
& \text{s.t. } \boldsymbol{\mu} \in (\mathcal{V}_{\boldsymbol{\mu}}^{(\widetilde{k})} \cap \mathcal{O}_{\boldsymbol{\mu}}^{(\widetilde{k})c}) \cup (\underset{\widetilde{k} \in \{1,\ldots,\widetilde{K}_1\}}{\cap} \mathcal{O}_{\boldsymbol{\mu}}^{(\widetilde{k})}).
\end{aligned}
\tag{A.29}
$$

Combining the definition of $\widehat{\boldsymbol{\mu}}^{(\widetilde{k})}$ in Lemma S8, (A.28) and (A.29), we can get the equivalent form of $\widehat{\boldsymbol{\mu}}$, that is,

$$
\widehat{\boldsymbol{\mu}}^{\circ} = \underset{\{\widehat{\boldsymbol{\mu}}^{(\widetilde{k})\circ}\}_{\widetilde{k} \in \{1,\ldots,\widetilde{K}_1\}}}{\arg\min} \mathcal{Q}_{\boldsymbol{\mu}}^{(\widetilde{k})}(\widehat{\boldsymbol{\mu}}^{(\widetilde{k})\circ}),
\tag{A.30}
$$

where $\widehat{\boldsymbol{\mu}}^{(\widetilde{k})\circ}$ is defined in (A.29). Next, we consider two cases: $(i)'$ $\mathcal{A}_{\boldsymbol{\mu}}$ is empty, and $(ii)'$ $\mathcal{A}_{\boldsymbol{\mu}}$ is non-empty.

$(i)'$ When $\mathcal{A}_{\boldsymbol{\mu}}$ is empty, by Lemma S8, for any $\widetilde{k} \in \{1, \ldots, \widetilde{K}_1\}$, $\widehat{\boldsymbol{\mu}}^{(\widetilde{k})} = \overline{\boldsymbol{z}}^{(0)}$ is the unique

global minimum of $\mathcal{Q}_{\boldsymbol{\mu}}^{(\widetilde{k})}$. So for any $\widetilde{k} \in \{1, \ldots, \widetilde{K}_1\}$, we have

$$
\begin{aligned}
\|\widehat{\boldsymbol{\mu}}^{(\widetilde{k})} - \widetilde{\boldsymbol{\xi}}_{\widetilde{k}}^{\boldsymbol{\mu}}\|_2 &= \|\overline{\boldsymbol{z}}^{(0)} - \widetilde{\boldsymbol{\xi}}_{\widetilde{k}}^{\boldsymbol{\mu}}\|_2 \\
&= \|\overline{\boldsymbol{z}}^{(0)} - \boldsymbol{\mu}^{(0)\star} + \boldsymbol{\mu}^{(0)\star} - \widetilde{\boldsymbol{\xi}}_{\widetilde{k}}^{\boldsymbol{\mu}\star} + \widetilde{\boldsymbol{\xi}}_{\widetilde{k}}^{\boldsymbol{\mu}\star} - \widetilde{\boldsymbol{\xi}}_{\widetilde{k}}^{\boldsymbol{\mu}}\|_2 \\
&\geq \|\boldsymbol{\mu}^{(0)\star} - \widetilde{\boldsymbol{\xi}}_{\widetilde{k}}^{\boldsymbol{\mu}\star}\|_2 - \|\overline{\boldsymbol{z}}^{(0)} - \boldsymbol{\mu}^{(0)\star}\|_2 - \|\widetilde{\boldsymbol{\xi}}_{\widetilde{k}}^{\boldsymbol{\mu}} - \widetilde{\boldsymbol{\xi}}_{\widetilde{k}}^{\boldsymbol{\mu}\star}\|_2 \\
&\geq h^{(\widetilde{k})} - c_{\phi_n^{\boldsymbol{\mu}}} c_{\phi} \phi_{n_0}^{\boldsymbol{\mu}} - c_{\phi_{n_0}^{\boldsymbol{\mu}}} \phi_{n_0}^{\boldsymbol{\mu}} \gg \phi_{n_0}^{\boldsymbol{\mu}},
\end{aligned}
\tag{A.31}
$$

the last inequality is from Condition 1. Then we have $\|\widehat{\boldsymbol{\mu}}^{(\widetilde{k})} - \widetilde{\boldsymbol{\xi}}_{\widetilde{k}}^{\boldsymbol{\mu}}\|_2 = \|\overline{\boldsymbol{z}}^{(0)} - \widetilde{\boldsymbol{\xi}}_{\widetilde{k}}^{\boldsymbol{\mu}}\|_2 > aC_{\lambda_1}\phi_{n_0}^{\boldsymbol{\mu}} = a\lambda_1$. Therefore, for any $\widetilde{k} \in \{1, \ldots, \widetilde{K}_1\}$, $\widehat{\boldsymbol{\mu}}^{(\widetilde{k})} = \overline{\boldsymbol{z}}^{(0)} \in \underset{\widetilde{k} \in \{1, \ldots, \widetilde{K}_1\}}{\cap} \mathcal{O}_{\boldsymbol{\mu}}^{(\widetilde{k})} \subseteq (\mathcal{V}_{\boldsymbol{\mu}}^{(\widetilde{k})} \cap \mathcal{O}_{\boldsymbol{\mu}}^{(\widetilde{k})}) \cup (\underset{\widetilde{k} \in \{1, \ldots, \widetilde{K}_1\}}{\cap} \mathcal{O}_{\boldsymbol{\mu}}^{(\widetilde{k})})$. Combining $\widehat{\boldsymbol{\mu}}^{(\widetilde{k})\circ} = \arg\min_{\boldsymbol{\mu}} \mathcal{Q}_{\boldsymbol{\mu}}^{(\widetilde{k})}(\boldsymbol{\mu})$ in the subspace $(\mathcal{V}_{\boldsymbol{\mu}}^{(\widetilde{k})} \cap \mathcal{O}_{\boldsymbol{\mu}}^{(\widetilde{k})c}) \cup (\underset{\widetilde{k} \in \{1, \ldots, \widetilde{K}_1\}}{\cap} \mathcal{O}_{\boldsymbol{\mu}}^{(\widetilde{k})})$, and $\widehat{\boldsymbol{\mu}}^{(\widetilde{k})} = \arg\min_{\boldsymbol{\mu}} \mathcal{Q}_{\boldsymbol{\mu}}^{(\widetilde{k})}(\boldsymbol{\mu})$ is the global minimum, then we have $\widehat{\boldsymbol{\mu}}^{(\widetilde{k})\circ} = \widehat{\boldsymbol{\mu}}^{(\widetilde{k})} = \overline{\boldsymbol{z}}^{(0)}$, for any $\widetilde{k} \in \{1, \ldots, \widetilde{K}_1\}$. Furthermore, by (A.30), we have $\widehat{\boldsymbol{\mu}}^{(\widetilde{k})\circ} = \overline{\boldsymbol{z}}^{(0)}$ is the global minimum of $\mathcal{Q}_{\boldsymbol{\mu}}^{(\widetilde{k})}(\boldsymbol{\mu})$ when $\mathcal{A}_{\boldsymbol{\mu}}$ is empty.

$(ii)'$ When $\mathcal{A}_{\boldsymbol{\mu}}$ is non-empty, by Lemma S8, for $\widetilde{k} \in \{\widetilde{k} | \widehat{\boldsymbol{\Omega}}_{\widetilde{k}}^{\boldsymbol{\mu}} = \mathcal{A}_{\boldsymbol{\mu}}, 1 \leq \widetilde{k} \leq \widetilde{K}_1\}$, $\widehat{\boldsymbol{\mu}}^{(\widetilde{k})} = \widetilde{\boldsymbol{\xi}}_{\widetilde{k}}^{\boldsymbol{\mu}}$ is the global minimum of $\mathcal{Q}_{\boldsymbol{\mu}}^{(\widetilde{k})}(\boldsymbol{\mu})$. Obviously, $\widehat{\boldsymbol{\mu}}^{(\widetilde{k})} = \widetilde{\boldsymbol{\xi}}_{\widetilde{k}}^{\boldsymbol{\mu}} \in \mathcal{V}_{\boldsymbol{\mu}}^{(\widetilde{k})} \cap \mathcal{O}_{\boldsymbol{\mu}}^{(\widetilde{k})} \subseteq (\mathcal{V}_{\boldsymbol{\mu}}^{(\widetilde{k})} \cap \mathcal{O}_{\boldsymbol{\mu}}^{(\widetilde{k})c}) \cup (\underset{\widetilde{k} \in \{1, \ldots, \widetilde{K}_1\}}{\cap} \mathcal{O}_{\boldsymbol{\mu}}^{(\widetilde{k})})$. Combining that $\widehat{\boldsymbol{\mu}}^{(\widetilde{k})\circ} = \arg\min \mathcal{Q}_{\boldsymbol{\mu}}^{(\widetilde{k})}(\boldsymbol{\mu})$ in the subspace $(\mathcal{V}_{\boldsymbol{\mu}}^{(\widetilde{k})} \cap \mathcal{O}_{\boldsymbol{\mu}}^{(\widetilde{k})c}) \cup (\underset{\widetilde{k} \in \{1, \ldots, \widetilde{K}_1\}}{\cap} \mathcal{O}_{\boldsymbol{\mu}}^{(\widetilde{k})})$, then we have $\widehat{\boldsymbol{\mu}}^{(\widetilde{k})\circ} = \widetilde{\boldsymbol{\xi}}_{\widetilde{k}}^{\boldsymbol{\mu}}$ for $\widetilde{k} \in \{\widetilde{k} | \widehat{\boldsymbol{\Omega}}_{\widetilde{k}}^{\boldsymbol{\mu}} = \mathcal{A}_{\boldsymbol{\mu}}, 1 \leq \widetilde{k} \leq \widetilde{K}_1\}$. Next, we show that for any $\widetilde{k}' \in \{\widetilde{k} | \widehat{\boldsymbol{\Omega}}_{\widetilde{k}}^{\boldsymbol{\mu}} \subseteq \mathcal{A}_{\boldsymbol{\mu}}^c, 1 \leq \widetilde{k} \leq \widetilde{K}_1\}$ and $\widetilde{k} \in \{\widetilde{k} | \widehat{\boldsymbol{\Omega}}_{\widetilde{k}}^{\boldsymbol{\mu}} = \mathcal{A}_{\boldsymbol{\mu}}, 1 \leq \widetilde{k} \leq \widetilde{K}_1\}$, $\mathcal{Q}_{\boldsymbol{\mu}}^{(\widetilde{k}')}(\widehat{\boldsymbol{\mu}}^{(\widetilde{k}')\circ}) > \mathcal{Q}_{\boldsymbol{\mu}}^{(\widetilde{k})}(\widehat{\boldsymbol{\mu}}^{(\widetilde{k})\circ})$.

By Lemma S8, for any $\widetilde{k}' \in \{\widetilde{k} | \widehat{\boldsymbol{\Omega}}_{\widetilde{k}}^{\boldsymbol{\mu}} \subseteq \mathcal{A}_{\boldsymbol{\mu}}^c, 1 \leq \widetilde{k} \leq \widetilde{K}_1\}$, $\widehat{\boldsymbol{\mu}}^{(\widetilde{k})\circ} = \overline{\boldsymbol{z}}^{(0)}$ is the global minimum of $\mathcal{Q}_{\boldsymbol{\mu}}^{(\widetilde{k}')}(\boldsymbol{\mu})$. Combining that $\widehat{\boldsymbol{\mu}}^{(\widetilde{k}')\circ} = \arg\min_{\boldsymbol{\mu}} \mathcal{Q}_{\boldsymbol{\mu}}^{(\widetilde{k}')}(\boldsymbol{\mu})$ in the subspace $(\mathcal{V}_{\boldsymbol{\mu}}^{(\widetilde{k}')} \cap \mathcal{O}_{\boldsymbol{\mu}}^{(\widetilde{k}')c}) \cap (\underset{\widetilde{k} \in \{1, \ldots, \widetilde{K}_1\}}{\cap} \mathcal{O}_{\boldsymbol{\mu}}^{(\widetilde{k})})$, $\widehat{\boldsymbol{\mu}}^{(\widetilde{k})} = \arg\min_{\boldsymbol{\mu}} \mathcal{Q}_{\boldsymbol{\mu}}^{(\widetilde{k})}(\boldsymbol{\mu})$ is the global minimum, and $\widehat{\boldsymbol{\mu}}^{(\widetilde{k})} = \overline{\boldsymbol{z}}^{(0)} \notin$

$(\mathcal{V}_{\boldsymbol{\mu}}^{(\widetilde{k}')} \cap \mathcal{O}_{\boldsymbol{\mu}}^{(\widetilde{k}')c}) \cap (\underset{\widetilde{k}\in\{1,\ldots,\widetilde{K}_1\}}{\cap} \mathcal{O}_{\boldsymbol{\mu}}^{(\widetilde{k})})$, so we have

$$
\begin{aligned}
\mathcal{Q}_{\boldsymbol{\mu}}^{(\widetilde{k}')}(\widehat{\boldsymbol{\mu}}^{(\widetilde{k}')\circ}) &> \mathcal{Q}_{\boldsymbol{\mu}}^{(\widetilde{k}')}(\overline{\boldsymbol{z}}^{(0)}) = l_{\boldsymbol{\mu}}^{(\widetilde{k})}(\overline{\boldsymbol{z}}^{(0)}) + p_{\boldsymbol{\mu}}^{(\widetilde{k})}(\overline{\boldsymbol{z}}^{(0)}) \\
&= \frac{1}{2}\|\boldsymbol{\mu} - \overline{\boldsymbol{z}}^{(0)}\|_2^2 + p_{\boldsymbol{\mu}}^{(\widetilde{k})}(\|\overline{\boldsymbol{z}}^{(0)} - \widetilde{\boldsymbol{\xi}}_{\widetilde{k}'}^{\boldsymbol{\mu}}\|_2, \lambda_1),
\end{aligned}
\tag{A.32}
$$

and by $(i)'$ and (A.31), when $C_{\lambda_1}$ is large enough to satisfy (A.7)(A.8)(A.9), we have

$$
\|\overline{\boldsymbol{z}}^{(0)} - \widetilde{\boldsymbol{\xi}}_{\widetilde{k}'}^{\boldsymbol{\mu}}\|_2 > a\lambda_1 > \|\overline{\boldsymbol{z}}^{(0)} - \widetilde{\boldsymbol{\xi}}_{\widetilde{k}}^{\boldsymbol{\mu}}\|_2,
\tag{A.33}
$$

then by (A.32), we have

$$
\mathcal{Q}_{\boldsymbol{\mu}}^{(\widetilde{k}')}(\widehat{\boldsymbol{\mu}}^{(\widetilde{k}')\circ}) > \mathcal{Q}_{\boldsymbol{\mu}}^{(\widetilde{k})}(\overline{\boldsymbol{z}}^{(0)}),
\tag{A.34}
$$

and we know that $\widehat{\boldsymbol{\mu}}^{(\widetilde{k})\circ} = \widetilde{\boldsymbol{\xi}}_{\widetilde{\boldsymbol{k}}}^{\boldsymbol{\mu}}$ is the global minimum of $\mathcal{Q}_{\boldsymbol{\mu}}^{(\widetilde{k})}(\boldsymbol{\mu})$, when $C_{\lambda_1}$ is large enough to satisfy $(A.7)(A.8)(A.9)$, so by $(A.34)$ we have

$$
\mathcal{Q}_{\boldsymbol{\mu}}^{(\widetilde{k}')}(\widehat{\boldsymbol{\mu}}^{(\widetilde{k})\circ}) > \mathcal{Q}_{\boldsymbol{\mu}}^{(\widetilde{k})}(\overline{\boldsymbol{z}}^{(0)}) > \mathcal{Q}_{\boldsymbol{\mu}}^{(\widetilde{k})}(\widetilde{\boldsymbol{\xi}}_{\widetilde{k}}^{\boldsymbol{\mu}}) = \mathcal{Q}_{\boldsymbol{\mu}}^{(\widetilde{k})}(\widehat{\boldsymbol{\mu}}^{(\widetilde{k})\circ}).
\tag{A.35}
$$

Therefore, $\widehat{\boldsymbol{\mu}}^{\circ} = \underset{\{\widehat{\boldsymbol{\mu}}^{(\widetilde{k})\circ}\}_{\widetilde{k}\in\{1,\ldots,\widetilde{K}_1\}}}{\arg\min} \mathcal{Q}_{\boldsymbol{\mu}}^{(\widetilde{k})}(\widehat{\boldsymbol{\mu}}^{(0)\circ}) = \underset{\{\widetilde{\boldsymbol{\xi}}_{\widetilde{k}}^{\boldsymbol{\mu}}|\widehat{\boldsymbol{\Omega}}_{\widetilde{k}}^{\boldsymbol{\mu}}=\mathcal{A}_{\boldsymbol{\mu}},1\leq\widetilde{k}\leq\widetilde{K}_1\}}{\arg\min} \mathcal{Q}_{\boldsymbol{\mu}}^{(\widetilde{k})}(\widetilde{\boldsymbol{\xi}}_{\widetilde{k}}^{\boldsymbol{\mu}})$.

According to $(i)'$ and $(ii)'$, we have

$$
\widehat{\boldsymbol{\mu}}^{\circ} = \overline{\boldsymbol{z}}^{(0)}\mathbb{I}(\mathcal{A}_{\boldsymbol{\mu}} \text{ is empty}) + \underset{\{\widetilde{\boldsymbol{\xi}}_{\widetilde{k}}^{\boldsymbol{\mu}}|\widehat{\boldsymbol{\Omega}}_{\widetilde{k}}^{\boldsymbol{\mu}}=\mathcal{A}_{\boldsymbol{\mu}},1\leq\widetilde{k}\leq\widetilde{K}_1\}}{\arg\min} \mathcal{Q}_{\boldsymbol{\mu}}^{(\widetilde{k})}(\widetilde{\boldsymbol{\xi}}_{\widetilde{k}}^{\boldsymbol{\mu}})\mathbb{I}(\mathcal{A}_{\boldsymbol{\mu}} \text{ is non-empty}).
\tag{A.36}
$$

By Lemma S8, we know that $\widehat{\boldsymbol{\mu}}^{\circ}$ is the global minimum of $(A.27)$ when $n_0 \to \infty$. By $(A.3)$, we know that

$$
\|\widehat{\boldsymbol{\mu}}^{o} - \boldsymbol{\mu}^{(0)\star}\|_2 = O_p\left[\left(h_{\boldsymbol{\mu}} + \sqrt{\frac{|\widehat{\boldsymbol{\Omega}}_{\widetilde{k}}^{\boldsymbol{\mu}}|q}{\sum_{i=1}^{|\widehat{\boldsymbol{\Omega}}_{\widetilde{k}}^{\boldsymbol{\mu}}|} n_{\widehat{\boldsymbol{\Omega}}_{\widetilde{k}}^{\boldsymbol{\mu}}[i]}}}\right)\mathbb{I}(\mathcal{A}_{\boldsymbol{\mu}} \text{ is non-empty}) + \phi_{n_0}^{\boldsymbol{\mu}}\mathbb{I}(\mathcal{A}_{\boldsymbol{\mu}} \text{ is empty})\right].
$$

then Lemma S14 is proved.

## C.11 Proof of Lemma S15

We will use Lemma S13 to prove this Lemma. We first consider the objective function,

$$\mathcal{Q}_{\boldsymbol{\Sigma}}(\boldsymbol{\Sigma}) = \frac{1}{2}\|\boldsymbol{\Sigma} - \boldsymbol{S}^{(0)}\|_{\mathrm{F}}^2 + \min\{p(\|\boldsymbol{\Sigma} - \widetilde{\boldsymbol{\xi}}_{\widetilde{k}}^{\boldsymbol{\Sigma}}\|_{\mathrm{F}}, \lambda_2)\}_{\widetilde{k}=1}^{\widetilde{K}_2}, \tag{A.37}$$

and we can get the equivalent form of (A.37),

$$\begin{aligned}
\mathcal{Q}_{\boldsymbol{\Sigma}}(\boldsymbol{\Sigma}) = {} & \frac{1}{2}\|\boldsymbol{\Sigma} - \boldsymbol{S}^{(0)}\|_{\mathrm{F}}^2 + p(\|\boldsymbol{\Sigma} - \widetilde{\boldsymbol{\xi}}_{\widetilde{k}}^{\boldsymbol{\Sigma}}\|_{\mathrm{F}}, \lambda_2) \\
& \text{s.t } p(\|\boldsymbol{\Sigma} - \widetilde{\boldsymbol{\xi}}_{\widetilde{k}}^{\boldsymbol{\Sigma}}\|_{\mathrm{F}}, \lambda_2) \leq p(\|\boldsymbol{\Sigma} - \widetilde{\boldsymbol{\xi}}_{\widetilde{k}'}^{\boldsymbol{\Sigma}}\|_{\mathrm{F}}, \lambda_2), \text{ for } \forall\, \widetilde{k}' \neq \widetilde{k} \text{ and } 1 \leq \widetilde{k}' \leq \widetilde{K}_2,
\end{aligned} \tag{A.38}$$

and we denote that

$$\begin{aligned}
\mathcal{O}_{\boldsymbol{\Sigma}}^{(\widetilde{k})} &= \left\{\boldsymbol{\Sigma} \middle| \|\boldsymbol{\Sigma} - \widetilde{\boldsymbol{\xi}}_{\widetilde{k}}^{\boldsymbol{\Sigma}}\|_{\mathrm{F}} > a\lambda_2\right\}, \\
\mathcal{V}_{\boldsymbol{\Sigma}}^{(\widetilde{k})} &= \left\{\boldsymbol{\Sigma} \middle| \|\boldsymbol{\Sigma} - \widetilde{\boldsymbol{\xi}}_{\widetilde{k}}^{\boldsymbol{\Sigma}}\|_{\mathrm{F}} \leq \min_{\widetilde{k}' \in \{1,\ldots,\widetilde{K}_2\} \backslash \widetilde{k}} \|\boldsymbol{\Sigma} - \widetilde{\boldsymbol{\xi}}_{\widetilde{k}'}^{\boldsymbol{\Sigma}}\|_{\mathrm{F}}\right\}.
\end{aligned}$$

According to (A.37) and (A.38), $\widehat{\boldsymbol{\Sigma}} = \arg\min_{\boldsymbol{\Sigma} \in \mathbb{R}^{q \times q}} \mathcal{Q}_{\boldsymbol{\Sigma}}(\boldsymbol{\Sigma})$, and $\widehat{\boldsymbol{\Sigma}} \in (\underset{\widetilde{k} \in \{1,\ldots,\widetilde{K}_2\}}{\cup} (\mathcal{V}_{\boldsymbol{\Sigma}}^{(\widetilde{k})} \cap \mathcal{O}_{\boldsymbol{\Sigma}}^{(\widetilde{k})c})) \cup (\underset{\widetilde{k} \in \{1,\ldots,\widetilde{K}_2\}}{\cap} \mathcal{O}_{\boldsymbol{\Sigma}}^{(\widetilde{k})})$, which motivates us to define,

$$\begin{aligned}
\widehat{\boldsymbol{\Sigma}}^{(\widetilde{k})\circ} = {} & \underset{\boldsymbol{\Sigma} \in \mathbb{R}^{q \times q}}{\arg\min} \frac{1}{2}\|\boldsymbol{\Sigma} - \boldsymbol{S}^{(0)}\|_{\mathrm{F}}^2 + p(\|\boldsymbol{\Sigma} - \widetilde{\boldsymbol{\xi}}_{\widetilde{k}}^{\boldsymbol{\Sigma}}\|_{\mathrm{F}}, \lambda_2) \\
& \text{s.t. } \boldsymbol{\Sigma} \in (\mathcal{V}_{\boldsymbol{\Sigma}}^{(\widetilde{k})} \cap \mathcal{O}_{\boldsymbol{\Sigma}}^{(\widetilde{k})c}) \cup (\underset{\widetilde{k} \in \{1,\ldots,\widetilde{K}_2\}}{\cap} \mathcal{O}_{\boldsymbol{\Sigma}}^{(\widetilde{k})}).
\end{aligned} \tag{A.39}$$

Combining the definition of $\widehat{\boldsymbol{\Sigma}}^{(\widetilde{k})}$ in Lemma S13, (A.38) and (A.39), we can get the equivalent form of $\widehat{\boldsymbol{\Sigma}}$, that is,

$$\widehat{\boldsymbol{\Sigma}}^{\circ} = \underset{\{\widehat{\boldsymbol{\Sigma}}^{(\widetilde{k})\circ}\}_{\widetilde{k}\in\{1,\ldots,\widetilde{K}_2\}}}{\arg\min} \mathcal{Q}_{\boldsymbol{\Sigma}}^{(\widetilde{k})}(\widehat{\boldsymbol{\Sigma}}^{(\widetilde{k})\circ}), \tag{A.40}$$

where $\widehat{\boldsymbol{\Sigma}}^{(\widetilde{k})\circ}$ is defined in (A.39). Next, we consider two cases: $(i)'$ $\mathcal{A}_{\boldsymbol{\Sigma}}$ is empty, and $(ii)'$ $\mathcal{A}_{\boldsymbol{\Sigma}}$ is non-empty.

$(i)'$ When $\mathcal{A}_{\boldsymbol{\Sigma}}$ is empty, by Lemma S13, for any $\widetilde{k} \in \{1, \ldots, \widetilde{K}_2\}$, $\widehat{\boldsymbol{\Sigma}}^{(\widetilde{k})} = \boldsymbol{S}^{(0)}$ is the unique global minimum of $\mathcal{Q}_{\boldsymbol{\Sigma}}^{(\widetilde{k})}$. So for any $\widetilde{k} \in \{1, \ldots, \widetilde{K}_2\}$, we have

$$\begin{aligned}
\|\widehat{\boldsymbol{\Sigma}}^{(\widetilde{k})} - \widetilde{\boldsymbol{\xi}}_{\widetilde{k}}^{\boldsymbol{\Sigma}}\|_{\mathrm{F}} &= \|\boldsymbol{S}^{(0)} - \widetilde{\boldsymbol{\xi}}_{\widetilde{k}}^{\boldsymbol{\Sigma}}\|_{\mathrm{F}} \\
&= \|\boldsymbol{S}^{(0)} - \boldsymbol{\Sigma}^{(0)\star} + \boldsymbol{\Sigma}^{(0)\star} - \widetilde{\boldsymbol{\xi}}_{\widetilde{k}}^{\boldsymbol{\Sigma}\star} + \widetilde{\boldsymbol{\xi}}_{\widetilde{k}}^{\boldsymbol{\Sigma}\star} - \widetilde{\boldsymbol{\xi}}_{\widetilde{k}}^{\boldsymbol{\Sigma}}\|_{\mathrm{F}} \\
&\geq \|\boldsymbol{\Sigma}^{(0)\star} - \widetilde{\boldsymbol{\xi}}_{\widetilde{k}}^{\boldsymbol{\Sigma}\star}\|_{\mathrm{F}} - \|\boldsymbol{S}^{(0)} - \boldsymbol{\Sigma}^{(0)\star}\|_{\mathrm{F}} - \|\widetilde{\boldsymbol{\xi}}_{\widetilde{k}}^{\boldsymbol{\Sigma}} - \widetilde{\boldsymbol{\xi}}_{\widetilde{k}}^{\boldsymbol{\Sigma}\star}\|_{\mathrm{F}} \\
&\geq h^{(\widetilde{k})} - c_{\phi_n^{\boldsymbol{\Sigma}}} c_{\phi} \phi_{n_0}^{\boldsymbol{\Sigma}} - c_{\phi_{n_0}^{\boldsymbol{\Sigma}}} \phi_{n_0}^{\boldsymbol{\Sigma}} \gg \phi_{n_0}^{\boldsymbol{\Sigma}},
\end{aligned} \tag{A.41}$$

the last inequality is from Condition 1. Then we have $\|\widehat{\boldsymbol{\Sigma}}^{(\widetilde{k})} - \widetilde{\boldsymbol{\xi}}_{\widetilde{k}}^{\boldsymbol{\Sigma}}\|_{\mathrm{F}} = \|\boldsymbol{S}^{(0)} - \widetilde{\boldsymbol{\xi}}_{\widetilde{k}}^{\boldsymbol{\Sigma}}\|_{\mathrm{F}} > aC_{\lambda_2}\phi_{n_0}^{\boldsymbol{\Sigma}} = a\lambda_2$. Therefore, for any $\widetilde{k} \in \{1, \ldots, \widetilde{K}_2\}$, $\widehat{\boldsymbol{\Sigma}}^{(\widetilde{k})} = \boldsymbol{S}^{(0)} \in \underset{\widetilde{k}\in\{1,\ldots,\widetilde{K}_2\}}{\cap} \mathcal{O}_{\boldsymbol{\Sigma}}^{(\widetilde{k})} \subseteq (\mathcal{V}_{\boldsymbol{\Sigma}}^{(\widetilde{k})} \cap \mathcal{O}_{\boldsymbol{\Sigma}}^{(\widetilde{k})}) \cup (\underset{\widetilde{k}\in\{1,\ldots,\widetilde{K}_2\}}{\cap} \mathcal{O}_{\boldsymbol{\Sigma}}^{(\widetilde{k})})$. Combining $\widehat{\boldsymbol{\Sigma}}^{(\widetilde{k})\circ} = \arg\min_{\boldsymbol{\Sigma}} \mathcal{Q}_{\boldsymbol{\Sigma}}^{(\widetilde{k})}(\boldsymbol{\Sigma})$ in the subspace $(\mathcal{V}_{\boldsymbol{\Sigma}}^{(\widetilde{k})} \cap \mathcal{O}_{\boldsymbol{\Sigma}}^{(\widetilde{k})c}) \cup (\underset{\widetilde{k}\in\{1,\ldots,\widetilde{K}_2\}}{\cap} \mathcal{O}_{\boldsymbol{\Sigma}}^{(\widetilde{k})})$, and $\widehat{\boldsymbol{\Sigma}}^{(\widetilde{k})} = \arg\min_{\boldsymbol{\Sigma}} \mathcal{Q}_{\boldsymbol{\Sigma}}^{(\widetilde{k})}(\boldsymbol{\Sigma})$ is the global minimum, then we have $\widehat{\boldsymbol{\Sigma}}^{(\widetilde{k})\circ} = \widehat{\boldsymbol{\Sigma}}^{(\widetilde{k})} = \boldsymbol{S}^{(0)}$, for any $\widetilde{k} \in \{1, \ldots, \widetilde{K}_2\}$. Furthermore, by (A.40), we have $\widehat{\boldsymbol{\Sigma}}^{(\widetilde{k})\circ} = \boldsymbol{S}^{(0)}$ is the global minimum of $\mathcal{Q}_{\boldsymbol{\Sigma}}^{(\widetilde{k})}(\boldsymbol{\Sigma})$ when $\mathcal{A}_{\boldsymbol{\Sigma}}$ is empty.

$(ii)'$ When $\mathcal{A}_{\boldsymbol{\Sigma}}$ is non-empty, by Lemma S13, for $\widetilde{k} \in \{\widetilde{k} | \widehat{\boldsymbol{\Omega}}_{\widetilde{k}}^{\boldsymbol{\Sigma}} = \mathcal{A}_{\boldsymbol{\Sigma}}, 1 \leq \widetilde{k} \leq \widetilde{K}_2\}$, $\widehat{\boldsymbol{\Sigma}}^{(\widetilde{k})} = \widetilde{\boldsymbol{\xi}}_{\widetilde{k}}^{\boldsymbol{\Sigma}}$ is the global minimum of $\mathcal{Q}_{\boldsymbol{\Sigma}}^{(\widetilde{k})}(\boldsymbol{\Sigma})$. Obviously, $\widehat{\boldsymbol{\Sigma}}^{(\widetilde{k})} = \widetilde{\boldsymbol{\xi}}_{\widetilde{k}}^{\boldsymbol{\Sigma}} \in \mathcal{V}_{\boldsymbol{\Sigma}}^{(\widetilde{k})} \cap \mathcal{O}_{\boldsymbol{\Sigma}}^{(\widetilde{k})} \subseteq (\mathcal{V}_{\boldsymbol{\Sigma}}^{(\widetilde{k})} \cap \mathcal{O}_{\boldsymbol{\Sigma}}^{(\widetilde{k})c}) \cup (\underset{\widetilde{k}\in\{1,\ldots,\widetilde{K}_2\}}{\cap} \mathcal{O}_{\boldsymbol{\Sigma}}^{(\widetilde{k})})$. Combining that $\widehat{\boldsymbol{\Sigma}}^{(\widetilde{k})\circ} = \arg\min \mathcal{Q}_{\boldsymbol{\Sigma}}^{(\widetilde{k})}(\boldsymbol{\Sigma})$ in the subspace $(\mathcal{V}_{\boldsymbol{\Sigma}}^{(\widetilde{k})} \cap \mathcal{O}_{\boldsymbol{\Sigma}}^{(\widetilde{k})c}) \cup (\underset{\widetilde{k}\in\{1,\ldots,\widetilde{K}_2\}}{\cap} \mathcal{O}_{\boldsymbol{\Sigma}}^{(\widetilde{k})})$, then we have $\widehat{\boldsymbol{\Sigma}}^{(\widetilde{k})\circ} = \widetilde{\boldsymbol{\xi}}_{\widetilde{k}}^{\boldsymbol{\Sigma}}$ for $\widetilde{k} \in \{\widetilde{k} | \widehat{\boldsymbol{\Omega}}_{\widetilde{k}}^{\boldsymbol{\Sigma}} = \mathcal{A}_{\boldsymbol{\Sigma}}, 1 \leq \widetilde{k} \leq \widetilde{K}_2\}$. Next, we show that for any $\widetilde{k}' \in \{\widetilde{k} | \widehat{\boldsymbol{\Omega}}_{\widetilde{k}}^{\boldsymbol{\Sigma}} \subseteq \mathcal{A}_{\boldsymbol{\Sigma}}^c, 1 \leq \widetilde{k} \leq \widetilde{K}_2\}$ and $\widetilde{k} \in \{\widetilde{k} | \widehat{\boldsymbol{\Omega}}_{\widetilde{k}}^{\boldsymbol{\Sigma}} = \mathcal{A}_{\boldsymbol{\Sigma}}, 1 \leq \widetilde{k} \leq \widetilde{K}_2\}$, $\mathcal{Q}_{\boldsymbol{\Sigma}}^{(\widetilde{k}')}(\widehat{\boldsymbol{\Sigma}}^{(\widetilde{k}')\circ}) > \mathcal{Q}_{\boldsymbol{\Sigma}}^{(\widetilde{k})}(\widehat{\boldsymbol{\Sigma}}^{(\widetilde{k})\circ})$.

By Lemma S13, for any $\widetilde{k}' \in \{\widetilde{k}|\widehat{\boldsymbol{\Omega}}^{\boldsymbol{\Sigma}}_{\widetilde{k}} \subseteq \mathcal{A}^c_{\boldsymbol{\Sigma}}, 1 \leq \widetilde{k} \leq \widetilde{K}_2\}$, $\widehat{\boldsymbol{\Sigma}}^{(\widetilde{k})\circ} = \boldsymbol{S}^{(0)}$ is the global minimum of $\mathcal{Q}^{(\widetilde{k}')}_{\boldsymbol{\Sigma}}(\boldsymbol{\Sigma})$. Combining that $\widehat{\boldsymbol{\Sigma}}^{(\widetilde{k}')\circ} = \arg\min_{\boldsymbol{\Sigma}} \mathcal{Q}^{(\widetilde{k}')}_{\boldsymbol{\Sigma}}(\boldsymbol{\Sigma})$ in the subspace $(\mathcal{V}^{(\widetilde{k}')}_{\boldsymbol{\Sigma}} \cap \mathcal{O}^{(\widetilde{k}')c}_{\boldsymbol{\Sigma}}) \cap (\underset{\widetilde{k}\in\{1,\ldots,\widetilde{K}_2\}}{\cap} \mathcal{O}^{(\widetilde{k})}_{\boldsymbol{\Sigma}})$, $\widehat{\boldsymbol{\Sigma}}^{(\widetilde{k})} = \arg\min_{\boldsymbol{\Sigma}} \mathcal{Q}^{(\widetilde{k})}_{\boldsymbol{\Sigma}}(\boldsymbol{\Sigma})$ is the global minimum, and $\widehat{\boldsymbol{\Sigma}}^{(\widetilde{k})} = \boldsymbol{S}^{(0)} \notin (\mathcal{V}^{(\widetilde{k}')}_{\boldsymbol{\Sigma}} \cap \mathcal{O}^{(\widetilde{k}')c}_{\boldsymbol{\Sigma}}) \cap (\underset{\widetilde{k}\in\{1,\ldots,\widetilde{K}_2\}}{\cap} \mathcal{O}^{(\widetilde{k})}_{\boldsymbol{\Sigma}})$, so we have

$$
\begin{aligned}
\mathcal{Q}^{(\widetilde{k}')}_{\boldsymbol{\Sigma}}(\widehat{\boldsymbol{\Sigma}}^{(\widetilde{k}')\circ}) &> \mathcal{Q}^{(\widetilde{k}')}_{\boldsymbol{\Sigma}}(\boldsymbol{S}^{(0)}) = l^{(\widetilde{k})}_{\boldsymbol{\Sigma}}(\boldsymbol{S}^{(0)}) + p^{(\widetilde{k})}_{\boldsymbol{\Sigma}}(\boldsymbol{S}^{(0)}) \\
&= \frac{1}{2}\|\boldsymbol{\Sigma} - \boldsymbol{S}^{(0)}\|^2_{\mathrm{F}} + p^{(\widetilde{k})}_{\boldsymbol{\Sigma}}(\|\boldsymbol{S}^{(0)} - \widetilde{\boldsymbol{\xi}}^{\boldsymbol{\Sigma}}_{\widetilde{k}'}\|_{\mathrm{F}}, \lambda_2),
\end{aligned}
\tag{A.42}
$$

and by $(i)'$ and (A.41), when $C_{\lambda_2}$ is large enough to satisfy (A.20)(A.21)(A.22), we have

$$
\|\boldsymbol{S}^{(0)} - \widetilde{\boldsymbol{\xi}}^{\boldsymbol{\Sigma}}_{\widetilde{k}'}\|_{\mathrm{F}} > a\lambda_2 > \|\boldsymbol{S}^{(0)} - \widetilde{\boldsymbol{\xi}}^{\boldsymbol{\Sigma}}_{\widetilde{k}}\|_{\mathrm{F}},
\tag{A.43}
$$

then by (A.42), we have

$$
\mathcal{Q}^{(\widetilde{k}')}_{\boldsymbol{\Sigma}}(\widehat{\boldsymbol{\Sigma}}^{(\widetilde{k}')\circ}) > \mathcal{Q}^{(\widetilde{k})}_{\boldsymbol{\Sigma}}(\boldsymbol{S}^{(0)}),
\tag{A.44}
$$

and we know that $\widehat{\boldsymbol{\Sigma}}^{(\widetilde{k})\circ} = \widetilde{\boldsymbol{\xi}}^{\boldsymbol{\Sigma}}_{\widetilde{\boldsymbol{k}}}$ is the global minimum of $\mathcal{Q}^{(\widetilde{k})}_{\boldsymbol{\Sigma}}(\boldsymbol{\Sigma})$, when $C_{\lambda_2}$ is large enough to satisfy $(A.20)(A.21)(A.22)$, so by $(A.44)$ we have

$$
\mathcal{Q}^{(\widetilde{k}')}_{\boldsymbol{\Sigma}}(\widehat{\boldsymbol{\Sigma}}^{(\widetilde{k})\circ}) > \mathcal{Q}^{(\widetilde{k})}_{\boldsymbol{\Sigma}}(\boldsymbol{S}^{(0)}) > \mathcal{Q}^{(\widetilde{k})}_{\boldsymbol{\Sigma}}(\widetilde{\boldsymbol{\xi}}^{\boldsymbol{\Sigma}}_{\widetilde{k}}) = \mathcal{Q}^{(\widetilde{k})}_{\boldsymbol{\Sigma}}(\widehat{\boldsymbol{\Sigma}}^{(\widetilde{k})\circ}).
\tag{A.45}
$$

Therefore, $\widehat{\boldsymbol{\Sigma}}^{\circ} = \underset{\{\widehat{\boldsymbol{\Sigma}}^{(\widetilde{k})\circ}\}_{\widetilde{k}\in\{1,\ldots,\widetilde{K}_2\}}}{\arg\min} \mathcal{Q}^{(\widetilde{k})}_{\boldsymbol{\Sigma}}(\widehat{\boldsymbol{\Sigma}}^{(0)\circ}) = \underset{\{\widetilde{\boldsymbol{\xi}}^{\boldsymbol{\Sigma}}_{\widetilde{k}}|\widehat{\boldsymbol{\Omega}}^{\boldsymbol{\Sigma}}_{\widetilde{k}}=\mathcal{A}_{\boldsymbol{\Sigma}},1\leq\widetilde{k}\leq\widetilde{K}_2\}}{\arg\min} \mathcal{Q}^{(\widetilde{k})}_{\boldsymbol{\Sigma}}(\widetilde{\boldsymbol{\xi}}^{\boldsymbol{\Sigma}}_{\widetilde{k}})$.

According to $(i)'$ and $(ii)'$, we have

$$
\widehat{\boldsymbol{\Sigma}}^{\circ} = \boldsymbol{S}^{(0)}\mathbb{I}(\mathcal{A}_{\boldsymbol{\Sigma}} \text{ is empty}) + \underset{\{\widetilde{\boldsymbol{\xi}}^{\boldsymbol{\Sigma}}_{\widetilde{k}}|\widehat{\boldsymbol{\Omega}}^{\boldsymbol{\Sigma}}_{\widetilde{k}}=\mathcal{A}_{\boldsymbol{\Sigma}},1\leq\widetilde{k}\leq\widetilde{K}_2\}}{\arg\min} \mathcal{Q}^{(\widetilde{k})}_{\boldsymbol{\Sigma}}(\widetilde{\boldsymbol{\xi}}^{\boldsymbol{\Sigma}}_{\widetilde{k}})\mathbb{I}(\mathcal{A}_{\boldsymbol{\Sigma}} \text{ is non-empty}).
\tag{A.46}
$$

By Lemma S13, we know that $\widehat{\boldsymbol{\Sigma}}^{\circ}$ is the global minimum of $(A.37)$ when $n_0 \to \infty$. By $(A.14)$,

we know that

$$\|\widehat{\boldsymbol{\Sigma}} - \boldsymbol{\Sigma}^{(0)\star}\|_{\mathrm{F}} = O_p \left[ \left( h_{\boldsymbol{\Sigma}} + \sqrt{\frac{|\widehat{\boldsymbol{\Omega}}_{\widetilde{k}}^{\boldsymbol{\Sigma}}| q^2 \log q}{\sum_{i=1}^{|\widehat{\boldsymbol{\Omega}}_{\widetilde{k}}^{\boldsymbol{\Sigma}}|} n_{\widehat{\boldsymbol{\Omega}}_{\widetilde{k}}^{\boldsymbol{\Sigma}}[i]}}} \right) \mathbb{I}(\mathcal{A}_{\boldsymbol{\Sigma}} \text{ is non-empty}) + \phi_{n_0}^{\boldsymbol{\Sigma}} \mathbb{I}(\mathcal{A}_{\boldsymbol{\Sigma}} \text{ is empty}) \right].$$

then Lemma S15 is proved.

## C.12 Proof of Lemma S16

This Lemma follows from Lemma 1 in [5] and is omitted here.

## C.13 Proof of Lemma S18

Write $\overrightarrow{\boldsymbol{z}}_i^{(0)} = (\overrightarrow{\boldsymbol{z}}_{i1}^{(0)}, \ldots, \overrightarrow{\boldsymbol{z}}_{iq+1}^{(0)})^\top$. By a slight modification of Nemirovski's inequality (Lemma S17), we have

$$\begin{aligned}
&\mathbb{E} \left[ \max_{1 \le j \le q+1} \sup_{\boldsymbol{\theta} \in \Theta} \left| \frac{1}{n_0} \sum_{i=1}^{n_0} \overrightarrow{\boldsymbol{z}}_{ij}^{(0)} L(y_i, \boldsymbol{x}_i^{(0)}, \boldsymbol{\theta}) - \mathbb{E} \left\{ \overrightarrow{\boldsymbol{z}}_{ij}^{(0)} L(y_i, \boldsymbol{x}_i^{(0)}, \boldsymbol{\theta}) \right\} \right|^2 \right] \\
&\quad \le \frac{8 \log(2q+2)}{n_0^2} \mathbb{E} \left[ \max_{1 \le j \le q+1} \sup_{\boldsymbol{\theta} \in \Theta} \sum_{i=1}^{n_0} \overrightarrow{\boldsymbol{z}}_{ij}^{(0)2} \left\{ L(y, \boldsymbol{x}_i^{(0)}, \boldsymbol{\theta}) \right\}^2 \right] \\
&\quad \le \frac{8 \log(2q+2)}{n_0^2} \mathbb{E} \left[ \sum_{i=1}^{n_0} \max_{1 \le j \le q+1} \overrightarrow{\boldsymbol{z}}_{ij}^{(0)2} \sup_{\boldsymbol{\theta} \in \Theta} \left\{ L(y_i, \boldsymbol{x}_i^{(0)}, \boldsymbol{\theta}) \right\}^2 \right] \\
&\quad \le \frac{8 \log(2q+2)}{n_0^2} c^2 n_0 \mathbb{E} \left[ \sup_{\boldsymbol{\theta} \in \Theta} \left\{ L(y_i, \boldsymbol{x}_i, \boldsymbol{\theta}) \right\}^2 \right] \\
&\quad = O \left( \frac{\log q}{n_0} \right),
\end{aligned}$$

where the last inequality is by Condition 2 and Condition 4. Then by Markov's inequality and Cauchy-Schwartz inequality, for a large enough constant $C > 0$, we have

$$
\begin{aligned}
&\Pr\left[\max_{1\le j\le q+1}\sup_{\boldsymbol{\theta}\in\Theta}\left|\frac{1}{n_0}\sum_{i=1}^{n_0}\overrightarrow{\boldsymbol{z}}_{ij}^{(0)}L(y_i,\boldsymbol{x}_i^{(0)},\boldsymbol{\theta})-\mathbb{E}\left\{\overrightarrow{\boldsymbol{z}}_{ij}^{(0)}L(y_i,\boldsymbol{x}_i^{(0)},\boldsymbol{\theta})\right\}\right|>C\sqrt{\frac{\log q}{n_0}}\right]\\
&\quad\le\frac{1}{C}\sqrt{\frac{n_0}{\log q}}\mathbb{E}\left[\max_{1\le j\le q+1}\sup_{\boldsymbol{\theta}\in\Theta}\left|\frac{1}{n_0}\sum_{i=1}^{n_0}\overrightarrow{\boldsymbol{z}}_{ij}^{(0)}L(y_i,\boldsymbol{x}_i^{(0)},\boldsymbol{\theta})-\mathbb{E}\left\{\overrightarrow{\boldsymbol{z}}_{ij}^{(0)}L(y_i,\boldsymbol{x}_i^{(0)},\boldsymbol{\theta})\right\}\right|\right]\\
&\quad\le\frac{1}{C}\sqrt{\frac{n_0}{\log q}}\left(\mathbb{E}\left[\max_{1\le j\le q+1}\sup_{\boldsymbol{\theta}\in\Theta}\left|\frac{1}{n_0}\sum_{i=1}^{n_0}\overrightarrow{\boldsymbol{z}}_{ij}^{(0)}L(y_i,\boldsymbol{x}_i^{(0)},\boldsymbol{\theta})-\mathbb{E}\left\{\overrightarrow{\boldsymbol{z}}_{ij}^{(0)}L(y_i,\boldsymbol{x}_i^{(0)},\boldsymbol{\theta})\right\}\right|^2\right]\right)^{1/2}\\
&\quad=O\left(\frac{1}{C}\right),
\end{aligned}
$$

then we know that

$$
\max_{1\le j\le q+1}\sup_{\boldsymbol{\theta}\in\Theta}\left|\frac{1}{n_0}\sum_{i=1}^{n_0}\overrightarrow{\boldsymbol{z}}_{ij}^{(0)}L(y_i,\boldsymbol{x}_i^{(0)},\boldsymbol{\theta})-\mathbb{E}\left\{\overrightarrow{\boldsymbol{z}}_{ij}^{(0)}L(y_i,\boldsymbol{x}_i^{(0)},\boldsymbol{\theta})\right\}\right|=O_p\left(\sqrt{\frac{\log q}{n_0}}\right),
$$

which means

$$
\begin{aligned}
&\sup_{\boldsymbol{\theta}\in\Theta}\left\|\frac{1}{n_0}\sum_{i=1}^{n_0}\overrightarrow{\boldsymbol{z}}_{i}^{(0)}L(y_i,\boldsymbol{x}_i^{(0)},\boldsymbol{\theta})-\mathbb{E}\left\{\overrightarrow{\boldsymbol{z}}_{i}^{(0)}L(y_i,\boldsymbol{x}_i^{(0)},\boldsymbol{\theta})\right\}\right\|_2\\
&\le\sqrt{q+1}\max_{1\le j\le q+1}\sup_{\boldsymbol{\theta}\in\Theta}\left|\frac{1}{n_0}\sum_{i=1}^{n_0}\overrightarrow{\boldsymbol{z}}_{ij}^{(0)}L(y_i,\boldsymbol{x}_i^{(0)},\boldsymbol{\theta})-\mathbb{E}\left\{\overrightarrow{\boldsymbol{z}}_{ij}^{(0)}L(y_i,\boldsymbol{x}_i^{(0)},\boldsymbol{\theta})\right\}\right|\\
&=O_p\left(\sqrt{\frac{q\log q}{n_0}}\right).
\end{aligned}
\tag{A.47}
$$

On the other hand, by Condition 2, we have

$$
\begin{aligned}
\sup_{\boldsymbol{\theta}\in\Theta} \left\| \mathbb{E}\left\{ \overrightarrow{\boldsymbol{z}}_{i}^{(0)} L(y_i, \boldsymbol{x}_i^{(0)}, \boldsymbol{\theta}) \right\} \right\|_2 &\leq \sqrt{q+1} \sup_{\boldsymbol{\theta}\in\Theta} \max_{1\leq j\leq q} \left| \mathbb{E}\left\{ \overrightarrow{\boldsymbol{z}}_{ij}^{(0)} L(y_i, \boldsymbol{x}_i^{(0)}, \boldsymbol{\theta}) \right\} \right| \\
&\leq \sqrt{q+1} \sup_{\boldsymbol{\theta}\in\Theta} \mathbb{E}\left\{ \max_{1\leq j\leq q+1} |\overrightarrow{\boldsymbol{z}}_{ij}^{(0)}| |L(y_i, \boldsymbol{x}_i^{(0)}, \boldsymbol{\theta}| \right\} \\
&\leq \sqrt{q+1} c \sup_{\boldsymbol{\theta}\in\Theta} \mathbb{E}\left\{ \left| L(y_i, \boldsymbol{x}_i^{(0)}, \boldsymbol{\theta}) \right| \right\} \\
&= O_p\left(\sqrt{q}\right),
\end{aligned}
\tag{A.48}
$$

where the last equality holds since $\mathbb{E}(|L(y_i, \boldsymbol{x}_i^{(0)}, \boldsymbol{\theta})|) \leq \mathbb{E}(\sup\limits_{\boldsymbol{\theta}\in\Theta} |L(y_i, \boldsymbol{x}_i^{(0)}, \boldsymbol{\theta})|) < \infty$. Combining (A.47) and (A.48), when $\log q = O(n_0)$,

$$
\left\| \frac{1}{n_0} \sum_{i=1}^{n_0} \overrightarrow{\boldsymbol{z}}_{ij}^{(0)} L(y_i, \boldsymbol{x}_i^{(0)}, \boldsymbol{\theta}) \right\|_2 = O_p(\sqrt{q}). \tag{A.49}
$$

Then Lemma S18 is proved.

## C.14 Proof of Lemma S19

When $\mathbb{E}(\overrightarrow{\boldsymbol{z}}^{(0)}\overrightarrow{\boldsymbol{z}}^{(0)\top}) = \boldsymbol{I}_{q+1}$ and $\mathbb{E}(\overrightarrow{\boldsymbol{z}}^{(0)}) = (1, \mathbf{0}_q^\top)^\top$, using the Woodbury matrix identity, we have

$$
\begin{aligned}
& \left\| \frac{1}{n_{\widehat{\mathcal{A}}}} \sum_{i=1}^{n_{\widehat{\mathcal{A}}}} \overrightarrow{\boldsymbol{z}}_i \left( \frac{1}{n_0} \sum_{i=1}^{n_0} \overrightarrow{\boldsymbol{z}}_i^{(0)} \overrightarrow{\boldsymbol{z}}_i^{(0)\top} \right)^{-1} - \mathbb{E}\left( \overrightarrow{\boldsymbol{z}}^{(0)\top} \right) \left\{ \mathbb{E}\left( \overrightarrow{\boldsymbol{z}}^{(0)} \overrightarrow{\boldsymbol{z}}^{(0)\top} \right) \right\}^{-1} \right\|_2 \\
& \leq \left\| \left\{ \frac{1}{n_{\widehat{\mathcal{A}}}} \sum_{i=1}^{n_{\widehat{\mathcal{A}}}} \overrightarrow{\boldsymbol{z}}_i - \mathbb{E}\left( \overrightarrow{\boldsymbol{z}}^{(0)\top} \right) \right\} \left( \frac{1}{n_0} \sum_{i=1}^{n_0} \overrightarrow{\boldsymbol{z}}_i^{(0)} \overrightarrow{\boldsymbol{z}}_i^{(0)\top} \right)^{-1} \right\|_2 \\
& \quad + \left\| \mathbb{E}\left( \overrightarrow{\boldsymbol{z}}^{(0)\top} \right) \left[ \left( \frac{1}{n_0} \sum_{i=1}^{n_0} \overrightarrow{\boldsymbol{z}}_i^{(0)} \overrightarrow{\boldsymbol{z}}_i^{(0)\top} \right)^{-1} - \left\{ \mathbb{E}\left( \overrightarrow{\boldsymbol{z}}^{(0)} \overrightarrow{\boldsymbol{z}}^{(0)\top} \right) \right\}^{-1} \right] \right\|_2 \\
& \leq \left\| \frac{1}{n_{\widehat{\mathcal{A}}}} \sum_{i=1}^{n_{\widehat{\mathcal{A}}}} \overrightarrow{\boldsymbol{z}}_i - \mathbb{E}\left( \overrightarrow{\boldsymbol{z}}^{(0)\top} \right) \right\|_2 \Psi_{\min}^{-1} \left( \frac{1}{n_0} \sum_{i=1}^{n_0} \overrightarrow{\boldsymbol{z}}_i^{(0)} \overrightarrow{\boldsymbol{z}}_i^{(0)\top} \right) \\
& \quad + \left\| \mathbb{E}\left( \overrightarrow{\boldsymbol{z}}^{(0)\top} \right) \right\|_2 \Psi_{\min}^{-1} \left( \frac{1}{n_0} \sum_{i=1}^{n_0} \overrightarrow{\boldsymbol{z}}_i^{(0)} \overrightarrow{\boldsymbol{z}}_i^{(0)\top} \right) \Psi_{\min}^{-1} \left( \mathbb{E}\left( \overrightarrow{\boldsymbol{z}}^{(0)} \overrightarrow{\boldsymbol{z}}^{(0)\top} \right) \right) \\
& \qquad \times \left\| \frac{1}{n_0} \sum_{i=1}^{n_0} \overrightarrow{\boldsymbol{z}}_i^{(0)} \overrightarrow{\boldsymbol{z}}_i^{(0)\top} - \mathbb{E}\left( \overrightarrow{\boldsymbol{z}}^{(0)} \overrightarrow{\boldsymbol{z}}^{(0)\top} \right) \right\|_2
\end{aligned}
$$

Firstly, for $\| \frac{1}{n_{\widehat{\mathcal{A}}}} \sum_{i=1}^{n_{\widehat{\mathcal{A}}}} \overrightarrow{\boldsymbol{z}}_i - \mathbb{E}(\overrightarrow{\boldsymbol{z}}^{(0)\top}) \|_2$, by Theorem 2, we know that

$$
\left\| \frac{1}{n_{\widehat{\mathcal{A}}}} \sum_{i=1}^{n_{\widehat{\mathcal{A}}}} \overrightarrow{\boldsymbol{z}}_i - \mathbb{E}\left( \overrightarrow{\boldsymbol{z}}^{(0)\top} \right) \right\|_2 = O_p(h_{\boldsymbol{\mu}} + \phi_{n_{\widehat{\mathcal{A}}}}^{\boldsymbol{\mu}}) = O_p\left( \sqrt{\frac{q}{n_0}} \right). \tag{A.50}
$$

For $\Psi_{\min}^{-1}(\frac{1}{n_0} \sum_{i=1}^{n_0} \overrightarrow{\boldsymbol{z}}_i^{(0)} \overrightarrow{\boldsymbol{z}}_i^{(0)\top})$, by Lemma S11, there exists two constants $t_1 > t_2 > 0$ such that

$$
\Pr\left( t_1 > \Psi\left( \frac{1}{n_0} \sum_{i=1}^{n_0} (\boldsymbol{z}_i^{(0)} - \overline{\boldsymbol{z}}^{(0)})(\boldsymbol{z}_i^{(0)} - \overline{\boldsymbol{z}}^{(0)})^\top \right) > t_2 \right) \to 1.
$$

then by Lemma S9, we know that

$$
\begin{aligned}
\Psi_{\min}\left(\frac{1}{n_0}\sum_{i=1}^{n_0}\overrightarrow{\boldsymbol{z}}_i^{(0)}\overrightarrow{\boldsymbol{z}}_i^{(0)\top}\right) &= \min\left\{1, \Psi_{\min}\left(\frac{1}{n_0}\boldsymbol{z}_i^{(0)}\boldsymbol{z}_i^{(0)\top}\right)\right\} \\
&= \min\left\{1, \Psi_{\min}\left(\left[\frac{1}{n_0}\sum_{i=1}^{n_0}(\boldsymbol{z}_i^{(0)}-\overline{\boldsymbol{z}}^{(0)})(\boldsymbol{z}_i^{(0)}-\overline{\boldsymbol{z}}^{(0)})^\top\right]+\overline{\boldsymbol{z}}^{(0)}\overline{\boldsymbol{z}}^{(0)\top}\right)\right\} \\
&\geq \min\left\{1, \Psi_{\min}\left(\frac{1}{n_0}\sum_{i=1}^{n_0}(\boldsymbol{z}_i^{(0)}-\overline{\boldsymbol{z}}^{(0)})(\boldsymbol{z}_i^{(0)}-\overline{\boldsymbol{z}}^{(0)})^\top\right)+\Psi_{\min}\left(\overline{\boldsymbol{z}}^{(0)}\overline{\boldsymbol{z}}^{(0)\top}\right)\right\} \\
&\geq \min\left\{1, \Psi_{\min}\left(\frac{1}{n_0}\sum_{i=1}^{n_0}(\boldsymbol{z}_i^{(0)}-\overline{\boldsymbol{z}}^{(0)})(\boldsymbol{z}_i^{(0)}-\overline{\boldsymbol{z}}^{(0)})^\top\right)\right\} \geq \min\{1, t_2\},
\end{aligned}
\tag{A.51}
$$

with probability tending to 1. For $\|\mathbb{E}(\overrightarrow{\boldsymbol{z}}^{(0)\top})\|_2$, we know that $\|\mathbb{E}(\overrightarrow{\boldsymbol{z}}^{(0)\top})\|_2 = O(1)$. For $\Psi_{\min}^{-1}(\mathbb{E}(\overrightarrow{\boldsymbol{z}}^{(0)}\overrightarrow{\boldsymbol{z}}^{(0)\top}))$, we know that $\Psi_{\min}^{-1}(\mathbb{E}(\overrightarrow{\boldsymbol{z}}^{(0)}\overrightarrow{\boldsymbol{z}}^{(0)\top})) = O(1)$. For $\|\frac{1}{n_0}\sum_{i=1}^{n_0}\overrightarrow{\boldsymbol{z}}_i^{(0)}\overrightarrow{\boldsymbol{z}}_i^{(0)\top} - \mathbb{E}(\overrightarrow{\boldsymbol{z}}^{(0)}\overrightarrow{\boldsymbol{z}}^{(0)\top})\|_2$,

$$
\begin{aligned}
\left\|\frac{1}{n_0}\sum_{i=1}^{n_0}\overrightarrow{\boldsymbol{z}}_i^{(0)}\overrightarrow{\boldsymbol{z}}_i^{(0)\top}-\mathbb{E}\left(\overrightarrow{\boldsymbol{z}}^{(0)}\overrightarrow{\boldsymbol{z}}^{(0)\top}\right)\right\|_2 &= \left\|\frac{1}{n_0}\sum_{i=1}^{n_0}(\boldsymbol{z}_i^{(0)}-\overline{\boldsymbol{z}}^{(0)})(\boldsymbol{z}_i^{(0)}-\overline{\boldsymbol{z}}^{(0)})^\top-\operatorname{Cov}\left(\boldsymbol{z}^{(0)}\right)\right\|_2 \\
&\quad + \left\|\overline{\boldsymbol{z}}^{(0)}\overline{\boldsymbol{z}}^{(0)\top}-\boldsymbol{\mu}^{(0)\star}\boldsymbol{\mu}^{(0)\star\top}\right\|_2 \\
&\leq \left\|\frac{1}{n_0}\sum_{i=1}^{n_0}(\boldsymbol{z}_i^{(0)}-\overline{\boldsymbol{z}}^{(0)})(\boldsymbol{z}_i^{(0)}-\overline{\boldsymbol{z}}^{(0)})^\top-\operatorname{Cov}\left(\boldsymbol{z}^{(0)}\right)\right\|_2 \\
&\quad + \left\|\overline{\boldsymbol{z}}^{(0)}-\boldsymbol{\mu}^{(0)\star}\right\|_2\left(\left\|\overline{\boldsymbol{z}}^{(0)}\right\|_2+\left\|\boldsymbol{\mu}^{(0)\star}\right\|_2\right) \\
&\leq O_p\left(\sqrt{\frac{q\log q}{n_0}}+\sqrt{\frac{q}{n_0}}\right) = O_p\left(\sqrt{\frac{q\log q}{n_0}}\right)
\end{aligned}
\tag{A.52}
$$

the last inequality is by Lemma S4, S5 and Condition 2. Then combine (A.50)(A.51)(A.52), we get

$$
\left\|\frac{1}{n_{\widehat{\mathcal{A}}}}\sum_{i=1}^{n_{\widehat{\mathcal{A}}}}\overrightarrow{\boldsymbol{z}}_i\left(\frac{1}{n_0}\sum_{i=1}^{n_0}\overrightarrow{\boldsymbol{z}}_i^{(0)}\overrightarrow{\boldsymbol{z}}_i^{(0)\top}\right)^{-1}-\mathbb{E}\left(\overrightarrow{\boldsymbol{z}}^{(0)\top}\right)\left\{\mathbb{E}\left(\overrightarrow{\boldsymbol{z}}^{(0)}\overrightarrow{\boldsymbol{z}}^{(0)\top}\right)\right\}^{-1}\right\|_2 = O_p\left(\sqrt{\frac{q}{n_0}}+\sqrt{\frac{q\log q}{n_0}}\right).
\tag{A.53}
$$

then Lemma S19 is proved.

## C.15 Proof of Lemma S20

By the Conditions of $\overrightarrow{\boldsymbol{z}}_i^{(0)}$ and $\overrightarrow{\boldsymbol{z}}_i$ in main text and Theorem 2, we know that $\overrightarrow{\boldsymbol{z}}_i^{(0)}$ and $\overrightarrow{\boldsymbol{z}}_i$ are in the sample space $\mathcal{S}$ which is defined as

$$
\begin{aligned}
\mathcal{S} = &\Bigg\{ \{\overrightarrow{\boldsymbol{z}}_i^{(0)}\}_{i=1}^{n_0}, \{\overrightarrow{\boldsymbol{z}}_i\}_{i=1}^{n_{\widehat{\mathcal{A}}}}, \overrightarrow{\boldsymbol{z}}_i^{(0)} = (1, \boldsymbol{z}_i^{(0)\top})^\top, \overrightarrow{\boldsymbol{z}}_i = (1, \widehat{\boldsymbol{z}}_i^\top)^\top \in \mathbb{R}^{q+1} \Bigg| \|\boldsymbol{z}_i^{(0)}\|_\infty, \|\widehat{\boldsymbol{z}}_i\|_\infty \\
&\text{is bounded a.e. There exists a constant } c' \text{ such that } 1/c' < \Psi(\mathrm{Cov}(\boldsymbol{z}_i^{(0)})) < c' \text{ and } 1/c' < \Psi(\mathrm{Cov}(\widehat{\boldsymbol{z}}_i)) < c'. \\
&\text{There exists a constant } M' \text{ such that } \mathbb{E}\|\overrightarrow{\boldsymbol{z}}^{(0)} \boldsymbol{\delta}^{(t)}_{\overrightarrow{\boldsymbol{z}}^{(0)}}\|_2^2 / \{\mathbb{E}\|\overrightarrow{\boldsymbol{z}}^{(0)}\|_2^2 \mathbb{E}|\boldsymbol{\delta}^{(t)}_{\overrightarrow{\boldsymbol{z}}^{(0)}}|^2\} \leq M', \ t = 1, \ldots, d. \\
&\|\frac{1}{n_{\widehat{\mathcal{A}}}} \sum_{i=1}^{n_{\widehat{\mathcal{A}}}} \overrightarrow{\boldsymbol{z}}_i - \overrightarrow{\boldsymbol{\mu}}^{(0)\star}\|_2 = O_p\left\{(h_{\boldsymbol{\mu}} + \phi^{\boldsymbol{\mu}}_{n_{\widehat{\mathcal{A}}}})\right\}, \\
&\|\frac{1}{n_{\widehat{\mathcal{A}}}} \sum_{i=1}^{n_{\widehat{\mathcal{A}}}} \left(\overrightarrow{\boldsymbol{z}}_i - \overrightarrow{\overline{\boldsymbol{z}}}\right)\left(\overrightarrow{\boldsymbol{z}}_i - \overrightarrow{\overline{\boldsymbol{z}}}\right)^\top - \overrightarrow{\boldsymbol{\Sigma}}^{(0)\star}\|_{\mathrm{F}} = O_p\left\{(h_{\boldsymbol{\Sigma}} + \phi^{\boldsymbol{\Sigma}}_{n_{\widehat{\mathcal{A}}}})\right\}. \|(\boldsymbol{\Sigma}^{(0)\star})^{-1/2}\|_\infty \text{ is bounded} \Bigg\},
\end{aligned}
$$

where $\mathrm{Cov}(\boldsymbol{z}_i^{(0)}) = \boldsymbol{\Sigma}^{(0)\star}$, $\mathrm{Cov}(\widehat{\boldsymbol{z}}_i) = \boldsymbol{\Sigma}^{(k)\star}$, where $\widehat{\boldsymbol{z}}_i$ belongs to the $k$th unlabeled dataset. $\overrightarrow{\overline{\boldsymbol{z}}} = \frac{1}{n_{\widehat{\mathcal{A}}}} \sum_{i=1}^{n_{\widehat{\mathcal{A}}}} \overrightarrow{\boldsymbol{z}}_i$, $\overrightarrow{\boldsymbol{\Sigma}}^{(0)\star} = \begin{pmatrix} 0 & \boldsymbol{0}_q^\top \\ \boldsymbol{0}_q & \mathrm{Cov}(\boldsymbol{z}_i^{(0)}) \end{pmatrix}$, $\overrightarrow{\boldsymbol{\mu}}^{(0)\star} = (1, \boldsymbol{\mu}^{(0)\star\top})^\top$, and the definition of $\boldsymbol{\delta}^{(t)}_{\overrightarrow{\boldsymbol{z}}^{(0)}}$ is given in Condition 6. We prove that $\overrightarrow{\boldsymbol{s}}_i^{(0)}$ and $\overrightarrow{\boldsymbol{s}}_i$ also belong to $\mathcal{S}$.

Next, define $\overrightarrow{\boldsymbol{s}}_i^{(0)} = (1, \boldsymbol{s}_i^{(0)\top})^\top$ and $\overrightarrow{\boldsymbol{s}}_i = (1, \boldsymbol{s}_i^\top)^\top$, where $\boldsymbol{s}_i^{(0)} = (\boldsymbol{\Sigma}^{(0)\star})^{-1/2}(\boldsymbol{z}_i^{(0)} - \boldsymbol{\mu}^{(0)\star})$ and $\boldsymbol{s}_i = (\boldsymbol{\Sigma}^{(0)\star})^{-1/2}(\widehat{\boldsymbol{z}}_i - \boldsymbol{\mu}^{(0)\star})$. By the regularity condition $\|(\boldsymbol{\Sigma}^{(0)\star})^{-1/2}\|_\infty = O(1)$, the boundedness of $\|\boldsymbol{z}_i^{(0)}\|_\infty$ and $\|\widehat{\boldsymbol{z}}_i\|_\infty$ implies the boundedness of $\|\boldsymbol{s}_i^{(0)}\|_\infty$ and $\|\boldsymbol{s}_i\|_\infty$. Indeed, $\|\boldsymbol{s}_i^{(0)}\|_\infty \leq \|(\boldsymbol{\Sigma}^{(0)\star})^{-1/2}\|_\infty \|\boldsymbol{z}_i^{(0)} - \boldsymbol{\mu}^{(0)\star}\|_\infty = O(1)$, because $\|\boldsymbol{\mu}^{(0)\star}\|_\infty = \|\mathbb{E}\boldsymbol{z}_i^{(0)}\|_\infty \leq \mathbb{E}\|\boldsymbol{z}_i^{(0)}\|_\infty = O(1)$. Similarly, $\|\boldsymbol{s}_i\|_\infty \leq \|(\boldsymbol{\Sigma}^{(0)\star})^{-1/2}\|_\infty \|\widehat{\boldsymbol{z}}_i - \boldsymbol{\mu}^{(0)\star}\|_\infty = O(1)$. Hence $\|\overrightarrow{\boldsymbol{s}}_i^{(0)}\|_\infty$ and $\|\overrightarrow{\boldsymbol{s}}_i\|_\infty$ are bounded a.e.

Since $\mathrm{Cov}(\boldsymbol{s}_i^{(0)}) = (\boldsymbol{\Sigma}^{(0)\star})^{-1/2}\mathrm{Cov}(\boldsymbol{z}_i^{(0)})(\boldsymbol{\Sigma}^{(0)\star})^{-1/2} = \boldsymbol{I}_q$, there exists a constant $c'$ such that $1/c' < \Psi_{\min}(\mathrm{Cov}(\boldsymbol{s}_i^{(0)})) \leq \Psi_{\max}(\mathrm{Cov}(\boldsymbol{s}_i^{(0)})) < c'$. Moreover, $\mathrm{Cov}(\boldsymbol{s}_i) = (\boldsymbol{\Sigma}^{(0)\star})^{-1/2}\mathrm{Cov}(\widehat{\boldsymbol{z}}_i) \ (\boldsymbol{\Sigma}^{(0)\star})^{-1/2}$. Since $\widehat{\boldsymbol{z}}_i \in \mathcal{S}$ and $1/c' < \Psi_{\min}(\boldsymbol{\Sigma}^{(0)\star}) \leq \Psi_{\max}(\boldsymbol{\Sigma}^{(0)\star}) < c'$, there exists a constant $c''$ such that $1/c'' < \Psi_{\min}(\mathrm{Cov}(\boldsymbol{s}_i)) \leq \Psi_{\max}(\mathrm{Cov}(\boldsymbol{s}_i)) < c''$.

Next, we verify Condition 6 for the normalized basis. The transformation from $\overrightarrow{\boldsymbol{s}}^{(0)}$ to $\overrightarrow{\boldsymbol{z}}^{(0)}$ can be written as $\overrightarrow{\boldsymbol{z}}^{(0)} = \boldsymbol{T}\overrightarrow{\boldsymbol{s}}^{(0)}$, where $\boldsymbol{T} = \begin{pmatrix} 1 & \boldsymbol{0}_q^\top \\ \boldsymbol{\mu}^{(0)\star} & (\boldsymbol{\Sigma}^{(0)\star})^{1/2} \end{pmatrix}$ is nonsingular. Hence $\mathrm{span}\{\overrightarrow{\boldsymbol{s}}^{(0)}\} = \mathrm{span}\{\overrightarrow{\boldsymbol{z}}^{(0)}\}$. Let $\boldsymbol{A}_{\boldsymbol{z}}(\boldsymbol{\theta}^\star)$ and $\boldsymbol{A}_{\boldsymbol{s}}(\boldsymbol{\theta}^\star)$ denote the projection coefficient matrices

defined by $\overrightarrow{\boldsymbol{z}}^{(0)}$ and $\overrightarrow{\boldsymbol{s}}^{(0)}$, respectively. Since $\overrightarrow{\boldsymbol{z}}^{(0)} = \boldsymbol{T}\overrightarrow{\boldsymbol{s}}^{(0)}$, we have $\boldsymbol{A}_{\boldsymbol{z}}(\boldsymbol{\theta}^\star) = \boldsymbol{T}^{-\top}\boldsymbol{A}_{\boldsymbol{s}}(\boldsymbol{\theta}^\star)$, and therefore $\boldsymbol{A}_{\boldsymbol{z}}(\boldsymbol{\theta}^\star)^\top\overrightarrow{\boldsymbol{z}}^{(0)} = \boldsymbol{A}_{\boldsymbol{s}}(\boldsymbol{\theta}^\star)^\top\overrightarrow{\boldsymbol{s}}^{(0)}$. Thus $\boldsymbol{\delta}_{\overrightarrow{\boldsymbol{z}}^{(0)}} = \boldsymbol{\delta}_{\overrightarrow{\boldsymbol{s}}^{(0)}}$. Since the normalized basis spans the same projection space as the original basis, it is also theoretically optimal. Therefore Condition 6 holds for $\overrightarrow{\boldsymbol{s}}^{(0)}$, that is, there exists a constant $M'$ such that $\mathbb{E}\|\overrightarrow{\boldsymbol{s}}^{(0)}\boldsymbol{\delta}^{(t)}_{\overrightarrow{\boldsymbol{s}}^{(0)}}\|_2^2/\{\mathbb{E}\|\overrightarrow{\boldsymbol{s}}^{(0)}\|_2^2\mathbb{E}|\boldsymbol{\delta}^{(t)}_{\overrightarrow{\boldsymbol{s}}^{(0)}}|^2\} \leq M'$ for $t = 1, \ldots, d$.

Since $\|\frac{1}{n_{\widehat{\mathcal{A}}}}\sum_{i=1}^{n_{\widehat{\mathcal{A}}}}\overrightarrow{\boldsymbol{z}}_i - \overrightarrow{\boldsymbol{\mu}}^{(0)\star}\|_2 = O_p\{h_{\boldsymbol{\mu}} + \phi^{\boldsymbol{\mu}}_{n_{\widehat{\mathcal{A}}}}\}$, it remains to verify the same rate for the normalized variables. Because $\mathbb{E}(\boldsymbol{s}_i^{(0)}) = \boldsymbol{0}_q$, we have $\|\frac{1}{n_{\widehat{\mathcal{A}}}}\sum_{i=1}^{n_{\widehat{\mathcal{A}}}}\boldsymbol{s}_i - \mathbb{E}(\boldsymbol{s}_i^{(0)})\|_2 = \|(\boldsymbol{\Sigma}^{(0)\star})^{-1/2}\{\frac{1}{n_{\widehat{\mathcal{A}}}}\sum_{i=1}^{n_{\widehat{\mathcal{A}}}}\widehat{\boldsymbol{z}}_i - \boldsymbol{\mu}^{(0)\star}\}\|_2 \leq \|(\boldsymbol{\Sigma}^{(0)\star})^{-1/2}\|_2\|\frac{1}{n_{\widehat{\mathcal{A}}}}\sum_{i=1}^{n_{\widehat{\mathcal{A}}}}\widehat{\boldsymbol{z}}_i - \boldsymbol{\mu}^{(0)\star}\|_2 = O_p\{h_{\boldsymbol{\mu}} + \phi^{\boldsymbol{\mu}}_{n_{\widehat{\mathcal{A}}}}\}$, where $\|(\boldsymbol{\Sigma}^{(0)\star})^{-1/2}\|_2 = O(1)$ follows from the eigenvalue condition on $\boldsymbol{\Sigma}^{(0)\star}$. Therefore $\|\frac{1}{n_{\widehat{\mathcal{A}}}}\sum_{i=1}^{n_{\widehat{\mathcal{A}}}}\overrightarrow{\boldsymbol{s}}_i - \mathbb{E}(\overrightarrow{\boldsymbol{s}}_i^{(0)})\|_2 = O_p\{h_{\boldsymbol{\mu}} + \phi^{\boldsymbol{\mu}}_{n_{\widehat{\mathcal{A}}}}\}$.

Similarly, we verify the covariance rate. Let $\overline{\boldsymbol{s}} = \frac{1}{n_{\widehat{\mathcal{A}}}}\sum_{i=1}^{n_{\widehat{\mathcal{A}}}}\boldsymbol{s}_i$ and $\overline{\widehat{\boldsymbol{z}}} = \frac{1}{n_{\widehat{\mathcal{A}}}}\sum_{i=1}^{n_{\widehat{\mathcal{A}}}}\widehat{\boldsymbol{z}}_i$. Then $\frac{1}{n_{\widehat{\mathcal{A}}}}\sum_{i=1}^{n_{\widehat{\mathcal{A}}}}(\boldsymbol{s}_i - \overline{\boldsymbol{s}})(\boldsymbol{s}_i - \overline{\boldsymbol{s}})^\top - \mathrm{Cov}(\boldsymbol{s}_i^{(0)}) = (\boldsymbol{\Sigma}^{(0)\star})^{-1/2}\left[\frac{1}{n_{\widehat{\mathcal{A}}}}\sum_{i=1}^{n_{\widehat{\mathcal{A}}}}(\widehat{\boldsymbol{z}}_i - \overline{\widehat{\boldsymbol{z}}})(\widehat{\boldsymbol{z}}_i - \overline{\widehat{\boldsymbol{z}}})^\top - \boldsymbol{\Sigma}^{(0)\star}\right](\boldsymbol{\Sigma}^{(0)\star})^{-1/2}$. Hence $\|\frac{1}{n_{\widehat{\mathcal{A}}}}\sum_{i=1}^{n_{\widehat{\mathcal{A}}}}(\boldsymbol{s}_i - \overline{\boldsymbol{s}})(\boldsymbol{s}_i - \overline{\boldsymbol{s}})^\top - \mathrm{Cov}(\boldsymbol{s}_i^{(0)})\|_{\mathrm{F}} \leq \|(\boldsymbol{\Sigma}^{(0)\star})^{-1/2}\|_2^2\|\frac{1}{n_{\widehat{\mathcal{A}}}}\sum_{i=1}^{n_{\widehat{\mathcal{A}}}}(\widehat{\boldsymbol{z}}_i - \overline{\widehat{\boldsymbol{z}}})(\widehat{\boldsymbol{z}}_i - \overline{\widehat{\boldsymbol{z}}})^\top - \boldsymbol{\Sigma}^{(0)\star}\|_{\mathrm{F}} = O_p\{h_{\boldsymbol{\Sigma}} + \phi^{\boldsymbol{\Sigma}}_{n_{\widehat{\mathcal{A}}}}\}$. Equivalently, for the augmented variables, $\|\frac{1}{n_{\widehat{\mathcal{A}}}}\sum_{i=1}^{n_{\widehat{\mathcal{A}}}}(\overrightarrow{\boldsymbol{s}}_i - \overrightarrow{\overline{\boldsymbol{s}}})(\overrightarrow{\boldsymbol{s}}_i - \overrightarrow{\overline{\boldsymbol{s}}})^\top - \overrightarrow{\boldsymbol{\Sigma}}_{\boldsymbol{s}}^{(0)\star}\|_{\mathrm{F}} = O_p\{h_{\boldsymbol{\Sigma}} + \phi^{\boldsymbol{\Sigma}}_{n_{\widehat{\mathcal{A}}}}\}$, where $\overrightarrow{\boldsymbol{\Sigma}}_{\boldsymbol{s}}^{(0)\star} = \begin{pmatrix} 0 & \boldsymbol{0}_q^\top \\ \boldsymbol{0}_q & \boldsymbol{I}_q \end{pmatrix}$.

Finally, $\mathrm{Cov}(\boldsymbol{s}_i^{(0)}) = \boldsymbol{I}_q$, and hence $\|\mathrm{Cov}(\boldsymbol{s}_i^{(0)})^{-1/2}\|_\infty = \|\boldsymbol{I}_q\|_\infty = 1$. Therefore $\{\overrightarrow{\boldsymbol{s}}_i^{(0)}\}_{i=1}^{n_0}$ and $\{\overrightarrow{\boldsymbol{s}}_i\}_{i=1}^{n_{\widehat{\mathcal{A}}}}$ satisfy the same conditions in $\mathcal{S}$.

## C.16 Proof of Lemma S21

The objective function is as follows,

$$
\begin{aligned}
\mathcal{L}(\boldsymbol{\theta}) &= \frac{c^\star}{n_0}\sum_{i=1}^{n_0} L(y_i, \boldsymbol{x}_i^{(0)}, \boldsymbol{\theta}) + \frac{1 - c^\star}{n_{\widehat{\mathcal{A}}}}\sum_{i=1}^{n_{\widehat{\mathcal{A}}}}\overrightarrow{\boldsymbol{z}}_i^\top\widehat{\boldsymbol{\beta}}(\boldsymbol{\theta}) \\
&= \frac{1}{n_0}\sum_{i=1}^{n_0}\left\{c^\star + (1 - c^\star)\left(\frac{1}{n_{\widehat{\mathcal{A}}}}\sum_{i=1}^{n_{\widehat{\mathcal{A}}}}\overrightarrow{\boldsymbol{z}_i}\right)^\top\left(\frac{1}{n_0}\sum_{i=1}^{n_0}\overrightarrow{\boldsymbol{z}}_i^{(0)}\overrightarrow{\boldsymbol{z}}_i^{(0)\top}\right)^{-1}\overrightarrow{\boldsymbol{z}}_i^{(0)}\right\} L\left(y_i, \boldsymbol{x}_i^{(0)}, \boldsymbol{\theta}\right).
\end{aligned}
$$

We first show that it suffices to consider the situation where $\mathbb{E}(\overrightarrow{\boldsymbol{z}}^{(0)}\overrightarrow{\boldsymbol{z}}^{(0)\top}) = \boldsymbol{I}_{q+1}$ and

$\mathbb{E}(\overrightarrow{\boldsymbol{z}}^{(0)}) = (1, \mathbf{0}_q^\top)^\top$ in the following proofs. When $\mathbb{E}(\overrightarrow{\boldsymbol{z}}^{(0)}\overrightarrow{\boldsymbol{z}}^{(0)\top}) \neq \boldsymbol{I}_{q+1}$ and $\mathbb{E}(\overrightarrow{\boldsymbol{z}}^{(0)}) \neq (1, \mathbf{0}_q^\top)^\top$, note that

$$
\overrightarrow{\boldsymbol{z}}_i^{(0)} = \begin{pmatrix} 1 & \mathbf{0}_q^\top \\ \boldsymbol{\mu}^{(0)\star} & \left(\boldsymbol{\Sigma}^{(0)\star}\right)^{1/2} \end{pmatrix} \overrightarrow{\boldsymbol{s}}_i^{(0)}, \quad \overrightarrow{\boldsymbol{z}}_i = \begin{pmatrix} 1 & \mathbf{0}_q^\top \\ \boldsymbol{\mu}^{(0)\star} & \left(\boldsymbol{\Sigma}^{(0)\star}\right)^{1/2} \end{pmatrix} \overrightarrow{\boldsymbol{s}}_i,
$$

where $\mathbb{E}(\overrightarrow{\boldsymbol{s}}^{(0)}\overrightarrow{\boldsymbol{s}}^{(0)\top}) = \boldsymbol{I}_{q+1}$, and $\mathbb{E}(\overrightarrow{\boldsymbol{s}}^{(0)}) = (1, \mathbf{0}_q^\top)^\top$, and

$$
\overrightarrow{\boldsymbol{s}}_i = \begin{pmatrix} 1 & \mathbf{0}_q^\top \\ \boldsymbol{\mu}^{(0)\star} & \left(\boldsymbol{\Sigma}^{(0)\star}\right)^{1/2} \end{pmatrix}^{-1} \overrightarrow{\boldsymbol{z}}_i = \begin{pmatrix} 1 & \mathbf{0}_q^\top \\ -\left(\boldsymbol{\Sigma}^{(0)\star}\right)^{-1/2} \boldsymbol{\mu}^{(0)\star} & \left(\boldsymbol{\Sigma}^{(0)\star}\right)^{-1/2} \end{pmatrix} \overrightarrow{\boldsymbol{z}}_i
$$

and we observe that

$$
\begin{aligned}
& \left( \frac{1}{n_{\widehat{\mathcal{A}}}} \sum_{i=1}^{n_{\widehat{\mathcal{A}}}} \overrightarrow{\boldsymbol{z}_i} \right)^\top \left( \frac{1}{n_0} \sum_{i=1}^{n_0} \overrightarrow{\boldsymbol{z}}_i^{(0)} \overrightarrow{\boldsymbol{z}}_i^{(0)\top} \right)^{-1} \overrightarrow{\boldsymbol{z}}_i^{(0)} \\
&= \left( \frac{1}{n_{\widehat{\mathcal{A}}}} \sum_{i=1}^{n_{\widehat{\mathcal{A}}}} \overrightarrow{\boldsymbol{z}_i} \right)^\top \left\{ \begin{pmatrix} 1 & \mathbf{0}_q^\top \\ \boldsymbol{\mu}^{(0)\star} & (\boldsymbol{\Sigma}^{(0)\star})^{1/2} \end{pmatrix} \left( \frac{1}{n_0} \sum_{i=1}^{n_0} \overrightarrow{\boldsymbol{s}}_i^{(0)} \overrightarrow{\boldsymbol{s}}_i^{(0)\top} \right) \begin{pmatrix} 1 & \boldsymbol{\mu}^{(0)\star\top} \\ \mathbf{0}_q & (\boldsymbol{\Sigma}^{(0)\star})^{1/2} \end{pmatrix} \right\}^{-1} \\
& \qquad \times \begin{pmatrix} 1 & \mathbf{0}_q^\top \\ \boldsymbol{\mu}^{(0)\star} & (\boldsymbol{\Sigma}^{(0)\star})^{1/2} \end{pmatrix} \overrightarrow{\boldsymbol{s}}_i^{(0)} \\
&= \left( \frac{1}{n_{\widehat{\mathcal{A}}}} \sum_{i=1}^{n_{\widehat{\mathcal{A}}}} \overrightarrow{\boldsymbol{s}_i} \right)^\top \left( \frac{1}{n_0} \sum_{i=1}^{n_0} \overrightarrow{\boldsymbol{s}}_i^{(0)} \overrightarrow{\boldsymbol{s}}_i^{(0)\top} \right)^{-1} \overrightarrow{\boldsymbol{s}}_i^{(0)}.
\end{aligned}
$$

By Lemma S20, we have proved that $\{\overrightarrow{\boldsymbol{s}}_i^{(0)}\}_{i=1}^{n_0}$ and $\{\overrightarrow{\boldsymbol{s}}_i\}_{i=1}^{n_{\widehat{\mathcal{A}}}}$ are also in $\mathcal{S}$. The consistency argument invokes $\mathcal{S}$ only through the mean- and covariance-convergence rates and the boundedness and eigenvalue properties, which follow from the conditions of Theorem 2 and Condition 2 and are preserved under the affine normalization. The moment-ratio property of $\boldsymbol{\delta}_{\overrightarrow{\boldsymbol{z}}^{(0)}}$ is not used here, and enters only in the asymptotic normality established in Lemma S22 and thereafter. Combining with the fact that the value of the objective function remains unchanged between the two basis spaces before and after normalization, it suffices to consider

the situation where $\mathbb{E}(\overrightarrow{\boldsymbol{z}}^{(0)}\overrightarrow{\boldsymbol{z}}^{(0)\top}) = \boldsymbol{I}_{q+1}$ and $\mathbb{E}(\overrightarrow{\boldsymbol{z}}^{(0)}) = (1, \boldsymbol{0}_q^\top)^\top$. To prove the consistency, denote

$$
\begin{aligned}
\widetilde{\mathcal{L}}(\boldsymbol{\theta}) \triangleq{}& \frac{c^\star}{n_0}\sum_{i=1}^{n_0} L(y_i, \boldsymbol{x}_i^{(0)}, \boldsymbol{\theta}) \\
&+ (1-c^\star)\mathbb{E}\left(\overrightarrow{\boldsymbol{z}}^{(0)\top}\right)\left\{\mathbb{E}\left(\overrightarrow{\boldsymbol{z}}^{(0)}\overrightarrow{\boldsymbol{z}}^{(0)\top}\right)\right\}^{-1}\left\{\frac{1}{n_0}\sum_{i=1}^{n_0}\overrightarrow{\boldsymbol{z}}_i^{(0)} L(y_i, \boldsymbol{x}_i^{(0)}, \boldsymbol{\theta})\right\} \\
={}& \frac{1}{n_0}\sum_{i=1}^{n_0} L(y_i, \boldsymbol{x}_i^{(0)}, \boldsymbol{\theta}).
\end{aligned}
$$

We first need to show that for $q = o(\sqrt{n/\log n})$, $\underset{\boldsymbol{\theta}\in\Theta}{\sup}|\mathcal{L}(\boldsymbol{\theta}) - \widetilde{\mathcal{L}}(\boldsymbol{\theta})| = o_p(1)$. By the definition of $\mathcal{L}(\boldsymbol{\theta})$, we have

$$
\begin{aligned}
|\mathcal{L}(\boldsymbol{\theta}) - \widetilde{\mathcal{L}}(\boldsymbol{\theta})| ={}& \left|(1-c^\star)\left[\frac{1}{n_{\widehat{\mathcal{A}}}}\sum_{i=1}^{n_{\widehat{\mathcal{A}}}}\overrightarrow{\boldsymbol{z}}_i\left(\frac{1}{n_0}\sum_{i=1}^{n_0}\overrightarrow{\boldsymbol{z}}_i^{(0)}\overrightarrow{\boldsymbol{z}}_i^{(0)\top}\right)^{-1} - \mathbb{E}\left(\overrightarrow{\boldsymbol{z}}^{(0)\top}\right)\left\{\mathbb{E}\left(\overrightarrow{\boldsymbol{z}}^{(0)}\overrightarrow{\boldsymbol{z}}^{(0)\top}\right)\right\}^{-1}\right]\right. \\
&\qquad \left.\frac{1}{n_0}\sum_{i=1}^{n_0}\overrightarrow{\boldsymbol{z}}_i^{(0)} L(y_i, \boldsymbol{x}_i^{(0)}, \boldsymbol{\theta})\right| \\
\leq{}& (1-c^\star)\left\|\frac{1}{n_{\widehat{\mathcal{A}}}}\sum_{i=1}^{n_{\widehat{\mathcal{A}}}}\overrightarrow{\boldsymbol{z}}_i\left(\frac{1}{n_0}\sum_{i=1}^{n_0}\overrightarrow{\boldsymbol{z}}_i^{(0)}\overrightarrow{\boldsymbol{z}}_i^{(0)\top}\right)^{-1} - \mathbb{E}\left(\overrightarrow{\boldsymbol{z}}^{(0)\top}\right)\left\{\mathbb{E}\left(\overrightarrow{\boldsymbol{z}}^{(0)}\overrightarrow{\boldsymbol{z}}^{(0)\top}\right)\right\}^{-1}\right\|_2 \\
&\qquad \left\|\frac{1}{n_0}\sum_{i=1}^{n_0}\overrightarrow{\boldsymbol{z}}_i^{(0)} L(y_i, \boldsymbol{x}_i^{(0)}, \boldsymbol{\theta})\right\|_2.
\end{aligned}
$$

By Lemma S18 and Lemma S19, $n_0 \lesssim n_{\widehat{\mathcal{A}}}$, and $q^2\log q = o(n_0)$, that is $q = o(\sqrt{n_0/\log n_0})$, we have

$$
\begin{aligned}
\left|\mathcal{L}(\boldsymbol{\theta}) - \widetilde{\mathcal{L}}(\boldsymbol{\theta})\right| &= O_p\left(\sqrt{\frac{q^2}{n_0}} + \sqrt{\frac{q^2\log q}{n_0}}\right) \\
&= o_p(1).
\end{aligned}
$$

We have shown that $\sup_{\theta\in\Theta}\|\mathcal{L}(\boldsymbol{\theta}) - \widetilde{\mathcal{L}}(\boldsymbol{\theta})\|_2 = o_p(1)$. Since $\mathbb{E}\{\sup_{\boldsymbol{\theta}\in\Theta}|L(y_i, \boldsymbol{x}_i^{(0)}, \boldsymbol{\theta})|\} < \infty$ by Condition 4, Lemma S16 gives $\sup_{\boldsymbol{\theta}\in\Theta}|\widetilde{\mathcal{L}}(\boldsymbol{\theta}) - \mathbb{E}[L(y_i, \boldsymbol{x}_i^{(0)}, \boldsymbol{\theta})]| = o_p(1)$. Thus

$$
\sup_{\boldsymbol{\theta}\in\boldsymbol{\Theta}}\left|\mathcal{L}(\boldsymbol{\theta}) - \mathbb{E}(L(y_i, \boldsymbol{x}_i^{(0)}, \boldsymbol{\theta}))\right| = o_p(1),
$$

as $\boldsymbol{\theta}^\star$ is the unique minimizer of $\mathbb{E}[L(y_i, \boldsymbol{x}_i^{(0)}, \boldsymbol{\theta})]$. The consistency is proved.

## C.17 Proof of Lemma S22

To establish asymptotic normality, using Taylor's expansion, we have

$$\frac{\partial}{\partial \boldsymbol{\theta}} \mathcal{L}(\widehat{\boldsymbol{\theta}}) = \frac{\partial}{\partial \boldsymbol{\theta}} \mathcal{L}\left(\boldsymbol{\theta}^\star\right) + \frac{\partial^2}{\partial \boldsymbol{\theta} \partial \boldsymbol{\theta}^\top} \mathcal{L}(\breve{\boldsymbol{\theta}})(\widehat{\boldsymbol{\theta}} - \boldsymbol{\theta}^\star),$$

where $\breve{\boldsymbol{\theta}}$ is between $\widehat{\boldsymbol{\theta}}$ and $\boldsymbol{\theta}^\star$. Simplified and organized to obtain

$$\sqrt{n_0}\left(\widehat{\boldsymbol{\theta}} - \boldsymbol{\theta}^\star\right) = \left\{\frac{\partial^2}{\partial \boldsymbol{\theta} \partial \boldsymbol{\theta}^\top} \mathcal{L}(\breve{\boldsymbol{\theta}})\right\}^{-1} \sqrt{n_0}\left\{-\frac{\partial}{\partial \boldsymbol{\theta}} \mathcal{L}(\boldsymbol{\theta}^\star)\right\}.$$

We first show that $\sup_{\boldsymbol{\theta} \in \mathcal{N}} \| \frac{\partial^2}{\partial \boldsymbol{\theta} \partial \boldsymbol{\theta}^\top} \mathcal{L}(\boldsymbol{\theta}) - \mathbb{E}\{\frac{\partial^2}{\partial \boldsymbol{\theta} \partial \boldsymbol{\theta}^\top} L(y_i, \boldsymbol{x}_i^{(0)}, \boldsymbol{\theta})\} \|_2 = o_p(1)$. Observe that

$$\begin{aligned}
&\left\| \frac{\partial^2}{\partial \boldsymbol{\theta} \partial \boldsymbol{\theta}^\top} \mathcal{L}(\boldsymbol{\theta}) - \frac{\partial^2}{\partial \boldsymbol{\theta} \partial \boldsymbol{\theta}^\top} \widetilde{L}(\boldsymbol{\theta}) \right\|_2 \\
&= (1 - c^\star) \left\| \left[ \frac{1}{n_{\widehat{\mathcal{A}}}} \sum_{i=1}^{n_{\widehat{\mathcal{A}}}} \overrightarrow{\boldsymbol{z}}_i \left( \frac{1}{n_0} \sum_{i=1}^{n_0} \overrightarrow{\boldsymbol{z}}_i^{(0)} \overrightarrow{\boldsymbol{z}}_i^{(0)\top} \right)^{-1} - \mathbb{E}\left( \overrightarrow{\boldsymbol{z}}^{(0)\top} \right) \left\{ \mathbb{E}\left( \overrightarrow{\boldsymbol{z}}^{(0)} \overrightarrow{\boldsymbol{z}}^{(0)\top} \right) \right\}^{-1} \right] \right. \\
&\qquad\qquad \left. \frac{1}{n_0} \sum_{i=1}^{n_0} \overrightarrow{\boldsymbol{z}}_i^{(0)} \frac{\partial^2}{\partial \boldsymbol{\theta} \partial \boldsymbol{\theta}^\top} L(y_i, \boldsymbol{x}_i^{(0)}, \boldsymbol{\theta}) \right\|_2 \\
&\leq (1 - c^\star) \max_{1 \leq k \leq n_0} \left| \frac{1}{n_{\widehat{\mathcal{A}}}} \sum_{i=1}^{n_{\widehat{\mathcal{A}}}} \overrightarrow{\boldsymbol{z}}_i^\top \left( \frac{1}{n_0} \overrightarrow{\boldsymbol{z}}_i^{(0)} \overrightarrow{\boldsymbol{z}}_i^{(0)\top} \right)^{-1} - \mathbb{E}\left( \overrightarrow{\boldsymbol{z}}^{(0)} \right) \left\{ \mathbb{E}\left( \overrightarrow{\boldsymbol{z}}^{(0)} \overrightarrow{\boldsymbol{z}}^{(0)\top} \right) \right\}^{-1} \overrightarrow{\boldsymbol{z}}_k^{(0)} \right| \\
&\qquad\qquad \left\| \frac{1}{n_0} \sum_{i=1}^{n_0} \frac{\partial^2}{\partial \boldsymbol{\theta} \partial \boldsymbol{\theta}^\top} L(y_i, \boldsymbol{x}_i^{(0)}, \boldsymbol{\theta}) \right\|_2 \\
&\leq (1 - c^\star) \sqrt{q+1}\, c \left\| \frac{1}{n_{\widehat{\mathcal{A}}}} \sum_{i=1}^{n_{\widehat{\mathcal{A}}}} \overrightarrow{\boldsymbol{z}}_i^\top \left( \frac{1}{n_0} \overrightarrow{\boldsymbol{z}}_i^{(0)} \overrightarrow{\boldsymbol{z}}_i^{(0)\top} \right)^{-1} - \mathbb{E}\left( \overrightarrow{\boldsymbol{z}}^{(0)} \right) \left\{ \mathbb{E}\left( \overrightarrow{\boldsymbol{z}}^{(0)} \overrightarrow{\boldsymbol{z}}^{(0)\top} \right) \right\}^{-1} \right\|_2 \\
&\qquad\qquad \left\| \frac{1}{n_0} \sum_{i=1}^{n_0} \frac{\partial^2}{\partial \boldsymbol{\theta} \partial \boldsymbol{\theta}^\top} L(y_i, \boldsymbol{x}_i^{(0)}, \boldsymbol{\theta}) \right\|_2,
\end{aligned} \tag{A.54}$$

where the last inequality follows from Condition 2. Considering that $\mathbb{E}\{\sup_{\boldsymbol{\theta}\in\mathcal{N}}\|\partial^2 L(y_i, \boldsymbol{x}_i^{(0)}, \boldsymbol{\theta})/\partial\boldsymbol{\theta}\partial\boldsymbol{\theta}^\top\|_2\} < \infty$ based on Condition 5, it follows from Condition 3 and Lemma S16 that,

$$\sup_{\boldsymbol{\theta}\in\mathcal{N}} \left\| \frac{1}{n_0}\sum_{i=1}^{n_0} \frac{\partial^2}{\partial\boldsymbol{\theta}\partial\boldsymbol{\theta}^\top} L(y_i, \boldsymbol{x}_i^{(0)}, \boldsymbol{\theta}) - \mathbb{E}\left\{ \frac{\partial^2}{\partial\boldsymbol{\theta}\partial\boldsymbol{\theta}^\top} L(y_i, \boldsymbol{x}_i^{(0)}, \boldsymbol{\theta}) \right\} \right\|_2 = o_p(1).$$

Then

$$\begin{aligned}
&\sup_{\boldsymbol{\theta}\in\mathcal{N}} \left\| \frac{1}{n_0}\sum_{i=1}^{n_0} \frac{\partial^2}{\partial\boldsymbol{\theta}\partial\boldsymbol{\theta}^\top} L(y_i, \boldsymbol{x}_i^{(0)}, \boldsymbol{\theta}) \right\|_2 \\
&\leq \sup_{\boldsymbol{\theta}\in\mathcal{N}} \left\| \frac{1}{n_0}\sum_{i=1}^{n_0} \frac{\partial^2}{\partial\boldsymbol{\theta}\partial\boldsymbol{\theta}^\top} L(y_i, \boldsymbol{x}_i^{(0)}, \boldsymbol{\theta}) - \mathbb{E}\left\{ \frac{\partial^2}{\partial\boldsymbol{\theta}\partial\boldsymbol{\theta}^\top} L(y_i, \boldsymbol{x}_i^{(0)}, \boldsymbol{\theta}) \right\} \right\|_2 \\
&\quad + \sup_{\boldsymbol{\theta}\in\mathcal{N}} \left\| \mathbb{E}\left\{ \frac{\partial^2}{\partial\boldsymbol{\theta}\partial\boldsymbol{\theta}^\top} L(y_i, \boldsymbol{x}_i^{(0)}, \boldsymbol{\theta}) \right\} \right\|_2 \\
&\leq o_p(1) + \sup_{\boldsymbol{\theta}\in\mathcal{N}} \left\| \mathbb{E}\left\{ \frac{\partial^2}{\partial\boldsymbol{\theta}\partial\boldsymbol{\theta}^\top} L(y_i, \boldsymbol{x}_i^{(0)}, \boldsymbol{\theta}) \right\} \right\|_2 \\
&\leq o_p(1) + \sup_{\boldsymbol{\theta}\in\mathcal{N}} \mathbb{E}\left\{ \left\| \frac{\partial^2}{\partial\boldsymbol{\theta}\partial\boldsymbol{\theta}^\top} L(y_i, \boldsymbol{x}_i^{(0)}, \boldsymbol{\theta}) \right\|_2 \right\} \\
&= O_p(1),
\end{aligned} \tag{A.55}$$

where the last inequality is by Jensen's inequality and the last equality is by Condition 5. Thus, combining (A.53)(A.54)(A.55), we have

$$\sup_{\boldsymbol{\theta}\in\mathcal{N}} \left\| \frac{\partial^2}{\partial\boldsymbol{\theta}\partial\boldsymbol{\theta}^\top} \mathcal{L}(\boldsymbol{\theta}) - \frac{\partial^2}{\partial\boldsymbol{\theta}\partial\boldsymbol{\theta}^\top} \widetilde{L}(\boldsymbol{\theta}) \right\|_2 = O_p\left( \sqrt{\frac{q^2}{n_0}} + \sqrt{\frac{q^2 \log q}{n_0}} \right),$$

which imply that $\sup_{\boldsymbol{\theta}\in\mathcal{N}}\|\partial^2 L(\boldsymbol{\theta})/\partial\boldsymbol{\theta}\partial\boldsymbol{\theta}^\top - \mathbb{E}\{\partial^2 L(y_i, \boldsymbol{x}_i^{(0)}, \boldsymbol{\theta}/\partial\boldsymbol{\theta}\partial\boldsymbol{\theta}^\top)\}\|_2 = o_p(1)$ with $q^2 \log q = o(n_0)$, that is $q = \sqrt{n_0/\log n_0}$. Then by the continuous mapping theorem, we have

$$\frac{\partial^2}{\partial\boldsymbol{\theta}\partial\boldsymbol{\theta}^\top} \mathcal{L}(\breve{\boldsymbol{\theta}}) = \mathbb{E}\left\{ \frac{\partial^2}{\partial\boldsymbol{\theta}\partial\boldsymbol{\theta}^\top} L(y_i, \boldsymbol{x}_i^{(0)}, \boldsymbol{\theta}^\star) \right\} + o_p(1).$$

# D Proof of Theorem 1

For (1), by Lemma S6, Lemma S7 and the definition of $\mathcal{A}$, $\mathcal{A} = \mathcal{A}_{\boldsymbol{\mu}} \cap \mathcal{A}_{\boldsymbol{\Sigma}}$, it is clear that $\Pr(\mathcal{A} = \widehat{\boldsymbol{\Omega}}^{\boldsymbol{\mu}}_{\widetilde{k}} \cap \widehat{\boldsymbol{\Omega}}^{\boldsymbol{\Sigma}}_{\widetilde{k}'},\ \textit{for some}\ 1 \leq \widetilde{k} \leq \widetilde{K}_1,\ 1 \leq \widetilde{k}' \leq \widetilde{K}_2) \to 1$, if $\mathcal{A}$ is non-empty. For (2), by the fact that for any $1 \leq \widetilde{k} \leq \widetilde{K}_1$, $\Pr(\widehat{\boldsymbol{\Omega}}^{\boldsymbol{\mu}}_{\widetilde{k}} \subseteq \mathcal{A}^c_{\boldsymbol{\mu}} \text{ or } \widehat{\boldsymbol{\Omega}}^{\boldsymbol{\mu}}_{\widetilde{k}} = \mathcal{A}_{\boldsymbol{\mu}}) \to 1$, and for any $1 \leq \widetilde{k}' \leq \widetilde{K}_2$, $\Pr(\widehat{\boldsymbol{\Omega}}^{\boldsymbol{\Sigma}}_{\widetilde{k}'} \subseteq \mathcal{A}^c_{\boldsymbol{\Sigma}} \text{ or } \widehat{\boldsymbol{\Omega}}^{\boldsymbol{\Sigma}}_{\widetilde{k}'} = \mathcal{A}_{\boldsymbol{\Sigma}}) \to 1$. It is also easy to derive that $\forall\ 1 \leq \widetilde{k} \leq \widetilde{K}_1, 1 \leq \widetilde{k}' \leq \widetilde{K}_2$, $\Pr(\widehat{\boldsymbol{\Omega}}^{\boldsymbol{\mu}}_{\widetilde{k}} \cap \widehat{\boldsymbol{\Omega}}^{\boldsymbol{\Sigma}}_{\widetilde{k}'} \subseteq \mathcal{A}^c \textit{ or } \widehat{\boldsymbol{\Omega}}^{\boldsymbol{\mu}}_{\widetilde{k}} \cap \widehat{\boldsymbol{\Omega}}^{\boldsymbol{\Sigma}}_{\widetilde{k}'} = \mathcal{A}) \to 1$, we omit the details here.

# E Proof of Theorem 2

We will use Lemma S14 and Lemma S15 to prove this theorem. First, we consider the consistency of the information selection. By the definition of $\widehat{\mathcal{A}}$,

$$\widehat{\mathcal{A}} = \left\{ k \middle| 1 \leq k \leq K,\ 1 \leq \widetilde{k} \leq \widetilde{K}_1,\ 1 \leq \widetilde{k}' \leq \widetilde{K}_2,\ k \in \widehat{\boldsymbol{\Omega}}^{\boldsymbol{\mu}}_{\widetilde{k}} \cap \widehat{\boldsymbol{\Omega}}^{\boldsymbol{\Sigma}}_{\widetilde{k}'},\ \left(\widehat{\boldsymbol{\mu}}, \widehat{\boldsymbol{\Sigma}}\right) = \left(\widetilde{\boldsymbol{\xi}}^{\boldsymbol{\mu}}_{\widetilde{k}}, \widetilde{\boldsymbol{\xi}}^{\boldsymbol{\Sigma}}_{\widetilde{k}'}\right) \right\}, \tag{A.56}$$

and the definition of $\mathcal{A}_{\boldsymbol{\mu}}, \mathcal{A}_{\boldsymbol{\Sigma}}$, where $\mathcal{A}_{\boldsymbol{\mu}} = \{k | 1 \leq k \leq K, \|\boldsymbol{\mu}^{(k)\star} - \boldsymbol{\mu}^{(0)\star}\|_2 \lesssim h_{\boldsymbol{\mu}}\}$, $\mathcal{A}_{\boldsymbol{\Sigma}} = \{k | 1 \leq k \leq K, \|\boldsymbol{\Sigma}^{(k)\star} - \boldsymbol{\Sigma}^{(0)\star}\|_{\mathrm{F}} \lesssim h_{\boldsymbol{\Sigma}}\}$, $\mathcal{A} = \mathcal{A}_{\boldsymbol{\mu}} \cap \mathcal{A}_{\boldsymbol{\Sigma}}$ for some sufficiently small $h_{\boldsymbol{\mu}}$ and $h_{\boldsymbol{\Sigma}}$. If $\mathcal{A}$ is empty, then $\mathcal{A}_{\boldsymbol{\mu}}$ or $\mathcal{A}_{\boldsymbol{\Sigma}}$ is empty, then by Lemma S14 and Lemma S15, $\widehat{\boldsymbol{\mu}} = \overline{\boldsymbol{z}}^{(0)}$ or $\widehat{\boldsymbol{\Sigma}} = \boldsymbol{S}^{(0)}$, then we know $\widehat{\boldsymbol{\Omega}}^{\boldsymbol{\mu}}_{\widetilde{k}}$ or $\widehat{\boldsymbol{\Omega}}^{\boldsymbol{\Sigma}}_{\widetilde{k}}$ is empty and $\widehat{\mathcal{A}}$ is empty, $\widehat{\mathcal{A}} = \mathcal{A}$. If $\mathcal{A}$ is non-empty, by Lemma S14 and Lemma S15, we know that $\widehat{\boldsymbol{\mu}} = \widetilde{\boldsymbol{\xi}}^{\boldsymbol{\mu}}_{\widetilde{k}}$ and $\widehat{\boldsymbol{\Sigma}} = \widetilde{\boldsymbol{\xi}}^{\boldsymbol{\Sigma}}_{\widetilde{k}'}$, where $\widehat{\boldsymbol{\Omega}}^{\boldsymbol{\mu}}_{\widetilde{k}} = \mathcal{A}_{\boldsymbol{\mu}}$ and $\widehat{\boldsymbol{\Omega}}^{\boldsymbol{\Sigma}}_{\widetilde{k}'} = \mathcal{A}_{\boldsymbol{\Sigma}}$, $\widehat{\mathcal{A}} = \mathcal{A}$, thus when $n_0 \to \infty$, $\Pr(\widehat{\mathcal{A}} = \mathcal{A}) \to 1$.

Next, we consider the parameter estimation consistency. Denote $k(j)$ as the $j$-th element

in $\mathcal{A}$, $1 \leq j \leq |\widehat{\mathcal{A}}|$, $n_{\mathcal{A}} = \sum_{1 \leq j \leq |\mathcal{A}|} n_{k(j)}$, $h^{(k(j))} \triangleq \|\boldsymbol{\mu}^{(k(j))\star} - \boldsymbol{\mu}^{(0)\star}\|_2$, by Lemma S4, we have

$$
\begin{aligned}
\left\| \frac{1}{n_{\widehat{\mathcal{A}}}} \sum_{i=1}^{n_{\widehat{\mathcal{A}}}} \widehat{\boldsymbol{z}}_i - \boldsymbol{\mu}^{(0)\star} \right\|_2 &= \left\| \frac{\sum_{j=1}^{|\widehat{\mathcal{A}}|} \left[ \overline{\boldsymbol{z}}^{(k(j))} - \boldsymbol{\mu}^{(k(j))\star} + \boldsymbol{\mu}^{(k(j))\star} - \boldsymbol{\mu}^{(0)\star} \right] n_{k(j)}}{n_{\widehat{\mathcal{A}}}} \right\|_2 \\
&\leq \sum_{j=1}^{|\widehat{\mathcal{A}}|} \frac{n_{k(j)}}{n_{\widehat{\mathcal{A}}}} \left\| \overline{\boldsymbol{z}}^{(k(j))} - \boldsymbol{\mu}^{(k(j))\star} \right\|_2 + \sum_{j=1}^{|\widehat{\mathcal{A}}|} \frac{n_{k(j)}}{n_{\widehat{\mathcal{A}}}} h^{(k(j))} \\
&= O_p \left( \sum_{j=1}^{|\widehat{\mathcal{A}}|} \frac{n_{k(j)}}{n_{\widehat{\mathcal{A}}}} \sqrt{\frac{q}{n_{k(j)}}} + \sum_{j=1}^{|\widehat{\mathcal{A}}|} \frac{n_{k(j)}}{n_{\widehat{\mathcal{A}}}} h^{(k(j))} \right) \\
&= O_p \left( \sqrt{\frac{|\widehat{\mathcal{A}}| q}{n_{\widehat{\mathcal{A}}}}} + h_{\boldsymbol{\mu}} \right) = O_p \left( h_{\boldsymbol{\mu}} + \sqrt{\frac{q}{n_{\widehat{\mathcal{A}}}}} \right) = O_p \left( h_{\boldsymbol{\mu}} + \phi_{n_{\widehat{\mathcal{A}}}}^{\boldsymbol{\mu}} \right),
\end{aligned}
\tag{A.57}
$$

A similar result can be derived for the covariance matrix, by Lemma S5, we have

$$
\begin{aligned}
\left\| \frac{1}{n_{\widehat{\mathcal{A}}}} \sum_{i=1}^{n_{\widehat{\mathcal{A}}}} \left( \widehat{\boldsymbol{z}}_i - \overline{\boldsymbol{z}} \right) \left( \widehat{\boldsymbol{z}}_i - \overline{\boldsymbol{z}} \right)^{\top} - \boldsymbol{\Sigma}^{(0)\star} \right\|_{\mathrm{F}} &= \left\| \frac{\sum_{j=1}^{|\widehat{\mathcal{A}}|} \left[ \boldsymbol{S}^{(k(j))} - \boldsymbol{\Sigma}^{(k(j))\star} + \boldsymbol{\Sigma}^{(k(j))\star} - \boldsymbol{\Sigma}^{(0)\star} \right] n_{k(j)}}{n_{\widehat{\mathcal{A}}}} \right\|_{\mathrm{F}} \\
&\leq \sum_{j=1}^{|\widehat{\mathcal{A}}|} \frac{n_{k(j)}}{n_{\widehat{\mathcal{A}}}} \left\| \boldsymbol{S}^{(k(j))} - \boldsymbol{\Sigma}^{(k(j))\star} \right\|_{\mathrm{F}} + \sum_{j=1}^{|\widehat{\mathcal{A}}|} \frac{n_{k(j)}}{n_{\widehat{\mathcal{A}}}} \| \boldsymbol{\Sigma}^{(k(j))\star} - \boldsymbol{\Sigma}^{(0)\star} \|_{\mathrm{F}} \\
&= O_p \left( \sum_{j=1}^{|\widehat{\mathcal{A}}|} \frac{n_{k(j)}}{n_{\widehat{\mathcal{A}}}} \sqrt{\frac{q^2 \log q}{n_{k(j)}}} + \sum_{j=1}^{|\widehat{\mathcal{A}}|} h^{(k(j))} \right) \\
&= O_p \left( \sqrt{\frac{|\widehat{\mathcal{A}}| q^2 \log q}{n_{\widehat{\mathcal{A}}}}} + h_{\boldsymbol{\Sigma}} \right) = O_p \left( h_{\boldsymbol{\Sigma}} + \sqrt{\frac{q^2 \log q}{n_{\widehat{\mathcal{A}}}}} \right) = O_p \left( h_{\boldsymbol{\Sigma}} + \phi_{n_{\widehat{\mathcal{A}}}}^{\boldsymbol{\Sigma}} \right).
\end{aligned}
\tag{A.58}
$$

# F Proof of Theorem 3

The consistency of $\widehat{\boldsymbol{\theta}}$ follows from Lemma S21, which requires the conditions of Theorem 2 and Conditions 3 and 4. Condition 6 is used only to bound $\boldsymbol{\Pi}_3$ in the proof of asymptotic normality below. Next, we intend to prove the asymptotic normality of $\sqrt{n_0} \partial L(\boldsymbol{\theta}^{\star}) / \partial \boldsymbol{\theta}$. Recall

the projection coefficient matrix $\boldsymbol{A}(\boldsymbol{\theta}^\star) = \left\{\mathbb{E}(\overrightarrow{\boldsymbol{z}}^{(0)}\overrightarrow{\boldsymbol{z}}^{(0)\top})\right\}^{-1}\mathbb{E}\left\{\overrightarrow{\boldsymbol{z}}^{(0)}\{\partial L(y_i, \boldsymbol{x}_i^{(0)}, \boldsymbol{\theta}^\star)/\partial\boldsymbol{\theta}\}^\top\right\}$ is a $(q+1)\times d$ matrix. By Lemma S20, it suffices to work under the normalization $\mathbb{E}\{\overrightarrow{\boldsymbol{z}}^{(0)}\overrightarrow{\boldsymbol{z}}^{(0)\top}\} = \boldsymbol{I}_{q+1}$ and $\mathbb{E}\{\overrightarrow{\boldsymbol{z}}^{(0)}\} = (1, \boldsymbol{0}_q^\top)^\top$.

We first record a useful bound for $\boldsymbol{A}(\boldsymbol{\theta}^\star)$. Let $g_t(y, \boldsymbol{x}^{(0)}, \boldsymbol{\theta}^\star) = \partial L(y, \boldsymbol{x}^{(0)}, \boldsymbol{\theta}^\star)/\partial\theta_t$ and let $\boldsymbol{A}_{\cdot t}(\boldsymbol{\theta}^\star)$ be the $t$-th column of $\boldsymbol{A}(\boldsymbol{\theta}^\star)$. Under the normalization, $\boldsymbol{A}_{\cdot t}(\boldsymbol{\theta}^\star) = \mathbb{E}\{\overrightarrow{\boldsymbol{z}}^{(0)} g_t(y, \boldsymbol{x}^{(0)}, \boldsymbol{\theta}^\star)\}$. For any $\boldsymbol{a} \in \mathbb{R}^{q+1}$ with $\|\boldsymbol{a}\|_2 = 1$, by the Cauchy–Schwarz inequality, $\{\boldsymbol{a}^\top \boldsymbol{A}_{\cdot t}(\boldsymbol{\theta}^\star)\}^2 = \{\mathbb{E}[(\boldsymbol{a}^\top\overrightarrow{\boldsymbol{z}}^{(0)})g_t]\}^2 \leq \mathbb{E}\{(\boldsymbol{a}^\top\overrightarrow{\boldsymbol{z}}^{(0)})^2\}\mathbb{E}(g_t^2) = \mathbb{E}(g_t^2)$. Taking the supremum over $\|\boldsymbol{a}\|_2 = 1$ gives $\|\boldsymbol{A}_{\cdot t}(\boldsymbol{\theta}^\star)\|_2^2 \leq \mathbb{E}(g_t^2)$. Therefore, by Condition 5, $\|\boldsymbol{A}_{\cdot t}(\boldsymbol{\theta}^\star)\|_2 = O(1)$ for $t = 1, \ldots, d$. Furthermore, $\|\boldsymbol{A}(\boldsymbol{\theta}^\star)\|_{\mathrm{F}}^2 = \sum_{t=1}^d \|\boldsymbol{A}_{\cdot t}(\boldsymbol{\theta}^\star)\|_2^2 \leq \mathbb{E}\|\partial L(y, \boldsymbol{x}^{(0)}, \boldsymbol{\theta}^\star)/\partial\boldsymbol{\theta}\|_2^2 = O(1)$, and hence $\|\boldsymbol{A}(\boldsymbol{\theta}^\star)\|_2 = O(1)$.

Let $\boldsymbol{Q}$ be the $n_0 \times d$ matrix with the $i$-th row being $\boldsymbol{\delta}_{\overrightarrow{\boldsymbol{z}}^{(0)}, i} = \partial L(y_i, \boldsymbol{x}_i^{(0)}, \boldsymbol{\theta}^\star)/\partial\boldsymbol{\theta} - \boldsymbol{A}(\boldsymbol{\theta}^\star)^\top\overrightarrow{\boldsymbol{z}}_i^{(0)}$, $\boldsymbol{Z}$ be the $n_0 \times (q+1)$ matrix with the $i$-th row being $\overrightarrow{\boldsymbol{z}}_i^{(0)}$, $\boldsymbol{L}_{\boldsymbol{\theta}^\star}$ be the $n_0 \times d$ matrix with the $i$-th row being $\partial L(y_i, \boldsymbol{x}_i^{(0)}, \boldsymbol{\theta}^\star)/\partial\boldsymbol{\theta}$, and $\boldsymbol{1}_{n_0}$ be a $n_0$ vector with each element being 1. Let $\widehat{\overrightarrow{\boldsymbol{\mu}}} = n_{\widehat{\mathcal{A}}}^{-1}\sum_{i=1}^{n_{\widehat{\mathcal{A}}}}\overrightarrow{\boldsymbol{z}}_i$ and $\overrightarrow{\boldsymbol{\mu}}^{(0)\star} = \mathbb{E}(\overrightarrow{\boldsymbol{z}}^{(0)})$. Since the first component of each augmented vector is one, $\|\overrightarrow{\boldsymbol{\mu}}^{(k)\star} - \overrightarrow{\boldsymbol{\mu}}^{(0)\star}\|_2 = \|\boldsymbol{\mu}^{(k)\star} - \boldsymbol{\mu}^{(0)\star}\|_2$. Observe that

$$
\begin{aligned}
\frac{\partial}{\partial\boldsymbol{\theta}}\mathcal{L}(\boldsymbol{\theta}^\star) &= \frac{c^\star \boldsymbol{1}_{n_0}^\top \boldsymbol{L}_{\boldsymbol{\theta}^\star}}{n_0} + (1 - c^\star)\widehat{\overrightarrow{\boldsymbol{\mu}}}^\top(\boldsymbol{Z}^\top\boldsymbol{Z})^{-1}\boldsymbol{Z}^\top\boldsymbol{L}_{\boldsymbol{\theta}^\star} \\
&= \frac{\boldsymbol{1}_{n_0}^\top}{n_0}\left\{c^\star\boldsymbol{L}_{\boldsymbol{\theta}^\star} + (1 - c^\star)\boldsymbol{Q}\right\} + (1 - c^\star)\left(\widehat{\overrightarrow{\boldsymbol{\mu}}} - \overrightarrow{\boldsymbol{\mu}}^{(0)\star}\right)^\top\boldsymbol{A}(\boldsymbol{\theta}^\star) \\
&\quad + (1 - c^\star)\left(\widehat{\overrightarrow{\boldsymbol{\mu}}} - \frac{\boldsymbol{1}_{n_0}^\top\boldsymbol{Z}}{n_0}\right)^\top\left(\boldsymbol{Z}^\top\boldsymbol{Z}\right)^{-1}\boldsymbol{Z}^\top\boldsymbol{Q} \\
&\triangleq \boldsymbol{\Pi}_1 + \boldsymbol{\Pi}_2 + \boldsymbol{\Pi}_3,
\end{aligned}
$$

where the equality uses $\overrightarrow{\boldsymbol{\mu}}^{(0)\star\top}\boldsymbol{A}(\boldsymbol{\theta}^\star) = \boldsymbol{0}_d$.

By the multivariate central limit theorem,

$$
\begin{aligned}
\sqrt{n_0}\boldsymbol{\Pi}_1 &= \sqrt{n_0}\left(\frac{\mathbf{1}_{n_0}^{\top}}{n_0}\boldsymbol{Q}\right) + c^{\star}\sqrt{n_0}\left(\frac{\mathbf{1}_{n_0}^{\top}}{n_0}\boldsymbol{Z}\boldsymbol{A}(\boldsymbol{\theta}^{\star})\right) \\
&\xrightarrow{d} \mathcal{N}\left(\mathbf{0}, \mathbb{E}\left[\boldsymbol{\delta}_{\overrightarrow{\boldsymbol{z}}^{(0)}}\boldsymbol{\delta}_{\overrightarrow{\boldsymbol{z}}^{(0)}}^{\top}\right] + c^{\star 2}\mathbb{E}\left[\boldsymbol{A}(\boldsymbol{\theta}^{\star})^{\top}\overrightarrow{\boldsymbol{z}}^{(0)}\overrightarrow{\boldsymbol{z}}^{(0)\top}\boldsymbol{A}(\boldsymbol{\theta}^{\star})\right]\right).
\end{aligned}
$$

For $\boldsymbol{\Pi}_2$, define

$$
\overrightarrow{\boldsymbol{\Delta}}_{\boldsymbol{\mu}} = \sum_{j=1}^{|\widehat{\mathcal{A}}|} \frac{n_{k(j)}}{n_{\widehat{\mathcal{A}}}} \left\{\overrightarrow{\boldsymbol{\mu}}^{(k(j))\star} - \overrightarrow{\boldsymbol{\mu}}^{(0)\star}\right\}.
$$

Then

$$
\begin{aligned}
\sqrt{n_0}\boldsymbol{\Pi}_2 &= (1 - c^{\star})\sqrt{n_0}\left(\widehat{\overrightarrow{\boldsymbol{\mu}}} - \overrightarrow{\boldsymbol{\mu}}^{(0)\star}\right)^{\top}\boldsymbol{A}(\boldsymbol{\theta}^{\star}) \\
&= (1 - c^{\star})\sqrt{\rho_{\widehat{\mathcal{A}}}}\sum_{j=1}^{|\widehat{\mathcal{A}}|}\left(\sqrt{\frac{n_{k(j)}}{n_{\widehat{\mathcal{A}}}}}\sqrt{n_{k(j)}}\left(\overline{\overrightarrow{\boldsymbol{z}}}^{(k(j))} - \overrightarrow{\boldsymbol{\mu}}^{(k(j))\star}\right)\right)^{\top}\boldsymbol{A}(\boldsymbol{\theta}^{\star}) \\
&\quad + (1 - c^{\star})\sqrt{n_0}\,\overrightarrow{\boldsymbol{\Delta}}_{\boldsymbol{\mu}}^{\top}\boldsymbol{A}(\boldsymbol{\theta}^{\star}).
\end{aligned}
$$

The first term on the right-hand side is centered. Its covariance is

$$
(1 - c^{\star})^2\rho_{\widehat{\mathcal{A}}}\sum_{j=1}^{|\widehat{\mathcal{A}}|}\frac{n_{k(j)}}{n_{\widehat{\mathcal{A}}}}\boldsymbol{A}(\boldsymbol{\theta}^{\star})^{\top}\operatorname{Cov}(\overrightarrow{\boldsymbol{z}}^{(k(j))})\boldsymbol{A}(\boldsymbol{\theta}^{\star}).
$$

Since $\overrightarrow{\boldsymbol{\mu}}^{(0)\star\top}\boldsymbol{A}(\boldsymbol{\theta}^{\star}) = \mathbf{0}_d$, this covariance can be written as

$$
(1 - c^{\star})^2\rho_{\widehat{\mathcal{A}}}\mathbb{E}\left[\boldsymbol{A}(\boldsymbol{\theta}^{\star})^{\top}\overrightarrow{\boldsymbol{z}}^{(0)}\overrightarrow{\boldsymbol{z}}^{(0)\top}\boldsymbol{A}(\boldsymbol{\theta}^{\star})\right] + \boldsymbol{R}_{\boldsymbol{\Sigma}},
$$

where

$$
\boldsymbol{R}_{\boldsymbol{\Sigma}} = (1 - c^{\star})^2\rho_{\widehat{\mathcal{A}}}\boldsymbol{A}(\boldsymbol{\theta}^{\star})^{\top}\left[\sum_{j=1}^{|\widehat{\mathcal{A}}|}\frac{n_{k(j)}}{n_{\widehat{\mathcal{A}}}}\left\{\operatorname{Cov}(\overrightarrow{\boldsymbol{z}}^{(k(j))}) - \operatorname{Cov}(\overrightarrow{\boldsymbol{z}}^{(0)})\right\}\right]\boldsymbol{A}(\boldsymbol{\theta}^{\star}).
$$

By $\|\boldsymbol{A}(\boldsymbol{\theta}^\star)\|_2 = O(1)$ and the covariance closeness condition in Theorem 2,

$$\|\boldsymbol{R}_{\boldsymbol{\Sigma}}\|_2 = O_p\{(1 - c^\star)^2 \rho_{\widehat{\mathcal{A}}} h_{\boldsymbol{\Sigma}}\}.$$

Therefore,

$$\sqrt{n_0} \left\{ \boldsymbol{\Pi}_2 - (1 - c^\star) \overrightarrow{\boldsymbol{\Delta}}_{\boldsymbol{\mu}}^\top \boldsymbol{A}(\boldsymbol{\theta}^\star) \right\} \xrightarrow{d} \mathcal{N} \left( \boldsymbol{0}_d, \, (1 - c^\star)^2 \rho_{\widehat{\mathcal{A}}} \mathbb{E} \left[ \boldsymbol{A}(\boldsymbol{\theta}^\star)^\top \overrightarrow{\boldsymbol{z}}^{(0)} \overrightarrow{\boldsymbol{z}}^{(0)\top} \boldsymbol{A}(\boldsymbol{\theta}^\star) \right] + \boldsymbol{R}_{\boldsymbol{\Sigma}} \right).$$

Next, we prove that $\boldsymbol{\Pi}_3$ satisfies $\|\boldsymbol{\Pi}_3\|_2 = o_p(n_0^{-1/2})$ for $q = o(\sqrt{n_0 / \log n_0})$. Note that

$$\begin{aligned}
\sqrt{n_0} \, \|\boldsymbol{\Pi}_3\|_2 &= \sqrt{n_0} \left\| (1 - c^\star) \left( \widehat{\overrightarrow{\boldsymbol{\mu}}} - \frac{\boldsymbol{1}_{n_0}^\top \boldsymbol{Z}}{n_0} \right)^\top \left( \boldsymbol{Z}^\top \boldsymbol{Z} \right)^{-1} \boldsymbol{Z}^\top \boldsymbol{Q} \right\|_2 \\
&\leq (1 - c^\star) \left\| \frac{\widehat{\overrightarrow{\boldsymbol{\mu}}} - \frac{\boldsymbol{1}_{n_0}^\top \boldsymbol{Z}}{n_0}}{n_0^{-1/4}} \right\|_2 \Psi_{\min}^{-1} \left( \frac{\boldsymbol{Z}^\top \boldsymbol{Z}}{n_0} \right) \left\| \frac{\boldsymbol{Z}^\top \boldsymbol{Q}}{n_0^{3/4}} \right\|_2 .
\end{aligned}$$

Since $\mathbb{E}(\overrightarrow{\boldsymbol{z}}_i^{(0)}) = (1, \boldsymbol{0}_q^\top)^\top$ and $\mathbb{E}(\overrightarrow{\boldsymbol{z}}^{(0)} \overrightarrow{\boldsymbol{z}}^{(0)\top}) = \boldsymbol{I}_{q+1}$,

$$\mathbb{E} \left\| \frac{n_0^{-1} \{\boldsymbol{1}_{n_0}^\top \boldsymbol{Z}\}_{-1}}{n_0^{-1/4}} \right\|_2^2 \leq n_0^{-3/2} n_0 \mathbb{E} \left\| \boldsymbol{z}_i^{(0)} \right\|_2^2 = O \left( \frac{q}{\sqrt{n_0}} \right) \to 0,$$

and

$$\mathbb{E} \left\| \frac{\widehat{\overrightarrow{\boldsymbol{\mu}}}_{-1}}{n_0^{-1/4}} \right\|_2^2 \leq \frac{\sqrt{n_0}}{n_{\widehat{\mathcal{A}}}^2} \sum_{j=1}^{|\widehat{\mathcal{A}}|} n_{k(j)} \mathbb{E} \left\| \boldsymbol{z}_i^{(k(j))} \right\|_2^2 = O \left( \frac{\sqrt{n_0} q}{n_{\widehat{\mathcal{A}}}} \right) \to 0.$$

By (A.51),

$$\Psi_{\min}^{-1} \left( \frac{\boldsymbol{Z}^\top \boldsymbol{Z}}{n_0} \right) \leq \frac{1}{\min\{1, t_2\}}.$$

Since $\overrightarrow{\boldsymbol{z}}_1^{(0)} \boldsymbol{\delta}_{\overrightarrow{\boldsymbol{z}}^{(0)},1}^{(t)}, \ldots, \overrightarrow{\boldsymbol{z}}_{n_0}^{(0)} \boldsymbol{\delta}_{\overrightarrow{\boldsymbol{z}}^{(0)},n_0}^{(t)}$ are i.i.d. random vectors with mean $\boldsymbol{0}_{q+1}$, where $\boldsymbol{\delta}_{\overrightarrow{\boldsymbol{z}}^{(0)},i}^{(t)}$ is

the $t$-th element of $\boldsymbol{\delta}_{\overrightarrow{\boldsymbol{z}}^{(0)},i}$, we have

$$
\begin{aligned}
\mathbb{E}\left\|\frac{\boldsymbol{Z}^\top\boldsymbol{Q}}{n_0^{3/4}}\right\|_2^2 &\leq \frac{1}{n_0^{3/2}}\sum_{t=1}^{d}\mathbb{E}\left\|\boldsymbol{Z}^\top\boldsymbol{Q}_{(t)}\right\|_2^2 \\
&= \frac{1}{\sqrt{n_0}}\sum_{t=1}^{d}\mathbb{E}\left\|\overrightarrow{\boldsymbol{z}}^{(0)}\boldsymbol{\delta}_{\overrightarrow{\boldsymbol{z}}^{(0)}}^{(t)}\right\|_2^2.
\end{aligned}
$$

By Condition 6, in its squared-moment form, $\mathbb{E}\|\overrightarrow{\boldsymbol{z}}^{(0)}\boldsymbol{\delta}_{\overrightarrow{\boldsymbol{z}}^{(0)}}^{(t)}\|_2^2 \leq M'\{\mathbb{E}\|\overrightarrow{\boldsymbol{z}}^{(0)}\|_2^2\mathbb{E}|\boldsymbol{\delta}_{\overrightarrow{\boldsymbol{z}}^{(0)}}^{(t)}|^2\}$. Moreover, by Condition 5 and the projection identity, $\mathbb{E}|\boldsymbol{\delta}_{\overrightarrow{\boldsymbol{z}}^{(0)}}^{(t)}|^2 < \infty$. Hence

$$
\mathbb{E}\left\|\frac{\boldsymbol{Z}^\top\boldsymbol{Q}}{n_0^{3/4}}\right\|_2^2 = O\left(\frac{q}{\sqrt{n_0}}\right) \to 0.
$$

Thus $\sqrt{n_0}\|\boldsymbol{\Pi}_3\|_2 = o_p(1)$.

For case (iii), the additional fixed-$q$ condition gives $\|\boldsymbol{B}_{\boldsymbol{\mu}}\|_2 = O_p(n_0^{-1/2})$. By Lemma S22 and Condition 5, the local sample Hessian at $\breve{\boldsymbol{\theta}}$ differs from $\boldsymbol{M}$ by $o_p(1)$. The score decomposition above then gives $\|\widehat{\boldsymbol{\theta}} - \boldsymbol{\theta}^\star\|_2 = O_p(n_0^{-1/2})$, and hence the Taylor remainder satisfies

$$
\left\|\left\{\frac{\partial^2}{\partial\boldsymbol{\theta}\partial\boldsymbol{\theta}^\top}\mathcal{L}(\breve{\boldsymbol{\theta}}) - \boldsymbol{M}\right\}(\widehat{\boldsymbol{\theta}} - \boldsymbol{\theta}^\star)\right\|_2 = o_p(n_0^{-1/2}).
$$

In particular, the part of this remainder acting on the transfer bias is $o_p(n_0^{-1/2})$.

Combining the limits for $\boldsymbol{\Pi}_1$, $\boldsymbol{\Pi}_2$, and $\boldsymbol{\Pi}_3$, we obtain

$$
\sqrt{n_0}\left\{\frac{\partial}{\partial\boldsymbol{\theta}}\mathcal{L}(\boldsymbol{\theta}^\star) - (1-c^\star)\overrightarrow{\boldsymbol{\Delta}}_{\boldsymbol{\mu}}^\top\boldsymbol{A}(\boldsymbol{\theta}^\star)\right\} \xrightarrow{d} \mathcal{N}(\boldsymbol{0}_d, \boldsymbol{V}_{\rho_{\widehat{\mathcal{A}}}}),
$$

where

$$
\boldsymbol{V}_{\rho_{\widehat{\mathcal{A}}}} = \mathbb{E}[\boldsymbol{\delta}_{\overrightarrow{\boldsymbol{z}}^{(0)}}\boldsymbol{\delta}_{\overrightarrow{\boldsymbol{z}}^{(0)}}^\top] + \{c^{\star 2} + (1-c^\star)^2\rho_{\widehat{\mathcal{A}}}\}\mathbb{E}[\boldsymbol{A}(\boldsymbol{\theta}^\star)^\top\overrightarrow{\boldsymbol{z}}^{(0)}\overrightarrow{\boldsymbol{z}}^{(0)\top}\boldsymbol{A}(\boldsymbol{\theta}^\star)] + \boldsymbol{R}_{\boldsymbol{\Sigma}}.
$$

The preceding bound justifies the following Taylor expansion in case (iii): Using the Taylor expansion $\widehat{\boldsymbol{\theta}} - \boldsymbol{\theta}^\star = -\boldsymbol{M}^{-1}\partial\mathcal{L}(\boldsymbol{\theta}^\star)/\partial\boldsymbol{\theta} + o_p(n_0^{-1/2})$, we have

$$\sqrt{n_0}\,\boldsymbol{\Sigma}_{\rho_{\widehat{\mathcal{A}}}}^{-1/2}\left[\widehat{\boldsymbol{\theta}} - \boldsymbol{\theta}^\star + (1 - c^\star)\boldsymbol{M}^{-1}\boldsymbol{A}(\boldsymbol{\theta}^\star)^\top\overrightarrow{\boldsymbol{\Delta}}_{\boldsymbol{\mu}}\right] \xrightarrow{d} \mathcal{N}(\boldsymbol{0}_d, \boldsymbol{I}_d),$$

where $\boldsymbol{\Sigma}_{\rho_{\widehat{\mathcal{A}}}} = \boldsymbol{M}^{-1}\boldsymbol{V}_{\rho_{\widehat{\mathcal{A}}}}\boldsymbol{M}^{-1}$. Equivalently, with $\boldsymbol{B}_{\boldsymbol{\mu}} = -(1 - c^\star)\boldsymbol{M}^{-1}\boldsymbol{A}(\boldsymbol{\theta}^\star)^\top\overrightarrow{\boldsymbol{\Delta}}_{\boldsymbol{\mu}}$, this is $\sqrt{n_0}\boldsymbol{\Sigma}_{\rho_{\widehat{\mathcal{A}}}}^{-1/2}(\widehat{\boldsymbol{\theta}} - \boldsymbol{\theta}^\star - \boldsymbol{B}_{\boldsymbol{\mu}}) \xrightarrow{d} \mathcal{N}(\boldsymbol{0}_d, \boldsymbol{I}_d)$.

# G Bias–variance trade-off in Theorem 3

This section develops the bias–variance trade-off underlying Theorem 3 and, in particular, provides the proof of Corollary 1 of the main text: the coordinate-wise mean squared error comparison between the proposed estimator and the supervised estimator, and the resulting sufficient condition for strict improvement.

In the covariate-shift, semi-supervised case, Theorem 3 gives

$$\sqrt{n_0}\boldsymbol{\Sigma}_{\rho_{\widehat{\mathcal{A}}}}^{-1/2}\left(\widehat{\boldsymbol{\theta}} - \boldsymbol{\theta}^\star - \boldsymbol{B}_{\boldsymbol{\mu}}\right) \xrightarrow{d} \mathcal{N}(\boldsymbol{0}_d, \boldsymbol{I}_d), \tag{A.59}$$

where $\boldsymbol{B}_{\boldsymbol{\mu}} = -(1 - c^\star)\boldsymbol{M}^{-1}\boldsymbol{A}(\boldsymbol{\theta}^\star)^\top\overrightarrow{\boldsymbol{\Delta}}_{\boldsymbol{\mu}}$ and $\|\overrightarrow{\boldsymbol{\Delta}}_{\boldsymbol{\mu}}\|_2 = O_p(h_{\boldsymbol{\mu}})$. Thus the nonzero first-order bias is caused by the systematic mean shift of the selected unlabeled domains. This section compares this squared bias with the variance reduction relative to the supervised estimator. Throughout, $c^\star = n_0/(n_0 + n_{\widehat{\mathcal{A}}})$ and $\rho_{\widehat{\mathcal{A}}} = n_0/n_{\widehat{\mathcal{A}}}$, so that

$$1 - c^\star = \frac{n_{\widehat{\mathcal{A}}}}{n_0 + n_{\widehat{\mathcal{A}}}}, \qquad \rho_{\widehat{\mathcal{A}}}n_{\widehat{\mathcal{A}}} = n_0. \tag{A.60}$$

By Lemma S20, it suffices to work under the normalization

$$\mathbb{E}\{\overrightarrow{\boldsymbol{z}}^{(0)}\overrightarrow{\boldsymbol{z}}^{(0)\top}\} = \boldsymbol{I}_{q+1}, \qquad \mathbb{E}\{\overrightarrow{\boldsymbol{z}}^{(0)}\} = (1, \boldsymbol{0}_q^\top)^\top.$$

Under this normalization, as shown in the proof of Theorem 3,

$$\|\boldsymbol{A}(\boldsymbol{\theta}^\star)\|_2 = O(1). \tag{A.61}$$

## G.1 Source of the bias and of the variance reduction

Recall from the proof of Theorem 3 that

$$\frac{\partial \mathcal{L}(\boldsymbol{\theta}^\star)}{\partial \boldsymbol{\theta}} = \boldsymbol{\Pi}_1 + \boldsymbol{\Pi}_2 + \boldsymbol{\Pi}_3,$$

where

$$\boldsymbol{\Pi}_1 = \frac{\boldsymbol{1}_{n_0}^\top}{n_0}\{c^\star \boldsymbol{L}_{\boldsymbol{\theta}^\star} + (1 - c^\star)\boldsymbol{Q}\}, \qquad \boldsymbol{\Pi}_2 = (1 - c^\star)(\widehat{\overrightarrow{\boldsymbol{\mu}}} - \overrightarrow{\boldsymbol{\mu}}^{(0)\star})^\top \boldsymbol{A}(\boldsymbol{\theta}^\star),$$

and $\|\boldsymbol{\Pi}_3\|_2 = o_p(n_0^{-1/2})$. The selected unlabeled mean can be decomposed as

$$\widehat{\overrightarrow{\boldsymbol{\mu}}} - \overrightarrow{\boldsymbol{\mu}}^{(0)\star} = \sum_{j=1}^{|\widehat{\mathcal{A}}|} \frac{n_{k(j)}}{n_{\widehat{\mathcal{A}}}}\{\overline{\overrightarrow{\boldsymbol{z}}}^{(k(j))} - \overrightarrow{\boldsymbol{\mu}}^{(k(j))\star}\} + \overrightarrow{\boldsymbol{\Delta}}_{\boldsymbol{\mu}}. \tag{A.62}$$

The first term in (A.62) is centered and contributes to the variance. The second term $\overrightarrow{\boldsymbol{\Delta}}_{\boldsymbol{\mu}}$ is systematic and produces the first-order bias. By Theorem 2,

$$\|\overrightarrow{\boldsymbol{\Delta}}_{\boldsymbol{\mu}}\|_2 = O_p(h_{\boldsymbol{\mu}}). \tag{A.63}$$

## G.2 Order of the bias

The first-order bias vector is

$$\boldsymbol{B}_{\boldsymbol{\mu}} = -(1 - c^\star)\boldsymbol{M}^{-1}\boldsymbol{A}(\boldsymbol{\theta}^\star)^\top \overrightarrow{\boldsymbol{\Delta}}_{\boldsymbol{\mu}}. \tag{A.64}$$

For the $t$-th coordinate, let

$$\boldsymbol{r}_t = \boldsymbol{A}(\boldsymbol{\theta}^\star)\boldsymbol{M}^{-1}\boldsymbol{e}_t,$$

where $\boldsymbol{e}_t$ is the $t$-th canonical vector in $\mathbb{R}^d$. Since $\|\boldsymbol{A}(\boldsymbol{\theta}^\star)\|_2 = O(1)$ and $\|\boldsymbol{M}^{-1}\|_2 = O(1)$, we have $\|\boldsymbol{r}_t\|_2 = O(1)$. The $t$-th coordinate of the leading bias is

$$B_{\boldsymbol{\mu},t} = -(1 - c^\star)\boldsymbol{r}_t^\top \overrightarrow{\boldsymbol{\Delta}}_{\boldsymbol{\mu}}.$$

Using (A.63),

$$B_{\boldsymbol{\mu},t}^2 \leq (1 - c^\star)^2 \|\boldsymbol{r}_t\|_2^2 \|\overrightarrow{\boldsymbol{\Delta}}_{\boldsymbol{\mu}}\|_2^2 = O_p\{(1 - c^\star)^2 h_{\boldsymbol{\mu}}^2\}. \tag{A.65}$$

The Taylor expansion and $\boldsymbol{\Pi}_3$ add only an $o_p(n_0^{-1/2})$ remainder on the $\widehat{\boldsymbol{\theta}}$ scale, hence an $o_p\{(1 - c^\star)^2 h_{\boldsymbol{\mu}}^2 + n_0^{-1}\}$ remainder after squaring.

## G.3 Order of the variance reduction

Let

$$\boldsymbol{\Gamma} = \mathbb{E}\left[\boldsymbol{A}(\boldsymbol{\theta}^\star)^\top \overrightarrow{\boldsymbol{z}}^{(0)} \overrightarrow{\boldsymbol{z}}^{(0)\top} \boldsymbol{A}(\boldsymbol{\theta}^\star)\right].$$

Under the normalization, $\boldsymbol{\Gamma} = \boldsymbol{A}(\boldsymbol{\theta}^\star)^\top \boldsymbol{A}(\boldsymbol{\theta}^\star)$, so $\|\boldsymbol{\Gamma}\|_2 = O(1)$. The supervised covariance part is

$$\boldsymbol{V} = \mathbb{E}[\boldsymbol{\delta}_{\overrightarrow{\boldsymbol{z}}^{(0)}} \boldsymbol{\delta}_{\overrightarrow{\boldsymbol{z}}^{(0)}}^\top] + \boldsymbol{\Gamma}.$$

For the proposed estimator under covariate shift,

$$\boldsymbol{V}_{\rho_{\widehat{\mathcal{A}}}} = \mathbb{E}[\boldsymbol{\delta}_{\overrightarrow{\boldsymbol{z}}^{(0)}} \boldsymbol{\delta}_{\overrightarrow{\boldsymbol{z}}^{(0)}}^{\top}] + \{c^{\star 2} + (1 - c^{\star})^2 \rho_{\widehat{\mathcal{A}}}\}\boldsymbol{\Gamma} + \boldsymbol{R}_{\boldsymbol{\Sigma}},$$

where $\|\boldsymbol{R}_{\boldsymbol{\Sigma}}\|_2 = O_p\{(1 - c^{\star})^2 \rho_{\widehat{\mathcal{A}}} h_{\boldsymbol{\Sigma}}\}$. Since

$$c^{\star 2} + (1 - c^{\star})^2 \rho_{\widehat{\mathcal{A}}} = \frac{n_0}{n_0 + n_{\widehat{\mathcal{A}}}} = c^{\star}, \tag{A.66}$$

we have

$$\boldsymbol{V} - \boldsymbol{V}_{\rho_{\widehat{\mathcal{A}}}} = (1 - c^{\star})\boldsymbol{\Gamma} - \boldsymbol{R}_{\boldsymbol{\Sigma}}. \tag{A.67}$$

Hence the variance reduction for the $t$-th coordinate is

$$\begin{aligned} \Delta_{\mathrm{var},t} &:= \left[\mathrm{Var}(\widehat{\boldsymbol{\theta}}_{\mathrm{sup}}) - \mathrm{Var}(\widehat{\boldsymbol{\theta}})\right]_{tt} \\ &= \frac{1 - c^{\star}}{n_0} \|\boldsymbol{r}_t\|_2^2 + O_p\left\{\frac{(1 - c^{\star})^2 \rho_{\widehat{\mathcal{A}}} h_{\boldsymbol{\Sigma}}}{n_0}\right\} + o(n_0^{-1}). \end{aligned} \tag{A.68}$$

The main variance reduction is therefore of order $n_0^{-1}$ for each fixed coordinate with nonzero projection strength.

## G.4 The trade-off

Combining (A.65) and (A.68), the per-coordinate MSE difference satisfies

$$\begin{aligned} \mathrm{MSE}(\widehat{\theta}_t) - \mathrm{MSE}(\widehat{\theta}_{\mathrm{sup},t}) &= (1 - c^{\star})^2 (\boldsymbol{r}_t^{\top} \overrightarrow{\boldsymbol{\Delta}}_{\boldsymbol{\mu}})^2 - \frac{1 - c^{\star}}{n_0} \|\boldsymbol{r}_t\|_2^2 \\ &\quad + O_p\left\{\frac{(1 - c^{\star})^2 \rho_{\widehat{\mathcal{A}}} h_{\boldsymbol{\Sigma}}}{n_0}\right\} + o_p\{(1 - c^{\star})^2 h_{\boldsymbol{\mu}}^2 + n_0^{-1}\}. \end{aligned} \tag{A.69}$$

This expression gives the exact trade-off. The added squared bias is caused by the selected-domain mean shift in the projection direction $\boldsymbol{r}_t$. The variance reduction is caused by estimating the predictable part of the score through the selected unlabeled samples.

A sufficient condition for strict improvement in the $t$-th coordinate is

$$|\boldsymbol{r}_t^\top \overrightarrow{\boldsymbol{\Delta}}_{\boldsymbol{\mu}}| = o_p\left(\frac{\|\boldsymbol{r}_t\|_2}{\sqrt{(1-c^\star)n_0}}\right),$$

together with $\rho_{\widehat{\mathcal{A}}} h_{\boldsymbol{\Sigma}} = o(1)$. If $1 - c^\star \asymp 1$, this reduces to $|\boldsymbol{r}_t^\top \overrightarrow{\boldsymbol{\Delta}}_{\boldsymbol{\mu}}| = o_p(\|\boldsymbol{r}_t\|_2/\sqrt{n_0})$. A conservative sufficient condition is $h_{\boldsymbol{\mu}} = o(n_0^{-1/2})$.

Finally, if the working model is correctly specified, the score is orthogonal to the span of the deterministic functions of $\boldsymbol{x}^{(0)}$, and hence $\boldsymbol{A}(\boldsymbol{\theta}^\star) = \boldsymbol{0}$. Then $\boldsymbol{r}_t = \boldsymbol{0}$ for all $t$, so both the first-order bias and the variance-reduction term vanish. In this case, $\boldsymbol{V}_{\rho_{\widehat{\mathcal{A}}}} = \boldsymbol{V}$, and the proposed estimator is asymptotically as efficient as the supervised estimator.

Equation (A.69), the sufficient condition for strict improvement, and the correctly-specified case together establish the three claims of Corollary 1.

# H Details of the computation

For generating the MST, we can refer to Prim's algorithm which is developed from the cut property of the MST [2]. Prim's algorithm constructs a minimum spanning tree using a greedy strategy. As shown in Algorithm S2, it starts from an arbitrary root vertex and iteratively selects the minimum-weight edge connecting the growing tree with the remaining vertices, until all vertices are included.

For solving the objective function (3) in the main text, we derive the effective ADMM (Alternating Direction Method of Multipliers) algorithm S6, where we set $\kappa = 1$, $a = 3$, $T = 50$, $\epsilon = 1e-5$. The objective function (4) in the main text is solved in the same way by Algorithm S7. For solving the objective function (6), we use the classical gradient descent algorithm which is provided in algorithm S12, where we set $T = 50$, $\gamma = 1$ and $\epsilon = 1e-5$.

**Algorithm S1:** Overall procedure of the proposed method

**Input:** Labeled data $\{y_i, \boldsymbol{x}_i^{(0)}\}_{i=1}^{n_0}$ and unlabeled data $\{\boldsymbol{x}_i^{(k)}\}_{i=1}^{n_k}$, $k = 1, \ldots, K$, maximum iterations $T$, step size $\gamma$ for gradient descent and convergence tolerance $\epsilon$.

**Output:** The parameter estimate $\widehat{\boldsymbol{\theta}}$.

**Initialization:** Set $\boldsymbol{\theta}^{[0]} = 0, \Lambda = \epsilon + 1, t = 0$;

$\widehat{\boldsymbol{\theta}}_{\text{sup}} \leftarrow$ supervised estimator of $\frac{1}{n_0} \sum_{i=1}^{n_0} L(y_i, \boldsymbol{x}_i^{(0)}, \boldsymbol{\theta})$;

$\alpha \leftarrow \text{GBIC}(y_i, \boldsymbol{x}_i^{(0)}, \widehat{\boldsymbol{\theta}}_{\text{sup}})$;

**for** $i = 1 : n_0$ **do**

- $\overrightarrow{\boldsymbol{z}}_i^{(0)} = (1, \boldsymbol{x}_i^{(0)\top}, \ldots, \boldsymbol{x}_i^{(0)\alpha\top})$;

**for** $r = 1 : R$ **do**

- $\boldsymbol{I}_{\text{train}}^{(0)(r)} \sim \text{Uniform}(\{\boldsymbol{I} \subseteq \{1, \ldots, n_0\} : |\boldsymbol{I}| = \frac{n_0}{2}\})$, $\boldsymbol{I}_{\text{test}}^{(0)(r)} = \{1, \ldots, n_0\} \backslash \boldsymbol{I}_{\text{train}}^{(0)(r)}$;
- $\mathcal{L}_{\text{train}}^{(r)} = \{(y_i, \boldsymbol{x}_i^{(0)}) | i \in \boldsymbol{I}_{\text{train}}^{(0)(r)}\}$, $\mathcal{L}_{\text{test}}^{(r)} = \{(y_i, \boldsymbol{x}_i^{(0)}) | i \in \boldsymbol{I}_{\text{test}}^{(0)(r)}\}$;

$r_1 \leftarrow \underset{1 \leq r \leq R}{\arg\max} \; \| \text{mean of } \{\overrightarrow{\boldsymbol{z}}_i^{(0)} | i \in \boldsymbol{I}_{\text{test}}^{(0)(r)}\} - \text{mean of } \{\overrightarrow{\boldsymbol{z}}_i^{(0)} | i \in \boldsymbol{I}_{\text{train}}^{(0)(r)}\} \|_2$;

$r_2 \leftarrow \underset{1 \leq r \leq R}{\arg\max} \; \| \text{covariance of } \{\overrightarrow{\boldsymbol{z}}_i^{(0)} | i \in \boldsymbol{I}_{\text{test}}^{(0)(r)}\} - \text{covariance of } \{\overrightarrow{\boldsymbol{z}}_i^{(0)} | i \in \boldsymbol{I}_{\text{train}}^{(0)(r)}\} \|_{\text{F}}$;

**for** $k = 1 : K$ **do**

- $\boldsymbol{I}^{(k)} \leftarrow \{1, \ldots, n_k\}$, $\mathcal{U}^{(k)} = \{\boldsymbol{x}_i^{(k)} | i \in \boldsymbol{I}^{(k)}\}$;
- **for** $i = 1 : n_k$ **do**
  - $\overrightarrow{\boldsymbol{z}}_i^{(k)} = (1, \boldsymbol{x}_i^{(k)\top}, \ldots, \boldsymbol{x}_i^{(k)\alpha\top})$;

$C_{\lambda_1 \text{start}}, C_{\lambda_1 \text{end}} \leftarrow \text{Alg S4}(\{\overrightarrow{\boldsymbol{z}}_i^{(k)} | i \in \boldsymbol{I}^{(k)}\}_{k=1}^{K}, C_{\lambda_1} = 0.1, C_{\lambda_2} = 0)$;

$C_{\lambda_2 \text{start}}, C_{\lambda_2 \text{end}} \leftarrow \text{Alg S5}(\{\overrightarrow{\boldsymbol{z}}_i^{(k)} | i \in \boldsymbol{I}^{(k)}\}_{k=1}^{K}, C_{\lambda_1} = 0, C_{\lambda_2} = 0.1)$;

$C_{\lambda_{1\text{opt}}}, \lambda_{1\text{opt}} \leftarrow \text{Alg S10}(\{\overrightarrow{\boldsymbol{z}}_i^{(0)} | i \in \boldsymbol{I}_{\text{train}}^{(0)(r_1)}, \boldsymbol{I}_{\text{test}}^{(0)(r_1)}\}, \{\overrightarrow{\boldsymbol{z}}_i^{(k)} | i \in \boldsymbol{I}^{(k)}\}_{k=1}^{K}, C_{\lambda_{1\text{start}}}, C_{\lambda_{1\text{end}}})$;

$C_{\lambda_{2\text{opt}}}, \lambda_{2\text{opt}} \leftarrow \text{Alg S11}(\{\overrightarrow{\boldsymbol{z}}_i^{(0)} | i \in \boldsymbol{I}_{\text{train}}^{(0)(r_2)}, \boldsymbol{I}_{\text{test}}^{(0)(r_2)}\}, \{\overrightarrow{\boldsymbol{z}}_i^{(k)} | i \in \boldsymbol{I}^{(k)}\}_{k=1}^{K}, C_{\lambda_{2\text{start}}}, C_{\lambda_{2\text{end}}})$;

$\widetilde{\boldsymbol{\xi}}^{\boldsymbol{\mu}} \leftarrow \text{Alg S3}(\{\overrightarrow{\boldsymbol{z}}_i^{(k)} | i \in \boldsymbol{I}_{\text{train}}^{(k)}\}_{k=0}^{K}, C_{\lambda_1 \text{opt}}, C_{\lambda_2} = 0)$;

$\widetilde{\boldsymbol{\xi}}^{\boldsymbol{\Sigma}} \leftarrow \text{Alg S3}(\{\overrightarrow{\boldsymbol{z}}_i^{(k)} | i \in \boldsymbol{I}_{\text{train}}^{(k)}\}_{k=0}^{K}, C_{\lambda_1} = 0, C_{\lambda_2 \text{opt}})$;

$\widehat{\boldsymbol{\mu}} \leftarrow \text{Alg S6}(\text{mean of } \{\overrightarrow{\boldsymbol{z}}_i^{(0)} | i \in \boldsymbol{I}_{\text{train}}^{(0)(r_1)}\}, \widetilde{\boldsymbol{\xi}}^{\boldsymbol{\mu}}, \lambda_{1\text{opt}})$;

$\widehat{\boldsymbol{\Sigma}} \leftarrow \text{Alg S7}(\text{covariance of } \{\overrightarrow{\boldsymbol{z}}_i^{(0)} | i \in \boldsymbol{I}_{\text{train}}^{(0)(r_2)}\}, \widetilde{\boldsymbol{\xi}}^{\boldsymbol{\Sigma}}, \lambda_{2\text{opt}})$;

$\widehat{\mathcal{A}} = \{k \big| 1 \leq k \leq K, \; 1 \leq \widetilde{k} \leq \widetilde{K}_1, \; 1 \leq \widetilde{k}' \leq \widetilde{K}_2, \; k \in \widehat{\boldsymbol{\Omega}}_{\widetilde{k}}^{\boldsymbol{\mu}} \cap \widehat{\boldsymbol{\Omega}}_{\widetilde{k}'}^{\boldsymbol{\Sigma}}, \; (\widehat{\boldsymbol{\mu}}, \widehat{\boldsymbol{\Sigma}}) = (\widetilde{\boldsymbol{\xi}}_{\widetilde{k}}^{\boldsymbol{\mu}}, \widetilde{\boldsymbol{\xi}}_{\widetilde{k}'}^{\boldsymbol{\Sigma}})\}$;

$\widehat{\boldsymbol{\theta}} \leftarrow \text{Alg S12}(\{y_i, \boldsymbol{x}_i^{(0)}\}_{i=1}^{n_0}, \{\overrightarrow{\boldsymbol{z}_i}^{(0)}\}_{i=1}^{n_0}, \{\overrightarrow{\boldsymbol{z}_i}\}_{i=1}^{n_{\widehat{\mathcal{A}}}}, c^{\star} = n_0 / (n_0 + n_{\widehat{\mathcal{A}}}), T, \gamma, \epsilon)$;

**return** $\widehat{\boldsymbol{\theta}}$;

Note: Algorithms S2–S12 are given below. S2: Prim's algorithm for MST construction. S3: MST pruning and subtree averaging. S4–S5: Hyperparameter interval search. S6–S7: ADMM solvers for mean/covariance objectives. S8–S9: Lambda interval determination. S10–S11: Joint hyperparameter optimization. S12: Gradient descent for parameter estimation.

**Algorithm S2:** Prim's Algorithm for Minimum Spanning Tree Construction

**Input:** Connected undirected graph $\mathbb{G} = (\mathbb{V}, \mathbb{E})$, edge weight function $\boldsymbol{D} : \mathbb{E} \to \mathbb{R}$.
**Output:** Edge set $\mathbb{T}$ of the minimum spanning tree.

Initialize priority queue $Q$;
$\mathbb{T} \leftarrow \emptyset$;
Select arbitrary starting vertex $i \in \mathbb{V}$;

- **for** *each vertex* $j \in \mathbb{V}$ **do**
  - **if** $j = i$ **then**
    - $key[j] \leftarrow 0$;
  - **else**
    - $key[j] \leftarrow \infty$;
  - $parent[j] \leftarrow \text{null}$;
  - Insert $j$ into $Q$ with $key[j]$ as priority;
- **while** $Q \neq \emptyset$ **do**
  - $t \leftarrow \text{extract-min}(Q)$;
  - **if** $parent[t] \neq$ *null* **then**
    - $\mathbb{T} \leftarrow \mathbb{T} \cup \{(t, parent[t])\}$;
  - **for** *each adjacent vertex* $j$ *of* $t$ **do**
    - **if** $j \in Q$ ***and*** $w(t, j) < key[j]$ **then**
      - $parent[j] \leftarrow t$;
      - $key[j] \leftarrow \boldsymbol{D}_{t,j}$;
      - Update $j$'s priority in $Q$;

**return** $\mathbb{T}$.

**Algorithm S3:** Algorithm for pruning the MST

**Input:** The unlabeled data $\{\boldsymbol{x}_i^{(k)}\}_{i=1}^{n_k}$, $k = 1, \ldots, K$ and its corresponding deterministic function $\{\overrightarrow{\boldsymbol{z}}_i^{(k)}\}_{i=1}^{n_k}$, $k = 1, \ldots, K$, tuning parameters $C_{\lambda_1}$, $C_{\lambda_2}$.

**Output:** The disconnected subtrees $\{\widehat{\mathbb{T}}_1^{\boldsymbol{\mu}}, \widehat{\mathbb{T}}_2^{\boldsymbol{\mu}}, \ldots, \widehat{\mathbb{T}}_{\widetilde{K}_1}^{\boldsymbol{\mu}}\}$, $\{\widehat{\mathbb{T}}_1^{\boldsymbol{\Sigma}}, \widehat{\mathbb{T}}_2^{\boldsymbol{\Sigma}}, \ldots, \widehat{\mathbb{T}}_{\widetilde{K}_2}^{\boldsymbol{\Sigma}}\}$, and the corresponding weighted averages of the estimated mean and covariance $\widetilde{\boldsymbol{\xi}}^{\boldsymbol{\mu}} = \{\widetilde{\boldsymbol{\xi}}_{\widetilde{1}}^{\boldsymbol{\mu}\top}, \ldots, \widetilde{\boldsymbol{\xi}}_{\widetilde{K}_1}^{\boldsymbol{\mu}\top}\}$, $\widetilde{\boldsymbol{\xi}}^{\boldsymbol{\Sigma}} = \{\widetilde{\boldsymbol{\xi}}_{\widetilde{1}}^{\boldsymbol{\Sigma}\top}, \ldots, \widetilde{\boldsymbol{\xi}}_{\widetilde{K}_2}^{\boldsymbol{\Sigma}\top}\}$.

**Initialization:** Set $\phi_{n_0}^{\boldsymbol{\mu}} = \sqrt{q/n_0}, \phi_{n_0}^{\boldsymbol{\Sigma}} = \sqrt{q^2 \log q/n_0}$;

**Step 1:** Get fully connected graphs $\mathbb{G}^{\boldsymbol{\mu}} = (\mathbb{V}^{\boldsymbol{\mu}}, \mathbb{E}^{\boldsymbol{\mu}})$ and $\mathbb{G}^{\boldsymbol{\Sigma}} = (\mathbb{V}^{\boldsymbol{\Sigma}}, \mathbb{E}^{\boldsymbol{\Sigma}})$ by treating the estimated means and covariances of $\boldsymbol{z}$ for all unlabeled datasets as the vertex sets $\mathbb{V}^{\boldsymbol{\mu}}$ and $\mathbb{V}^{\boldsymbol{\Sigma}}$, respectively, all edges $\{(i,j)\}_{1 \leq i,j \leq K}$ as the edge sets $\mathbb{E}^{\boldsymbol{\mu}}$ and $\mathbb{E}^{\boldsymbol{\Sigma}}$, and $\boldsymbol{D}_{i,j}^{\boldsymbol{\mu}}$, $\boldsymbol{D}_{i,j}^{\boldsymbol{\Sigma}}$ as the edge weight of vertices $i$ and $j$ in $\mathbb{E}^{\boldsymbol{\mu}}$ and $\mathbb{E}^{\boldsymbol{\Sigma}}$ respectively. $\boldsymbol{D}_{i,j}^{\boldsymbol{\mu}} = \|\overline{\boldsymbol{z}}^{(s_i)} - \overline{\boldsymbol{z}}^{(s_j)}\|_2$, $\boldsymbol{D}_{i,j}^{\boldsymbol{\Sigma}} = \|\boldsymbol{S}^{(s_i)} - \boldsymbol{S}^{(s_j)}\|_{\mathrm{F}}$, $1 \leq i, j \leq |\boldsymbol{\Omega}|$, $\boldsymbol{\Omega} = \{k | 1 \leq k \leq K\}$, $s_i$ is the $i$-th element in $\boldsymbol{\Omega}$, $s_j$ is the $j$-th element in $\boldsymbol{\Omega}$;

**Step 2:** $\mathbb{T}^{\boldsymbol{\mu}}, \mathbb{T}^{\boldsymbol{\Sigma}} \leftarrow$ Algorithm S2$(\mathbb{G}^{\boldsymbol{\mu}}, \mathbb{G}^{\boldsymbol{\Sigma}}, \boldsymbol{D}^{\boldsymbol{\mu}}, \boldsymbol{D}^{\boldsymbol{\Sigma}})$;

**Step 3:** Remove the edges $(i, j)$ in $\mathbb{E}^{\boldsymbol{\mu}}$ that $\boldsymbol{D}_{i,j}^{\boldsymbol{\mu}} > C_{\lambda_1} \phi_{n_0}^{\boldsymbol{\mu}}$ and the edges $(i, j)$ in $\mathbb{E}^{\boldsymbol{\Sigma}}$ that $\boldsymbol{D}_{i,j}^{\boldsymbol{\Sigma}} > C_{\lambda_2} \phi_{n_0}^{\boldsymbol{\Sigma}}$;

**Step 4:** Get multiple disconnected subtrees $\{\widehat{\mathbb{T}}_1^{\boldsymbol{\mu}}, \widehat{\mathbb{T}}_2^{\boldsymbol{\mu}}, \ldots, \widehat{\mathbb{T}}_{\widetilde{K}_1}^{\boldsymbol{\mu}}\}$, $\{\widehat{\mathbb{T}}_1^{\boldsymbol{\Sigma}}, \widehat{\mathbb{T}}_2^{\boldsymbol{\Sigma}}, \ldots, \widehat{\mathbb{T}}_{\widetilde{K}_2}^{\boldsymbol{\Sigma}}\}$;

**Step 5:** Construct the weighted averages of the estimated mean and covariance of $\boldsymbol{z}$ in the $\widetilde{k}$-th subtrees: $\widetilde{\boldsymbol{\xi}}_{\widetilde{k}}^{\boldsymbol{\mu}} = \frac{\sum_{i=1}^{|\widehat{\boldsymbol{\Omega}}_{\widetilde{k}}^{\boldsymbol{\mu}}|} \overline{\boldsymbol{z}}^{\left(s_i^{\boldsymbol{\mu},\widetilde{k}}\right)} n_{s_i^{\boldsymbol{\mu},\widetilde{k}}}}{\sum_{i=1}^{|\widehat{\boldsymbol{\Omega}}_{\widetilde{k}}^{\boldsymbol{\mu}}|} n_{s_i^{\boldsymbol{\mu},\widetilde{k}}}}, \quad \widetilde{\boldsymbol{\xi}}_{\widetilde{k}}^{\boldsymbol{\Sigma}} = \frac{\sum_{i=1}^{|\widehat{\boldsymbol{\Omega}}_{\widetilde{k}}^{\boldsymbol{\Sigma}}|} \boldsymbol{S}^{\left(s_i^{\boldsymbol{\Sigma},\widetilde{k}}\right)} n_{s_i^{\boldsymbol{\Sigma},\widetilde{k}}}}{\sum_{i=1}^{|\widehat{\boldsymbol{\Omega}}_{\widetilde{k}}^{\boldsymbol{\Sigma}}|} n_{s_i^{\boldsymbol{\Sigma},\widetilde{k}}}}$.

**return** $\{\widehat{\mathbb{T}}_1^{\boldsymbol{\mu}}, \ldots, \widehat{\mathbb{T}}_{\widetilde{K}_1}^{\boldsymbol{\mu}}\}$, $\{\widehat{\mathbb{T}}_1^{\boldsymbol{\Sigma}}, \ldots, \widehat{\mathbb{T}}_{\widetilde{K}_2}^{\boldsymbol{\Sigma}}\}$, $\widetilde{\boldsymbol{\xi}}^{\boldsymbol{\mu}} = \{\widetilde{\boldsymbol{\xi}}_{\widetilde{1}}^{\boldsymbol{\mu}\top}, \ldots, \widetilde{\boldsymbol{\xi}}_{\widetilde{K}_1}^{\boldsymbol{\mu}\top}\}$, $\widetilde{\boldsymbol{\xi}}^{\boldsymbol{\Sigma}} = \{\widetilde{\boldsymbol{\xi}}_{\widetilde{1}}^{\boldsymbol{\Sigma}\top}, \ldots, \widetilde{\boldsymbol{\xi}}_{\widetilde{K}_2}^{\boldsymbol{\Sigma}\top}\}$.

**Algorithm S4:** Algorithm for searching $C_{\lambda_1 \text{start}}$, $C_{\lambda_1 \text{end}}$

**Input:** The unlabeled data $\{\boldsymbol{x}_i^{(k)}\}_{i=1}^{n_k}$, $k = 1, \ldots, K$ and its corresponding deterministic function $\{\overrightarrow{\boldsymbol{z}}_i^{(k)}\}_{i=1}^{n_k}$, $k = 1, \ldots, K$, tuning parameters $C_{\lambda_1}$, $C_{\lambda_2}$.

**Output:** The left endpoints $C_{\lambda_1 \text{start}}$ and the right endpoints $C_{\lambda_1 \text{end}}$ of the tuning parameters $C_{\lambda_1}$.

**Initialization:** Set $\phi_{n_0}^{\boldsymbol{\mu}} = \sqrt{q/n_0}, \phi_{n_0}^{\boldsymbol{\Sigma}} = \sqrt{q^2 \log q/n_0}$;

$\widetilde{K}_1 \leftarrow$ Algorithm S3($\{\overrightarrow{\boldsymbol{z}}_i^{(k)}\}_{i=1}^{n_k}$, $k = 1, \ldots, K$, $C_{\lambda_1}$, $C_{\lambda_2}$);

- **while** $\widetilde{K}_1 \leq 1$ **do**
  - $C_{\lambda_1} = 0.5 \times C_{\lambda_1}$;
  - $\widetilde{K}_1 \leftarrow$ Algorithm S3($\{\overrightarrow{\boldsymbol{z}}_i^{(k)}\}_{i=1}^{n_k}$, $k = 1, \ldots, K$, $C_{\lambda_1}$, $C_{\lambda_2}$);
- **if** $\widetilde{K}_1 > 1$ **then**
  - **if** $\widetilde{K}_1 = K$ **then**
    - **while** $\widetilde{K}_1 \geq K$ **do**
      - $C_{\lambda_1} = 2 \times C_{\lambda_1}$;
      - $\widetilde{K}_1 \leftarrow$ Algorithm S3($\{\overrightarrow{\boldsymbol{z}}_i^{(k)}\}_{i=1}^{n_k}$, $k = 1, \ldots, K$, $C_{\lambda_1}$, $C_{\lambda_2}$);
    - $C_{\lambda_1 \text{start}} = 0.5 \times C_{\lambda_1}$;
  - **else**
    - **while** $\widetilde{K}_1 < K$ **do**
      - $C_{\lambda_1} = 0.5 \times C_{\lambda_1}$;
      - $\widetilde{K}_1 \leftarrow$ Algorithm S3($\{\overrightarrow{\boldsymbol{z}}_i^{(k)}\}_{i=1}^{n_k}$, $k = 1, \ldots, K$, $C_{\lambda_1}$, $C_{\lambda_2}$);
    - $C_{\lambda_1 \text{start}} = C_{\lambda_1}$;
  - $C_{\lambda_1} \leftarrow C_{\lambda_1 \text{start}}$;
  - $\widetilde{K}_1 \leftarrow$ Algorithm S3($\{\overrightarrow{\boldsymbol{z}}_i^{(k)}\}_{i=1}^{n_k}$, $k = 1, \ldots, K$, $C_{\lambda_1}$, $C_{\lambda_2}$);
  - **while** $\widetilde{K}_1 > 1$ **do**
    - $C_{\lambda_1} = 2 \times C_{\lambda_1}$;
    - $\widetilde{K}_1 \leftarrow$ Algorithm S3($\{\overrightarrow{\boldsymbol{z}}_i^{(k)}\}_{i=1}^{n_k}$, $k = 1, \ldots, K$, $C_{\lambda_1}$, $C_{\lambda_2}$);
  - $C_{\lambda_1 \text{end}} = C_{\lambda_1}$;

**return**

**Algorithm S5:** Algorithm for searching $C_{\lambda_2 \text{start}}$, $C_{\lambda_2 \text{end}}$

**Input:** The unlabeled data $\{\boldsymbol{x}_i^{(k)}\}_{i=1}^{n_k}$, $k = 1, \ldots, K$ and its corresponding deterministic function $\{\overrightarrow{\boldsymbol{z}}_i^{(k)}\}_{i=1}^{n_k}$, $k = 1, \ldots, K$, tuning parameters $C_{\lambda_1}$, $C_{\lambda_2}$.

**Output:** The left endpoints $C_{\lambda_2 \text{start}}$ and the right endpoints $C_{\lambda_2 \text{end}}$ of the tuning parameters $C_{\lambda_2}$.

**Initialization:** Set $\phi_{n_0}^{\boldsymbol{\mu}} = \sqrt{q/n_0}, \phi_{n_0}^{\boldsymbol{\Sigma}} = \sqrt{q^2 \log q/n_0}$;

$\widetilde{K}_2 \leftarrow$ Algorithm S3($\{\overrightarrow{\boldsymbol{z}}_i^{(k)}\}_{i=1}^{n_k}$, $k = 1, \ldots, K$, $C_{\lambda_1}$, $C_{\lambda_2}$);

**while** $\widetilde{K}_2 \leq 1$ **do**

- $C_{\lambda_2} = 0.5 \times C_{\lambda_2}$;
- $\widetilde{K}_2 \leftarrow$ Algorithm S3($\{\overrightarrow{\boldsymbol{z}}_i^{(k)}\}_{i=1}^{n_k}$, $k = 1, \ldots, K$, $C_{\lambda_1}$, $C_{\lambda_2}$);

**if** $\widetilde{K}_2 > 1$ **then**

- **if** $\widetilde{K}_2 = K$ **then**
  - **while** $\widetilde{K}_2 \geq K$ **do**
    - $C_{\lambda_2} = 2 \times C_{\lambda_2}$;
    - $\widetilde{K}_2 \leftarrow$ Algorithm S3($\{\overrightarrow{\boldsymbol{z}}_i^{(k)}\}_{i=1}^{n_k}$, $k = 1, \ldots, K$, $C_{\lambda_1}$, $C_{\lambda_2}$);
  - $C_{\lambda_2 \text{start}} = 0.5 \times C_{\lambda_2}$;
- **else**
  - **while** $\widetilde{K}_2 < K$ **do**
    - $C_{\lambda_2} = 0.5 \times C_{\lambda_2}$;
    - $\widetilde{K}_2 \leftarrow$ Algorithm S3($\{\overrightarrow{\boldsymbol{z}}_i^{(k)}\}_{i=1}^{n_k}$, $k = 1, \ldots, K$, $C_{\lambda_1}$, $C_{\lambda_2}$);
  - $C_{\lambda_2 \text{start}} = C_{\lambda_2}$;
- $C_{\lambda_2} \leftarrow C_{\lambda_2 \text{start}}$;
- $\widetilde{K}_1 \leftarrow$ Algorithm S3($\{\overrightarrow{\boldsymbol{z}}_i^{(k)}\}_{i=1}^{n_k}$, $k = 1, \ldots, K$, $C_{\lambda_1}$, $C_{\lambda_2}$);
- **while** $\widetilde{K}_2 > 1$ **do**
  - $C_{\lambda_2} = 2 \times C_{\lambda_2}$;
  - $\widetilde{K}_2 \leftarrow$ Algorithm S3($\{\overrightarrow{\boldsymbol{z}}_i^{(k)}\}_{i=1}^{n_k}$, $k = 1, \ldots, K$, $C_{\lambda_1}$, $C_{\lambda_2}$);
- $C_{\lambda_2 \text{end}} = C_{\lambda_2}$;

**return**

**Algorithm S6:** ADMM Algorithm for solving the objective function (3)

**Input:** The sample mean of the deterministic function in the labeled domain $\overline{\boldsymbol{z}}^{(0)}$, the weighted averages of the estimated mean of deterministic function in each subtree $\widetilde{\boldsymbol{\xi}}^{\boldsymbol{\mu}} = \{\widetilde{\boldsymbol{\xi}}_{\widetilde{1}}^{\boldsymbol{\mu}\top}, \ldots, \widetilde{\boldsymbol{\xi}}_{\widetilde{K}_1}^{\boldsymbol{\mu}\top}\}$, the tuning parameter $\lambda_1$, the penalty parameter $\kappa$, $a$, the maximum iterations $T$, the convergence tolerance $\epsilon$.

**Output:** The parameter estimate $\widehat{\boldsymbol{\mu}}$.

**Initialization:** Set $\boldsymbol{\mu}^{[0]} = \overline{\boldsymbol{z}}^{(0)}, \boldsymbol{\delta}^{[0]} = 0, \boldsymbol{\nu}^{[0]} = 0, \Lambda = \epsilon + 1, t = 0$.

**while** $\Lambda > \epsilon$ ***and*** $t \leq T$ **do**

- $\boldsymbol{\mu}^{[t+1]} \leftarrow \frac{1}{\kappa+1}\left(\overline{\boldsymbol{z}}^{(0)} + \kappa\boldsymbol{\delta}^{[t]} - \boldsymbol{\nu}^{[t]}\right)$;
- $\overline{\boldsymbol{\delta}} \leftarrow \boldsymbol{\mu}^{[t+1]} + \frac{\boldsymbol{\nu}^{[t]}}{\kappa}$;
- $\widetilde{k} \leftarrow \arg\min_{1 \leq k \leq \widetilde{K}_1} \|\overline{\boldsymbol{\delta}} - \widetilde{\boldsymbol{\xi}}_k^{\boldsymbol{\mu}}\|_2$;
- **if** $\|\overline{\boldsymbol{\delta}} - \widetilde{\boldsymbol{\xi}}_{\widetilde{k}}^{\boldsymbol{\mu}}\|_2 \leq a\lambda_1$ **then**
  - $\boldsymbol{\delta}^{[t+1]} = \widetilde{\boldsymbol{\xi}}_{\widetilde{k}}^{\boldsymbol{\mu}} + \frac{\left[1 - \frac{\lambda_1}{\kappa\|\overline{\boldsymbol{\delta}} - \widetilde{\boldsymbol{\xi}}_{\widetilde{k}}^{\boldsymbol{\mu}}\|_2}\right]_+}{1 - \frac{1}{a\kappa}}\left(\overline{\boldsymbol{\delta}} - \widetilde{\boldsymbol{\xi}}_{\widetilde{k}}^{\boldsymbol{\mu}}\right)$;
- **else**
  - $\boldsymbol{\delta}^{[t+1]} = \overline{\boldsymbol{\delta}}$;
- $\boldsymbol{\nu}^{[t+1]} = \boldsymbol{\nu}^{[t]} + \kappa(\boldsymbol{\mu}^{[t+1]} - \boldsymbol{\delta}^{[t+1]})$;
- $\Lambda = \|\boldsymbol{\mu}^{[t+1]} - \boldsymbol{\delta}^{[t+1]}\|_2$;
- $\widehat{\boldsymbol{\mu}} = \boldsymbol{\mu}^{[t+1]}$;
- $t = t + 1$;

**return** $\widehat{\boldsymbol{\mu}}$.

**Algorithm S7:** ADMM Algorithm for solving the objective function (4)

**Input:** The sample covariance of the deterministic function in the labeled domain $\boldsymbol{S}^{(0)}$, the weighted averages of the estimated covariance of deterministic function in each subtree $\widetilde{\boldsymbol{\xi}}^{\boldsymbol{\Sigma}} = \{\widetilde{\boldsymbol{\xi}}_{\widetilde{1}}^{\boldsymbol{\Sigma}\top}, \ldots, \widetilde{\boldsymbol{\xi}}_{\widetilde{K}_2}^{\boldsymbol{\Sigma}\top}\}$, the tuning parameter $\lambda_2$, the penalty parameter $\kappa$, $a$, the maximum iterations $T$, the convergence tolerance $\epsilon$.

**Output:** The parameter estimate $\widehat{\boldsymbol{\Sigma}}$.

**Initialization:** Set $\mathrm{vec}(\boldsymbol{\Sigma}^{[0]}) = \mathrm{vec}(\boldsymbol{S}^{(0)}), \boldsymbol{\delta}^{[0]} = 0, \boldsymbol{\nu}^{[0]} = 0, \Lambda = \epsilon + 1, t = 0.$

**while** $\Lambda > \epsilon$ ***and*** $t \leq T$ **do**

- $\mathrm{vec}(\boldsymbol{\Sigma}^{[t+1]}) \leftarrow \frac{1}{\kappa+1} \left(\mathrm{vec}(\boldsymbol{S}^{(0)}) + \kappa \boldsymbol{\delta}^{[t]} - \boldsymbol{\nu}^{[t]}\right)$;
- $\overline{\boldsymbol{\delta}} \leftarrow \mathrm{vec}(\boldsymbol{\Sigma}^{[t+1]}) + \frac{\boldsymbol{\nu}^{[t]}}{\kappa}$;
- $\widetilde{k} \leftarrow \arg\min_{1 \leq k \leq \widetilde{K}_2} \|\overline{\boldsymbol{\delta}} - \mathrm{vec}(\widetilde{\boldsymbol{\xi}}_k^{\boldsymbol{\Sigma}})\|_2$;
- **if** $\|\overline{\boldsymbol{\delta}} - \mathrm{vec}(\widetilde{\boldsymbol{\xi}}_k^{\boldsymbol{\Sigma}})\|_2 \leq a\lambda_2$ **then**
  - $\boldsymbol{\delta}^{[t+1]} = \mathrm{vec}(\widetilde{\boldsymbol{\xi}}_k^{\boldsymbol{\Sigma}}) + \frac{\left[1 - \frac{\lambda_2}{\kappa \|\overline{\boldsymbol{\delta}} - \mathrm{vec}(\widetilde{\boldsymbol{\xi}}_k^{\boldsymbol{\Sigma}})\|_2}\right]_+}{1 - \frac{1}{a\kappa}} \left(\overline{\boldsymbol{\delta}} - \mathrm{vec}(\widetilde{\boldsymbol{\xi}}_k^{\boldsymbol{\Sigma}})\right)$;
- **else**
  - $\boldsymbol{\delta}^{[t+1]} = \overline{\boldsymbol{\delta}}$;
- $\boldsymbol{\nu}^{[t+1]} = \boldsymbol{\nu}^{[t]} + \kappa(\mathrm{vec}(\boldsymbol{\Sigma}^{[t+1]}) - \boldsymbol{\delta}^{[t+1]})$;
- $\Lambda = \|\mathrm{vec}(\boldsymbol{\Sigma}^{[t+1]}) - \boldsymbol{\delta}^{[t+1]}\|_2$;
- $\widehat{\boldsymbol{\Sigma}} = \boldsymbol{\Sigma}^{[t+1]}$;
- $t = t + 1$;

**return** $\widehat{\boldsymbol{\Sigma}}$.

**Algorithm S8:** Algorithm for searching $\lambda_{1\text{start}}$, $\lambda_{1\text{end}}$

**Input:** The labeled data $\{\boldsymbol{x}_i^{(0)}\}_{i=1}^{n_0}$ and its corresponding deterministic function $\{\overrightarrow{\boldsymbol{z}}_i^{(0)}\}_{i=1}^{n_0}$. The unlabeled data $\{\boldsymbol{x}_i^{(k)}\}_{i=1}^{n_k}$, $k = 1, \ldots, K$ and its corresponding deterministic function $\{\overrightarrow{\boldsymbol{z}}_i^{(k)}\}_{i=1}^{n_k}$, $k = 1, \ldots, K$, tuning parameters $\lambda_1$, tuning parameters $C_{\lambda_1}$, $C_{\lambda_2}$

**Output:** The left endpoints $\lambda_{1\text{start}}$ and the right endpoints $\lambda_{1\text{end}}$ of the tuning parameters $\lambda_1$.

**Initialization:** ;

$\widetilde{\boldsymbol{\xi}}^{\boldsymbol{\mu}} = \{\widetilde{\boldsymbol{\xi}}_{\widetilde{1}}^{\boldsymbol{\mu}\top}, \ldots, \widetilde{\boldsymbol{\xi}}_{\widetilde{K}_1}^{\boldsymbol{\mu}\top}\} \leftarrow$ Algorithm S3($\{\overrightarrow{\boldsymbol{z}}_i^{(k)}\}_{i=1}^{n_k}$, $k = 1, \ldots, K$, $C_{\lambda_1}$, $C_{\lambda_2}$);

$\widehat{\boldsymbol{\mu}} \leftarrow$ Algorithm S6($\overline{\boldsymbol{z}}^{(0)}$, $\widetilde{\boldsymbol{\xi}}^{\boldsymbol{\mu}}$, $\lambda_1$);

- **while** $\widehat{\boldsymbol{\mu}} =$ some element in $\{\widetilde{\boldsymbol{\xi}}_{\widetilde{1}}^{\boldsymbol{\mu}\top}, \ldots, \widetilde{\boldsymbol{\xi}}_{\widetilde{K}_1}^{\boldsymbol{\mu}\top}\}$ **do**
  - $\lambda_1 = 0.5 \times \lambda_1$;
  - $\widehat{\boldsymbol{\mu}} \leftarrow$ Algorithm S6($\overline{\boldsymbol{z}}^{(0)}$, $\widetilde{\boldsymbol{\xi}}^{\boldsymbol{\mu}}$, $\lambda_1$);
- **if** $\widehat{\boldsymbol{\mu}} \neq$ any element in $\{\widetilde{\boldsymbol{\xi}}_{\widetilde{1}}^{\boldsymbol{\mu}\top}, \ldots, \widetilde{\boldsymbol{\xi}}_{\widetilde{K}_1}^{\boldsymbol{\mu}\top}\}$ **then**
  - **if** $\widehat{\boldsymbol{\mu}} =$ the mean of $\{\overrightarrow{\boldsymbol{z}}_i^{(0)}\}_{i=1}^{n_0}$ **then**
    - **while** $\widehat{\boldsymbol{\mu}} =$ the mean of $\{\overrightarrow{\boldsymbol{z}}_i^{(0)}\}_{i=1}^{n_0}$ **do**
      - $\lambda_1 = 2 \times \lambda_1$;
      - $\widehat{\boldsymbol{\mu}} \leftarrow$ Algorithm S6($\overline{\boldsymbol{z}}^{(0)}$, $\widetilde{\boldsymbol{\xi}}^{\boldsymbol{\mu}}$, $\lambda_1$);
    - $\lambda_{1\text{start}} = 0.5 \times \lambda_1$;
  - **else**
    - **while** $\widehat{\boldsymbol{\mu}} \neq$ the mean of $\{\overrightarrow{\boldsymbol{z}}_i^{(0)}\}_{i=1}^{n_0}$ **do**
      - $\lambda_1 = 0.5 \times \lambda_1$;
      - $\widehat{\boldsymbol{\mu}} \leftarrow$ Algorithm S6($\overline{\boldsymbol{z}}^{(0)}$, $\widetilde{\boldsymbol{\xi}}^{\boldsymbol{\mu}}$, $\lambda_1$);
    - $\lambda_{1\text{start}} = \lambda_1$;
  - $\lambda_1 \leftarrow \lambda_{1\text{start}}$;
  - $\widehat{\boldsymbol{\mu}} \leftarrow$ Algorithm S6($\overline{\boldsymbol{z}}^{(0)}$, $\widetilde{\boldsymbol{\xi}}^{\boldsymbol{\mu}}$, $\lambda_1$);
  - **while** $\widehat{\boldsymbol{\mu}} \neq$ any element in $\{\widetilde{\boldsymbol{\xi}}_{\widetilde{1}}^{\boldsymbol{\mu}\top}, \ldots, \widetilde{\boldsymbol{\xi}}_{\widetilde{K}_1}^{\boldsymbol{\mu}\top}\}$ **do**
    - $\lambda_1 = 2 \times \lambda_1$;
    - $\widehat{\boldsymbol{\mu}} \leftarrow$ Algorithm S6($\overline{\boldsymbol{z}}^{(0)}$, $\widetilde{\boldsymbol{\xi}}^{\boldsymbol{\mu}}$, $\lambda_1$);
  - $\lambda_{1\text{end}} = \lambda_1$;

**return**

**Algorithm S9:** Algorithm for searching $\lambda_{2\text{start}}$, $\lambda_{2\text{end}}$

**Input:** The labeled data $\{\boldsymbol{x}_i^{(0)}\}_{i=1}^{n_0}$ and its corresponding deterministic function $\{\overrightarrow{\boldsymbol{z}}_i^{(0)}\}_{i=1}^{n_0}$. The unlabeled data $\{\boldsymbol{x}_i^{(k)}\}_{i=1}^{n_k}$, $k = 1, \ldots, K$ and its corresponding deterministic function $\{\overrightarrow{\boldsymbol{z}}_i^{(k)}\}_{i=1}^{n_k}$, $k = 1, \ldots, K$, tuning parameters $\lambda_2$, tuning parameters $C_{\lambda_1}$, $C_{\lambda_2}$

**Output:** The left endpoints $\lambda_{2\text{start}}$ and the right endpoints $\lambda_{2\text{end}}$ of the tuning parameters $\lambda_2$.

**Initialization:**

$\widetilde{\boldsymbol{\xi}}^{\boldsymbol{\Sigma}} = \{\widetilde{\boldsymbol{\xi}}_{\widetilde{1}}^{\boldsymbol{\Sigma}\top}, \ldots, \widetilde{\boldsymbol{\xi}}_{\widetilde{K}_2}^{\boldsymbol{\Sigma}\top}\} \leftarrow$ Algorithm S3($\{\overrightarrow{\boldsymbol{z}}_i^{(k)}\}_{i=1}^{n_k}$, $k = 1, \ldots, K$, $C_{\lambda_1}$, $C_{\lambda_2}$);

$\widehat{\boldsymbol{\Sigma}} \leftarrow$ Algorithm S7($\boldsymbol{S}^{(0)}$, $\widetilde{\boldsymbol{\xi}}^{\boldsymbol{\Sigma}}$, $\lambda_2$);

- **while** $\widehat{\boldsymbol{\Sigma}} =$ some element in $\{\widetilde{\boldsymbol{\xi}}_{\widetilde{1}}^{\boldsymbol{\Sigma}\top}, \ldots, \widetilde{\boldsymbol{\xi}}_{\widetilde{K}_2}^{\boldsymbol{\Sigma}\top}\}$ **do**
  - $\lambda_2 = 0.5 \times \lambda_2$;
  - $\widehat{\boldsymbol{\Sigma}} \leftarrow$ Algorithm S7($\boldsymbol{S}^{(0)}$, $\widetilde{\boldsymbol{\xi}}^{\boldsymbol{\Sigma}}$, $\lambda_2$);
- **if** $\widehat{\boldsymbol{\Sigma}} \neq$ any element in $\{\widetilde{\boldsymbol{\xi}}_{\widetilde{1}}^{\boldsymbol{\Sigma}\top}, \ldots, \widetilde{\boldsymbol{\xi}}_{\widetilde{K}_2}^{\boldsymbol{\Sigma}\top}\}$ **then**
  - **if** $\widehat{\boldsymbol{\Sigma}} =$ the covariance of $\{\overrightarrow{\boldsymbol{z}}_i^{(0)}\}_{i=1}^{n_0}$ **then**
    - **while** $\widehat{\boldsymbol{\Sigma}} =$ the covariance of $\{\overrightarrow{\boldsymbol{z}}_i^{(0)}\}_{i=1}^{n_0}$ **do**
      - $\lambda_2 = 2 \times \lambda_2$;
      - $\widehat{\boldsymbol{\Sigma}} \leftarrow$ Algorithm S7($\boldsymbol{S}^{(0)}$, $\widetilde{\boldsymbol{\xi}}^{\boldsymbol{\Sigma}}$, $\lambda_2$);
    - $\lambda_{2\text{start}} = 0.5 \times \lambda_2$;
  - **else**
    - **while** $\widehat{\boldsymbol{\Sigma}} \neq$ the covariance of $\{\overrightarrow{\boldsymbol{z}}_i^{(0)}\}_{i=1}^{n_0}$ **do**
      - $\lambda_2 = 0.5 \times \lambda_2$;
      - $\widehat{\boldsymbol{\Sigma}} \leftarrow$ Algorithm S7($\boldsymbol{S}^{(0)}$, $\widetilde{\boldsymbol{\xi}}^{\boldsymbol{\Sigma}}$, $\lambda_2$);
    - $\lambda_{2\text{start}} = \lambda_2$;
  - $\lambda_2 \leftarrow \lambda_{2\text{start}}$;
  - $\widehat{\boldsymbol{\Sigma}} \leftarrow$ Algorithm S7($\boldsymbol{S}^{(0)}$, $\widetilde{\boldsymbol{\xi}}^{\boldsymbol{\Sigma}}$, $\lambda_2$);
  - **while** $\widehat{\boldsymbol{\Sigma}} \neq$ any element in $\{\widetilde{\boldsymbol{\xi}}_{\widetilde{1}}^{\boldsymbol{\Sigma}\top}, \ldots, \widetilde{\boldsymbol{\xi}}_{\widetilde{K}_2}^{\boldsymbol{\Sigma}\top}\}$ **do**
    - $\lambda_2 = 2 \times \lambda_2$;
    - $\widehat{\boldsymbol{\Sigma}} \leftarrow$ Algorithm S7($\boldsymbol{S}^{(0)}$, $\widetilde{\boldsymbol{\xi}}^{\boldsymbol{\Sigma}}$, $\lambda_2$);
  - $\lambda_{2\text{end}} = \lambda_2$;

**return**

**Algorithm S10:** Algorithm for searching $C_{\lambda_{1\text{opt}}}$, $\lambda_{1\text{opt}}$

**Input:** The labeled data $\{\boldsymbol{x}_i^{(0)}\}_{i=1}^{n_0}$ and its corresponding deterministic function $\{\overrightarrow{\boldsymbol{z}}_i^{(0)}\}_{i=1}^{n_0}$. The unlabeled data $\{\boldsymbol{x}_i^{(k)}\}_{i=1}^{n_k}$, $k = 1, \ldots, K$ and its corresponding deterministic function $\{\overrightarrow{\boldsymbol{z}}_i^{(k)}\}_{i=1}^{n_k}$, $k = 1, \ldots, K$, the test labeled data's deterministic function $\{\overrightarrow{\boldsymbol{z}}_i^{(0)} | i \in \boldsymbol{I}_{\text{test}}\}$ tuning parameters $C_{\lambda_{1\text{start}}}$, $C_{\lambda_{1\text{end}}}$.

**Output:** $C_{\lambda_{1\text{opt}}}$, $\lambda_{1\text{opt}}$.

**Initialization:**;

**for** $i, C_{\lambda_1} = \text{linspace}(C_{\lambda_1\text{start}}, C_{\lambda_1\text{end}}, 50)$ **do**

- $\lambda_{1\text{start}}, \lambda_{1\text{end}}, \widetilde{\boldsymbol{\xi}}^{\boldsymbol{\mu}} \leftarrow \text{Algorithm S8}(\{\overrightarrow{\boldsymbol{z}}_i^{(k)}\}, k = 0, \ldots, K, \lambda_1 = 0.1, C_{\lambda_1}, C_{\lambda_2} = 0)$;
- **for** $j, \lambda_1 = \text{linspace}(\lambda_{1\text{start}}, \lambda_{1\text{end}}, 50)$ **do**
  - $\widehat{\boldsymbol{\mu}} \leftarrow \text{Algorithm S6}(\text{the mean of}\{\overrightarrow{\boldsymbol{z}}_i^{(0)}\}_{i=1}^{n_0}, \widetilde{\boldsymbol{\xi}}^{\boldsymbol{\mu}}, \lambda_1)$;
  - $\text{Error}_{i,j} \leftarrow \|\widehat{\boldsymbol{\mu}} - \text{the mean of } \{\overrightarrow{\boldsymbol{z}}_i^{(0)} | i \in \boldsymbol{I}_{\text{test}}\}\|_2$

**return** $C_{\lambda_{1\text{opt}}}, \lambda_{1\text{opt}} \leftarrow \arg\min_{i,j} \text{Error}_{i,j}$

**Algorithm S11:** Algorithm for searching $C_{\lambda_{2\text{opt}}}$, $\lambda_{2\text{opt}}$

**Input:** The labeled data $\{\boldsymbol{x}_i^{(0)}\}_{i=1}^{n_0}$ and its corresponding deterministic function $\{\overrightarrow{\boldsymbol{z}}_i^{(0)}\}_{i=1}^{n_0}$. The unlabeled data $\{\boldsymbol{x}_i^{(k)}\}_{i=1}^{n_k}$, $k = 1, \ldots, K$ and its corresponding deterministic function $\{\overrightarrow{\boldsymbol{z}}_i^{(k)}\}_{i=1}^{n_k}$, $k = 1, \ldots, K$, the test labeled data's deterministic function $\{\overrightarrow{\boldsymbol{z}}_i^{(0)} | i \in \boldsymbol{I}_{\text{test}}\}$ tuning parameters $C_{\lambda_{2\text{start}}}$, $C_{\lambda_{2\text{end}}}$.

**Output:** $C_{\lambda_{2\text{opt}}}$, $\lambda_{2\text{opt}}$.

**Initialization:**;

**for** $i, C_{\lambda_2} = \text{linspace}(C_{\lambda_2\text{start}}, C_{\lambda_2\text{end}}, 50)$ **do**

- $\lambda_{2\text{start}}, \lambda_{2\text{end}}, \widetilde{\boldsymbol{\xi}}^{\boldsymbol{\Sigma}} \leftarrow \text{Algorithm S9}(\{\overrightarrow{\boldsymbol{z}}_i^{(k)}\}, k = 0, \ldots, K, \lambda_2 = 0.1, C_{\lambda_1} = 0, C_{\lambda_2})$;
- **for** $j, \lambda_2 = \text{linspace}(\lambda_{2\text{start}}, \lambda_{2\text{end}}, 50)$ **do**
  - $\widehat{\boldsymbol{\Sigma}} \leftarrow \text{Algorithm S7}(\text{the covariance of}\{\overrightarrow{\boldsymbol{z}}_i^{(0)}\}_{i=1}^{n_0}, \widetilde{\boldsymbol{\xi}}^{\boldsymbol{\Sigma}}, \lambda_2)$;
  - $\text{Error}_{i,j} \leftarrow \|\widehat{\boldsymbol{\Sigma}} - \text{the covariance of } \{\overrightarrow{\boldsymbol{z}}_i^{(0)} | i \in \boldsymbol{I}_{\text{test}}\}\|_{\text{F}}$

**return** $C_{\lambda_{2\text{opt}}}, \lambda_{2\text{opt}} \leftarrow \arg\min_{i,j} \text{Error}_{i,j}$

**Algorithm S12:** Gradient Descent Algorithm for solving the objective function (6)

**Input:** The labeled data $\{y_i, \boldsymbol{x}_i^{(0)}\}_{i=1}^{n_0}$ and its corresponding deterministic function $\{\overrightarrow{\boldsymbol{z}}_i^{(0)}\}_{i=1}^{n_0}$, the selected unlabeled data $\widehat{\boldsymbol{x}}$ and its corresponding deterministic function $\{\overrightarrow{\boldsymbol{z}}_i\}_{i=1}^{n_{\widehat{\mathcal{A}}}}$, the weight parameter $c^\star = n_0/(n_0 + n_{\widehat{\mathcal{A}}})$, the maximum iterations $T$, the step size $\gamma$ for gradient descent, the convergence tolerance $\epsilon$.

**Output:** The parameter estimate $\widehat{\boldsymbol{\theta}}$.

**Initialization:** Set $\boldsymbol{\theta}^{[0]} = 0, \Lambda = \epsilon + 1, t = 0$;

**for** $i = 1 : n_0$ **do**

- $w_i = c^\star + (1 - c^\star) \left( \frac{1}{n_{\widehat{\mathcal{A}}}} \sum_{i=1}^{n_{\widehat{\mathcal{A}}}} \overrightarrow{\boldsymbol{z}}_i \right)^\top \left( \frac{1}{n_0} \sum_{i=1}^{n_0} \overrightarrow{\boldsymbol{z}}_i^{(0)} \overrightarrow{\boldsymbol{z}}_i^{(0)\top} \right)^{-1} \overrightarrow{\boldsymbol{z}}_i^{(0)}$

**while** $\Lambda > \epsilon$ ***and*** $t \leq T$ **do**

- $\boldsymbol{\theta}^{[t+1]} \leftarrow \boldsymbol{\theta}^{[t]} - \gamma \frac{1}{n_0} \sum_{i=1}^{n_0} w_i \frac{\partial L(y_i, \boldsymbol{x}_i^{(0)}, \boldsymbol{\theta}^{[t]})}{\partial \boldsymbol{\theta}}$;
- $\Lambda = \| \frac{1}{n_0} \sum_{i=1}^{n_0} w_i \frac{\partial L(y_i, \boldsymbol{x}_i^{(0)}, \boldsymbol{\theta}^{[t]})}{\partial \boldsymbol{\theta}} \|_2$;
- $\widehat{\boldsymbol{\theta}} = \boldsymbol{\theta}^{[t+1]}$;
- $t = t + 1$;

**return** $\widehat{\boldsymbol{\theta}}$.

# I Details of the high-order heterogeneous design in Example 4

This section describes the data construction in Example 4. There are six unlabeled domains: four are informative and two are harmful. The four informative domains share the first six moments of the labeled covariate but differ in higher moments. As a result, the selection rule of the main text keeps them and drops the two harmful domains, with no change to the algorithm.

In Example 4 the working model is linear least squares, with estimating function $\boldsymbol{\psi}(y, \boldsymbol{x}; \boldsymbol{\theta}) = \{y - \overrightarrow{\boldsymbol{x}}^\top \boldsymbol{\theta}\} \overrightarrow{\boldsymbol{x}}$ and $\overrightarrow{\boldsymbol{x}} = (1, \boldsymbol{x}^\top)^\top$, while the true regression function is quadratic, $\mathbb{E}(y \mid \boldsymbol{x}) = \beta_0 + \boldsymbol{\beta}_1^\top \boldsymbol{x} + \boldsymbol{\beta}_2^\top \boldsymbol{x}^2$. Given $\boldsymbol{x}$, the mean of the score is $\{\mathbb{E}(y \mid \boldsymbol{x}) - \overrightarrow{\boldsymbol{x}}^\top \boldsymbol{\theta}\} \overrightarrow{\boldsymbol{x}}$, which is a cubic in $\boldsymbol{x}$. We therefore use the order-three polynomial deterministic function of the main text, $\boldsymbol{z} = (\boldsymbol{x}^\top, \boldsymbol{x}^{2\top}, \boldsymbol{x}^{3\top})^\top$ (that is, $\alpha = 3$), where $\boldsymbol{x}^2$ and $\boldsymbol{x}^3$ are taken entrywise. The

mean $\boldsymbol{\mu} = \mathbb{E}(\boldsymbol{z})$ uses moments of $\boldsymbol{x}$ up to order three, and the covariance $\boldsymbol{\Sigma} = \mathrm{Cov}(\boldsymbol{z})$ uses moments up to order six. So if a source domain shares the first six moments of $\boldsymbol{x}$ with the labeled domain, then $\boldsymbol{\mu}^{(k)\star} = \boldsymbol{\mu}^{(0)\star}$ and $\boldsymbol{\Sigma}^{(k)\star} = \boldsymbol{\Sigma}^{(0)\star}$, and hence $k \in \mathcal{A}_{\boldsymbol{\mu}} \cap \mathcal{A}_{\boldsymbol{\Sigma}}$ for any $h_{\boldsymbol{\mu}} > 0$ and $h_{\boldsymbol{\Sigma}} > 0$. This holds no matter how the higher moments differ.

It is enough to construct, for each source $k$, a distribution $F_k$ of a single scalar variable $u$ with three properties: it is symmetric about zero, it matches the first six moments of $\mathcal{N}(0, 1)$, and it differs at the eighth. We then build the $p$-dimensional covariate from independent copies of such a scalar. We place $F_k$ on three symmetric pairs of points: an outer pair $\pm R_k$, a middle pair $\pm\sqrt{y_{2k}}$, and an inner pair $\pm\sqrt{y_{1k}}$, with $0 < y_{1k} < y_{2k} < R_k^2$. The probabilities are $q_k/2$ on each outer point, $(1 - q_k)(1 - \rho_k)/2$ on each middle point, and $(1 - q_k)\rho_k/2$ on each inner point. Here $q_k$ is the total mass on the outer pair, and $\rho_k$ is the share of the remaining mass placed on the inner pair. The whole family is driven by two free numbers, $R_k$ and $\tau_k$, and the others $(q_k, \rho_k, y_{1k}, y_{2k})$ are then solved so that the six moments match.

Because $F_k$ is symmetric about zero, its odd moments are all zero, so we only need to control the even ones. It is convenient to pass to $W = u^2$. Under $F_k$, the variable $W$ equals $R_k^2$ with probability $q_k$, equals $y_{2k}$ with probability $(1 - q_k)(1 - \rho_k)$, and equals $y_{1k}$ with probability $(1 - q_k)\rho_k$. The even moments of $u$ are exactly the moments of $W$, so matching the second, fourth, and sixth moments of $\mathcal{N}(0, 1)$, namely 1, 3, and 15, gives three equations,

$$
\begin{aligned}
q_k R_k^2 + (1 - q_k)\big[(1 - \rho_k) y_{2k} + \rho_k y_{1k}\big] &= 1, \\
q_k R_k^4 + (1 - q_k)\big[(1 - \rho_k) y_{2k}^2 + \rho_k y_{1k}^2\big] &= 3, \\
q_k R_k^6 + (1 - q_k)\big[(1 - \rho_k) y_{2k}^3 + \rho_k y_{1k}^3\big] &= 15.
\end{aligned}
$$

There are four unknowns $q_k, \rho_k, y_{1k}, y_{2k}$ here ($R_k$ is a fixed constant) and only three equations, so one quantity is free.

We spend that freedom on the outer mass, setting $q_k = \tau_k/R_k^6$. The outer pair then adds

exactly $\tau_k$ to the sixth moment and $\tau_k R_k^2$ to the eighth, so the single number $\tau_k$ controls the tail. With $q_k$ now known, we move its terms to the right-hand side and divide by $1 - q_k$. The two inner points must then carry the leftover moments

$$m_{2k} = \frac{1 - q_k R_k^2}{1 - q_k}, \qquad m_{4k} = \frac{3 - q_k R_k^4}{1 - q_k}, \qquad m_{6k} = \frac{15 - q_k R_k^6}{1 - q_k}.$$

The inner part of the distribution sits at two points, $y_{1k}$ with weight $\rho_k$ and $y_{2k}$ with weight $1 - \rho_k$, and these two weights add to one. For any quantity, let $\mathbb{E}_{\text{in}}$ denote its inner weighted sum: its value at $y_{1k}$ times $\rho_k$, plus its value at $y_{2k}$ times $1 - \rho_k$. The three leftover moments then read $\mathbb{E}_{\text{in}}(W) = m_{2k}$, $\mathbb{E}_{\text{in}}(W^2) = m_{4k}$, and $\mathbb{E}_{\text{in}}(W^3) = m_{6k}$. For instance the first is $\rho_k y_{1k} + (1 - \rho_k) y_{2k} = m_{2k}$, and the other two are the same with squares and cubes.

It remains to choose the two inner locations $y_{1k}$, $y_{2k}$ and the weight $\rho_k$ that meet these three conditions. We obtain the locations from their sum $s_k = y_{1k} + y_{2k}$ and product $c_k = y_{1k} y_{2k}$, because $y_{1k}$ and $y_{2k}$ are exactly the two roots of $t^2 - s_k t + c_k = 0$. To find $s_k$ and $c_k$, use that each location is a root of this quadratic, so $y_{1k}^2 = s_k y_{1k} - c_k$ and $y_{2k}^2 = s_k y_{2k} - c_k$. Multiply the first identity by $\rho_k$, the second by $1 - \rho_k$, and add them. The left side is $\mathbb{E}_{\text{in}}(W^2) = m_{4k}$, the term in $s_k$ is $s_k \mathbb{E}_{\text{in}}(W) = s_k m_{2k}$, and $c_k$ is unchanged because the two weights add to one, which gives $m_{4k} = s_k m_{2k} - c_k$. Multiplying the identity by $y$ gives $y^3 = s_k y^2 - c_k y$, which again holds at both locations, and forming the same weighted sum gives $m_{6k} = s_k m_{4k} - c_k m_{2k}$. These are two linear equations in $s_k$ and $c_k$, and solving them gives

$$s_k = \frac{m_{6k} - m_{2k} m_{4k}}{m_{4k} - m_{2k}^2}, \qquad c_k = s_k m_{2k} - m_{4k}.$$

The denominator $m_{4k} - m_{2k}^2$ equals $\mathbb{E}_{\text{in}}(W^2) - \mathbb{E}_{\text{in}}(W)^2$, the variance of $W$ under the inner weights, which is positive, so $s_k$ is well defined. The locations are then the two roots $y_{1k}, y_{2k} = \frac{1}{2}\bigl(s_k \mp \sqrt{s_k^2 - 4c_k}\bigr)$, and the weight comes from the first condition $\rho_k y_{1k} + (1 - \rho_k) y_{2k} = m_{2k}$, namely $\rho_k = (y_{2k} - m_{2k})/(y_{2k} - y_{1k})$. A pair $(R_k, \tau_k)$ is admissible when the four probabilities

Table S2: The six-point symmetric source distributions $F_k$ in Example 4. Each matches $\mathcal{N}(0,1)$ at orders 2, 4, 6 (values 1, 3, 15) and departs at order 8 (normal value 105).

| $k$ | $(R_k, \tau_k)$ | $q_k$ | $\rho_k$ | $y_{1k}$ | $y_{2k}$ | $m_{8k}$ |
|---|---|---|---|---|---|---|
| 1 | $(5, 2)$ | $1.28 \times 10^{-4}$ | 0.880 | 0.484 | 4.754 | 111.4 |
| 2 | $(6, 2)$ | $4.29 \times 10^{-5}$ | 0.875 | 0.472 | 4.694 | 132.6 |
| 3 | $(6, 3)$ | $6.43 \times 10^{-5}$ | 0.851 | 0.418 | 4.313 | 159.5 |
| 4 | $(8, 3)$ | $1.14 \times 10^{-5}$ | 0.843 | 0.395 | 4.235 | 242.6 |

all lie in $[0, 1]$ and $0 < y_{1k} < y_{2k} < R_k^2$.

We use $(R_k, \tau_k) = (5, 2), (6, 2), (6, 3), (8, 3)$ for $k = 1, 2, 3, 4$. Table S2 lists the resulting distributions. Each one matches $\mathcal{N}(0,1)$ exactly at orders two, four, and six (values 1, 3, and 15), while its eighth moment is larger than the normal value 105 by a growing amount. So the four sources agree with the labeled domain through the mean and covariance of $\boldsymbol{z}$, and differ only from the eighth moment on.

To reach $p$ dimensions, let $\boldsymbol{\Sigma}^{(0)} = \boldsymbol{L}\boldsymbol{L}^\top$ and let $\boldsymbol{\mu}^{(0)}$ be the labeled mean. The labeled covariate is $\boldsymbol{x}^{(0)} = \boldsymbol{\mu}^{(0)} + \boldsymbol{L}\boldsymbol{u}^{(0)}$ with $\boldsymbol{u}^{(0)} \sim \mathcal{N}(\mathbf{0}, \boldsymbol{I}_p)$. For each informative source $k \in \{1, 2, 3, 4\}$, the entries of $\boldsymbol{u}^{(k)}$ are independent and each follows $F_k$, and $\boldsymbol{x}^{(k)} = \boldsymbol{\mu}^{(0)} + \boldsymbol{L}\boldsymbol{u}^{(k)}$. Because the entries of $\boldsymbol{u}$ are independent and each matches $\mathcal{N}(0,1)$ up to order six, every mixed moment of $\boldsymbol{u}$ up to order six is the same as under the normal, and so is every moment of $\boldsymbol{x} = \boldsymbol{\mu}^{(0)} + \boldsymbol{L}\boldsymbol{u}$ up to order six. This gives $\boldsymbol{\mu}^{(k)\star} = \boldsymbol{\mu}^{(0)\star}$ and $\boldsymbol{\Sigma}^{(k)\star} = \boldsymbol{\Sigma}^{(0)\star}$, so all four sources lie in $\mathcal{A}_{\boldsymbol{\mu}} \cap \mathcal{A}_{\boldsymbol{\Sigma}}$, even though each $\boldsymbol{x}^{(k)}$ is non-normal.

Two further domains are made to fail the low-order match, so they are correctly left out: $\boldsymbol{x}^{(5)} \sim \mathcal{N}(\boldsymbol{\mu}^{(0)} - \mathbf{1}_p, \boldsymbol{\Sigma}^{(0)} + \boldsymbol{I}_p)$ and $\boldsymbol{x}^{(6)} \sim \mathcal{N}(\boldsymbol{\mu}^{(0)} + \mathbf{1}_p, \boldsymbol{\Sigma}^{(0)} + \boldsymbol{I}_p)$. They already differ from the labeled domain in the mean (a shift of $\mp\mathbf{1}_p$) and in the covariance (an increase of $\boldsymbol{I}_p$), so $5, 6 \notin \mathcal{A}_{\boldsymbol{\mu}}$ and $5, 6 \notin \mathcal{A}_{\boldsymbol{\Sigma}}$. The informative set is therefore $\mathcal{A} = \{1, 2, 3, 4\}$, and the selection rule of the main text recovers it with no change.

# J Figures and tables

Table S3: Estimation results of $\boldsymbol{\theta}^\star$ under the linear working model for Example 1 with $K = 6$ and $n_k = 1000$. In each cell, mean over 500 replicates. TIME is the average running time per replicate in seconds.

| METHOD | $p$ | $n_0$ | SE | SSE | ARE | BIAS | MSE | MRR | CP | TIME |
|---|---|---|---|---|---|---|---|---|---|---|
| SUPERVISED | 5 | 250 | 0.642 | 0.608 | 1.000 | 0.028 | 0.440 | 0.000 | 0.936 | 0.0001 |
| | | 500 | 0.454 | 0.437 | 1.000 | 0.038 | 0.221 | 0.000 | 0.945 | 0.0001 |
| | | 1000 | 0.321 | 0.311 | 1.000 | 0.038 | 0.111 | 0.000 | 0.943 | 0.0001 |
| | | 2000 | 0.222 | 0.221 | 1.000 | 0.033 | 0.054 | 0.000 | 0.947 | 0.0002 |
| DRESS | 5 | 250 | 1.100 | 0.383 | 0.432 | 0.036 | 1.352 | -2.075 | 0.541 | 0.0006 |
| | | 500 | 0.785 | 0.285 | 0.424 | 0.060 | 0.694 | -2.133 | 0.556 | 0.0007 |
| | | 1000 | 0.622 | 0.214 | 0.371 | 0.050 | 0.438 | -2.930 | 0.529 | 0.0009 |
| | | 2000 | 0.509 | 0.163 | 0.314 | 0.043 | 0.301 | -4.533 | 0.527 | 0.0012 |
| PSS | 5 | 250 | 1.065 | 0.382 | 0.451 | 0.036 | 1.264 | -1.875 | 0.552 | 0.0006 |
| | | 500 | 0.741 | 0.284 | 0.457 | 0.058 | 0.615 | -1.778 | 0.577 | 0.0007 |
| | | 1000 | 0.557 | 0.214 | 0.424 | 0.048 | 0.348 | -2.126 | 0.569 | 0.0009 |
| | | 2000 | 0.410 | 0.163 | 0.396 | 0.040 | 0.192 | -2.539 | 0.609 | 0.0012 |
| PROPOSED | 5 | 250 | 0.467 | 0.489 | 1.860 | 0.043 | 0.226 | 0.486 | 0.954 | 0.6672 |
| | | 500 | 0.338 | 0.349 | 1.759 | 0.042 | 0.120 | 0.456 | 0.951 | 0.6825 |
| | | 1000 | 0.258 | 0.259 | 1.525 | 0.037 | 0.071 | 0.363 | 0.950 | 0.6794 |
| | | 2000 | 0.189 | 0.194 | 1.358 | 0.030 | 0.039 | 0.285 | 0.953 | 0.6887 |
| ORACLE | 5 | 250 | 0.450 | 0.492 | 2.020 | 0.044 | 0.209 | 0.524 | 0.963 | 0.0010 |
| | | 500 | 0.328 | 0.350 | 1.879 | 0.039 | 0.112 | 0.493 | 0.955 | 0.0012 |
| | | 1000 | 0.252 | 0.259 | 1.596 | 0.035 | 0.068 | 0.393 | 0.952 | 0.0017 |
| | | 2000 | 0.185 | 0.198 | 1.423 | 0.030 | 0.037 | 0.319 | 0.957 | 0.0028 |

Table S4: Estimation results of $\boldsymbol{\theta}^\star$ under the linear working model for Example 1 with $K = 6$ and $n_k = 10000$. In each cell, mean over 500 replicates. TIME is the average running time per replicate in seconds.

| Method | $p$ | $n_0$ | SE | SSE | ARE | BIAS | MSE | MRR | CP | TIME |
|---|---|---|---|---|---|---|---|---|---|---|
| SUPERVISED | 5 | 250 | 0.642 | 0.608 | 1.000 | 0.028 | 0.440 | 0.000 | 0.936 | 0.0001 |
| | | 500 | 0.454 | 0.437 | 1.000 | 0.038 | 0.221 | 0.000 | 0.945 | 0.0001 |
| | | 1000 | 0.321 | 0.311 | 1.000 | 0.038 | 0.111 | 0.000 | 0.943 | 0.0002 |
| | | 2000 | 0.222 | 0.221 | 1.000 | 0.033 | 0.054 | 0.000 | 0.947 | 0.0002 |
| DRESS | 5 | 250 | 1.033 | 0.367 | 0.469 | 0.050 | 1.187 | -1.700 | 0.551 | 0.0039 |
| | | 500 | 0.706 | 0.266 | 0.487 | 0.064 | 0.556 | -1.511 | 0.582 | 0.0041 |
| | | 1000 | 0.508 | 0.193 | 0.477 | 0.055 | 0.288 | -1.588 | 0.586 | 0.0043 |
| | | 2000 | 0.373 | 0.139 | 0.444 | 0.045 | 0.158 | -1.900 | 0.572 | 0.0045 |
| PSS | 5 | 250 | 1.029 | 0.367 | 0.471 | 0.050 | 1.179 | -1.682 | 0.553 | 0.0039 |
| | | 500 | 0.702 | 0.266 | 0.491 | 0.063 | 0.549 | -1.481 | 0.585 | 0.0039 |
| | | 1000 | 0.503 | 0.193 | 0.484 | 0.054 | 0.282 | -1.528 | 0.587 | 0.0042 |
| | | 2000 | 0.364 | 0.139 | 0.457 | 0.045 | 0.151 | -1.769 | 0.579 | 0.0045 |
| PROPOSED | 5 | 250 | 0.432 | 0.449 | 2.195 | 0.044 | 0.192 | 0.562 | 0.950 | 0.8498 |
| | | 500 | 0.299 | 0.304 | 2.282 | 0.039 | 0.093 | 0.579 | 0.950 | 0.8616 |
| | | 1000 | 0.207 | 0.213 | 2.422 | 0.032 | 0.045 | 0.596 | 0.949 | 0.8661 |
| | | 2000 | 0.153 | 0.154 | 2.098 | 0.028 | 0.025 | 0.535 | 0.945 | 0.8829 |
| ORACLE | 5 | 250 | 0.424 | 0.450 | 2.291 | 0.041 | 0.185 | 0.580 | 0.952 | 0.0024 |
| | | 500 | 0.292 | 0.306 | 2.397 | 0.038 | 0.089 | 0.599 | 0.955 | 0.0027 |
| | | 1000 | 0.206 | 0.213 | 2.445 | 0.032 | 0.045 | 0.598 | 0.950 | 0.0031 |
| | | 2000 | 0.150 | 0.154 | 2.190 | 0.029 | 0.024 | 0.551 | 0.952 | 0.0042 |

Table S5: Estimation results of $\boldsymbol{\theta}^\star$ under the linear working model for Example 2 with $K = 36$ and $n_k = 5000$. In each cell, mean over 500 replicates. TIME is the average running time per replicate in seconds.

| METHOD | $p$ | $n_0$ | SE | SSE | ARE | BIAS | MSE | MRR | CP | TIME |
|---|---|---|---|---|---|---|---|---|---|---|
| SUPERVISED | 5 | 250 | 0.642 | 0.608 | 1.000 | 0.028 | 0.440 | 0.000 | 0.936 | 0.0001 |
| | | 500 | 0.454 | 0.437 | 1.000 | 0.038 | 0.221 | 0.000 | 0.945 | 0.0001 |
| | | 1000 | 0.321 | 0.311 | 1.000 | 0.038 | 0.111 | 0.000 | 0.943 | 0.0001 |
| | | 2000 | 0.222 | 0.221 | 1.000 | 0.033 | 0.054 | 0.000 | 0.947 | 0.0002 |
| DRESS | 5 | 250 | 1.023 | 0.365 | 0.475 | 0.047 | 1.161 | -1.642 | 0.559 | 0.0132 |
| | | 500 | 0.696 | 0.265 | 0.498 | 0.063 | 0.539 | -1.433 | 0.582 | 0.0135 |
| | | 1000 | 0.499 | 0.191 | 0.490 | 0.054 | 0.277 | -1.482 | 0.577 | 0.0139 |
| | | 2000 | 0.359 | 0.137 | 0.466 | 0.042 | 0.146 | -1.680 | 0.576 | 0.0138 |
| PSS | 5 | 250 | 1.021 | 0.365 | 0.476 | 0.047 | 1.159 | -1.636 | 0.559 | 0.0113 |
| | | 500 | 0.694 | 0.265 | 0.499 | 0.063 | 0.537 | -1.423 | 0.582 | 0.0114 |
| | | 1000 | 0.497 | 0.191 | 0.492 | 0.054 | 0.274 | -1.463 | 0.580 | 0.0117 |
| | | 2000 | 0.356 | 0.137 | 0.471 | 0.042 | 0.144 | -1.639 | 0.578 | 0.0121 |
| PROPOSED | 5 | 250 | 0.473 | 0.450 | 1.808 | 0.044 | 0.233 | 0.471 | 0.930 | 1.4803 |
| | | 500 | 0.305 | 0.305 | 2.199 | 0.043 | 0.098 | 0.559 | 0.949 | 1.5037 |
| | | 1000 | 0.213 | 0.214 | 2.281 | 0.034 | 0.048 | 0.571 | 0.941 | 1.5099 |
| | | 2000 | 0.151 | 0.154 | 2.154 | 0.028 | 0.025 | 0.546 | 0.949 | 1.5151 |
| ORACLE | 5 | 250 | 0.421 | 0.452 | 2.321 | 0.041 | 0.182 | 0.586 | 0.947 | 0.0031 |
| | | 500 | 0.288 | 0.307 | 2.474 | 0.039 | 0.087 | 0.609 | 0.956 | 0.0028 |
| | | 1000 | 0.207 | 0.214 | 2.416 | 0.033 | 0.045 | 0.595 | 0.947 | 0.0031 |
| | | 2000 | 0.148 | 0.154 | 2.273 | 0.029 | 0.024 | 0.564 | 0.953 | 0.0041 |

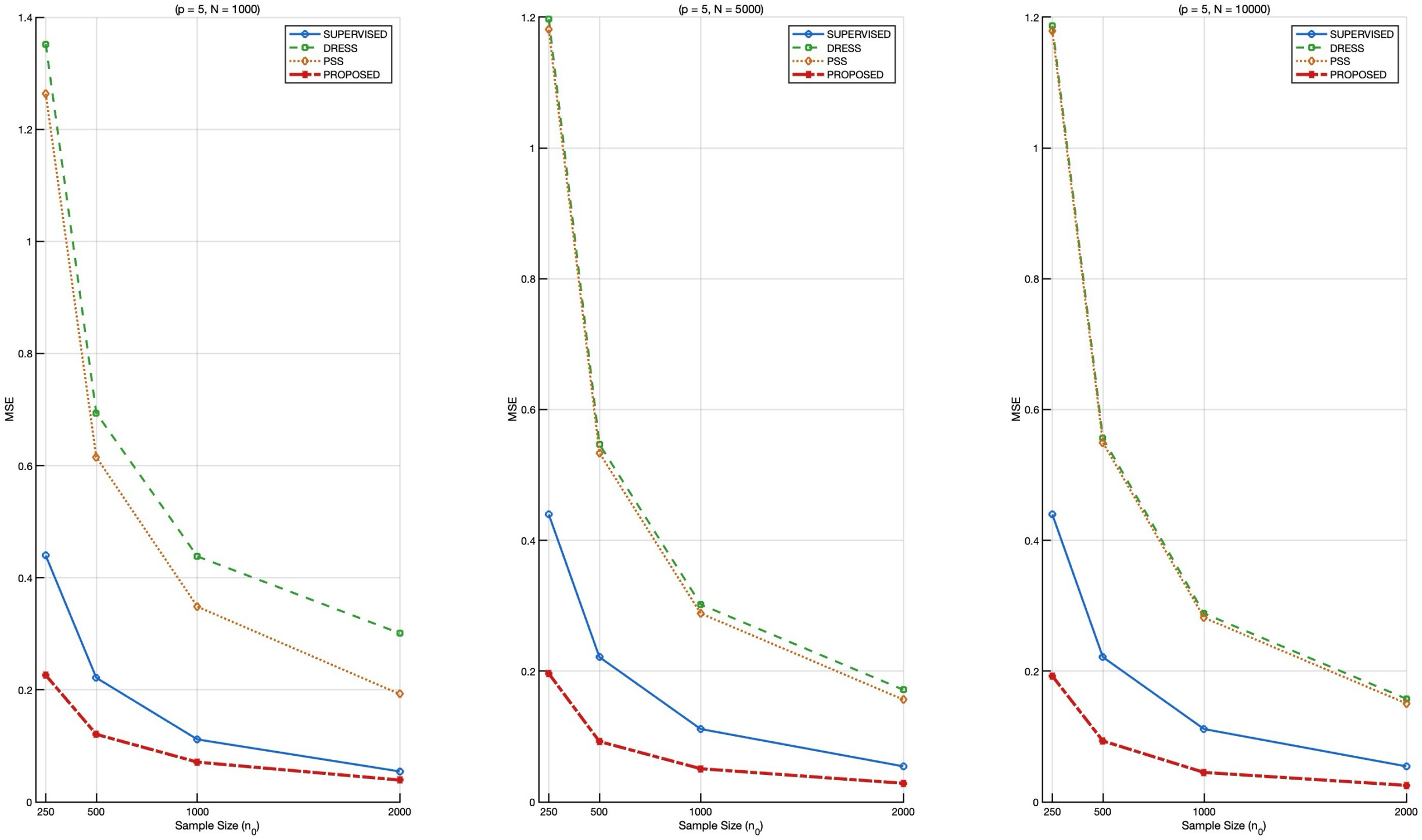


Figure S1: Example 1. Trends of MSE with the size of labeled data samples $n_0$ and the size of unlabeled data samples $n_k$.

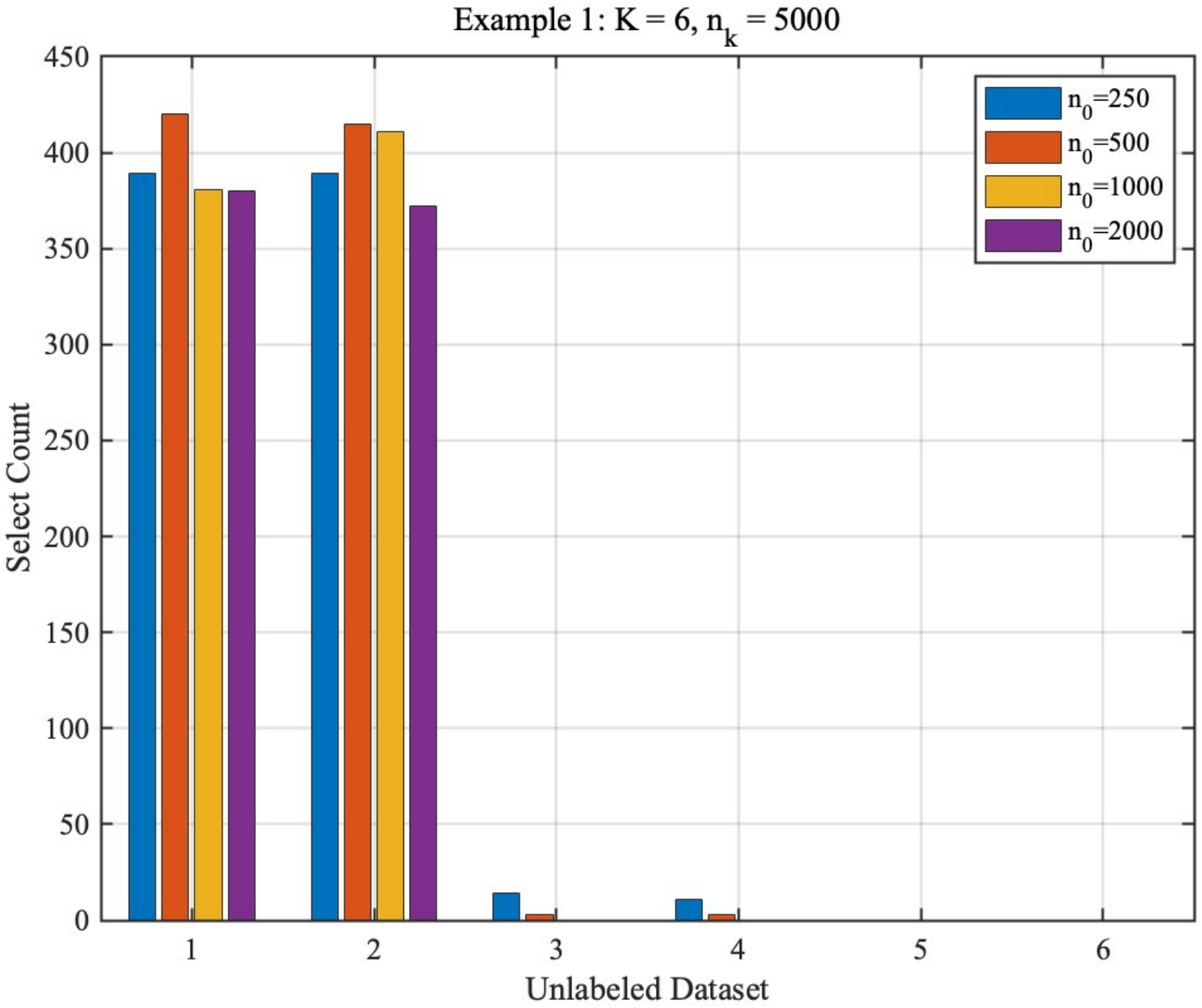


Figure S2: Example 1. Number of times unlabeled domains with different degrees of covariate shift are selected over 500 simulations. The size of each unlabeled domain is $n_k = 5000$, and the covariate dimension is $p = 5$. $K = 6$ unlabeled domains, with $\boldsymbol{\epsilon}^{\boldsymbol{\mu}} = (-0.01, 0.01, -0.5, 0.5, -1, 1)$ and $\boldsymbol{\epsilon}^{\boldsymbol{\Sigma}} = (0.01, 0.01, 0.5, 0.5, 1, 1)$.

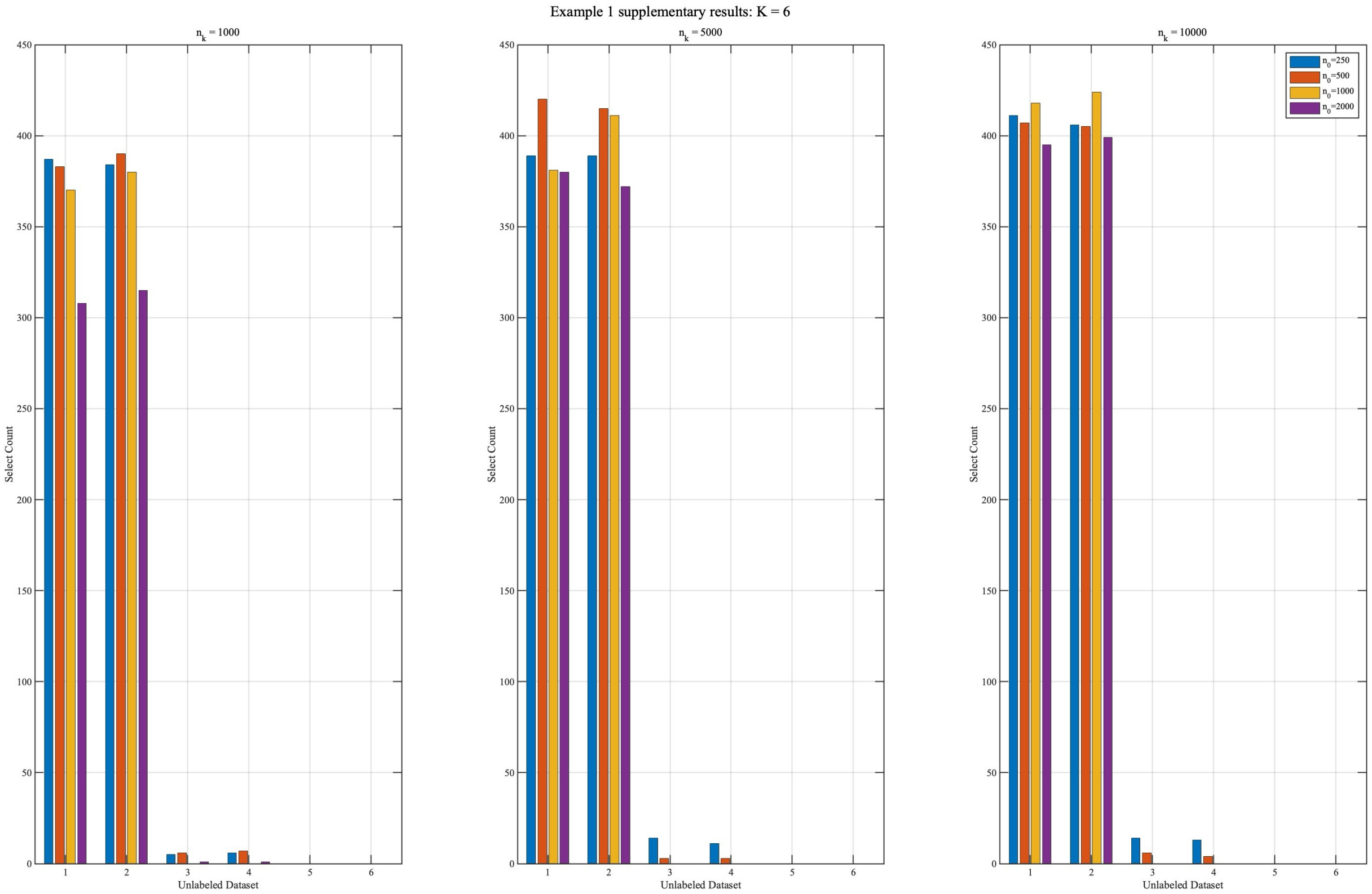


Figure S3: Example 1. Number of times unlabeled domains with different degrees of covariate shift are selected over 500 simulations. The size of each unlabeled domain is $n_k = 1000, 5000, 10000$, and the covariate dimension is $p = 5$. $K = 6$ unlabeled domains, with $\boldsymbol{\epsilon}^{\boldsymbol{\mu}} = (-0.01, 0.01, -0.5, 0.5, -1, 1)$ and $\boldsymbol{\epsilon}^{\boldsymbol{\Sigma}} = (0.01, 0.01, 0.5, 0.5, 1, 1)$.

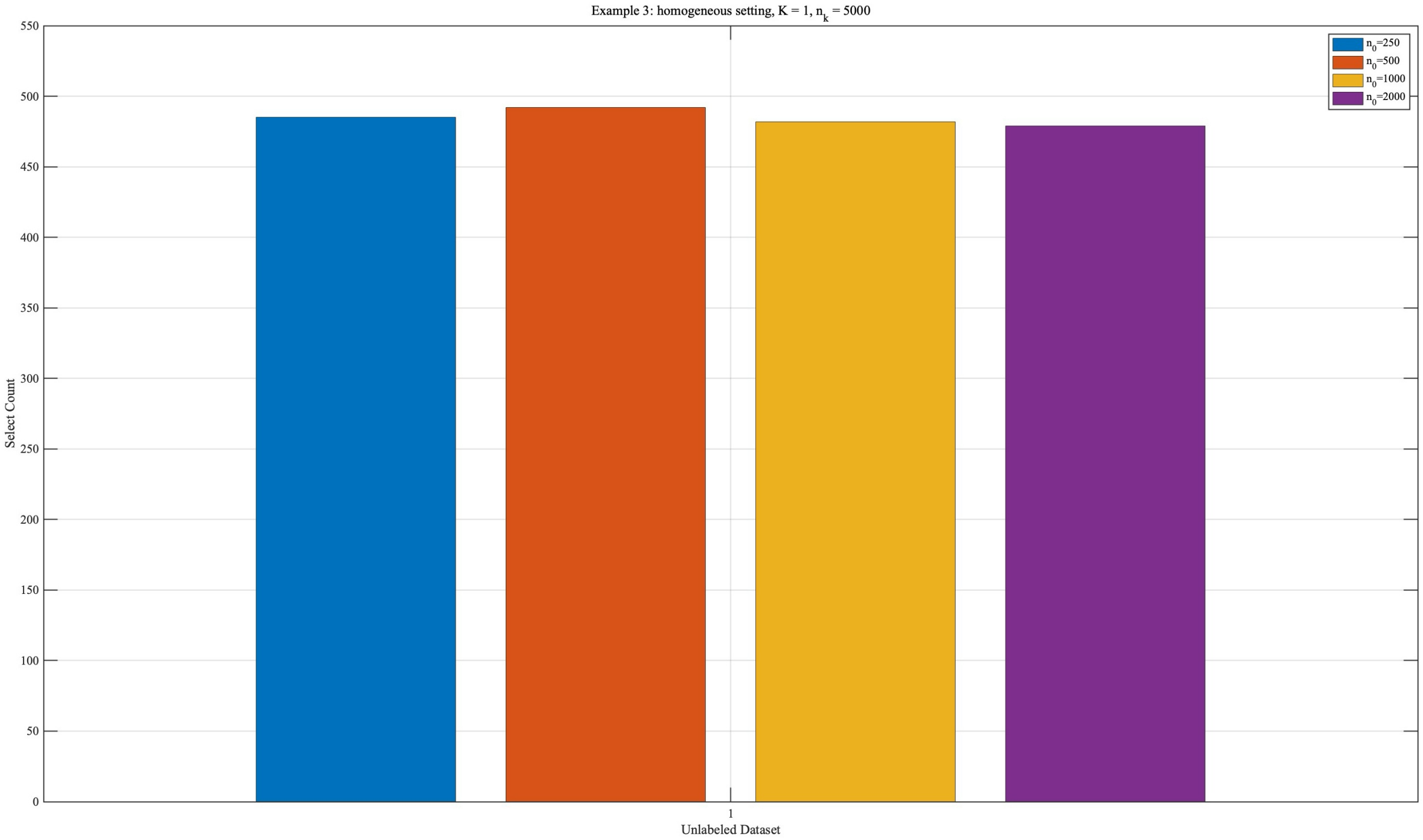


Figure S4: Example 3. Number of times the homogeneous unlabeled domain ($K = 1$) is selected over 500 simulations. The size of the unlabeled domain is $n_k = 5000$, and the covariate dimension is $p = 5$.

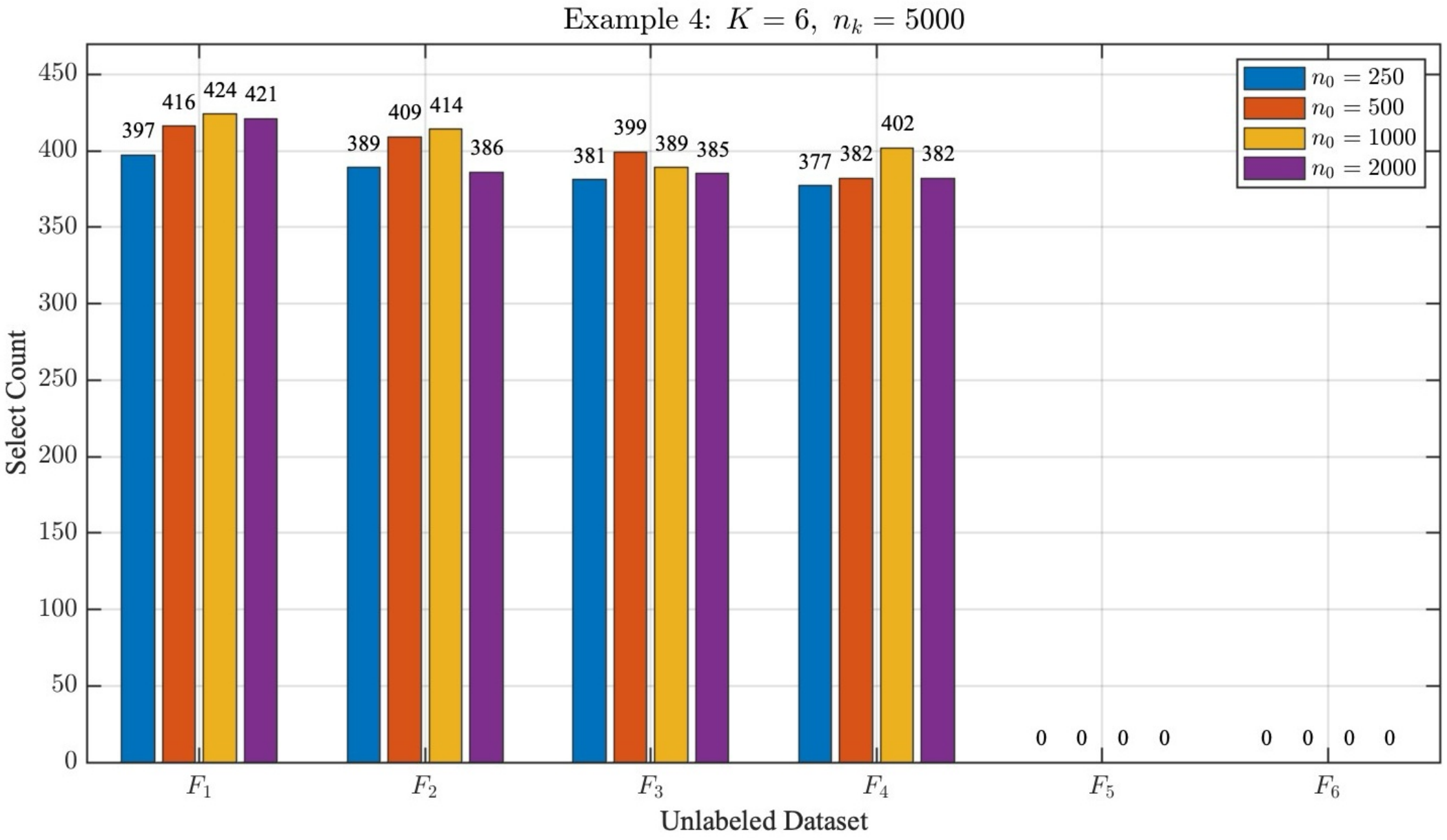


Figure S5: Example 4. Number of times each of the $K = 6$ unlabeled domains is selected over 500 simulations. The size of each unlabeled domain is $n_k = 5000$, and the covariate dimension is $p = 5$.

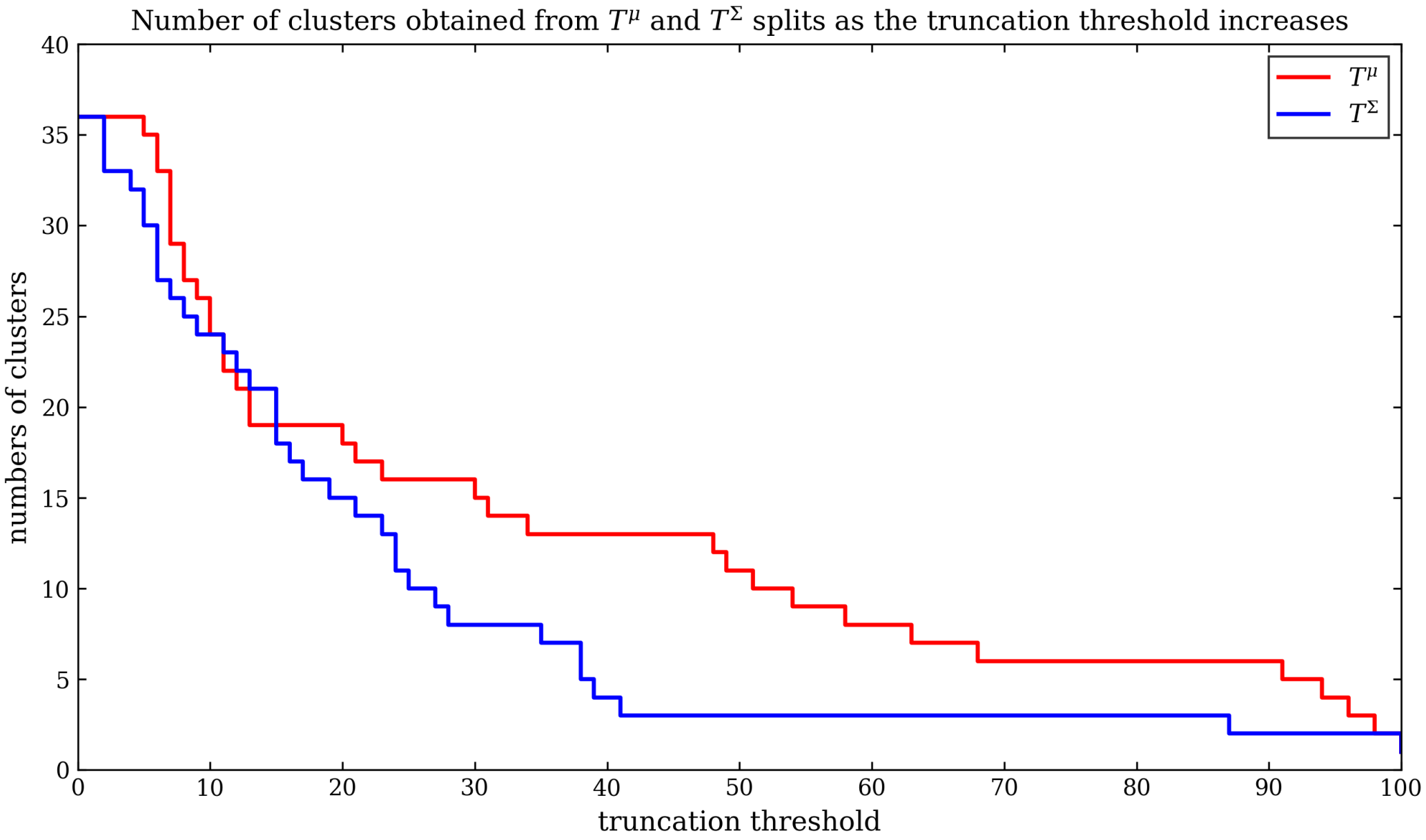


Figure S6: Number of clusters obtained from $\mathbb{T}^{\boldsymbol{\mu}}$ and $\mathbb{T}^{\boldsymbol{\Sigma}}$ as the pruning cutoff increases in one simulation.

Table S6: Estimation results of $\boldsymbol{\theta}^\star$ under the linear working model for Example 4 with $K = 6$ and $n_k = 5000$. In each cell, mean over 500 replicates. TIME is the average running time per replicate in seconds.

| Method | $p$ | $n_0$ | SE | SSE | ARE | BIAS | MSE | MRR | CP | TIME |
|---|---|---|---|---|---|---|---|---|---|---|
| SUPERVISED | 5 | 250 | 0.642 | 0.608 | 1.000 | 0.028 | 0.440 | 0.000 | 0.936 | 0.0001 |
| | | 500 | 0.454 | 0.437 | 1.000 | 0.038 | 0.221 | 0.000 | 0.945 | 0.0001 |
| | | 1000 | 0.321 | 0.311 | 1.000 | 0.038 | 0.111 | 0.000 | 0.943 | 0.0001 |
| | | 2000 | 0.222 | 0.221 | 1.000 | 0.033 | 0.054 | 0.000 | 0.947 | 0.0002 |
| DRESS | 5 | 250 | 0.852 | 0.362 | 0.620 | 0.049 | 0.794 | -0.806 | 0.617 | 0.0019 |
| | | 500 | 0.590 | 0.266 | 0.637 | 0.066 | 0.384 | -0.733 | 0.650 | 0.0019 |
| | | 1000 | 0.436 | 0.195 | 0.597 | 0.055 | 0.210 | -0.884 | 0.633 | 0.0021 |
| | | 2000 | 0.334 | 0.143 | 0.515 | 0.031 | 0.124 | -1.286 | 0.631 | 0.0025 |
| PSS | 5 | 250 | 0.848 | 0.362 | 0.626 | 0.049 | 0.785 | -0.785 | 0.617 | 0.0019 |
| | | 500 | 0.584 | 0.266 | 0.647 | 0.065 | 0.376 | -0.697 | 0.654 | 0.0019 |
| | | 1000 | 0.427 | 0.195 | 0.616 | 0.054 | 0.202 | -0.808 | 0.640 | 0.0021 |
| | | 2000 | 0.320 | 0.143 | 0.547 | 0.031 | 0.114 | -1.100 | 0.646 | 0.0025 |
| PROPOSED | 5 | 250 | 0.420 | 0.449 | 2.324 | 0.042 | 0.182 | 0.586 | 0.952 | 0.7241 |
| | | 500 | 0.287 | 0.304 | 2.495 | 0.043 | 0.086 | 0.612 | 0.958 | 0.7168 |
| | | 1000 | 0.208 | 0.213 | 2.395 | 0.036 | 0.046 | 0.590 | 0.948 | 0.7342 |
| | | 2000 | 0.154 | 0.154 | 2.082 | 0.029 | 0.025 | 0.532 | 0.946 | 0.7382 |
| ORACLE | 5 | 250 | 0.419 | 0.450 | 2.352 | 0.041 | 0.180 | 0.590 | 0.954 | 0.0026 |
| | | 500 | 0.286 | 0.305 | 2.515 | 0.042 | 0.085 | 0.615 | 0.959 | 0.0031 |
| | | 1000 | 0.204 | 0.213 | 2.497 | 0.036 | 0.044 | 0.605 | 0.953 | 0.0035 |
| | | 2000 | 0.149 | 0.155 | 2.229 | 0.029 | 0.024 | 0.559 | 0.951 | 0.0047 |


\end{document}